%% file: main.tex
\documentclass[a4paper,fleqn]{cas-sc}
\input{preamble}

\usepackage[authoryear]{natbib}

\begin{document}
\let\WriteBookmarks\relax

\shorttitle{Decision making in cancer treatment}

\shortauthors{Celani \& Puliafito}

\title [mode = title]{Decision making in cancer treatment:
  from optimal control to reinforcement learning}

\author[1,3]{Antonio Celani}%

\cormark[1]

\ead{antonio.celani@unito.it}

\credit{Conceptualization, Methodology, Writing}

\affiliation[1]{organization={Dipartimento di Oncologia, Universit\`a degli Studi di Torino},
    addressline={Regione Gonzole, 10},
    city={Orbassano (TO)},
    postcode={10043},
    country={Italy}
}
\author[1,2]{Alberto Puliafito}%

\ead{alberto.puliafito@unito.it}

\credit{Conceptualization, Methodology, Writing}

\affiliation[2]{organization={INOC, Istituto Nazionale Oncologico Candiolo; IRCCS},
    addressline={Viale della Ricerca 7},
    city={Candiolo (TO)},
    postcode={10060},
   country={Italy}
}
\affiliation[3]{organization={INFN Sezione di Torino},
    addressline={via Pietro Giuria 1},
    city={Torino},
    postcode={10125},
   country={Italy}
}

\cormark[1]

\cortext[cor1]{Corresponding author. These authors contributed equally.}

\begin{abstract}
The management of a cancer patient requires a sequence of decisions: which drugs to prescribe, at what dose, in what combination, and when to treat, withhold or monitor. These choices are made under uncertainty and unfold over timelines of months to years, with objectives that range from eradication to containment and surveillance.
Such sequential decision problems under uncertainty over extended horizons, in which each decision shapes the options available at the next, are the subject of decision-making theory.
This review describes how that theory, from optimal control to model-free reinforcement learning, applies to the scheduling of cancer treatment.
We organise the subject along two axes: how much the decision-maker knows about the dynamics of the system and how well they can measure its state.
The case of known deterministic dynamics with a perfectly
observed state is the object of classical optimal control theory. There, the Pontryagin principle and the Hamilton--Jacobi--Bellman equation provide the theoretical and computational tools to derive optimal controls. These methods extend to stochastic processes, which are the adequate description of small cell populations.
The assumption of perfect observability is very strong and almost always unrealistic. Relaxing it leads to problems where the state of the system is hidden and only partially observable, or where some model parameters are unknown.
This is the domain of partially observable Markov decision processes, which combine model-based inference with control theory. Finally, we consider the widespread and most difficult case where the model is not known or not trusted and reinforcement learning provides the tools to solve the optimisation problem using data. Each
step is developed from first principles for a physics readership and then
applied to minimal models of biologically and clinically relevant decision processes, ranging from deterministic population dynamics to simulated clinical trials.
\end{abstract}


\maketitle
\part{Cancer treatment as a decision process}
\input{sections/introduction}

\input{sections/historical}

\part{Deterministic, fully observable optimal control}
\label{part:oc}

\input{sections/oc_fundamentals}
\input{sections/cellcycle}
\input{sections/scheduling}
\input{sections/cytostatic}
\input{sections/toxicity}
\input{sections/immune}
\input{sections/resistance}

\part{Stochastic optimal control}
\label{part:soc}

\input{sections/soc_fundamentals}
\input{sections/birthdeath}
\input{sections/sr_stochastic}
\input{sections/twodrug}

\part{Partial observability}
\label{part:po}

\input{sections/pomdp}
\input{sections/rescan}
\input{sections/marrow_pomdp}

\part{Model-free decision making}
\label{part:rl}

\input{sections/rl_fundamentals}
\input{sections/trial_rl}
\input{sections/offline_rl}


\input{sections/conclusions}

\input{sections/acknowledgements}

\appendix
\input{sections/appendix}

\printcredits

\bibliographystyle{cas-model2-names}

\bibliography{cas-refs}


\end{document}

%% file: preamble.tex
\usepackage[T1]{fontenc}
\usepackage[utf8]{inputenc}
\usepackage{microtype}

\usepackage{amsmath,amssymb,amsthm,mathtools}
\usepackage{bm}
\usepackage{graphicx}
\usepackage{booktabs}
\usepackage{longtable}
\usepackage{needspace}
\usepackage{enumitem}
\usepackage{xcolor}
\usepackage{caption}
\usepackage{subcaption}
\usepackage{tikz}
\usetikzlibrary{arrows.meta,calc,positioning}
\usepackage{hyperref}
\hypersetup{
  colorlinks = true,
  linkcolor  = blue!45!black,
  citecolor  = green!35!black,
  urlcolor   = blue!45!black,
  bookmarksnumbered = true
}
\usepackage[capitalise,noabbrev]{cleveref}

\definecolor{Gblue}{HTML}{3B6FB5}
\definecolor{Sgreen}{HTML}{2F9E5E}
\definecolor{Morange}{HTML}{D98A2B}
\definecolor{Cred}{HTML}{C0392B}
\definecolor{Cmag}{HTML}{AD1457}

\theoremstyle{plain}
\newtheorem{theorem}{Theorem}[section]
\newtheorem{proposition}[theorem]{Proposition}
\newtheorem{lemma}[theorem]{Lemma}
\theoremstyle{definition}

\newtheorem{remark}[theorem]{Remark}

\usepackage[most]{tcolorbox}
\newtcolorbox{physicsbox}[1][]{
  enhanced, breakable,
  colback  = blue!3!white,
  colframe = blue!35!black,
  boxrule  = 0.5pt,
  left=6pt, right=6pt, top=5pt, bottom=5pt,
  fonttitle = \bfseries,
  #1
}
\newtcolorbox{clinicbox}[1][]{
  enhanced, breakable,
  colback  = orange!5!white,
  colframe = orange!55!black,
  boxrule  = 0.5pt,
  left=6pt, right=6pt, top=5pt, bottom=5pt,
  fonttitle = \bfseries,
  #1
}

\newcommand{\R}{\mathbb{R}}
\newcommand{\N}{\mathbb{N}}
\newcommand{\E}{\mathbb{E}}
\newcommand{\Prob}{\mathbb{P}}
\newcommand{\dd}{\mathrm{d}}
\newcommand{\e}{\mathrm{e}}
\newcommand{\p}{\partial}

\DeclareMathOperator*{\argmin}{arg\,min}
\newcommand{\ip}[2]{\left\langle #1,\, #2 \right\rangle}

\newcommand{\norm}[1]{\left\| #1 \right\|}
\newcommand{\Tr}{^{\!\top}}

\newcommand{\U}{\mathcal{U}}
\newcommand{\Ham}{\mathcal{H}}
\newcommand{\Lgen}{\mathcal{L}}
\newcommand{\Hmin}{\mathcal{M}}
\newcommand{\Val}{V}
\newcommand{\Ben}{\mathcal{B}}
\newcommand{\costate}{p}
\newcommand{\switch}{\sigma_{\!s}}

\newcommand{\Amax}{A_{\max}}
\newcommand{\EC}{\mathrm{EC}_{50}}
\newcommand{\Rz}{R}

\newcommand{\muth}{\theta}
\newcommand{\eps}{\varepsilon}

\newcommand{\cycfrac}{\varepsilon}
\newcommand{\cycfracu}{\varepsilon_u}

\newcommand{\gimm}{\gamma_T}

\newcommand{\Neff}{\widetilde{N}}
\newcommand{\Rcyc}{\mathcal{R}}


%% file: sections/introduction.tex
\section{Introduction}
\label{sec:intro}

A patient presents with a tumour and one or more drugs exist that could shrink it or keep it in check. The question is then one of scheduling: how much, how often, for how long, in what order and in which combination. An important factor that shapes therapeutic choices is the information that the clinician may obtain about the patient, at presentation and during therapy. What to measure, when and how to adjust or change the therapy in response to these observations, is an equally important part of the process.

These decisions, interventional and observational, are made sequentially, under uncertainty, in a dynamically evolving system where consequences are only partially observed and often delayed. Such problems fall within the scope of the theory of sequential decision-making.
The purpose of this review is to show how the different clinical decision-making processes encountered in cancer therapy can be cast in a formal mathematical language so that the question about optimisation can be addressed in precise terms.
This formalisation leads to algorithms that can help the clinician in planning and adapting the therapeutic choices.

Formulating the optimisation of cancer therapy as a control problem
requires the identification of three parts: the dynamics of the system, the admissible controls that enter the dynamics, and the objective. All of them pose serious challenges for the modellers. In particular, the choice of the cost function to minimise is at least as important as the dynamical model, and it is where clinical priorities and patient preferences enter the problem.

The use of compact mathematical models, in decision theory as well as in all other fields of science, provides powerful prediction tools but is exposed to the bias that assumption-heavy approaches bring with them. At the other end of the spectrum, data-driven approaches are less affected by bias but suffer from the variance due to sampling. In this review we will describe the arc from classical optimal control theory, where the problem is \emph{planning} based on a model of dynamics and cost, to reinforcement learning, where the decision-maker faces the problem of \emph{learning} the best course of action from data.

\subsection{What decision-making theory is about}
\label{sec:intro-scope}
\begin{figure}[!htbp]
\centering
\includegraphics[width=\linewidth]{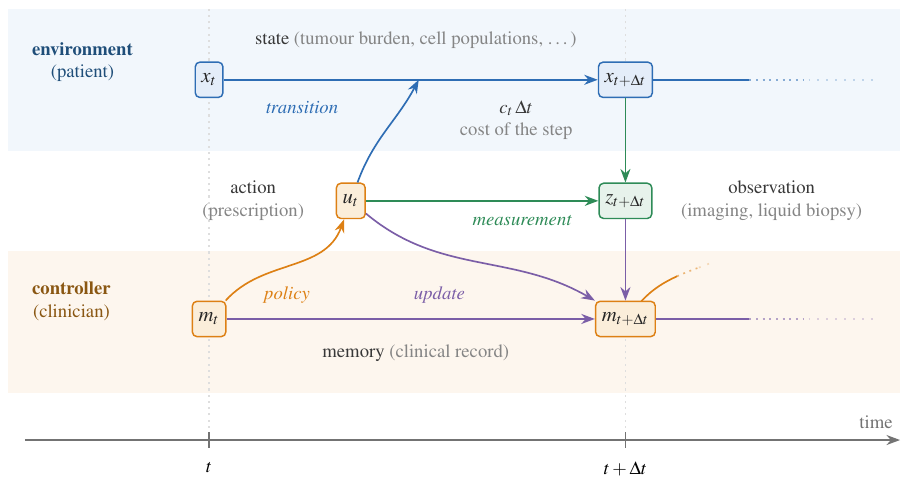}
\caption{\textbf{The causal structure of the decision-making process.}
The decision-maker, environment, actions and observations are described by dynamical variables; costs are scalar real variables. Arrows depict a causal relationship, which can be probabilistic in nature. The policy dictates the action to take in a given memory state. The action influences the state of the environment and jointly they influence the observation. Finally, the update takes stock of the action taken and observation received and modifies the memory state.} 
\label{fig:decision_loop}
\end{figure}

\Cref{fig:decision_loop} shows the basic structure of a decision-making process. The language of decision-making is general and abstract, so as to accommodate applications ranging from robotics to human decision-making.

At any given step in time, the decision-maker, also known as the controller (here the clinician), makes a decision (a prescription, which could be administering one or more drugs at certain doses, or ordering a test) based on its current information (the clinical record). The environment (the patient) is characterised by a state which can change in response to the decision made by the controller and which determines what the controller will be able to observe (a scan, a blood count).
Based on what it has decided and the observations that have been made, the controller will update its information state and will be in a position to repeat the process at the next time-step. At each step, an immediate cost is accrued and the objective is to minimise the cumulative cost over a definite time horizon, often a very long one.
If the system is stochastic, the objective to minimise is the expected cumulative cost.

A first important classification regards the memory, or information state, of the decision-maker. If it contains only the current time ($m_t=t$) one says that the controller is executing an \emph{open-loop schedule}. In any other case where the decision is based also on some informative observation about the patient one speaks of \emph{feedback control}. In general optimal feedback controls have costs no larger than those of open-loop ones, because they exploit information.

\begin{figure}[!htbp]
\centering
\includegraphics[width=\linewidth]{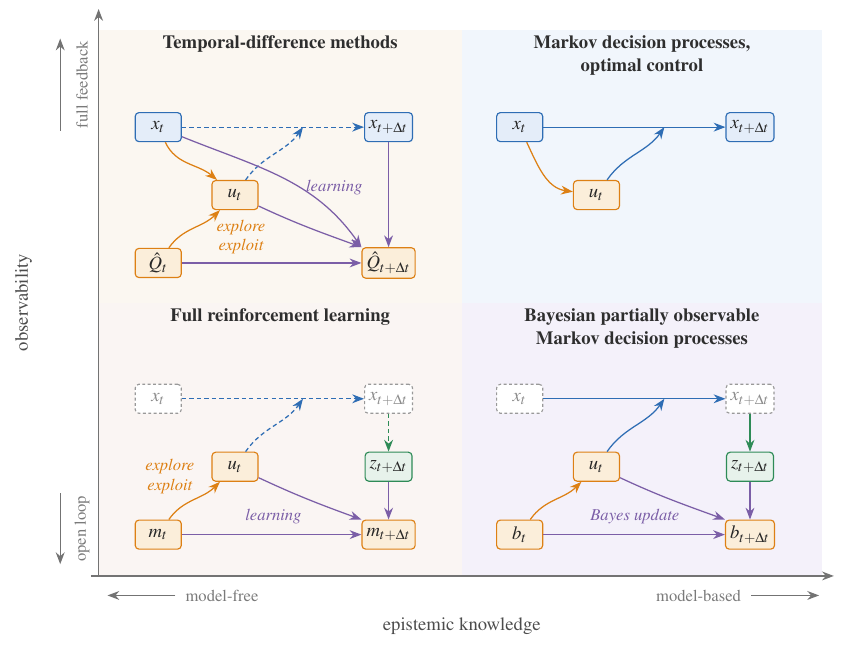}
\caption{\textbf{Classification of decision problems by model knowledge and observability.}
The four broad classes of decision-making problems, organised by the degree of knowledge that the decision-maker has about the dynamics of the environment and the degree of observability of the environment state. Each corner of the diagram requires different, yet interconnected, algorithmic approaches. The state of the system $x_t$, together with the control $u_t$, determines the probability of the next state $x_{t+\Delta t}$ as well as the observation available to the decision-maker $z_{t+\Delta t}$. The memory of the decision-maker can take the form of a belief $b_t$, i.e. a probability distribution over hidden system states and/or parameters, for Partially Observable Markov Decision Processes (POMDPs). In model-free approaches it can be an estimate $\hat{Q}_t$ of the expected costs that a given action will incur, from a given state, following a given policy in the future, or take more complex forms here abstractly represented as $m_t$.}
\label{fig:decision_map}
\end{figure}

How the decision-maker acts is strongly influenced by what they know about the dynamical laws that govern the environment and its interaction with them, as well as by how accurate their representation of the world is, i.e. how precise their observations are.

An omniscient decision-maker (upper right corner of \cref{fig:decision_map}) perfectly knows and perfectly observes the environment and the decision-making is a question of \emph{planning} and is therefore reduced to a sequential optimisation problem. This is the setting of \emph{optimal control theory} which is discussed in its deterministic setting in \cref{part:oc} and in the stochastic one in \cref{part:soc}. Both are instances of the more general theory of \emph{Markov decision processes}.

A decision-maker who has only imperfect access to the state variables (partial observability) yet fully knows the laws governing the system and the way observations are generated is facing a problem of \emph{planning under uncertainty}. This includes situations where only a subset of dynamical variables is accessible to the decision-maker, and/or there is uncertainty about the parameters in the trusted model. The decision-maker is still facing a computational problem, of much greater difficulty in general. When the decision-maker has a perfect memory of its past interactions with the world, this becomes a \emph{Bayesian} Partially Observable Markov Decision Process (POMDP; lower right corner of \cref{fig:decision_map}). This is taken up in \cref{part:po}.

When observability is perfect but the knowledge of the world's laws is absent or cannot be trusted we are in the domain of \emph{model-free control} (upper left corner of \cref{fig:decision_map}). The problem here is to \emph{learn} how to make decisions and relies on data, either collected by interaction with the environment
by a trial-and-error process, or available beforehand. The optimisation problem here must be solved using samples and the techniques of \emph{stochastic approximation} are the basis of \emph{Reinforcement Learning} approaches. We discuss them in \cref{part:rl}.

Finally, when observability is limited, models are not available, and memory is imperfect, the problem falls within the scope of modern reinforcement learning methods, a setting that covers most real-life decision problems.

\subsection{How to read this review}
\label{sec:intro-guide}

\Cref{sec:historical} is a self-contained history of scheduling in oncology and
can be read alone. Its closing subsection maps each historical episode onto the
section that formalises it.
Readers who want the control theory should begin at
\cref{sec:oc-fundamentals} and may then take any application section.
Readers interested primarily in resistance may read
\cref{sec:resistance,sec:sr-stoch,sec:rescan} as a sequence. Readers
interested in what can be learned from data can focus on
\cref{sec:rl,sec:trial-rl,sec:offline-rl}.
A direct comparison between full and partial observability is made for the bone-marrow toxicity model in \cref{sec:toxicity} and \cref{sec:marrow-pomdp}.
Cure probabilities and arising resistance to drugs are stochastic effects treated in \cref{sec:bd,sec:sr-stoch,sec:twodrug}.

The fundamentals sections
(\ref{sec:oc-fundamentals}, \ref{sec:soc}, \ref{sec:pomdp}, \ref{sec:rl}) and
the historical survey (\cref{sec:historical}) are expository, and are written
with the intent that they should be readable by a physicist without a background in either decision-making theory or
oncology. The applications are worked examples, not a survey of
published results. Each takes a minimal model, states its assumptions, solves
it numerically or in closed form, reports the results and critically examines the relationship with the literature. The
applications mostly depend on the fundamentals of their own Part. Some of the
findings appear to be new. 

\paragraph{What is not in the review.}
Radiotherapy appears in \cref{sec:historical} for
its historical role in fractionation, but the spatial dose-planning problem
that dominates its modern literature is not treated.
Pharmacokinetics enters only through the observation that writing a saturating
concentration--effect relation in terms of the concentration, instead of the dose,
preserves control-affinity (\cref{sec:gsm-drugs}). Spatially resolved models,
angiogenesis, and the mechanics of tumour growth are outside the scope. Of
machine learning, only the parts relevant to the decision problem are treated here; deep
architectures, representation learning and the empirical literature on
simulator-trained policies are only briefly surveyed in \cref{sec:rl-oncology}.

\paragraph{Set-off boxes and notation.} A \emph{physics box} states the interpretation
of a result in the language of dynamical systems, Hamiltonian systems or statistical mechanics; it may be skipped without loss of continuity. A
\emph{clinical box} states what the result may (or may not) imply for practice.

Notation is collected in \cref{app:notation}.

Note that throughout this review \emph{agent} denotes a drug, as in \emph{single-agent therapy}; the decision-maker is the
\emph{controller}, or the \emph{learner} in Part~\ref{part:rl}. Readers whose
background is reinforcement learning, where the agent is the decision-maker,
will need that substitution throughout.

\paragraph{Introductory readings.} An excellent introduction to the physics of cancer is given in the book by \citet{laporta2017physics}. A reader looking for background on control theory should start from \citet{bechhoefer2021control}. A pedagogical introduction to sequential decision-making processes is \citet{littman1996algorithms} and the standard reference for Reinforcement Learning is the book by \citet{suttonbarto2018}.

%% file: sections/historical.tex
\section{The cancer treatment scheduling problem: a historical review}
\label{sec:historical}

\subsection{Nitrogen mustard, antifolates and the origins of chemotherapy}
\label{sec:hist-origins}

The first chemical agent to become an approved cancer therapy has its origin in
an episode of the Second World War~\citep{conant2020great}. During the Italian
campaign, on 2 December 1943, German bombers attacked the Allied-held port of
Bari, where several ships were docked, in a raid the press called ``a little
Pearl Harbor''. Among the vessels destroyed was the \emph{SS John Harvey}, an
American ship carrying a secret cargo of 2000 M47A1 mustard gas bombs, held
against the possibility that Germany might resort to chemical warfare. The
disaster caused more than 2000 casualties, among them military personnel and
civilians with chemical burns and lung damage. The investigation of the
unexplained blisters and burns was assigned to Dr Stewart Francis Alexander, a
medical expert in chemical warfare with the United States Army, who systematically collected blood samples from survivors and performed autopsies on the deceased. His
investigation established that mustard gas selectively depleted white blood
cells in exposed patients, which suggested its use against leukaemia. Together
with evidence collected in 1942 from a secret experiment led by the
pharmacologists Louis Goodman and Alfred Gilman at Yale, this led to the first
approval of mechlorethamine, a nitrogen mustard compound sold under the brand
name Mustargen, as a chemotherapeutic drug by the Food and Drug Administration
in 1949.

In the same years Sidney Farber took other important steps towards the use of
antifolates against childhood leukaemias, work that led to the approval of
methotrexate as an anticancer therapy in
1953~\citep{farber1948temporary,farber1956advances}. Methotrexate is a structural analogue of vitamin B9 that blocks cancer cells in the S phase of the cell cycle, inducing cell death.
Separately, in the
mid-1950s, Li and Hertz obtained with methotrexate the first complete remission
of a solid tumour ever witnessed, in choriocarcinoma~\citep{li1956effect}.

The first results were encouraging, but two major
difficulties emerged immediately: (i) the acquisition of resistance, cells
rapidly ceasing to respond to the drug, and (ii) severe off-target toxicity, in
the form of bone marrow suppression, gastrointestinal mucositis and acute
kidney injury.

Drugs of such potency posed a practical problem at once, that of finding the
best compromise between tumour regression, overall survival or time to
progression, and quality of life, by choosing the right dose and the right
timing of treatment. Cancer treatment was formulated as an optimisation problem
as early as the 1960s for radiation
therapy~\citep{bahr1968method,oleinik1965application}, and the first optimal
control formalisations for chemotherapy appeared from the
1970s onwards~\citep{lincoln1970tumor,swan1977optimal,swan1980optimal}. Any
such formalisation rests on a quantitative description of tumour growth and of
the action of the drug upon it, a modelling literature reviewed by
\citet{jarrett2018}. The choice of the best dose and schedule is inherently an
optimisation problem, in which the effect of the drug on tumour cells is
assessed while toxicity is kept low; other aspects may also enter the
objective, such as avoiding or delaying resistance, organisational needs, drug
costs and many further factors.

\subsection{The log-kill hypothesis and the maximum tolerated dose}
\label{sec:hist-logkill}

In the decades following the approval of methotrexate, several other cytotoxic
chemotherapies were introduced, with different mechanisms of action: alkylating
agents (DNA-damaging, such as mechlorethamine), platinum-based compounds (DNA
crosslinkers, such as oxaliplatin), antimetabolites (inhibiting DNA synthesis,
such as methotrexate), plant alkaloids and microtubule inhibitors (such as
vincristine or paclitaxel), topoisomerase inhibitors (blocking DNA replication,
such as doxorubicin) and cytotoxic antibiotics (DNA intercalators, such as
bleomycin).

Chemotherapeutics generally have a direct dose--response relation for efficacy,
are associated with marked myelosuppression and toxicity, and have a limited
therapeutic window, a small range of concentrations in which the effect is
large and the toxicity manageable. Formulation was traditionally intravenous,
requiring the patient to be present at the hospital on selected days of each
cycle for several cycles. The cycles could not be prolonged because of the
strength of the side effects. The classical scheme of treatment for these drugs
was therefore to administer the maximum tolerated dose (MTD) every few weeks,
so that the patient recovers between doses. The MTD is established during
phase~I clinical trials, followed by single-arm phase~II trials that establish
how effective the drug is at that dose. In the terms of classical optimal
control, a therapy based on the MTD is a bang--bang control, one that takes
only the extreme values of its admissible range.

The MTD paradigm was given its mathematical basis by the work of Skipper,
Schabel and Wilcox~\citep{SKIPPER:1964aa}, derived directly from the behaviour
of bacterial cell populations exposed to antibacterial agents. Their findings
provided evidence that each round of chemotherapy kills a constant fraction of
cells, not a constant number, hence the name ``log-kill hypothesis''. In the log-kill framework the effect of the drug
enters the dynamics of tumour growth as a first-order kinetic term, which
accounts for the constant fraction of cells killed at a given dose.

The log-kill hypothesis therefore predicts that killing the entire tumour, or
maximising tumour kill without risking the patient's life, requires treatment
at the maximum possible dose, with rest periods in which the patient recovers
from the induced toxicity. Evidence that tumours relapse after several cycles
of chemotherapy was nevertheless mounting. In a number of later studies Skipper
and coworkers developed the important intuition that combining treatments with
different chemotherapeutic drugs is more effective than administering one drug
after the other. Their findings held under three hypotheses: that the drugs
have independent mechanisms of action, that they do not induce
cross-resistance, and that their toxicities do not overlap, so that clinicians
may give full doses of each drug simultaneously. Under these assumptions the
surviving fractions multiply, and the logarithmic character of the kill is
preserved.

These discoveries led to significant advances in the design of chemotherapy,
among them two celebrated trials: VAMP (vincristine, amethopterin, i.e.\ methotrexate, 6-mercaptopurine
and prednisone)~\citep{freireich1964quadruple} and MOPP (mechlorethamine, the
vincristine brand Oncovin, procarbazine and
prednisone)~\citep{devita1970combination}, for childhood leukaemias and
Hodgkin's lymphoma respectively, which combined four different drugs and
achieved remission rates without precedent.

\subsection{Norton--Simon and dose density}
\label{sec:hist-nortonsimon}

In parallel, the approaches that had given very promising results in
haematological tumours were being tested in solid tumours, with less promising
outcomes. By the
mid-1970s it was clear that in many forms of cancer, solid tumours in particular, the
remissions induced by combination therapy often did not last. The emergence
of drug resistance, already well documented, explained part of this, but not
the observation that many patients, rechallenged with the same drug or drug
combination, would respond again, as a population selected for resistance
should not.

That question prompted Norton and Simon to investigate the relation between the
size of tumours and their response to
therapy~\citep{norton1977tumor,Norton:1986aa,nortonsimon1976}. Because log-kill
has a given dose remove a constant \emph{fraction} of the cells, it predicts a
fractional rate of regression that is the same whatever the size of the tumour.
Clinically, however, small tumours regress much faster than large
ones. The explanation was found in the growth rate of large as against small
tumours. Saturating growth, Gompertzian for
example~\citep{laird1964dynamics,laird1965dynamics}, was already known to
describe many tumours better than simple exponential growth, and introduces a
nonlinear growth rate with a finite carrying capacity. This breaks the log-kill
hypothesis, in which cell kill is independent of the growth rate. Cytotoxic
drugs typically target dividing cells, which in an exponentially growing
population are a constant fraction. If the growth rate depends on tumour size,
that no longer holds, because the fraction of dividing cells then depends on
size, and large tumours are in consequence less sensitive than small ones. In
Norton--Simon models the effect of the drug therefore enters the tumour growth
dynamics as a term proportional to the nonlinear growth rate.

Because the same factor multiplies both kill and growth, the model has two
consequences. First, the rate of regression under therapy tracks the growth
rate the tumour had before therapy began, so under a saturating law, where a
small tumour grows faster in proportion than a large one, small tumours regress
faster; this is the observation the hypothesis was constructed to explain.
Second, the rate of cytoreduction has an upper bound. At the burden where
recruitment balances loss the proportional growth rate equals the loss rate by
definition, so an agent acting only on cycling cells can reduce the burden no
faster than twice that loss rate, however potent it is. In a large tumour
cytoreduction is therefore slow because few cells are proliferating.
\Cref{sec:ns-efficiency} makes both statements quantitative, in the derivatives
\cref{eq:ns_efficiency} and the plateau bound
\cref{eq:ns_plateau_bound}.

Norton and Simon proposed accordingly to avoid treatment breaks as far as
possible, since these permit unwanted rapid regrowth, particularly once therapy
has started, and argued that ``intensified'' treatment, sometimes called
dose-dense therapy, might confer a benefit. Instead of increasing the dose,
the Norton--Simon approach increases the frequency of treatment, thereby
reducing the drug-free rest periods, and combines therapies in alternation so
as to reduce treatment holidays. Dose-dense approaches have been implemented
successfully in clinical practice for early breast
cancer~\citep{fornier2005dose,citron2008dose}, lymphoma and non-small-cell lung
cancer~\citep{lyman2012systematic}, ovarian~\citep{gong2023dose} and urothelial
carcinoma~\citep{sternberg2001}.

\subsection{Goldie--Coldman and the probability of resistance}
\label{sec:hist-goldiecoldman}

Predicting, and better still avoiding, the emergence of resistance was a
concern in oncology from the moment chemotherapy was discovered. In the early
experiments conducted at Yale in 1942 with nitrogen mustard, and in the first tests
carried out by Sidney Farber with aminopterin, it was already clear that the
drugs induce a definite and measurable response and that cells may become
refractory during treatment~\citep{goodman1946nitrogen,farber1948temporary}.

Goldie and Coldman tackled the problem mathematically in
1979~\citep{goldiecoldman1979,goldie1982rationale}, starting from the classic
work of Luria and Delbr\"uck on the emergence of resistance in bacterial
populations. Their theory predicts that the probability that a tumour of $N$
cells contains no resistant cell falls as $\e^{-\alpha N}$, with $\alpha$ the
mutation rate per cell division. Since a detectable tumour contains at least $N_d\simeq 10^9$ cells,
and mutation rates are estimated to be no smaller than
$10^{-8}$--$10^{-9}$~\citep{chu1968mammalian, shapiro1972mutagenesis,
tlsty1989differences, araten2005quantitative, araten2010quantitative,
bozic2010accumulation, diaz2012molecular, bozic2013evolutionary,
bozic2014timing, bozic2017resisting, russo2019adaptive}, this simple argument
predicts that a tumour carries resistant cells by the time it is detectable,
with probability close to one.

For a treatment with two drugs whose cross-resistance mutations are negligible,
\citet{goldiecoldman1979} obtained instead a probability of escaping resistance
that scales as $\e^{-\alpha^{2}N\log_{2}N}$, a slower decay than in the
single-mutation case. The problem is inherently stochastic, since the mutations occur at random
and are Poisson distributed. The optimisation of treatment moreover requires
the impact of a present choice on future and unknown stochastic events to be
assessed, with outcomes known only much later, so that the correct
responsibility for a given cost must be assigned to a specific past action
across a long delay.

In the case of two drugs, while the probability of a double mutant is smaller
for small tumours, the probability of carrying a double mutant becomes close to one
soon after that of carrying a single one, with a number of important
consequences for treatment strategy: (i) in post-surgical disease, starting
treatment while the tumour is small is critical if resistance is to be avoided;
(ii) when treatment is early, drug combinations are more effective than a
single drug; (iii) when simultaneous combinations are not tolerable,
alternation beats giving single drugs for several cycles and then switching.

The clinical evidence supporting the Goldie--Coldman hypothesis is, however,
limited~\citep{michor2015improving,strobl2023treatment}. A clinical trial in
patients with resectable mammary carcinoma and more than three positive
axillary lymph nodes compared alternating with sequential regimens of
doxorubicin and CMF (cyclophosphamide, methotrexate and fluorouracil), and
established a significant advantage for the sequential
regimen~\citep{bonadonna1995sequential}. Another trial, evaluating alternating
and sequential regimens of docetaxel and doxorubicin as first-line chemotherapy
for metastatic breast cancer, obtained similar results for the two
strategies~\citep{paridaens2003randomized}. In these clinical settings, at
least, the Goldie--Coldman hypothesis requires refinement before it describes
how resistance eventually develops and what it does to treatment.

\subsection{Radiotherapy: fractionation and the optimisation of dose in space}
\label{sec:hist-radiotherapy}

Alongside the emergence of chemotherapy, radiotherapy was evolving rapidly into
another highly effective anticancer modality. It was born at the end of the
nineteenth century and took its first steps towards the improvement of dosage
around the end of the 1920s, when Ferroux and Regaud showed that fractionation
of the dose in animal models preserves the skin while maintaining the effect of
radiation on testicular tissue~\citep{ferroux1927discordance}. Building on
these findings, Coutard applied prolonged, fractionated X-ray treatment
systematically to cancers of the tonsillar region, hypopharynx and larynx, and
reported his clinical results in 1932~\citep{coutard1932roentgentherapy}. The
success of Coutard's approach helped to establish fractionation in clinical
radiotherapy and contributed to the abandonment of single-dose treatment.

Subsequent technological advances allowed physicists to deliver much higher
doses much deeper in the tissue. Where the optimisation of chemotherapy
concerned mostly dose and timing, the optimisation of radiotherapy concerned
mostly dose and spatial confinement, so as to spare healthy tissue from
undesired damage. After the work of Leksell, radiotherapy was used as an
alternative to surgery for brain tumours, through the development of
stereotactic convergence, a dedicated technique that allows the rays
to converge on the region of interest while minimising the off-target
dose~\citep{larsson1958high, leksell1951stereotaxic,
leksell1971stereotaxis, lunsford1996leksell}.

Radiotherapy then evolved through increasingly precise optimisation of the
spatial dose distribution. Megavoltage machines and CT-based three-dimensional
planning made it possible to improve tumour coverage while reducing the
irradiation of normal tissue, and treatment planning became an explicit
mathematical optimisation problem governed by dose objectives and organ-at-risk
constraints~\citep{brahme1988optimization,bortfeld2006imrt}. Image-guided and
adaptive radiotherapy subsequently closed the optimisation loop, allowing
treatment plans to be evaluated and modified in response to anatomical changes
observed during therapy.

\subsection{The tumour microenvironment and metronomic therapy}
\label{sec:hist-microenvironment}

Between the 1970s and the 2000s a number of discoveries documented
the role of the tumour microenvironment. Tumours beyond a few millimetres
were found to require a dedicated system of blood vessels to support oxygenation and
hence growth, which fuelled research on how to block
that process in order to block tumour growth, in antiangiogenic
therapy~\citep{folkman1971tumor,kim1993inhibition,hanahan1996patterns}. It was
also established that tumours share a number of features of wounded tissue,
pointing to a non-resolving state of inflammation around them which itself
drives a perpetual state of tissue remodelling and immunosuppressive
inflammation~\citep{dvorak1986tumors,dvorak2015tumors}. Work by Bissell and
others showed that malignancy in cancer cells depends also on the signals
exchanged with the extracellular matrix, which may override the effect of
genetic mutations~\citep{nelson2006extracellular}.

In the first decades of the twenty-first century, further contributions of the
tumour microenvironment were identified: the role of cancer-associated
fibroblasts in promoting tumour
growth~\citep{bhowmick2004tgf,kalluri2006fibroblasts,orimo2005stromal}, the
contribution of immune cells transitioning from antitumour effectors to
immunosuppressive
cells~\citep{koebel2007adaptive,dunn2002immunoediting,dunn2004three}, and the
existence of complex preparatory signalling events that prime metastatic sites
for the arrival of cells shed by the primary
tumour~\citep{peinado2012melanoma,hoshino2015tumour,kaplan2005vegfr1}. From the
point of view of modelling, tumour-cell-autonomous reasoning gives way to
multi-component dynamical systems, in which the tumour interacts with other
compartments and the outcome of treatment is determined by the combined action
of those compartments and by the impact of the drug on each of them and on
their interaction.

\label{sec:hist-metronomic}

Research into tumour vascular biology revealed that the long drug holidays
necessitated by chemotherapy-induced bone marrow toxicity inadvertently allow
the tumour vasculature to recover, and thereby drive
relapse~\citep{klement2000continuous,browder2000antiangiogenic,hanahan2000metronomic}.
To avoid such extended treatment breaks, ``metronomic'' therapy was introduced,
which relies on the frequent administration of lower doses. This is by
definition a continuous, or singular, control, one taking values between the
minimum and the maximum.

Enabled by the development of orally bioavailable chemotherapeutics, clinical
trials established the efficacy of metronomic therapy in breast
cancer~\citep{colleoni2002low} and subsequently demonstrated favourable
immunomodulatory effects~\citep{ghiringhelli2007metronomic}. Later studies
evaluated metronomic therapy across several other malignancies, showing clear
benefits in inhibiting tumour angiogenesis, in modulating host immunity, and in
targeting tumour cells, their progenitors and neighbouring stromal cells.
Metronomic regimens also demonstrated superior overall toxicity profiles,
particularly for frail patients, alongside lower costs and easier
administration than standard MTD
schedules~\citep{bocci2016pharmacokinetics,andre2014metronomics}.

\subsection{The advent of targeted therapies and immunotherapy}
\label{sec:hist-targeted}

While most of the progress described so far was made in the context of
chemotherapy, cancer treatment protocols were transformed by the introduction
of targeted therapies. These followed important research on oncogenes, the
subset of genes in the genome that are mutated or abnormally overexpressed in
cancer cells and are responsible for uncontrolled growth, proliferation and
survival. Targeted drugs, the innovation of the 2000s, are directed selectively
at oncogene products (trastuzumab at the HER2 receptor in breast cancer, imatinib at
the BCR--ABL fusion protein in chronic myeloid leukaemia) and later at other
cancer-related genes~\citep{sawyers2004targeted,a2015targeted}. Unlike
non-specific cytotoxic chemotherapy, these agents
induce significant disease regression with far fewer severe side effects. Their
higher specificity, however, made them more vulnerable to secondary resistance,
which rapidly emerged as a major limitation when the agents were used singly.

A number of trials were therefore
devoted to assessing the efficacy of drug
combinations~\citep{bozic2010accumulation,allazikani2012combinatorial,lopez2017combine}
as an alternative strategy for avoiding or delaying it. The share of clinical
trials investigating monotherapy declined from 70\% in 2007 to less than
30\% in 2021~\citep{yang2023target}.

During the 1990s the foundations of cancer immunotherapy were also laid with the discovery of CTLA-4 as an inhibitory checkpoint on T-cell activation~\citep{leach1996enhancement,dobosz2019intriguing}, which led to new therapeutic approaches. In general, cancer immunotherapy uses the patient's own immune system against the tumour, via different strategies, primarily immune
checkpoint inhibitors, adoptive immune cell therapies, cancer vaccines and cytokine expansion.

Immune checkpoint
inhibitors are therapeutic monoclonal antibodies, such as anti-PD-1/PD-L1 and
anti-CTLA-4, engineered to block the co-inhibitory signalling pathways that
physiological tissues use to maintain immunological self-tolerance. By
disrupting these receptor--ligand interactions, blockade of immune checkpoints
restores antitumour effector activity and counteracts tumour-mediated immune
evasion~\citep{ribas2018cancer}.
Immune checkpoint blockade has shown durable responses across a wide set of malignancies, though responses are confined to a minority of unselected patients and are strongly modulated by biomarkers such as PD-L1 expression and microsatellite instability status. Among responders, a subset develops acquired resistance; immune-related adverse events affect a broader fraction of treated patients independently of response.

Adoptive immune cell therapies are instead cell-based: functional immune cells
are harvested, then processed or genetically modified outside the body
(\emph{ex vivo}), and reinfused into the patient to target and destroy cancer
cells. Chimeric antigen receptor T cells (CAR-T) and tumour-infiltrating
lymphocytes are examples~\citep{rosenberg2015adoptive}. Immune cell therapies
have shown high rates of response, up to 90\% in haematological
tumours, but they present severe acute toxicities, high manufacturing costs,
obligatory lymphodepletion prior to treatment and limited efficacy in solid
tumours.

Cancer vaccines are aimed at presenting dendritic cells with tumour-specific antigens in order to increase production and activation of immune effectors directed against tumour cells displaying the target antigen. Cancer vaccines have shown great efficacy for prophylaxis (among others the HBV vaccine), while clinical efficacy as a therapeutic agent has been more limited~\citep{pail2025cancer,sayour2024cancer}. mRNA-based vaccines targeted at personalised neoantigens are currently being tested~\citep{katsikis2024challenges}.

On a different front, cytokine-based expansion relies on boosting the proliferation of immune cells~\citep{propper2022harnessing}. Common cytokines used for this purpose are IL-2, IL-15 and IL-7. Often such approaches are combined with adoptive cell therapy so that engineered cells are sustained by increased expansion. IL-2 has shown durable and complete remission in a subset of patients in melanoma~\citep{atkins1999high,rosenberg20142} and is clinically approved, but cytokine-based expansion is overall hampered by pronounced side effects. Recent approaches aim at a spatio-temporally controlled administration of cytokines~\citep{santollani2023spatiotemporally} in order to optimise their overall antitumour efficacy.

These therapies differ in specificity, molecular mechanism of action, toxicity
profile, pharmacokinetics and pharmacodynamics, and mechanisms of resistance,
and each of these differences changes the mathematical description of the drug
effect and hence the optimal schedule.

\subsection{Intermittent and adaptive therapy}
\label{sec:hist-adaptive}

The introduction of targeted therapies and of the treatment paradigms that came
with them spurred research aimed at finding more effective therapeutic
strategies adapted to different toxicity requirements. In the 1990s
certain prostate cancers were found to benefit from intermittent therapy, that
is, from prolonged drug holidays that help to resensitise the
tumour~\citep{akakura1993effects,sato1996intermittent}. Clinical applications
were encouraging and demonstrated the effectiveness of the approach even in the
long
term~\citep{crook2012intermittent,bruchovsky2006final,goldenberg1995intermittent}.
The same approach was then attempted in other cancers:
melanoma~\citep{algazi2020continuous,dasthakur2013modelling}, gastrointestinal
stromal tumours~\citep{blesius2011neoadjuvant}, renal cell
carcinoma~\citep{ornstein2017phase}, EGFR-mutant non-small-cell lung
cancer~\citep{grommes2011pulsatile} and metastatic colorectal
cancer~\citep{adams2011coin}.

Most of these trials did not give the hoped-for results, with the exception of
the trial in renal cell carcinoma, presumably because extreme inter-patient
variability was addressed with a protocol intended to fit all patients.
Inter-patient variability explains, at least in part, the limited success of many
optimisation strategies. The well-known heterogeneity among patients, and among
malignancies, makes the discovery and the application of universal protocols
extremely impractical and unlikely to succeed. Regulatory restrictions on
clinical trials, and the difficulty of obtaining the frequent patient-specific
measurements that a truly personalised approach requires, make the task harder
still.

Often inevitable, resistance was also the reason for the development of
adaptive therapies, which aim at the control of tumour size in place of its
eradication. Resistant cancer cells have been shown to divide more slowly than
their sensitive parental ancestors, so that after a drug washout the sensitive
cells outcompete the resistant ones. Resistant cells further endure
bioenergetic trade-offs that reduce their metabolic efficiency, and so carry an
overall fitness cost of
resistance~\citep{kam2015sweat,gnocchi2025dysfunctional,yu2023evolution,Kane2025.12.29.696883}.
This situation describes two competing species that consume the same resources,
and is therefore similar to ecological settings such as the Lotka--Volterra
models. Robert Gatenby and colleagues developed the idea of adapting the
treatment so as to prevent resistant cells from taking over and to preserve the
competitive advantage of sensitive over resistant
cells~\citep{gatenby2009,gatenby2009change}. The problem so posed resembles
closed-loop control, in which the state of the tumour must be observed at
frequent or continuous intervals.

Instead of aiming to eradicate the tumour, adaptive therapy aims to maintain a
stable and manageable population of drug-sensitive cells, which act as a
biological ``buffer'' competitively suppressing the growth of resistant clones.
In practice, adaptive therapy is a form of dynamic scheduling: the patient is
treated until the tumour shrinks to a predefined target threshold, measured
through an appropriate proxy; a drug holiday or dose reduction follows,
allowing the population of drug-sensitive cells to survive and to outcompete
any emerging resistant cells; and when regrowth reaches the baseline threshold,
therapy is applied again to push the tumour size back down.

Clinical trials of adaptive therapy have so far given promising results in
prostate cancer, and trials in melanoma and ovarian cancer are in
progress~\citep{zhang2017,zhang2022phase,kim2021adaptive}. A number of further
approaches based on evolutionary game theory have been
reviewed~\citep{gatenby2020integrating,stankova2019,archetti2019cooperation}.
Adaptive therapy frames the optimisation of therapy as a game against an
opponent that can adapt to external moves, a setting which
reinforcement-learning approaches can
address~\citep{gallagher2024mathematical}. Such approaches, as seen in
Part~\ref{part:rl}, can work even without prior knowledge of the underlying
tumour model and in a regime of partial observability of tumour growth and
response.

\subsection{Non-genetic resistance and phenotypic plasticity: treatment as control of cell states}
\label{sec:hist-plasticity}

Many, if not all, of the approaches seen in this review face the problem
of therapy resistance. Resistance can arise through genetic mutation, but also
transiently and without heritable change. Non-genetic resistance has emerged in recent years as one
of the mechanisms behind the failure of systemic therapy. Its origins trace to the discovery that physical contact between tumour cells and the extracellular matrix confers protection against cytotoxic drugs, a phenomenon termed cell adhesion-mediated drug resistance~\citep{damiano1999cell,teicher1990tumor}. The field developed rapidly after 2010 with the study of Sharma and
colleagues~\citep{sharma2010}, which showed how treatment at high dose can
drive sensitive cells into a reversible phenotypic state of much lower
sensitivity to the drug. Many other studies have shown how the phenotypic
heterogeneity of tumours can give rise to drug-tolerant reversible states,
either through lineage dynamics or through the acquisition of a particular
phenotypic profile~\citep{marine2020nongenetic,quintanalvillalonga2020lineage}.

This situation resembles that described by Waddington's potential landscapes,
or a multistable dynamical system, in which the system may be steered so as to
nudge state trajectories out of deep drug-tolerant attractors and back into
sensitive basins before cytotoxic pulses are applied. Clinical trials designed
to target phenotypic plasticity and non-genetic resistance are in
progress~\citep{russo2024cancer,li2025drug}. From a dynamical point of view,
such biological situations may require therapeutic strategies that guide the
tumour into more vulnerable states, without necessarily reducing the tumour mass
at the outset, and that therefore couple the choice of drug, of
schedule and of dose.

\subsection{Chronotherapy}
\label{sec:hist-chrono}

Dynamical features of cancer populations were also used to develop an approach
that takes the name of chronotherapy, consisting in the administration of drugs
at specifically chosen times of day. The biological foundation of the approach
is the observation that circadian rhythms are connected to the process of
tumourigenesis, and that their alteration can contribute to the development of
cancer~\citep{sulli2019interplay,levi2010circadian,diamantopoulou2022metastatic}.
Circadian timing also influences the tolerability of anticancer drugs
significantly, and experiments have shown that their efficacy improves when
they are administered at the time of maximal tolerability, which is explained
in part by the poor circadian entrainment of cancer cells as against normal
cells. Clinical trials of chronotherapy have shown lessened toxicity and improved response, especially in men, in colorectal cancer and in head and neck
cancer~\citep{abusamak2025chronotherapy,giacchetti2006,levi1997randomised}, and
for immune checkpoint inhibitors across several
malignancies~\citep{qian2021effect,landre2024effect}.

\subsection{The erosion of the maximum-tolerated-dose paradigm}
\label{sec:hist-mtd-erosion}

Historically, the advent of targeted therapies, immunotherapies and cell-based
therapies has changed paradigms of cancer treatment that were developed for
chemotherapy and relied heavily on the MTD. Evidence collected over the past
two decades establishes that the MTD paradigm must evolve if modern cancer
treatment is to be optimised. The notion of an MTD is founded on drugs with a
small therapeutic index, the ratio of the population median toxic dose to the
population median effective dose. Traditional chemotherapeutics have a small
therapeutic index, whereas modern cancer therapies have much larger ones, and
for them toxicity need not be a good proxy for efficacy.

Novel drugs further differ significantly in their mechanisms of action and
require dose and schedule to be chosen for each. Continuous exposure to an
adoptive T-cell therapy leads rapidly to T-cell exhaustion and cytokine release
syndrome, so that for this therapy a step-up dose followed by intermittent
priming may be more
appropriate~\citep{long201541bb,lynn2019cjun,philipp2022tcell,giavridis2018car,teachey2016identification}.
Continuous inhibition of a kinase by a targeted agent could likewise cause
organ-level toxicity, such as rash, cardiotoxicity and cytopenia, which
suggests pulsatile or intermittent
dosing~\citep{flaherty2012phase,grommes2011pulsatile,dasthakur2013modelling}.

Data collected on newly adopted therapeutic strategies suggest that
biologically active doses may lie substantially below the MTD for molecularly
targeted agents, and that better markers should be used to determine the
optimal dose~\citep{postel2009clinical,sachs2016optimal}. Despite the mounting
evidence, most clinical trials still rely on the notion of an MTD as the
dominant escalation endpoint, even for targeted agents~\citep{le2009dose}.
Recent efforts of the Food and Drug Administration are directed at improving
the decision processes for drug dose and
scheduling~\citep{fouriezirkelbach2022improving,shah2021drug}, in particular by
optimising both dose and schedule before drug approval, and by examining
carefully the pharmacokinetics, the pharmacodynamics and the dose-- and
exposure--response relations for activity as well as for toxicity.

\subsection{Obstacles: observability and identifiability}
\label{sec:hist-obstacles}

Powerful and theoretically transparent as they are, optimal quantitative
approaches meet several drawbacks and obstacles to full implementation. Among
these is the difficulty of observing tumour response, especially when the
observation is needed frequently, so that the problem is one of partial
observability. Many optimisation techniques, classical optimal control among
them, rely on frequent if not continuous measurement of the outcome of a
particular strategy, which is incompatible with the financial, organisational
and clinical cost of that practice. Most standard techniques (magnetic
resonance imaging, computed tomography, molecular positron emission tomography,
biopsy, endoscopy and laparoscopy) cannot be performed often, and only some of
them give access to molecular detail within the tumour.

To address these difficulties, recent developments in diagnostics have supplied
different means of assessing the presence and the development of a tumour at
high frequency and relatively low cost. Several samples, site-specific or not,
may be collected in order to detect circulating cell-free DNA: saliva, stool,
urine and, above all,
blood~\citep{pantel2019liquid,siravegna2017integrating,pantel2026towards,batool2023liquidbiopsy,garzarelli2022biofluids}.
These techniques rely on DNA sequencing downstream of sample collection, and so
detect new mutations or changes in proportion prior to, during and after
therapy. Several trials have been conducted on such liquid biopsies, showing
that the technique is reliable enough to aid decisions on
therapy~\citep{tie2022circulating,tie2025circulating,bidard2022switch,sartore2022circulating}.

A second obstacle to model-based optimisation is the difficulty of having a
reliable model and of knowing its parameters with experimental accuracy, the
question of model identifiability. Given the large heterogeneity among patients
and malignancies, it is extremely difficult to develop universal models that
include all and only the relevant effects, among them tumour dynamics, bone
marrow toxicity, immune system dynamics and stromal components. This aspect is
made the more critical by the absence of any real substitute model for studying
patients. The development of model-free approaches may be of considerable help
in this context.

Two further difficulties recur in this review. First, the cost of the tumour
to the patient is not measured by any imaging study, yet the optimal schedule
depends on how this cost varies with the burden, as \cref{sec:sr-convexity}
shows. Second, a schedule which is optimal for a population need not be optimal
for any patient within it, because the parameters that determine the optimum
vary widely between patients and are rarely measured;
\cref{rem:off-markov} quantifies the effect of such heterogeneity on a policy
inferred from records.
\subsection{From history to formalism}
\label{sec:historical-map}

Each of the episodes recounted above is stated as a control problem in a
later section of this review. In \cref{sec:ns-hjb} the log-kill hypothesis and
the maximum tolerated dose schedule are obtained as the solution of a problem
whose kill term is first order in the burden and whose only cost is toxicity;
the bang--bang schedule at which oncology arrived empirically follows there
from a Hamiltonian linear in the control. The Norton--Simon
hypothesis, in which cell kill is proportional to proliferative activity, enters
through the cell-cycle model of \cref{sec:cellcycle}, in which the cycling
fraction is a state, and it changes the optimal schedule computed in
\cref{sec:cellcycle,sec:ns-hjb}. The combination and scheduling rules that VAMP
and MOPP established are treated in \cref{sec:cytostatic}.

The argument of Goldie and Coldman, that the probability of a resistant clone
is fixed by tumour size and mutation rate, becomes the resistance dynamics of
\cref{sec:resistance} and, where the numbers are small enough that the
discreteness of the mutation matters, the stochastic treatment of
\cref{sec:sr-stoch}. Marrow toxicity, which set the length of the drug holidays
and with it the notion of dose intensity, is modelled as a state in
\cref{sec:toxicity}, where metronomic dosing appears as a singular arc. The immune contribution to
cytotoxic efficacy, and the immunotherapies built upon it, are the subject of
\cref{sec:immune}.
Adaptive therapy and the strategy of containment are formalised in
\cref{sec:resistance}, where the competition between
sensitive and resistant clones is explicit and restrained dosing can outperform
debulking (\cref{sec:sr-convexity}). The drug-tolerant persister of
\cref{sec:hist-plasticity}, and with it the reversible phenotypic states that
eroded the maximum-tolerated-dose paradigm, is treated twice:
\cref{sec:sr-persist} derives the optimal schedule in the presence of a
reversible tolerant compartment, and \cref{rem:persist_closed} computes how that
compartment reduces the probability of a cure.

\begin{figure}[!htbp]
\centering
\includegraphics[width=\linewidth]{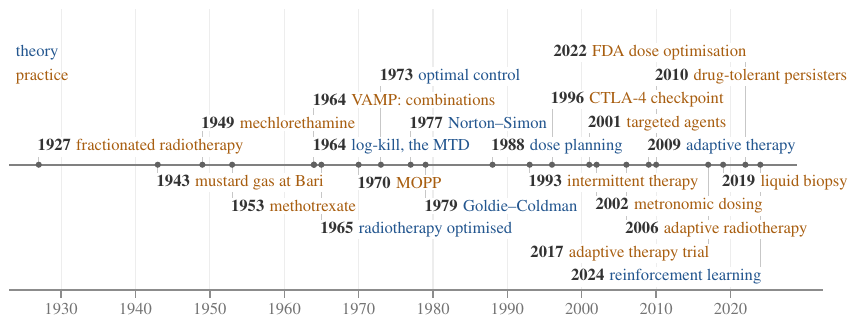}
\caption{\textbf{A timeline of cancer therapy.}}
\label{fig:history_timeline}
\end{figure}

The obstacles of \cref{sec:hist-obstacles} have their formal counterparts as
well. Liquid biopsy, and the surveillance of a patient after treatment, pose
the question of when to look, which \cref{sec:rescan} treats as a problem of
optimal scheduling of observations; switching regimen on incomplete information
is the partially observable problem of \cref{sec:marrow-pomdp}, in which the state is
a belief. The design of trials, and the limits of what can be learned from
records already collected, are the subject of
\cref{sec:trial-rl,sec:offline-rl}. \Cref{fig:history_timeline} places the episodes recounted above on a timeline; the rest of
the review develops the arguments for comparing the schedules that emerged from them.

%% file: sections/oc_fundamentals.tex
\section{Fundamentals of optimal control theory}
\label{sec:oc-fundamentals}

Optimal control theory provides the mathematical foundation for making
sequential decisions in continuous time so as to minimise a specified cost
functional. This section develops the two methodological pillars of optimal control: the local,
trajectory-wise approach via the Pontryagin minimum principle (PMP), and the
global, dynamic-programming approach via the Hamilton--Jacobi--Bellman (HJB)
equation. Both are classical \citep{pontryagin1962,bellman1957,
flemingrishel1975,liberzon2012}; the derivations below are cast in a form
adapted to the control-affine, constrained problems that dominate the rest of
the review.

\begin{physicsbox}[title={Dictionary between mechanics and control}]
Most of what follows has a direct counterpart in Hamiltonian mechanics. The
state $x$ is a generalised coordinate; the costate $\costate$ is its conjugate
momentum; the control Hamiltonian $\Ham$ generates the flow in phase space as
in mechanics once the control has been fixed; the cost-to-go $\Val$ is
Hamilton's principal function, and the identity $\costate=\nabla_x\Val$ is the
Hamilton--Jacobi relation. The new ingredient is the control $u$
itself, and the requirement that it lie in a prescribed set $\U$. Mechanics has
no such variable, the Hamiltonian there being simply a given function on phase
space, whereas here it must first be \emph{constructed}, by minimising over the
admissible controls at each point. When $\U$ is bounded that minimum is often
attained on its boundary, and most of the structure found below follows from
this.
\end{physicsbox}

\subsection{Problem formulation: the general finite-horizon case}
\label{sec:oc-formulation}

The finite-horizon optimal control problem is posed in Bolza form on a fixed
interval $[t_0,T]$. Let the state space be $\R^n$ and let the set of admissible
control values be $\U\subset\R^m$, typically compact. This set encodes the
physical or operational limits on the therapy, e.g. a maximal infusion rate or
a toxicity ceiling.

The state $x(t)\in\R^n$ evolves by the ordinary differential equation
\begin{equation}\label{eq:sys_dynamics}
  \dot x(t) = f\big(x(t),u(t)\big), \qquad x(t_0)=x_0,
\end{equation}
with $u(t)\in\U$ the control input. To ensure existence and uniqueness of the
trajectory, $f$ and $\nabla_x f$ are taken continuous and $f$ Lipschitz in $x$
uniformly in $u$ on compacts. Admissible controls are Lebesgue-measurable
functions $u:[t_0,T]\to\U$.

The objective is to find a measurable $u^*(\cdot)$ minimising
\begin{equation}\label{eq:cost_functional}
  J[u] = \int_{t_0}^{T} g\big(x(t),u(t)\big)\,\dd t + h\big(x(T)\big),
\end{equation}
where $g:\R^n\times\U\to\R$ is the running cost and $h:\R^n\to\R$ the terminal
cost, both continuously differentiable in $x$. The two terms play different
roles: $h$ penalises the final state and $g$ accumulates cost along the
trajectory. Problems with $g\equiv0$ are called
\emph{Mayer} problems, with $h\equiv0$ \emph{Lagrange} problems, and the
general case
\emph{Bolza}. Mayer problems in this field can be \emph{degenerate}, with
many schedules achieving the same terminal state; the running cost then
discriminates between them.

Define the \emph{control Hamiltonian} $\Ham:\R^n\times\U\times\R^n\to\R$,
\begin{equation}\label{eq:hamiltonian}
  \Ham(x,u,\costate) = g(x,u) + \costate\Tr f(x,u),
\end{equation}
with $\costate\in\R^n$ the costate (adjoint) vector.

\begin{remark}[Sign conventions]
We minimise, and take $\Ham=g+\costate\Tr f$ with the \emph{minimum} principle.
Much of the literature maximises a benefit and states a \emph{maximum}
principle: the two differ by an overall sign on $(\,g,h,\costate\,)$.
The convention is flagged when necessary.
\end{remark}

\subsection{The Pontryagin minimum principle}
\label{sec:pmp}

When $\U$ is bounded, classical calculus of variations does not apply directly:
a weak variation $u=u^*+\delta u$ may leave $\U$. The replacement is the
\emph{needle variation}.

\subsubsection{Needle variations and the state perturbation}

Fix $\tau\in[t_0,T)$, a pulse duration $\epsilon>0$, and an alternative control
value $v\in\U$. The perturbed control replaces $u^*$ only on
$[\tau,\tau+\epsilon)$:
\begin{equation}
  u_\epsilon(t)=
  \begin{cases}
    v, & t\in[\tau,\tau+\epsilon),\\
    u^*(t), & \text{otherwise}.
  \end{cases}
\end{equation}
Because $v,u^*(t)\in\U$, the variation is admissible however large the
difference $v-u^*(\tau)$, which a weak variation could not guarantee.

Let $x_\epsilon$ be the perturbed trajectory. For $t\le\tau$ it coincides with
$x^*$. Over the needle itself,
\begin{equation}
  x_\epsilon(\tau+\epsilon)-x^*(\tau+\epsilon)
  =\int_\tau^{\tau+\epsilon}\!\!\big[f(x_\epsilon(s),v)-f(x^*(s),u^*(s))\big]\dd s
  =\epsilon\,\Delta+o(\epsilon),
\end{equation}
where
\begin{equation}\label{eq:needle_kick}
  \Delta\;\equiv\;f\big(x^*(\tau),v\big)-f\big(x^*(\tau),u^*(\tau)\big)
\end{equation}
denotes the velocity difference injected at $\tau$.

For $t>\tau+\epsilon$ the control reverts to $u^*$, so the two trajectories
obey the same equation with slightly different data and their difference
propagates by the linearised dynamics. Writing $\delta
x(t)=\lim_{\epsilon\to0^+}\big(x_\epsilon(t)-x^*(t)\big)/\epsilon$,
\begin{equation}\label{eq:variational}
  \dot{\delta x}(t)=A(t)\,\delta x(t),\qquad A(t)=\nabla_x f\big(x^*(t),u^*(t)\big),
  \qquad \delta x(\tau^+)=\Delta ,
\end{equation}
whence
\begin{equation}\label{eq:delta_x_terminal}
  \delta x(t)=\Phi(t,\tau)\,\Delta ,
\end{equation}
$\Phi$ being the state transition matrix of $A$,
$\p_t\Phi(t,\tau)=A(t)\Phi(t,\tau)$, $\Phi(\tau,\tau)=I$. \Cref{eq:variational}
does not hold on the needle itself, where the controls differ; the needle
contributes only the initial condition $\Delta$.

\subsubsection{Cost perturbation and the adjoint equation}
\label{sec:pmp-cost}

The quantity to compute is $\delta
J=\lim_{\epsilon\to0^+}\big(J[u_\epsilon]-J[u^*]\big)/\epsilon$. The needle
perturbs the cost in three places: on the needle through the control, where $u$
differs by $O(1)$ over an interval of length $\epsilon$ while the state differs
by only $O(\epsilon)$; on the tail through the displaced state; and at the
horizon. Collecting,
\begin{equation}\label{eq:delta_J_raw}
  \delta J=\underbrace{\Delta g}_{\text{(i)}}
  +\underbrace{\int_\tau^{T}\nabla_x g\big(x^*(t),u^*(t)\big)\Tr\delta x(t)\,\dd t}_{\text{(ii)}}
  +\underbrace{\nabla_x h\big(x^*(T)\big)\Tr\delta x(T)}_{\text{(iii)}} ,
\end{equation}
with $\Delta g\equiv g(x^*(\tau),v)-g(x^*(\tau),u^*(\tau))$. Term~(i) is local
at $\tau$; terms~(ii) and~(iii) are not, since both involve $\delta x(\cdot)$
and hence the transition matrix, which depends on the entire future. A
pointwise criterion at $\tau$ cannot be read off as it stands. Introducing the
costate lets (ii)$\,+\,$(iii) be written as a single vector evaluated at
$\tau$.

Introduce $\costate(t)$ solving the backward \emph{adjoint equation}
\begin{equation}\label{eq:adjoint_dynamics}
  \boxed{\;\dot\costate(t) = -A(t)\Tr\costate(t) - \nabla_x g\big(x^*(t),u^*(t)\big)
  = -\nabla_x\Ham\big(x^*(t),u^*(t),\costate(t)\big),\;}
\end{equation}
subject to the \emph{transversality condition}
\begin{equation}\label{eq:transversality_cond}
  \costate(T)=\nabla_x h\big(x^*(T)\big).
\end{equation}

\begin{lemma}[Adjoint identity]\label{lem:costate}
Let $\delta x$ solve \cref{eq:variational} on $[\tau,T]$ and $\costate$ solve
\cref{eq:adjoint_dynamics}--\cref{eq:transversality_cond}. Then
\begin{equation}\label{eq:costate_collapse}
  \nabla_x h\big(x^*(T)\big)\Tr\delta x(T)
  +\int_\tau^{T}\nabla_x g\big(x^*(t),u^*(t)\big)\Tr\delta x(t)\,\dd t
  \;=\;\costate(\tau)\Tr\delta x(\tau).
\end{equation}
\end{lemma}

\begin{proof}
Differentiate $\varphi=\costate\Tr\delta x$: the two $A$ terms cancel and
$\dot\varphi=-\nabla_xg\Tr\delta x$. Integrate from $\tau$ to $T$ and
substitute
\cref{eq:transversality_cond}.
\end{proof}

Applying the lemma with $\delta x(\tau)=\Delta$ makes \cref{eq:delta_J_raw}
entirely local,
\begin{equation}\label{eq:delta_J_local}
  \delta J=\Delta g+\costate(\tau)\Tr\Delta ,
\end{equation}
and substituting \cref{eq:needle_kick} and regrouping by the value of the
control,
\begin{equation}\label{eq:delta_J_hamiltonian}
  \delta J=\Ham\big(x^*(\tau),v,\costate(\tau)\big)
   -\Ham\big(x^*(\tau),u^*(\tau),\costate(\tau)\big).
\end{equation}

A needle has width
$\epsilon>0$ and there is no variation of negative duration, so optimality
gives $\delta J\ge0$, and with $v\in\U$ arbitrary this is the pointwise
minimisation
\begin{equation}\label{eq:pmp_minimization}
  \boxed{\;\Ham\big(x^*(\tau),u^*(\tau),\costate(\tau)\big)
  \le \Ham\big(x^*(\tau),v,\costate(\tau)\big) \qquad \forall\, v\in\U .\;}
\end{equation}

\begin{physicsbox}[title={The costate as a marginal cost}]
Let $W(t,z)$ be the cost-to-go from state $z$ at time $t$ under the fixed
control $u^*$. Then \cref{eq:costate_collapse} amounts to
\begin{equation}\label{eq:costate_is_gradient}
  \costate(t)=\nabla_z W\big(t,x^*(t)\big),
\end{equation}
the sensitivity of the remaining cost to a displacement of the state now. The
adjoint equation states that this gradient is
transported backwards by the linearised flow, picking up the running cost as a
source; and $\delta J$ is (marginal cost of a state displacement) $\times$
(displacement the needle injects), plus the immediate cost of the needle.
\Cref{sec:equivalence} sharpens this to $\costate=\nabla_x\Val$ with $\Val$ the
\emph{optimal} cost-to-go.
\end{physicsbox}

\begin{theorem}[Pontryagin minimum principle]\label{thm:pmp}
Let $u^*(\cdot)$ be optimal for
\cref{eq:sys_dynamics}--\cref{eq:cost_functional} with trajectory $x^*(\cdot)$.
Then there exists an absolutely continuous costate $\costate(\cdot)$ satisfying
the adjoint equation \eqref{eq:adjoint_dynamics} and the transversality
condition \cref{eq:transversality_cond} such that for almost every
$t\in[t_0,T]$
\begin{equation}\label{eq:pmp_theorem}
  \Ham\big(x^*(t),u^*(t),\costate(t)\big)=\min_{v\in\U}\Ham\big(x^*(t),v,\costate(t)\big).
\end{equation}
Moreover, if the problem is autonomous \emph{and free of state constraints},
$\Ham(x^*(t),u^*(t),\costate(t))$ is constant along the optimal trajectory.
\end{theorem}

Differentiating $t\mapsto\Ham(x^*(t),u^*(t),\costate(t))$ by
the chain rule gives $\nabla_x\Ham\Tr\dot
x^*+\nabla_\costate\Ham\Tr\dot\costate$, which cancels by Hamilton's equations,
together with a further term $\nabla_u\Ham\Tr\dot u^*$. That term cannot be
discarded by setting $\nabla_u\Ham=0$ at the optimum, since for bounded $\U$ this may be false when $u^*$ is attained at the boundary. The tool that proves the constancy of $\Ham$ along the optimal trajectory is the envelope theorem below.

\begin{lemma}[Envelope theorem]\label{lem:danskin}
Let $\U\subset\R^m$ be compact, let $\Ham$ be the control Hamiltonian
\cref{eq:hamiltonian}---continuous on $\R^n\times\U\times\R^n$, continuously
differentiable in $(x,\costate)$ uniformly in $v\in\U$, and affine in
$\costate$ for each fixed $v$---and define the \emph{minimised Hamiltonian}
\begin{equation}\label{eq:minimised_hamiltonian}
  \Hmin(x,\costate)\;\equiv\;\min_{v\in\U}\Ham(x,v,\costate),
\end{equation}
a function of the phase-space variables alone. Then $\Hmin$ is locally
Lipschitz and concave in $\costate$, being a pointwise minimum of functions
affine in $\costate$; and at any point where the minimiser
$v^*=\argmin_{v\in\U}\Ham(x,v,\costate)$ is unique, $\Hmin$ is differentiable
with
\begin{equation}\label{eq:danskin}
  \nabla_x\Hmin=\nabla_x\Ham(x,v^*,\costate),\qquad
  \nabla_\costate\Hmin=\nabla_\costate\Ham(x,v^*,\costate)=f(x,v^*).
\end{equation}
No differentiability, indeed no continuity, of the map $(x,\costate)\mapsto
v^*$ is required.
\end{lemma}

\noindent The envelope theorem states that a first-order change in the
\emph{minimised} Hamiltonian picks up only the explicit dependence of $\Ham$ on the
parameter, because whatever the minimiser does in response is second order if
it moves in the interior and irrelevant if it does not move at all. This is the
same fact that permits differentiation of an already-minimised thermodynamic
potential with respect to an external parameter keeping only the explicit term.
Note that $\U$ need not be convex.

\noindent Constancy follows because $\dd\Hmin/\dd t$ vanishes almost everywhere
along the flow; for a non-autonomous problem the same computation leaves
$\dd\Hmin/\dd t=\p\Ham/\p t$. It fails in the presence of pure state
constraints, where the costate jumps on the contact set.

Constancy is the control-theoretic image of energy conservation for a
time-independent Hamiltonian. The passage from $\Ham(x,u,\costate)$ to
$\Hmin(x,\costate)$ is a Legendre-type elimination of the control, parallel to
the elimination of velocities in passing from $L(q,\dot q)$ to $H(q,\costate)$;
$\Ham$ is best thought of as a pre-Hamiltonian carrying an auxiliary variable,
and $\Hmin$ as the Hamiltonian of the problem.

\begin{remark}[Necessary conditions only]
The PMP gives necessary conditions only, so multiple extremals may exist. In non-convex problems some are not optimal. Optimality is established by
convexity where available, by comparison with a directly computed HJB
cost-to-go, or numerically.
\end{remark}

\begin{remark}[Existence of an optimal control]\label{rem:existence}
\Cref{thm:pmp} presupposes that a minimiser exists. Existence is a separate
question, settled classically by Filippov's condition \citep{filippov1962}: if
$\U$ is compact, the reachable set is bounded on $[t_0,T]$, and the extended
velocity set $\{(f(x,v),\,r):v\in\U,\ r\ge g(x,v)\}$ is convex for each $x$,
then an optimal control exists within the measurable controls. Control-affine
dynamics
\cref{eq:affine} with $\U$ a compact interval and $g$ convex in $u$ satisfy the
condition, which covers every deterministic model of \cref{part:oc}. Where
convexity fails, minimising sequences chatter and the infimum is attained only
among relaxed (measure-valued) controls, whose physical reading is a rapidly
alternating schedule. Apart from the Legendre--Clebsch condition
\eqref{eq:LC} for singular arcs, we do not treat second-order conditions or
conjugate-point tests for local optimality along an extremal.
\citet{schattlerledzewicz2012} develop them systematically.
\end{remark}

\subsubsection{Control-affine systems, bang--bang controls and singular arcs}
\label{sec:bangbang}

Almost every model in this review is \emph{control-affine}: the drug enters the
dynamics linearly,
\begin{equation}\label{eq:affine}
  f(x,u)=f_0(x)+\sum_{i=1}^m u_i\,f_i(x), \qquad
  g(x,u)=g_0(x)+\sum_i b_i u_i ,
\end{equation}
so that the Hamiltonian is affine in each $u_i$ with coefficient the
\emph{switching function} (which is also the sensitivity of the total cost to
a perturbation of $u_i$ at that instant)
\begin{equation}\label{eq:switchfun}
  \switch^{(i)}(t) = b_i + \costate(t)\Tr f_i\big(x(t)\big)
  = \frac{\p\Ham}{\p u_i}.
\end{equation}
Minimising an affine function of $u_i$ over an interval $[0,u^{i}_{\max}]$
forces $u_i$ to an endpoint whenever $\switch^{(i)}\neq0$:
\begin{equation}\label{eq:bangbang}
  u_i^*=\begin{cases}
    0, & \switch^{(i)}>0,\\
    u^i_{\max}, & \switch^{(i)}<0.
  \end{cases}
\end{equation}
This is the origin of \emph{bang--bang} schedules, which alternate between
maximum dose and no dose. Interior values of the control (i.e. between minimum and maximum values) can be optimal only on
a set of positive measure where $\switch^{(i)}\equiv0$, a \emph{singular arc}.
On such an arc all time derivatives of $\switch^{(i)}$ must also vanish, and
the successive conditions $\dd^k\switch^{(i)}/\dd t^k=0$ eventually determine
the singular control algebraically. For single-input problems the control first
appears in the even derivative $\dd^{2q}\switch/\dd t^{2q}$; $q$ is the
\emph{order} of the arc, and local optimality requires the generalised
Legendre--Clebsch condition
\begin{equation}\label{eq:LC}
  (-1)^q\,\frac{\p}{\p u}\frac{\dd^{2q}}{\dd t^{2q}}\frac{\p\Ham}{\p u}\;\ge\;0 .
\end{equation}

Singular arcs carry the sustained intermediate doses of this review: metronomic
maintenance under a toxicity penalty (\cref{sec:tox-singular}) and tumour
containment (\cref{sec:sr-singular}). In the models
treated here, a purely bang--bang optimum typically arises when the model lacks
a term (e.g. toxicity or resistance) that favours intermediate doses. See
\citet{schattlerledzewicz2012,ledzewiczschattler2015} for the systematic geometric
theory.

\subsubsection{State constraints}
\label{sec:stateconstraints}

Toxicity is naturally a constraint on a \emph{state} rather than on the
control, for instance a neutrophil count that must not fall below a threshold. A pure state
constraint $c(x(t))\le0$ makes the costate measure-valued and possibly
discontinuous,
\begin{equation}\label{eq:adjoint_stateconstraint}
  \dd\costate(t) = -\nabla_x\Ham\,\dd t + \nabla_x c\big(x(t)\big)\,\eta(\dd t),
\end{equation}
with $\eta\ge0$ supported on the contact set; \citet{hartlsethivickson1995}
survey the several inequivalent formulations of this maximum principle. On a
boundary arc the requirement that the trajectory remain on the constraint
surface fixes the control. A dose plateau held exactly on a hard toxicity
ceiling is therefore a boundary arc, whereas the plateau of
\cref{sec:tox-singular}, where toxicity enters as a penalty in the cost, is a
singular arc. The simplest practical
approach is the \emph{penalty} method, replacing the hard constraint by a steep
barrier in the running cost and stiffening it, which converges to the
constrained solution and requires no measure theory.

\subsection{The Hamilton--Jacobi--Bellman equation}
\label{sec:hjb}

Whereas the PMP characterises one optimal trajectory, dynamic programming
computes the optimal cost from every initial state. Define the
\emph{optimal cost-to-go}
\begin{equation}\label{eq:value_function_def}
  \Val(t,x)=\inf_{u(\cdot)}\left\{\int_t^T g\big(x(s),u(s)\big)\,\dd s + h\big(x(T)\big)\right\},
\end{equation}
the infimum being over admissible controls on $[t,T]$ with $x(t)=x$.

\begin{remark}[Terminology: cost-to-go and value function]\label{rem:cost-to-go}
The control literature calls \cref{eq:value_function_def} the
\emph{value function}. We keep the symbol $\Val$ but call it the cost-to-go,
since it is a cost, obtained by an infimum and minimised by the
controller. This review uses the word \emph{value} for two other quantities:
Fisher's reproductive value, which the costate measures
(\cref{sec:oc-summary}), and the value of information, which is a
benefit and is defined in \cref{eq:pomdp-voi}. In calling $\Val$ the
cost-to-go we follow \citet{bertsekas2017};
the terminology does not affect the results. Readers of
\citet{flemingrishel1975,bardicapuzzo1997,flemingsoner2006} should read
``cost-to-go'' as ``value function'' throughout.
\end{remark}
Bellman's principle of optimality states that for any $\Delta t>0$
\begin{equation}\label{eq:principle_of_optimality}
  \Val(t,x)=\inf_{u(\cdot)}\left\{\int_t^{t+\Delta t} g\,\dd s
  + \Val\big(t+\Delta t,\,x(t+\Delta t)\big)\right\}.
\end{equation}
Assuming $\Val\in C^1$ and Taylor expanding,
\begin{equation}
  \Val\big(t+\Delta t,x(t+\Delta t)\big)=\Val(t,x)+\frac{\p \Val}{\p t}\Delta t
  +\ip{\nabla_x \Val}{f(x,u)}\Delta t+o(\Delta t),
\end{equation}
substituting, cancelling $\Val(t,x)$, dividing by $\Delta t$ and letting
$\Delta t\to0^+$ gives the finite-horizon HJB equation
\begin{equation}\label{eq:hjb_finite_horizon}
  \boxed{\;-\frac{\p \Val}{\p t}(t,x)
  =\inf_{u\in\U}\Big\{ g(x,u)+\ip{\nabla_x \Val(t,x)}{f(x,u)}\Big\}
  \;\equiv\; \Hmin\big(x,\nabla_x \Val(t,x)\big),\;}
\end{equation}
a nonlinear first-order PDE solved backward from the terminal condition
$\Val(T,x)=h(x)$. The right-hand side is the minimised Hamiltonian $\Hmin$ of
\cref{eq:minimised_hamiltonian}, evaluated at $\costate=\nabla_x\Val$, the same
object whose Hamiltonian flow is the extremal system. The bracketed minimiser
defines the optimal \emph{feedback law} $u^*(t,x)$. The feedback law is the
main practical advantage of the HJB approach, since it can respond to
measurement whereas an open-loop schedule cannot.

\subsubsection{Sufficiency: the verification theorem}

The derivation above assumed that $\Val$ is the cost-to-go and produced the
equation it satisfies. The converse statement is the one used in practice.

\begin{theorem}[Verification]\label{thm:verification}
Let $W\in C^1\big([t_0,T]\times\R^n\big)$ satisfy the HJB equation
\begin{equation}\label{eq:verification_hjb}
  -\frac{\p W}{\p t}(t,x)=\Hmin\big(x,\nabla_x W(t,x)\big)
  \qquad\text{on }[t_0,T]\times\R^n,
\end{equation}
with terminal data $W(T,\cdot)=h$, and suppose the measurable feedback
$u^*(t,x)$ attains the pointwise minimum in \cref{eq:minimised_hamiltonian} at
$\costate=\nabla_x W(t,x)$ and generates a solution $x^*$ of $\dot
x=f\big(x,u^*(t,x)\big)$ from every initial condition. Then $W=\Val$, and the
control $t\mapsto u^*\big(t,x^*(t)\big)$ is optimal.
\end{theorem}

\begin{proof}
Let $u$ be any admissible control with trajectory $x$ starting from $(t,x)$.
Along it, $\dd W\big(s,x(s)\big)/\dd s=\p_sW+\ip{\nabla_xW}{f(x(s),u(s))}
=-\Hmin\big(x(s),\nabla_xW\big)+\ip{\nabla_xW}{f(x(s),u(s))}\ge-g\big(x(s),u(s)\big)$,
the inequality because $\Hmin$ is the infimum over $\U$ of
$g+\ip{\nabla_xW}{f}$. Integrating from $t$ to $T$ and using $W(T,\cdot)=h$
gives $W(t,x)\le\int_t^Tg\,\dd s+h(x(T))=J[u]$; taking the infimum over $u$
yields $W\le\Val$. Along the feedback trajectory generated by $u^*$ the
inequality is an equality at every $s$, so $W(t,x)=J[u^*]\ge\Val(t,x)$. Hence
$W=\Val$ and $u^*$ attains it.
\end{proof}

\begin{remark}[Viscosity solutions]
$\Val$ is generically not $C^1$: characteristics cross, and kinks form, so
\cref{thm:verification} in its classical form applies only where the
cost-to-go happens to be smooth. The correct notion is the Crandall--Lions
\emph{viscosity} solution \citep{crandalllions1983,bardicapuzzo1997}, for which
\cref{eq:hjb_finite_horizon} has a unique continuous solution equal to
\cref{eq:value_function_def} under mild hypotheses, and for which the
verification statement survives with $\nabla_xW$ replaced by the sub- and
superdifferentials \citep{barlesperthame1988,flemingsoner2006}. Numerically the
practical consequence is that one must use \emph{upwind} (monotone) finite
differences.
\end{remark}

\begin{remark}[Discounting and the infinite horizon]\label{rem:discounting}
An alternative to the fixed horizon $T$ is a discounted infinite-horizon cost,
$J[u]=\int_{t_0}^{\infty}\e^{-\rho(t-t_0)}g(x,u)\,\dd t$ with discount rate
$\rho>0$. The discount is a model assumption. If the problem terminates at an
exponentially distributed random time $\mathcal{T}$ with hazard $\rho$,
independent of the state, then $\E\int_{t_0}^{\mathcal{T}}g\,\dd
t=\int_{t_0}^{\infty}\e^{-\rho(t-t_0)}g\,\dd t$ exactly. The discount rate is
therefore a competing hazard (the rate at which the patient leaves the problem
for reasons unrelated to the tumour), and $1/\rho$ is the effective horizon.
For autonomous $f$ and $g$ the cost-to-go loses its time argument and
\cref{eq:hjb_finite_horizon} becomes the stationary equation
\begin{equation}\label{eq:hjb_discounted}
  \rho\,\Val(x)=\inf_{u\in\U}\Big\{g(x,u)+\ip{\nabla_x\Val(x)}{f(x,u)}\Big\}
  =\Hmin\big(x,\nabla_x\Val(x)\big),
\end{equation}
whose analysis is the classical infinite-horizon theory
\citep{flemingsoner2006,bardicapuzzo1997,bertsekas2017}, and \cref{thm:verification}
transfers to it with the boundary condition replaced by a growth condition at
infinity. This review works at a stated finite horizon throughout, so that a
schedule is compared against a fixed clinical follow-up.
\end{remark}

\subsection{Equivalence: connecting HJB to PMP}
\label{sec:equivalence}

The two formalisms are related through Hamilton--Jacobi theory by the identity
\begin{equation}\label{eq:costate_equivalence}
  \costate(t)=\nabla_x \Val\big(t,x(t)\big):
\end{equation}
the costate is the local sensitivity of the optimal cost-to-go to the state (a
shadow price in economics, a momentum in mechanics). Differentiating
\cref{eq:costate_equivalence} along the optimal trajectory and differentiating
the HJB equation $-\p_t \Val=\Ham(x,u^*,\nabla_x \Val)$ with respect to $x$,
the term in $\p u^*/\p x$ vanishes by the envelope theorem (if the minimiser
is interior $\p\Ham/\p u=0$, and if it saturates a bound the induced variation
is tangential to the active constraint), while the Hessian terms cancel
identically. This leaves
\begin{equation}\label{eq:costate_total_deriv}
  \dot\costate(t)=-\frac{\p\Ham}{\p x},
\end{equation}
the adjoint equation \eqref{eq:adjoint_dynamics}, with the transversality
condition following from $\Val(T,\cdot)=h$. The equivalence requires $\Val\in
C^1$ locally; where $\Val$ has kinks the gradient must be replaced by the
subdifferential, and distinct extremals of the PMP correspond to the one-sided
gradients on either side, as happens at a switching surface.

\begin{physicsbox}[title={Costs and capabilities of the two methods}]
The PMP requires only the integration of $2n$ ODEs per iteration and is
essentially insensitive to dimension, but it yields a single open-loop
extremal and only necessary conditions, whereas the HJB approach requires a
grid in $\R^n$ and suffers from the curse of dimensionality, but yields the
global optimum as a feedback law valid from every initial condition.
This Part uses PMP throughout and HJB whenever the dimension is small enough and the
geometry of the control regions or a feedback rule is required.
\end{physicsbox}

\subsection{Numerical solution of the PMP: forward--backward sweep}
\label{sec:fbsm}

The PMP converts the problem into a two-point boundary value problem (state
fixed at $t_0$, costate at $T$), and the \emph{forward--backward sweep
method} (FBSM) \citep{lenhartworkman2007} exploits that structure directly:
guess $u^{(0)}$; integrate the state forward; integrate the costate backward
with $x^{(k)}$ frozen; update the control by minimising $\Ham$ pointwise (for
control-affine problems, the projection implied by \cref{eq:bangbang}) or by a
projected-gradient step, damped as
$u^{(k+1)}\leftarrow(1-\omega)u^{(k)}+\omega\,\hat u$ since the undamped
bang--bang update chatters; stop when the control settles and $\Ham$ is flat.

FBSM is simple and dimension-insensitive, and serves here for the
higher-dimensional models of \cref{sec:cellcycle,sec:toxicity}. It may,
however, diverge when the costate dynamics are stiff, it converges only to
local extrema, and its result depends on the initial guess when several
extremals exist; in such cases multiple shooting or direct collocation is
preferable.

\subsection{Numerical solution of the HJB equation}
\label{sec:hjb_numerics}

Discretise the domain, initialise $\Val^{N_t}(x)=h(x)$ and march backwards,
\begin{equation}\label{eq:hjb_explicit_update}
  \Val^{k}(x)=\Val^{k+1}(x)+\Delta t\,\min_{u\in\U}
  \Big\{g(x,u)+\ip{\nabla_x \Val^{k+1}(x)}{f(x,u)}\Big\}.
\end{equation}
The implementation involves three ingredients. \emph{Upwinding}: $\Val$ develops
kinks, so central differences are unstable and converge to the wrong
(non-viscosity) solution; one selects the one-sided difference by the sign of
the drift, inside the minimisation loop since $f$ depends on $u$ and $u$ on
$\nabla\Val$. \emph{A Courant--Friedrichs--Lewy condition}: $\Delta t\,\max_{x,u}\sum_i|f_i|/\Delta
x_i\le1$, whose maximum is attained at a vertex of $\U$ for control-affine dynamics.
\emph{The inner minimisation}: exhaustive for finite $\U$ and closed-form from \cref{eq:bangbang} for
control-affine dynamics.

\subsubsection*{The curse of dimensionality}

Grid-based HJB scales as $\mathcal{O}(N_t\,|\U|\,N_x^n)$ in memory and time,
which at the grid resolutions used in this review confines it to $n\le3$.
This is the main practical limitation of the deterministic approach as used
here, and the reason the higher-dimensional models are treated with the PMP.
In higher dimensions the options are mesh-free, e.g. representing $\Val$ by a neural
network, and Reinforcement Learning (\cref{sec:rl}) can be viewed as a family
of sampling-based approximations to the cost-to-go.

\subsection{Summary of the toolkit}
\label{sec:oc-summary}

The objects that recur in every subsequent section are collected below; the
complete symbol list, including the state variables of the biological models,
is given in \cref{app:notation}.

\begin{center}
\begin{tabular}{@{}lll@{}}
\toprule
Object & Symbol & Reading in this review \\
\midrule
state & $x$ & tumour burden, drug concentration, marrow reserve \\
control & $u\in\U$ & infusion rate or dose, bounded by toxicity \\
running cost & $g$ & burden carried per unit time; toxicity accrued \\
terminal cost & $h$ & residual disease at the horizon \\
costate & $\costate=\nabla_x \Val$ & marginal cost of one more cell; the
                            ecologist's \emph{reproductive value} \\
switching function & $\switch=\p\Ham/\p u$ & marginal benefit minus marginal price of dosing \\
cost-to-go & $\Val$ & optimal cost of continuing from the current state \\
\bottomrule
\end{tabular}
\end{center}

Identifying the costate with reproductive value gives the PMP a direct
biological interpretation in this field. The adjoint equation run backwards is the equation
for the expected future contribution of a cell in a given state. The switching
function then states that therapy is given when the reproductive-value-weighted
population the drug can reach exceeds the marginal cost of dosing, and
the optimal schedules below apply this criterion to different state spaces.

Fisher's reproductive value is the expected
contribution of an individual to the future population; for cells in the
compartment described by the state component $x_j$ it is measured by the
corresponding costate component $\costate_j=\p\Val/\p x_j$. Since $\Val$ is a cost, that contribution enters with a positive
sign, so a large contribution to future growth of the tumour corresponds to a
large cost to the patient. We keep the demographic name and read it throughout as the priority a
cell carries as a target. Where a state reduces the cost, as the immune
compartment does in \cref{sec:immune}, its reproductive value is negative.

\subsection{Relation to the literature}

The material of this section abstracts a mature body of work. The minimum
principle is due to \citet{pontryagin1962}; \citet{flemingrishel1975} and
\citet{liberzon2012} give the modern statements with the measurability and
regularity hypotheses we have suppressed, and \citet{filippov1962} the
existence theory. Dynamic programming in continuous time descends from
\citet{bellman1957}, its rigorous foundation from the viscosity theory of
\citet{crandalllions1983}, developed in the monographs of
\citet{bardicapuzzo1997} and \citet{flemingsoner2006}, with
\citet{barlesperthame1988} supplying the verification and comparison arguments in
the non-smooth case and \citet{bertsekas2017} the discrete-time and
infinite-horizon apparatus. State-constrained
problems are
surveyed by \citet{hartlsethivickson1995}. The geometric theory of singular
arcs and the Legendre--Clebsch conditions, in the specific setting of
compartmental cancer chemotherapy models, is developed at length by
\citet{schattlerledzewicz2012,ledzewiczschattler2015} and, for the cell-cycle
models of \cref{sec:cellcycle}, by \citet{swierniak2009}. The forward--backward
sweep and its practical failure modes are treated by
\citet{lenhartworkman2007}.

%% file: sections/cellcycle.tex
\section{The cell cycle as a control target}
\label{sec:cellcycle}

Roughly half of the cytotoxic pharmacopoeia acts on cells engaged in a specific
task (replicating DNA, assembling a spindle), and a model must resolve the
cell cycle in order to represent how a drug acts. This section builds
a simple model that can do that. We will consider three compartments $G$, $S$ and $M$, with
three pharmacological classes entering as separate controls. We then show that
when the cycle is fast compared with recruitment into it the model reduces to a
single scalar equation, \cref{eq:gsm_reduced}, in which every
phase-specific agent enters through one number.

This reduction justifies the use of one-state models in
\cref{sec:ns-hjb,sec:cytostatic} and clarifies their scope: the scalar
equation is the correct description for a slowly varying therapy. However, the reduced description
retains no information on the distribution of the population over the cycle, so it cannot
address fast within-cycle drug modulations.

\subsection{The G--S--M model}
\label{sec:gsm-model}

Partition the tumour into three compartments by cycle position: $G$, the
post-mitotic gap together with whatever quiescent pool exchanges freely with it
($G_1$ and $G_0$); $S$, DNA synthesis; $M$, the $G_2$/mitosis block, lumped
because $G_2$ is short and because no drug in common use distinguishes them.
The total burden is $N=G+S+M$ and the dynamics are
\begin{equation}\label{eq:gsm}
  \boxed{\;
  \begin{aligned}
    \dot G &= 2\gamma M - \alpha(N)\,G - \delta G,\\
    \dot S &= \alpha(N)\,G - \beta S - \delta S,\\
    \dot M &= \beta S - \gamma M - \delta M .
  \end{aligned}\;}
\end{equation}
Cells leave $G$ for $S$ at the \emph{recruitment rate} $\alpha(N)$; they
traverse $S$ in mean time $1/\beta$ and $M$ in mean time $1/\gamma$; a cell
completing mitosis is replaced by two cells in $G$, which is the factor $2$ and
the only source of new cells in the model. Death removes cells from every
compartment at rate $\delta$.

We note three features of the model.

First, $\alpha(N)$ is the only density-dependent rate:
the restriction point in late $G_1$ is where a cell integrates the supply of
growth factors, oxygen and nutrients and commits to replication. Density enters through that supply. As a tumour grows it outruns its perfusion, so oxygen and nutrient delivery per
cell falls, crowding raises the interstitial pressure, and recruitment into
cycle slows accordingly. Contact inhibition is typically not the mechanism here, since its loss
is a defining property of the transformed phenotype. Hence $\beta$ and $\gamma$
are constants and $\alpha$ carries the feedback.

Second, summing \cref{eq:gsm},
\begin{equation}\label{eq:gsm_ntot}
  \dot N = \gamma M - \delta N ,
\end{equation}
which says that the burden increases only through completed mitoses; the other
terms redistribute cells between compartments.

Third, the rates differ by orders of magnitude. The transit
times $\beta^{-1}$ and $\gamma^{-1}$ are hours: $S$ phase occupies some six to
eight hours and mitosis under one across most mammalian tumour cell lines, and
these are among the least variable quantities in tumour kinetics
\citep{smithmartin1973,steel1977}. The recruitment time $\alpha^{-1}$ is longer by one
to three orders of magnitude, since volume doubling times run from days in an
aggressive leukaemia to months in a bulky solid tumour
\citep{steel1977,tubiana1989}. The comparative fits of
\citet{benzekry2014} give the saturating laws that make $\alpha$ depend on $N$.
The loss rate $\delta$ is slower still, though it is the least well determined
of the four: cell loss factors in solid tumours are large and are inferred
indirectly \citep{steel1977}. The dimensionless ratio
\begin{equation}\label{eq:gsm_eps}
  \cycfrac \;=\; \alpha(N)\left(\frac1\beta+\frac1\gamma\right)
  \;=\; \frac{S+M}{N}\bigg|_{\text{equilibrated}}
\end{equation}
is therefore small, of order $10^{-1}$ in a fast leukaemia and $10^{-2}$ or
below in most solid tumours. It is the fraction of the population in transit
through $S$ and $M$, a quantity that can be estimated by an S-phase fraction or Ki-67 index.
The smallness of $\cycfrac$ permits the reduction of
\cref{sec:gsm-slow}.

\begin{remark}[Choosing $\alpha(N)$]\label{rem:alpha_form}
The logistic form $\alpha(N)=\alpha_0(1-N/K)$, used as it stands, is unsafe
here: nothing prevents $N>K$, and \cref{sec:gsm-drugs} allows agents that
reduce $K$; then $\alpha<0$ and the model develops an unphysical backward flux
from $S$ to $G$. Two forms avoid this: $\alpha(N)=\alpha_0/(1+N/K)$, which is
positive by construction, and the logistic form clamped at zero,
$\alpha(N)=\alpha_0\max(0,1-N/K)$. The results of this section hold for any
non-negative $\alpha(N)$. The numerical examples of
\cref{sec:ns-hjb,sec:cytostatic,sec:toxicity,sec:immune,sec:resistance} all use
the clamped logistic form, which allows comparison with the logistic
literature; the untreated plateau is then $N_0=K(1-\delta/\alpha_0)$.
\end{remark}

\begin{remark}[The limits of exponential dwell times]
\label{rem:dwell}
A linear compartment model gives each phase an exponentially distributed
residence time. This is a poor description of $S$ phase, whose duration is
tightly controlled \citep{smithmartin1973}.
A synchronised cohort released into $S$ desynchronises immediately,
so the model systematically understates the persistence of synchrony.
The simplest remedy replaces
each phase by a chain of $n$ sub-compartments traversed at rate $n\beta$,
giving a gamma-distributed transit with coefficient of variation $n^{-1/2}$
\citep{savic2007transit,friberg2002}. This preserves every result below, since the
slow reduction of \cref{sec:gsm-slow} depends on the mean transit times alone.
A more demanding remedy is age structure
\citep{mckendrick1926,metzdiekmann1986}, the setting in which drug targets and
circadian control have been treated most carefully
\citep{clairambault2007,billyclairambault2013}.
\end{remark}

\subsection{Modelling drugs as control variables}
\label{sec:gsm-drugs}

For modelling purposes an anticancer agent is best classified by the flux in \cref{eq:gsm} it modifies. There are
five candidates: the three transitions $\alpha$, $\beta$, $\gamma$, the death
rates $\delta$, and the factor $2$ at division. The pharmacological
classes are in one-to-one correspondence with subsets of them.

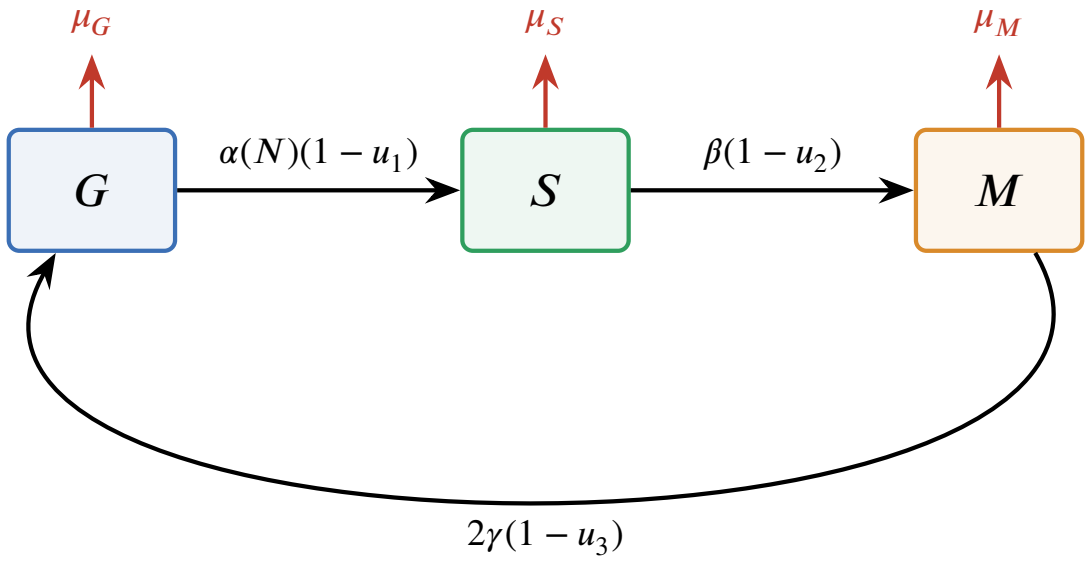
\begin{figure}[!htbp]
\centering
\begin{tikzpicture}[>=Stealth, thick,
  phase/.style={draw, rounded corners=2pt, minimum width=11mm,
                minimum height=8mm, font=\bfseries},
  drug/.style={Cred, font=\scriptsize\itshape},
  rate/.style={font=\scriptsize}]
  \node[phase, draw=Gblue,   fill=Gblue!8]   (G) at (0,0)   {$G$};
  \node[phase, draw=Sgreen,  fill=Sgreen!8]  (S) at (3.0,0) {$S$};
  \node[phase, draw=Morange, fill=Morange!8] (M) at (6.0,0) {$M$};

  \draw[->] (G) -- node[rate, above]{$\alpha(N)(1-u_1)$} (S);
  \draw[->] (S) -- node[rate, above]{$\beta(1-u_2)$} (M);
  \draw[->] (M) to[out=-60,in=-120]
       node[rate, below]{$2\gamma(1-u_3)$} (G);

  \foreach \n/\lab in {G/{\mu_G}, S/{\mu_S}, M/{\mu_M}}
    \draw[->, Cred] (\n) -- ++(0,0.9) node[drug, above]{$\lab$};
\end{tikzpicture}
\caption{The controlled G--S--M model \cref{eq:gsm_controlled}. Black arrows are
the cycle fluxes; red arrows are removal. A cytostatic ($u_1$) reduces
recruitment; phase-specific cytotoxics ($u_2$, $u_3$) either divert a fraction
of a transit flux to death or raise the death rate within a phase; a
cycle-independent agent ($u_4$, not shown) contributes to all three
$\mu$'s.}\label{fig:gsm_diagram}
\end{figure}

It is convenient to write the controlled system in a form that keeps every slot
open:
\begin{equation}\label{eq:gsm_controlled}
  \boxed{\;
  \begin{aligned}
    \dot G &= 2\gamma\,\theta\, M \;-\; a\,G \;-\; \mu_G G,\\
    \dot S &= a\,G \;-\; \big(\beta+\mu_S\big) S,\\
    \dot M &= \beta\,\phi\, S \;-\; \big(\gamma+\mu_M\big) M ,
  \end{aligned}\;}
\end{equation}
where the six coefficients carry the therapy:
\begin{equation}\label{eq:gsm_dictionary}
  \begin{aligned}
    a       &= \alpha(N)\,(1-u_1),                 &\qquad
    \mu_G   &= \delta + k_G u_4,\\
    \phi    &= 1-u_2,                              &\qquad
    \mu_S   &= \delta + \kappa_2 u_2 + k_S u_4,\\
    \theta  &= 1-u_3,                              &\qquad
    \mu_M   &= \delta + \kappa_3 u_3 + k_M u_4 .
  \end{aligned}
\end{equation}
Here $u_1$ is a cytostatic, $u_2$ and $u_3$ are $S$- and $M$-phase-specific
cytotoxics, and $u_4$ is a cycle-independent cytotoxic; $\theta$ and $\phi$ are
dimensionless surviving fractions of a flux, while the $\mu$'s are rates.
\Cref{tbl:drugclasses} summarises the correspondence and
\cref{fig:gsm_diagram} shows its graphical interpretation.

\begin{table}[width=.98\linewidth,cols=4,pos=!htbp]
\caption{The pharmacological classes, the flux each modifies, and the slot it
occupies in \cref{eq:gsm_controlled}. The last column anticipates
\cref{sec:gsm-slow} showing how drugs are represented in the fast-cycle
reduction.}\label{tbl:drugclasses}
\begin{tabular}{@{}
  >{\raggedright\arraybackslash}p{0.17\linewidth}
  >{\raggedright\arraybackslash}p{0.25\linewidth}
  >{\raggedright\arraybackslash}p{0.25\linewidth}
  >{\raggedright\arraybackslash}p{0.23\linewidth}@{}}
\toprule
Class & Flux modified & Slot & Slow limit \\
\midrule
Cytostatic & recruitment $\alpha(N)$ & $a$ & multiplies $\alpha$ \\[2pt]
Cytotoxic, phase-specific & transit $\beta$ or $\gamma$, or the factor $2$ &
  $\phi,\theta$ (checkpoint) or $\mu_S,\mu_M$ (log-kill) & enters only through
  $\Rcyc$ \\[2pt]
Cytotoxic, cycle-independent & death, all compartments & $\mu_G,\mu_S,\mu_M$ &
  survives as $k_G u_4$ \\[2pt]
Antiangiogenic & capacity $K$ inside $\alpha(N)$ & separate state equation &
  multiplies $\alpha$ \\
\bottomrule
\end{tabular}
\end{table}

\subsubsection{Cytostatic agents}

A cytostatic blocks a transition without killing. The canonical target is the
$G_1$/$S$ restriction point (which is for example where drugs like CDK4/6 inhibitors  act), so the
natural slot is $a=\alpha(N)(1-u_1)$ with $u_1\in[0,1]$ the fractional
blockade. Setting $u_1=1$ leaves $\dot N=\gamma M-\delta N$ unchanged in form.
The cycling compartments drain within hours and the tumour is left as a pure
$G$ pool decaying at $\delta$. A cytostatic thus arrests growth without
cytoreduction; in this model it contributes to a combination only through its
effect on the access of other drugs to their targets. An agent slowing $S\to M$ or $M\to G$ acts on $\beta$ or $\gamma$
and is a different vector field. An antiangiogenic agent does not act on the cell but can be thought of as changing $K$ inside $\alpha(N)$ through its own state equation
\citep{hahnfeldt1999,bodzioch2021}.

\subsubsection{Phase-specific cytotoxic agents}

These are the antimetabolites acting in $S$ (cytarabine, gemcitabine,
5-fluorouracil) and the antimitotics acting in $M$ (taxanes, vinca alkaloids).
There are two inequivalent ways to write them. The \emph{log-kill} form removes
cells at a rate proportional to compartment occupancy,
$\mu_S\supset\kappa_2u_2$, the Skipper hypothesis applied phase-wise (see \cref{sec:hist-logkill}). The
\emph{checkpoint} form removes them from the compartment's outgoing flux: only
$\phi=1-u_2$ of the cells finishing $S$ enter $M$, the rest carrying damage
that is executed when inspected; for an antimitotic, $\theta=1-u_3$ is the
viable fraction of mitoses, the formulation used throughout the compartmental
optimal-control literature
\citep{swierniak2009,ledzewicz2002twocompartment,ledzewiczschattler2015}.

The two coincide only at flux equilibrium. The checkpoint form is also bounded by construction,
whereas the log-kill rate must be capped by hand. We keep both slots open in
\cref{eq:gsm_dictionary}, and \cref{sec:gsm-slow} shows that the two forms are
indistinguishable in the slow dynamics.

\subsubsection{Cycle-independent agents}
Drugs belonging to this class are not specific to cycling cells so that their cytotoxic activity is uniform across the cell cycle. Examples are proteasome inhibitors (such as bortezomib and carfilzomib~\citep{kisselev2001proteasome}) which inhibit protein degradation resulting in accumulation of misfolded and pro-apoptotic proteins, or venetoclax, which targets the anti-apoptotic protein BCL-2~\citep{juarez2019venetoclax}.  Drugs of this type enter as a death rate in every
compartment $i$ as $\mu_i=k_iu_4$.

Nominally cycle-independent drugs often differ in potency between phases of the cell cycle, which corresponds to unequal potency parameters $k_i$. Alkylating agents and platinum compounds, for example, form adducts and crosslinks
irrespective of cycle position. They are classically called ``phase-non-specific'', a term that describes where the \emph{damage} is done rather than where the cell dies: a crosslink
is converted into a lethal lesion largely at the replication fork and at
mitosis, so a cell that is cycling is the more likely to be killed by damage it
acquired in any phase. Quiescent cells are correspondingly several-fold less
sensitive, and since $G$ lumps $G_0$ with $G_1$, the realistic ordering is
$k_G<k_S,k_M$. With $k_G$ distinct the model retains a quiescent
reservoir under maximal therapy, which underlies the
refractory residuum of \cref{sec:resistance}; in a model with more states this
reservoir would be represented by a separate quiescent or stem-like
compartment. The model does not determine how much smaller $k_G$ should be;
the qualitative consequences below depend only on the inequality,
and the quiescent limit of \cref{sec:gsm-degeneracy} shows the behaviour of the
model when $k_G$ is the only potency left acting.

In the reduced equation of \cref{sec:gsm-slow} the cycle-independent agent acts on the resting pool through $k_G$, while $k_S$ and $k_M$ enter only through $\Rcyc$; the single potency $k$ of the cycle-independent agent in \cref{sec:ns-hjb,sec:cytostatic} is this $k_G$.

\subsubsection{Pharmacokinetics and pharmacodynamics}
The controls above are drug \emph{effects}, not doses. The standard
representation adds a concentration compartment driven by the infusion rate and
a saturating concentration--effect relation \citep{hill1910,holford1981},
\begin{equation}\label{eq:gsm_pkpd}
  \dot C = w - \lambda_e C,
  \qquad
  u = \frac{C^{\,h}}{\EC^{\,h}+C^{\,h}},
  \qquad w\in[0,w_{\max}] ,
\end{equation}
with $w$ the infusion rate as the true control, $\lambda_e$ the elimination rate
of the drug, $\EC$ the concentration at which half the maximal effect is
reached, and $h$ the Hill coefficient (unrelated to the terminal cost $h$ of \cref{sec:oc-fundamentals}), which sets how sharply effect turns on
with concentration ($h=1$ is the hyperbolic case, $h>1$ a sigmoid).

The placement of the saturation affects the structure of the control problem.
Applied to the concentration, as in
\cref{eq:gsm_pkpd}, it leaves the infusion rate $w$ entering linearly and in one
equation only, so the augmented system $(G,S,M,C)$ stays affine in the control
even though the pharmacodynamics saturates. Applying the same Hill function to
the infusion rate instead makes the dynamics nonlinear in the control and
destroys that affinity. At steady state
$C=w/\lambda_e$, so the two placements give the same dose--effect curve up to a
rescaling of $\EC$, and they differ only in the transient and in the
tractability of the control problem. \Cref{eq:gsm_controlled} with
\cref{eq:gsm_pkpd} is therefore control-affine, with therapeutic vector fields
\begin{equation}\label{eq:gsm_vectorfields}
  g_1 = \alpha(N)G\begin{pmatrix}+1\\-1\\0\end{pmatrix},\quad
  g_2 = \beta S\begin{pmatrix}0\\0\\-1\end{pmatrix},\quad
  g_3 = 2\gamma M\begin{pmatrix}-1\\0\\0\end{pmatrix},\quad
  g_4 = -\begin{pmatrix}k_G G\\k_S S\\k_M M\end{pmatrix}
\end{equation}
in the checkpoint parametrisation.
\subsection{Slow dynamics: reduction to a single equation}
\label{sec:gsm-slow}
This section shows that under the condition $\cycfrac\ll1$ the model~\cref{eq:gsm_controlled} can be reduced to a one-dimensional ODE. This condition corresponds to the dynamical requirements that the transit compartments are fast
and nearly empty and that the resting pool is slow and holds essentially the whole
population. Before proceeding, we present an exact result on the reproductive value which opens the way to the one-dimensional reduction by identifying the slow variable.

\subsubsection{An exact identity for the reproductive value}

Cells in different compartments do not contribute equally to the future
population: a cell in $M$ is minutes from becoming two, a cell in $G$ may never
divide. The correct weighting is Fisher's reproductive value, the left Perron
eigenvector of the generator \citep{athreyaney1972,kimmelaxelrod2002}.
Define the per-pass survival probabilities
\begin{equation}\label{eq:gsm_pi}
  \pi_S \;=\; \phi\,\frac{\beta}{\beta+\mu_S},
  \qquad
  \pi_M \;=\; \theta\,\frac{\gamma}{\gamma+\mu_M},
\end{equation}
the probabilities that a cell entering $S$ reaches $M$, and that a cell
entering $M$ completes division, and the \emph{per-cycle reproductive number}
\begin{equation}\label{eq:gsm_R}
  \Rcyc \;=\; 2\,\pi_S\,\pi_M ,
\end{equation}
the expected number of viable daughters produced by one recruited cell. Both
drug formulations of \cref{sec:gsm-drugs} appear in \cref{eq:gsm_pi}, the
checkpoint fractions $\phi,\theta$ multiplicatively and the log-kill rates
$\mu_S,\mu_M$ through the competition between transit and death.

\begin{lemma}[Exact slow identity]\label{lem:gsm_identity}
Let
\begin{equation}\label{eq:gsm_Neff}
  \Neff \;=\; G \;+\; \Rcyc\, S \;+\; 2\pi_M\, M .
\end{equation}
Then, for the controlled system \cref{eq:gsm_controlled} with constant
coefficients,
\begin{equation}\label{eq:gsm_exact_identity}
  \dot\Neff \;=\; \Big[a\,\big(\Rcyc-1\big) \;-\; \mu_G\Big]\,G .
\end{equation}
\end{lemma}

\begin{proof}
Differentiate \cref{eq:gsm_Neff} using \cref{eq:gsm_controlled} and collect by
compartment. The $M$ terms are $2\gamma\theta M - 2\pi_M(\gamma+\mu_M)M$, and
$2\pi_M(\gamma+\mu_M) = 2\theta\gamma$ by \cref{eq:gsm_pi}, so they cancel. The
$S$ terms are $-\Rcyc(\beta+\mu_S)S + 2\pi_M\beta\phi S$, and
$\Rcyc(\beta+\mu_S) = 2\pi_M\pi_S(\beta+\mu_S) = 2\pi_M\beta\phi$, so they
cancel also. The remaining $G$ terms, $-aG-\mu_G G + \Rcyc\,aG$, give
\cref{eq:gsm_exact_identity}.
\end{proof}

\Cref{lem:gsm_identity} shows that the fast internal fluxes, which are
large, of order $\beta S$ and $\gamma M$, cancel identically with the weights
\cref{eq:gsm_Neff}, leaving only
terms proportional to the slow rates $a$ and $\mu_G$. The last step towards reduction is expressing $G$ in terms of $N$.

\begin{physicsbox}[title={The weighted population as an adiabatic invariant}]
The combination \cref{eq:gsm_Neff} plays the role of an adiabatic invariant.
The fast dynamics mixes the compartments but leaves $\Neff$
untouched, because the weighted flux leaving $S$ is the weighted flux entering
$M$ and the exchange is neutral. $\Neff$ changes only through recruitment of
new cells ($a$) and death of resting ones ($\mu_G$).
Read backwards, the weight on a compartment is the expected number of $G$ cells
one cell there will produce. Therapy changes both the size of the population
and the weights of its compartments.
\end{physicsbox}

\subsubsection{Quasi-equilibrium of the transit compartments}

Because $\beta,\gamma \gg a,\mu_i$, the fast compartments track their
instantaneous equilibria. Setting $\dot S=\dot M=0$ in
\cref{eq:gsm_controlled} at frozen $G$,
\begin{equation}\label{eq:gsm_qss}
  S^\star = \frac{a\,G}{\beta+\mu_S},
  \qquad
  M^\star = \frac{\beta\phi\, S^\star}{\gamma+\mu_M} = \frac{\pi_S\,a\,G}{\gamma+\mu_M},
\end{equation}
both smaller than $G$ by a factor of order $\cycfrac$. Substituting into
\cref{eq:gsm_Neff},
\begin{equation}\label{eq:gsm_epsu}
  \Neff = G\big(1+\cycfracu\big),
  \qquad
  \cycfracu \;=\; \Rcyc\;a\left(\frac{1}{\beta+\mu_S}+\frac{1}{\gamma+\mu_M}\right),
\end{equation}
The quantity $\cycfracu$ is the transit fraction through $S$ and $M$ \emph{weighted by the per-cycle reproductive
value}. It is therefore larger than the drugged counterpart of
\cref{eq:gsm_eps}: at zero control $\cycfracu\to\Rcyc\,\cycfrac$, about twice
$\cycfrac$, because an $S$ or $M$ cell counts in $\Neff$ for the $\Rcyc$
resting cells it will produce. The two are nevertheless of the same order of
magnitude, which suffices for the reduction. Combining with
\cref{eq:gsm_exact_identity},
\begin{equation}\label{eq:gsm_slow_exact}
  \dot\Neff \;=\; \frac{a\,(\Rcyc-1)-\mu_G}{1+\cycfracu}\;\Neff .
\end{equation}

\subsubsection{The reduced equation}

To leading order the weights in \cref{eq:gsm_Neff} are
irrelevant, $\Neff = N(1+O(\cycfrac))$, and the central result of this section
follows:
\begin{equation}\label{eq:gsm_reduced}
  \boxed{\;
  \dot N \;=\;
  \Big[\;\underbrace{\alpha(N)\,(1-u_1)\,\big(\Rcyc-1\big)}_{\text{cycle}}
  \;-\;\underbrace{\big(\delta + k_G u_4\big)}_{\text{resting pool}}\;\Big]\,N,
  \qquad \Rcyc = 2\pi_S\pi_M .\;}
\end{equation}
The three-dimensional controlled model thus reduces to one scalar equation in
which the four controls enter through two terms.

As a check, set every control to zero. Then $\pi_S=\beta/(\beta+\delta)$,
$\pi_M=\gamma/(\gamma+\delta)$ and $\cycfracu =
2\alpha(1/\beta+1/\gamma)+O(\delta/\beta)$, and expanding
\cref{eq:gsm_slow_exact} to second order in the slow rates gives the growth rate
$\lambda$ of the untreated population,
\begin{equation}\label{eq:gsm_undrugged_rate}
  \lambda \;=\; \alpha-\delta-2\alpha^2\left(\frac1\beta+\frac1\gamma\right)
  + O(\alpha\,\cycfrac^{2}),
\end{equation}
where the neglected terms are of third order in the slow rates, and
the cross terms $\alpha\delta$ have cancelled between $\Rcyc$ and
$\cycfracu$. This agrees with the exact characteristic equation of
\cref{eq:gsm}, which for constant $\alpha$ is the renewal (Euler--Lotka)
relation for one pass around a three-stage cycle,
\begin{equation}\label{eq:gsm_eulerlotka}
  (\lambda+\delta+\alpha)(\lambda+\delta+\beta)(\lambda+\delta+\gamma)
  \;=\; 2\alpha\beta\gamma ,
\end{equation}
whose slow root reproduces \cref{eq:gsm_undrugged_rate}.

\subsubsection{Exactness of the threshold}

The reduction is only asymptotic in its estimate of the growth \emph{rate}, but
its determination of the growth \emph{sign} is exact, and in
therapeutic terms the sign determines whether the tumour is eventually
eradicated or eventually relapses.

\begin{proposition}[Exactness of the eradication threshold]\label{prop:gsm_threshold}
Fix constant controls and constant $\alpha$, and let $\lambda_{\mathrm{dom}}$
be the dominant eigenvalue of the controlled system \cref{eq:gsm_controlled}.
Then
\begin{equation}\label{eq:gsm_signmatch}
  \operatorname{sgn}\lambda_{\mathrm{dom}}
  \;=\;
  \operatorname{sgn}\Big[a\,\big(\Rcyc-1\big)-\mu_G\Big]
\end{equation}
for \emph{all} parameter values, with no assumption that $\cycfrac$ is small.
In particular the tumour is eradicated if and only if $\Rcyc < 1 + \mu_G/a$.
\end{proposition}

\begin{proof}
The characteristic polynomial of \cref{eq:gsm_controlled} is
\begin{equation}\label{eq:gsm_char_drugged}
  F(\lambda)=(\lambda+a+\mu_G)(\lambda+\beta+\mu_S)(\lambda+\gamma+\mu_M)
  -2a\beta\gamma\,\phi\,\theta .
\end{equation}
The system matrix is Metzler, so a real dominant eigenvalue exists and is the
unique root of $F$ to the right of all three poles; $F$ is strictly increasing
there and $F(+\infty)=+\infty$, so $\operatorname{sgn}\lambda_{\mathrm{dom}} =
-\operatorname{sgn}F(0)$. Now
\begin{equation*}
  F(0)=(a+\mu_G)(\beta+\mu_S)(\gamma+\mu_M)-2a\beta\gamma\phi\theta
      =(\beta+\mu_S)(\gamma+\mu_M)\big[a+\mu_G-a\Rcyc\big],
\end{equation*}
using $2\beta\gamma\phi\theta = \Rcyc(\beta+\mu_S)(\gamma+\mu_M)$ from
\cref{eq:gsm_pi}--\cref{eq:gsm_R}. The bracket is
$-[a(\Rcyc-1)-\mu_G]$, which gives \cref{eq:gsm_signmatch}.
\end{proof}

The reduced model may therefore misestimate how fast a tumour shrinks by a
factor $1+O(\cycfrac)$, but it always predicts correctly whether the tumour
shrinks or grows. Any
eradication criterion derived from \cref{eq:gsm_reduced} is a criterion for the
full model.

\subsubsection{The initial condition}
The reduced equation needs an initial condition, which is not $N(0)$. On the
fast timescale an undrugged system started at $(G_0,S_0,M_0)$ has
$\int_0^\infty\gamma M\,\dd t=M_0+S_0$, so the matched initial condition is
\begin{equation}\label{eq:gsm_matching}
  N(0^+) \;=\; G_0+2S_0+2M_0 \;=\; \Neff(0),
\end{equation}
as the reproductive weighting dictates: cells already committed to the cycle
count double, because they complete their division within hours whatever is
done to them. In this model, two tumours of equal burden but different S-phase
fraction are therefore not equivalent initial data.

\subsubsection{Conditions of validity}
\Cref{eq:gsm_reduced} requires two things. First $\cycfracu\ll1$: the weighted
transit fraction is small, and \cref{eq:gsm_epsu} makes this a condition on the
\emph{harmonic} combination, so a single slow phase spoils the reduction
however fast the other is. Second, the controls must vary slowly compared with
the transit rates, $|\dot u_i|/u_i \ll \beta,\gamma$. The second condition is
restrictive, because the weights in \cref{eq:gsm_Neff} depend on the controls, so
$\pi_S$ ceases to be an instantaneous function of $u_2$ and becomes a
functional of the drug history over the preceding transit window.

Only the drug \emph{effect} $u_i$ has to vary slowly, which is a weaker
requirement than it first appears. With the concentration compartment of \cref{eq:gsm_pkpd}
interposed, a bolus dose produces an effect that decays on the elimination
timescale $\lambda_e^{-1}$. The condition is therefore $\min(|\dot u_i|/u_i,\lambda_e)\ll\beta,\gamma$:
an agent with an elimination half-life of days satisfies it however it is
administered, while one cleared within an hour will be correctly modelled by the reduced equation only if its control varies slowly enough.
\subsection{Scope of the reduced model}
\label{sec:gsm-degeneracy}

The reduction restricts the ways in which the controls can act.

\paragraph{Controls enter through two terms.}
The right-hand side contains the controls in exactly two places: the scalar
$\alpha(N)(1-u_1)(\Rcyc-1)$ and the scalar $k_Gu_4$. All phase-specific
agents ($S$- and $M$-specific, log-kill and checkpoint, in every
combination) enter only through $\Rcyc$, and multiplicatively. On the slow
manifold an $S$-blocker and an $M$-blocker with the same $\pi$ are
indistinguishable: there is no room for fast scheduling or synchronisation
because the reduced model retains no information on the distribution of the
population over the cycle.

\paragraph{Subcriticality condition.}
Since $\Rcyc=2\pi_S\pi_M$, the cycle is subcritical (each pass destroying more
cells than it creates) only when
\begin{equation}\label{eq:gsm_halfkill}
  \pi_S\,\pi_M \;<\; \tfrac12 ,
\end{equation}
that is, when more than half of each recruited cohort fails to complete
division. If fewer than half fail, $\pi_S\pi_M>\tfrac12$, recruitment remains
net-productive however large $\alpha$ is, and the tumour is held only by the resting-pool term $\mu_G$.

\begin{clinicbox}[title={Antagonism between cytostatic and cycle-specific agents}]
The cytostatic $u_1$ multiplies $(\Rcyc-1)$ in \cref{eq:gsm_reduced} and
appears nowhere else, so its effect changes sign at the threshold
\cref{eq:gsm_halfkill}. While $\Rcyc>1$ the cycle is productive and blockade
slows the tumour. Once a cytotoxic has pushed $\Rcyc<1$, passage through the
cycle is net lethal, and blockade prevents it, so that a cytostatic then protects the tumour
by keeping cells out of the compartment in which they were dying. Combining a
cytostatic with an effective cycle-specific agent is therefore antagonistic in
the regime in which the cytotoxic is effective, and the appropriate strategy
there is instead to drive cells into cycle before administering it. This is
the recruitment strategy of the compartmental literature
\citep{swierniak2009,ledzewiczschattler2015}.

\smallskip
Experimental work on CDK4/6 inhibitors is consistent with this result. The
protection given by a cytostatic is used deliberately in \emph{cyclotherapy},
where an arrest shields normal cells while cancer cells that cannot arrest
remain exposed~\citep{blagosklonny2002}: palbociclib protects intestinal
organoids against gemcitabine and SN-38, the active metabolite of irinotecan,
while RB1-mutant cells, which cannot arrest, remain
sensitive~\citep{blume2023}. The same mechanism protects whichever cells are
able to arrest, and when these are tumour cells it produces the antagonism
described above. In a panel of four cancer cell lines and six cytotoxic agents,
pre-treatment with a CDK4/6 inhibitor reduced killing in several combinations
relative to the cytotoxic alone~\citep{jin2019}. The same study tested the
recruitment strategy: synchronised release from arrest failed to enhance
killing in three of the four lines and increased resistance in one of them,
which indicates that effects other than cycle timing also contribute.
\end{clinicbox}

\paragraph{The quiescent limit.}
As $\alpha(N)\to0$ (a bulky tumour near capacity), every phase-specific term
in
\cref{eq:gsm_reduced} vanishes with it and $\dot N/N\to-(\delta+k_Gu_4)$: only
the cycle-independent agent, acting on the resting pool through $k_G$, has any
effect. The insensitivity of quiescent cells to cycle-specific drugs, often
assumed, follows here from the model structure. In this limit the response to therapy is set by $k_G$ alone, so the value of $k_G$, smaller than $k_S$ and $k_M$ on the grounds given in \cref{sec:gsm-drugs}, determines how much of a bulky tumour any agent can reach.

\paragraph{A mechanistic Norton--Simon law.}
The kill delivered by every phase-specific agent is proportional to
$\alpha(N)$, which in the undrugged model also sets the growth rate. The
reduced dynamics therefore obeys a Norton--Simon law, with cytoreduction
proportional to proliferative activity
\citep{nortonsimon1976,nortonsimon1977,norton1988}. The law is not imposed here but follows from the reduction. \Cref{sec:ns-hjb} treats Norton--Simon and Skipper scheduling within the same model to illustrate the optimal combination of a cycle-specific and a cycle-independent drug.

\medskip

\noindent \Cref{eq:gsm_reduced} is the correct slow-envelope description of
continuous, slowly varying therapy, and is the equation
\cref{sec:ns-hjb,sec:cytostatic} optimise. Those two sections ask slow-scheduling
questions (how to schedule two agents, each with its own dose budget, over a
horizon of months,
and when a cytostatic added to a cytotoxic helps or harms), and for questions
of that kind the reduced scalar equation is the correct instrument, accurate to
$O(\cycfrac)$ in the growth rate and, by \cref{prop:gsm_threshold}, exact in
the growth sign, so the schedules are ranked correctly. The full
system
\cref{eq:gsm_controlled} would be needed for questions that cannot be posed in
the reduced model (within-cycle timing, the phasing of a recruiting agent against a
phase-specific one on the transit timescale, and the maintenance of
synchrony), which we do not discuss in this review.

\subsection{Relation to the literature}
\label{sec:gsm-literature}

Compartmental models of the cell cycle as a control target descend from the
chemotherapy scheduling literature of \citet{swierniak2009}, whose two- and
three-compartment models with checkpoint controls are the direct ancestors of
\cref{eq:gsm_controlled}; \citet{ledzewicz2002twocompartment} give the singular-arc
analysis of the two-compartment case, and \citet{ledzewiczschattler2015} the
geometric treatment of the multi-compartment family.
The age-structured alternative goes back to \citet{mckendrick1926}, is
developed as a general theory of physiologically structured populations by
\citet{metzdiekmann1986}, and has been applied to circadian and phase-specific
scheduling by \citet{clairambault2007} and \citet{billyclairambault2013}. The
intermediate device of a transit chain, which gives a gamma-distributed
residence time at the cost of extra states, is standard in pharmacometrics
after \citet{friberg2002} and \citet{savic2007transit}.
\citet{smithmartin1973} is the classical
evidence that $S$-phase duration is far less variable than an exponential model
allows. For a broad survey of proliferation models and their use in oncology,
including the trade-off between compartmental and structured formulations that
this section resolves in favour of the former, see \citet{jarrett2018}.

%% file: sections/scheduling.tex
\section{Scheduling a cycle-independent and a cycle-specific agent}
\label{sec:ns-hjb}

This section treats the following question. Two drugs are available, one whose
kill rate is proportional to the burden and one whose kill rate is proportional
to proliferative activity. Each has its own cumulative-dose ceiling. In what
order should they be given? Clinically, this has applications in those trials where modern cycle-independent drugs are combined with standard chemotherapy. An example is the combination of venetoclax (an inhibitor of BCL-2, overproduced by cancer cells to avoid apoptosis) with cytarabine (an antimetabolite) in acute myeloid leukaemia~\citep{guerra2019venetoclax}.

From an optimal control viewpoint, the question concerns the allocation of two budgets
over a horizon of months ($T=120$\,d below), so the reduced description of \cref{sec:cellcycle} is adequate.

\subsection{The reduced control problem}
\label{sec:ns-problem}

Take the reduced dynamics \cref{eq:gsm_reduced} with two agents. Write the
cycle-specific control as the per-pass kill fraction $v$, so that
$\Rcyc=2(1-v)$ and $\Rcyc-1=1-2v$. The threshold $\Rcyc=1$ of
\cref{eq:gsm_halfkill} is then $v=\tfrac12$. Write the cycle-independent agent's
control as $u$ with potency $k$. Then
\begin{equation}\label{eq:ns_dynamics}
  \boxed{\;\dot N = \Big[\alpha(N)\big(1-2v\big)-\delta-k\,u\Big]N,\qquad
  N(0)=N_0,\;}
\end{equation}
with $u\in[0,1]$ and $v\in[0,v_{\max}]$, $v_{\max}\le1$. The computations below
take $v_{\max}=1$.

We take the initial condition to be the untreated plateau,
$\alpha(N_0)=\delta$, which for the clamped logistic form used in the
computations of this and the following sections (\cref{rem:alpha_form}) is
$N_0=K(1-\delta/\alpha_0)$. A tumour at presentation is typically neither at carrying
capacity nor growing exponentially, but at the burden where recruitment balances
death, which is the least favourable starting point for a cycle-specific agent.

The objective is the cumulative burden together with a terminal penalty,
\begin{equation}\label{eq:ns_cost}
  J[u,v]=\int_0^T N(t)\,\dd t + c_T\,N(T),
\end{equation}
subject to a cumulative-dose ceiling on each agent separately,
\begin{equation}\label{eq:ns_budgets}
  \int_0^T u(t)\,\dd t \;\le\; \Amax^{(u)},
  \qquad
  \int_0^T v(t)\,\dd t \;\le\; \Amax^{(v)} .
\end{equation}

\begin{remark}[Interpretation of the cost]\label{rem:ns_cost}
The Lagrange term is the cumulative burden and the Mayer term penalises the residual.
Pure Mayer problems here are degenerate and only the running cost discriminates between schedules reaching the same $N(T)$. The integral $\int N\,\dd
t$ weights the large-$N$ phase heavily and so biases towards early
cytoreduction.
\end{remark}

\begin{remark}[No resistance]\label{rem:ns_benchmark}
\Cref{eq:ns_dynamics} has one state. There is no resistant subclone, no
competition between phenotypes, and therefore no cost to killing sensitive
cells. Under those assumptions maximal cytoreduction is optimal essentially by
construction, and everything below is accordingly the \emph{no-resistance
benchmark}. A substantial literature argues that this benchmark is
wrong as clinical advice, because maximal debulking removes the competitive
suppression a sensitive population exerts on a resistant one, and selects for
the very cells that will kill the patient
\citep{gatenby2009,zhang2017,cunningham2018,stankova2019,viossat2021}. We return to this point in
\cref{sec:resistance}, in particular \cref{sec:sr-convexity}.
\end{remark}

\subsection{Dose budgets and shadow prices}
\label{sec:ns-isoperimetric}

Constraints of the form \cref{eq:ns_budgets} are \emph{isoperimetric}: they
restrict an integral of the control and not the control or the state pointwise. An isoperimetric constraint plays the role of a \emph{budget}, i.e. a scalar bound on the cumulative expenditure of a resource over the horizon.
They are handled by promoting the accumulated dose to a state. Define
\begin{equation}\label{eq:ns_augmented}
  \dot y_u = u,\quad y_u(0)=0,\qquad
  \dot y_v = v,\quad y_v(0)=0,
\end{equation}
with the terminal inequality constraints $y_u(T)\le\Amax^{(u)}$ and
$y_v(T)\le\Amax^{(v)}$. The augmented state is $(N,y_u,y_v)$.

The Hamiltonian
\begin{equation}\label{eq:ns_hamiltonian}
  \Ham = N + \costate\Big[\alpha(N)(1-2v)-\delta-ku\Big]N
       + \costate_u\,u + \costate_v\,v
\end{equation}
does not depend on $y_u$ or $y_v$, so by the adjoint equation
$\dot\costate_u=-\p\Ham/\p y_u=0$: the new costates are constants. Write them
$\lambda_u$ and $\lambda_v$. Transversality for a terminal inequality
constraint gives the sign and the complementary slackness,
\begin{equation}\label{eq:ns_slackness}
  \lambda_u\ge0,\qquad
  \lambda_u\Big(\Amax^{(u)}-\textstyle\int_0^T u\,\dd t\Big)=0,
\end{equation}
and likewise for $\lambda_v$. A budget that is not exhausted has zero shadow
price, and a binding budget has a positive one. For the general statement of
the maximum principle with terminal and state constraints see
\citet{hartlsethivickson1995}.

An isoperimetric dose ceiling is therefore exactly a constant linear \emph{price} on
the control, and \cref{eq:ns_hamiltonian} is the control-affine Hamiltonian of
\cref{sec:bangbang} with $b_i=\lambda_i$, so the machinery of
\cref{sec:oc-fundamentals} carries over unchanged.

\begin{physicsbox}[title={The dose multiplier as a chemical potential}]
A conserved total is being allocated across time, and the multiplier enforcing
the constraint is uniform over the domain, as a chemical potential is uniform
across phases in equilibrium. The optimal schedule equalises marginal benefit
per unit dose: therapy is given wherever the instantaneous marginal benefit exceeds
$\lambda$ and withheld wherever it does not, with $\lambda$ chosen so that the
budget constraint is satisfied. The zeros of the switching functions mark where
the marginal benefit equals the shadow price.
\end{physicsbox}

\subsection{The efficiency principle}
\label{sec:ns-efficiency}

The asymmetry between the two agents is visible before any optimisation. It appears clearly
in the logarithmic variable $x=\ln N$, in which
\cref{eq:ns_dynamics} becomes
\begin{equation}\label{eq:ns_logdynamics}
  \dot x = \alpha(N)\big(1-2v\big)-\delta-k\,u .
\end{equation}
Differentiating with respect to each control:
\begin{equation}\label{eq:ns_efficiency}
  \boxed{\;\frac{\p\dot x}{\p u} = -k,
  \qquad
  \frac{\p\dot x}{\p v} = -2\,\alpha(N).\;}
\end{equation}

The cycle-independent
agent's efficiency, the log kill delivered per unit dose, is a
constant independent of the state. The cycle-specific agent's efficiency is
$2\alpha(N)$, which is small when the tumour is large and grows as the tumour
shrinks. Each agent has its own budget, and each budget is best used where the
agent's efficiency is greatest, so the two agents contribute to optimal treatment when used at different times. The moment
at which the cycle-specific agent becomes efficient is itself brought about by
the other agent's action.

\paragraph{Cycle-specific kill rate at presentation.}
At the untreated plateau $\alpha(N_0)=\delta$ by definition, so by
\cref{eq:ns_efficiency} the maximum log-kill rate available to the
cycle-specific agent is
\begin{equation}\label{eq:ns_plateau_bound}
  \left|\frac{\p\dot x}{\p v}\right|_{N=N_0}\!\!\cdot v_{\max}
  \;\le\; 2\delta ,
\end{equation}
so the log-kill rate the agent can deliver is at most twice the tumour's
spontaneous death rate $\delta$. This is the precise form of
the statement that cycle-specific agents are nearly inactive against a tumour
at its untreated plateau (\cref{sec:hist-nortonsimon}).

\paragraph{The crossover.}
Comparing the two efficiencies, the cycle-specific agent delivers more log-kill
per unit dose, relative to its shadow price, when
\begin{equation}\label{eq:ns_crossover}
  \frac{2\alpha(N)}{k} \;>\; \frac{\lambda_v}{\lambda_u},
\end{equation}
the ratio of shadow prices fixing the relative cost of the two budgets.
The left-hand side increases monotonically as $N$ falls. There is therefore a
burden below which the cycle-specific agent is the more efficient, and
debulking with the cycle-independent agent brings the state below it.

\subsection{Switching functions}
\label{sec:ns-pmp}

With $\Ham$ affine in both controls, the minimum principle gives bang--bang
controls off the switching surfaces. Writing $q=\costate N$ for the log-costate
(the costate conjugate to $x=\ln N$), the switching functions are
\begin{equation}\label{eq:ns_switching}
  \sigma_u = \lambda_u - k\,q,
  \qquad
  \sigma_v = \lambda_v - 2\,q\,\alpha(N),
\end{equation}
so that each agent is at its upper bound where its switching function is
negative. Both thresholds are conditions on the same quantity $q$. The
cycle-independent agent is engaged where $q>\lambda_u/k$ and the cycle-specific
agent where $q>\lambda_v/2\alpha(N)$. The first threshold is a constant fixed
by the potency and the price; the second falls as the tumour shrinks, which is
\cref{eq:ns_efficiency} restated in costate language. The shadow prices enter
only through these two ratios, so the whole switching geometry is controlled by
the dimensionless group $2\alpha(N)/k$ against $\lambda_v/\lambda_u$ of
\cref{eq:ns_crossover}.

\subsection{Numerical solution}
\label{sec:ns-numerics}

The state is one-dimensional, so this is one of the few problems
where the numerical solution of the HJB equation is cheap and the global optimum is available in the form of a
feedback law. The equation solved is
\begin{equation}\label{eq:ns_hjb}
  -\p_t\Val = \min_{u,v}\Big\{ N + \lambda_u u + \lambda_v v
  + \p_x\Val\,\big[\alpha(N)(1-2v)-\delta-ku\big]\Big\},
  \qquad \Val(T,x)=c_TN,
\end{equation}
on a grid in $x=\ln N$ by a semi-Lagrangian scheme, a monotone scheme that
plays the role of the upwind differences of \cref{sec:hjb_numerics}.

The quantity the solver minimises is the
augmented cost in which the two budgets appear at their shadow prices,
\begin{equation}\label{eq:ns_jaug}
  J_{\rm aug}[u,v] = \int_0^T\! N\,\dd t + c_T N(T)
  + \lambda_u D_u + \lambda_v D_v ,
  \qquad
  D_u=\int_0^T\! u\,\dd t,\quad D_v=\int_0^T\! v\,\dd t .
\end{equation}

\begin{figure}[!htbp]
\centering
\includegraphics[width=\linewidth]{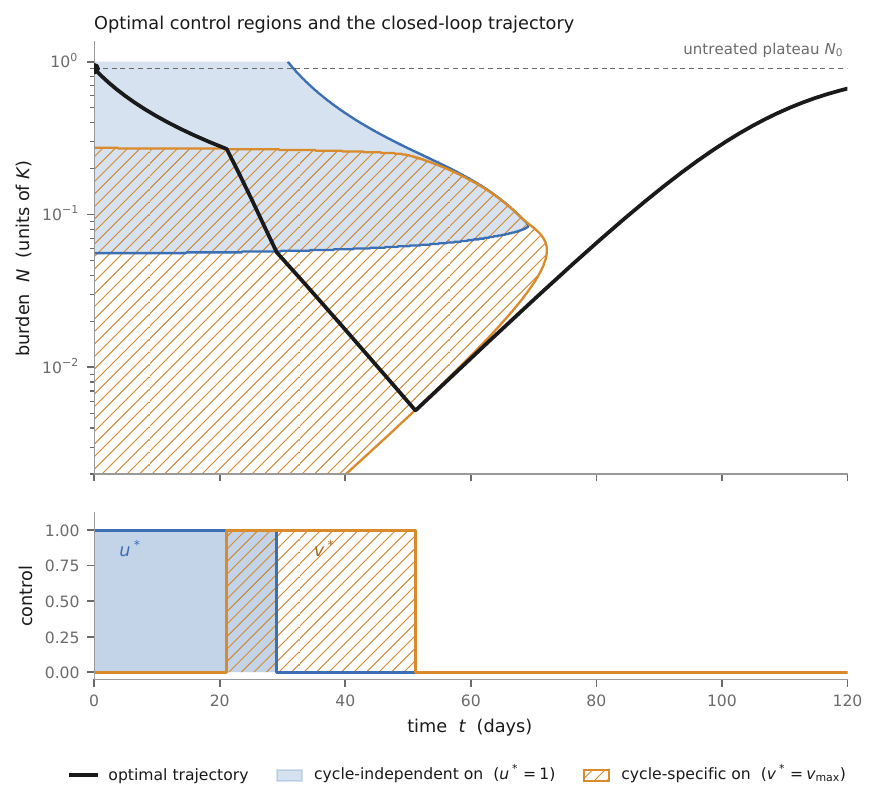}
\caption{\textbf{Optimal two-agent schedule.} Domains and a closed-loop trajectory for
\cref{eq:ns_dynamics}--\cref{eq:ns_budgets}, computed from the HJB equation
\cref{eq:ns_hjb} at shadow prices $\lambda_u=1.0$, $\lambda_v=1.8$. Upper panel:
the cycle-independent agent is on at times $t$ and burdens $N$ inside the
shaded region and the cycle-specific agent is on in the hatched region. Because the
controls are bang--bang, the control is maximal in each region, and their boundaries are a switching
surface. The
black curve is the optimal trajectory starting from the untreated plateau $N_0=0.9K$.
Lower panel: the corresponding schedule $(u^*(t),v^*(t))$ along that trajectory.
Debulking runs from $t=0$ to $t=29.0$;
the cycle-specific agent switches on at $t=21.1$, while debulking is still under
way, and runs at full dose until $t=51.1$, at which point the burden reaches its
minimum of $5.2\times10^{-3}K$. Therapy then stops, since at these settings the marginal benefit of
neither agent exceeds its shadow price, and the tumour regrows. Parameters
$\alpha_0=0.10$, $\delta=0.01$, $\beta=3$, $\gamma=8$, $k=0.10$ (all per day),
$v_{\max}=1$, $T=120$\,d, $c_T=10$; grids $n_x=1201$, $n_t=3200$. }
\label{fig:switching}
\end{figure}

Results are reported in \cref{fig:switching} at fixed shadow prices $\lambda_u=1.0$, $\lambda_v=1.8$.
The structure agrees with the efficiency principle, except that the two agents
overlap. The cycle-independent agent runs from the outset and stops at
$t=29.0$. The cycle-specific agent joins at $t=21.1$, while debulking is still
under way, and continues to $t=51.1$. At presentation $2\alpha(N_0)/k=0.20$,
whereas the cycle-specific agent switches on at $N=0.268K$ where
$2\alpha(N)/k=1.46$. Debulking has made it some seven times more
dose-efficient, and its use becomes optimal only after that improvement.

Holding $\lambda_u=1.0$ and raising $\lambda_v$,
the cycle-specific dose falls smoothly, taking the values $D_v=36.3$, $30.1$
and $25.1$ at $\lambda_v=1.70$, $1.80$ and $1.85$, and then collapses to zero
between $\lambda_v=1.85$ and $1.90$, and the cycle-independent dose vanishes
with it. At $\lambda_v=1.90$ the optimum uses neither budget and gives no
therapy at all. In this model the optimal use of the cycle-specific agent is
\emph{all-or-nothing}: either enough is given to make the cycle
subcritical while $\alpha(N)$ is large, or none.

The ordering does not depend on the potency of the debulking agent:
over an eightyfold range of
$k$, from $2\alpha(N_0)/k=0.05$ to $4.0$, the cycle-independent agent starts at
$t=0$ in every case and its dose centroid precedes the other agent's by between
$12$ and $22$ days. The width of the debulking window changes, lengthening
from $8$ to $41$ days as the agent weakens, because a weaker agent needs
longer to bring the state to the burden at which the second agent becomes
cost-effective. At the weakest potencies the two windows overlap from the outset, since
debulking has by then become slower than the horizon and there is nothing to
defer to, so the ordering statement degenerates instead of reversing. Replacing
the running cost by log-burden leaves the ordering intact
and stretches both arcs.

\subsection{Relation to the literature}
\label{sec:ns-discussion}

\noindent The two ingredients combined in this section have long and largely
separate literatures. That cytoreduction tracks instantaneous proliferative
activity rather than burden is the Norton--Simon hypothesis
\citep{nortonsimon1976,nortonsimon1977,norton1977tumor,norton1988}, whose
clinical corollary (compressing the intervals so that regrowth is treated while
it is fastest) is dose density, tested in the adjuvant breast-cancer trials
\citep{citron2003,citron2008dose,fornier2005dose}.
\Cref{eq:ns_efficiency} is the form in which this section uses it: the
cycle-specific agent's window is bounded on both sides, below by the shadow
price its efficiency must exceed and above by the burden at which its
efficiency has grown enough to exceed it. In \cref{eq:ns_efficiency} the law is
derived rather than postulated: the proportionality to $\alpha(N)$ follows from where in the cycle
the agent acts (\cref{sec:cellcycle}), and the growth law that fixes
$\alpha(N)$ may be taken from the standard comparative fits
\citep{benzekry2014,hahnfeldt1999}. The control-theoretic ingredient descends
from the compartmental models of \'{S}wierniak and of Ledzewicz and Sch\"attler, in
which cycle-specific and cycle-nonspecific agents carry separate controls and
the optimum is bang--bang with occasional singular arcs
\citep{swierniak2003optimal,swierniak2009,schattlerledzewicz2012,ledzewiczschattler2015};
cumulative-dose ceilings of the form \cref{eq:ns_budgets}, treated as constant
multipliers, are standard there and in the earlier chemotherapy control
literature
\citep{swan1990,martin1992,costa1995,fisterpanetta2000,bodzioch2021}, with
\citet{hartlsethivickson1995} for the constrained maximum principle and
\citet{lenhartworkman2007} for the applied apparatus.

%% file: sections/cytostatic.tex
\section{Adding a third, cytostatic, agent}
\label{sec:cytostatic}
The optimal schedule of \cref{fig:switching} ends in a long drug holiday where the tumour regrows.
 Here we investigate how using a cytostatic agent in addition to the other two drugs considered before affects the optimal solution. A typical example of such a setting is the treatment of hormone-receptor-positive, HER2-non-amplified (HR+/HER2-) breast cancer with a CDK4/6 inhibitor and chemotherapy~\citep{morrison2024cdk4}.

\subsection{The three-control problem}
\label{sec:cyt-problem}

By \cref{eq:gsm_reduced} a cytostatic multiplies the recruitment rate. We indicate with $w\in[0,1]$ its control (here $w$ denotes the cytostatic effect, not the infusion rate of
\cref{eq:gsm_pkpd}), and keep the two agents of \cref{sec:ns-problem},
\begin{equation}\label{eq:cyt_dynamics}
  \boxed{\;\dot N = \Big[\alpha(N)\,(1-w)\,\big(1-2v\big)-\delta-k\,u\Big]N,\;}
\end{equation}
with the same objective \cref{eq:ns_cost} and a third isoperimetric ceiling
$\int_0^T w\,\dd t\le\Amax^{(w)}$, handled as in
\cref{sec:ns-isoperimetric} and contributing a third constant shadow price
$\lambda_w\ge0$. The augmented cost minimised by the solver is
\cref{eq:ns_jaug} with the third term $\lambda_w D_w$ adjoined,
$D_w=\int_0^T w\,\dd t$.

\begin{remark}[The cytostatic cannot cause regression]\label{rem:cyt_brake}
Setting $w=1$ in \cref{eq:cyt_dynamics} gives $\dot N=(-\delta-ku)N$. The
cytostatic can at most remove the growth term entirely, so that acting alone
it can never drive the burden down faster than $\delta$, however potent it is
and whatever $\Amax^{(w)}$ allows. It suppresses regrowth but does not
produce cytoreduction. For $w<1$ the cytostatic slows growth and therefore reduces both the running and the terminal cost.
\end{remark}

\begin{remark}[Cytostatic toxicity]\label{rem:cyt_budget}
We give the cytostatic a cumulative-dose ceiling for uniformity.
Cytostatics are usually far better tolerated than
cytotoxics and are given continuously for months, which makes them suitable
as maintenance agents, so a duration or rate constraint would be more faithful.
\end{remark}

\subsection{Exclusivity of cycle-directed agents}
\label{sec:cyt-exclusivity}

The two cycle-directed agents controlled by $v$ and $w$ interact. The interaction is visible on expanding
the product in \cref{eq:cyt_dynamics}. With $q=\costate N$ the log-costate as
in \cref{sec:ns-pmp}, the relevant part of the Hamiltonian is
\begin{equation}\label{eq:cyt_crossterm}
  q\,\alpha(N)(1-w)(1-2v)
  \;=\; q\,\alpha(N)\Big[\,1 \;-\; 2v \;-\; w
  \;+\; \underbrace{2\,v\,w}_{\text{cross}}\,\Big],
\end{equation}
and the cross coefficient is $+2q\alpha(N)>0$. A \emph{positive} cross term in
a Hamiltonian one is minimising states that the two agents obstruct one
another: engaging both costs more than the sum of engaging each.

As a consequence, the Hamiltonian is bilinear in $(v,w)$ on the
box $[0,v_{\max}]\times[0,1]$, so its minimum is attained at a vertex. The switching functions
are now
\begin{equation}\label{eq:cyt_switching}
  \sigma_u = \lambda_u - k\,q,
  \qquad
  \sigma_v = \lambda_v - 2\,q\,\alpha(N)(1-w),
  \qquad
  \sigma_w = \lambda_w - q\,\alpha(N)\big(1-2v\big).
\end{equation}
They show how these drugs interfere.
\begin{proposition}[Pointwise exclusivity of the cycle-directed agents]\label{prop:cyt_exclusivity}
Along an optimal trajectory, with $q>0$, $\alpha(N)>0$ and shadow prices
$\lambda_v>0$, $\lambda_w>0$:
\begin{enumerate}[label=(\roman*),leftmargin=*,itemsep=2pt]
\item if $v^*(t)\ge\tfrac12$ then $w^*(t)=0$;
\item if $w^*(t)=1$ then $v^*(t)=0$.
\end{enumerate}
\end{proposition}

\begin{proof}
For (i), $v\ge\tfrac12$ gives $1-2v\le0$, so
$\sigma_w=\lambda_w-q\alpha(N)(1-2v)\ge\lambda_w>0$ and the minimum over
$w\in[0,1]$ of the $w$-affine part of $\Ham$ is attained at $w=0$. For (ii),
$w=1$ gives $\sigma_v=\lambda_v>0$, and the minimum over $v$ is attained at
$v=0$. If a price vanishes, the corresponding switching function can vanish
and the minimiser is not unique.
\end{proof}

Clause (i) states that once the cycle-specific agent has driven the cycle subcritical,
blocking recruitment protects the tumour from that agent. Conversely, by
clause (ii), a complete block leaves no cycling cells for the cytotoxic
to act on.


\subsection{The bracket schedule}
\label{sec:cyt-bracket}

\begin{figure}[!htbp]
\centering
\includegraphics[width=\linewidth]{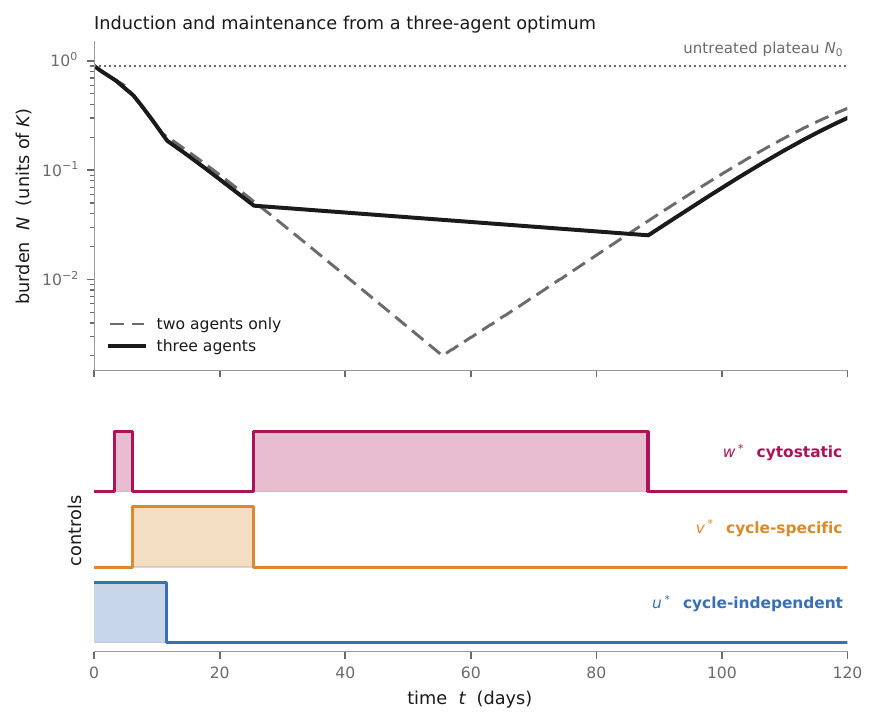}
\caption{The optimal three-agent schedule at $\lambda_u=1.0$,
$\lambda_v=1.2$, $\lambda_w=0.5$, prices at which both cycle-directed agents
are used. Lower panel: the cytostatic brackets the cycle-specific
window, holding briefly on $[3,6]$, withdrawing so the cytotoxic can act on
$[6,25]$, then resuming as maintenance on $[25,88]$, while the cycle-independent
agent debulks on $[0,12]$. Upper panel: the resulting burden against
the optimum at the same prices with the cytostatic withheld. The three-agent
trajectory is the shallower of the two for most of the horizon and the
lower one at its end.}\label{fig:bracket}
\end{figure}

\Cref{prop:cyt_exclusivity} excludes the two cycle-directed agents from acting together
whenever the cycle-specific dose is at least $\tfrac12$. With $v_{\max}=1$ and
bang--bang controls this covers every instant at which the cycle-specific agent
is on, and in the optimal solution shown in \cref{fig:bracket}, which has no
interior control values, the two agents alternate.
Comparison with the optimal schedule without cytostatic shows that the cytostatic prolongs control of the tumour but does not deepen the nadir.

\begin{clinicbox}[title={Induction and maintenance}]
\Cref{fig:bracket} shows the cytostatic running briefly, withdrawing while the
cytotoxic acts, and resuming for a long maintenance arc. The last two phases
resemble the induction-then-maintenance pattern of clinical practice, in which
cytotoxic treatment is followed by prolonged endocrine, immunomodulatory or
targeted maintenance: tamoxifen after adjuvant chemotherapy in breast cancer,
where giving it after rather than together with chemotherapy showed a trend
towards longer disease-free survival~\citep{albain2009}; lenalidomide after
stem-cell transplantation in multiple myeloma~\citep{attal2012}; and the PARP
inhibitor olaparib after platinum-based chemotherapy in ovarian
cancer~\citep{moore2018}. The brief initial cytostatic phase has no counterpart
in these schedules. In the model the pattern follows from the constraint of
exclusivity together with the efficiency ordering. The withdrawal before the
cytotoxic phase is the \emph{recruitment} manoeuvre of the compartmental
literature \citep{swierniak2009,ledzewiczschattler2015}: releasing the block
lets the cytotoxic reach the cells that re-enter the cycle.
\end{clinicbox}

Two caveats apply. First, the gain is small, 5.5\% of the augmented cost at
these prices. As shown in the upper panel of \cref{fig:bracket}, the
three-agent trajectory reaches a burden nadir an order of magnitude shallower than the
two-agent one, rebounds later and ends lower. The cytostatic prolongs control
at the expense of depth of response, and under a cumulative-burden objective on a
finite horizon these two effects very nearly cancel. The small gain in cost is not a boundary
effect, since the gain per unit time rises with the horizon and tends to a
constant, as expected from a sustained maintenance phase rather than from an
end-of-horizon artefact. Therefore, while the schedule is structurally interesting, from the therapeutic point of view it only offers a marginal advantage.

Second, the recruitment interpretation must be qualified. The reduced model
captures the \emph{static} antagonism (one cannot block and kill-in-cycle at
once) but not the dynamic benefit that makes recruitment attractive, the
release of a synchronised cohort into $S$ phase so that a phase-specific agent
meets all of it at once. Because this is a within-cycle timing effect,
\cref{eq:gsm_reduced} cannot represent it. \Cref{fig:bracket} is therefore a
lower bound on the case for combining a cytostatic with a cytotoxic.

\subsection{Relation to the literature}

On the clinical side, maintenance and metronomic schedules, in
which an agent is given continuously at low intensity to hold disease, are long
established, and the case made for them is durability
\citep{browder2000antiangiogenic,klement2000continuous,hanahan2000metronomic,colleoni2002low,andre2014metronomics};
the difficulty of stopping such an agent once started is visible in the
discontinuation trials \citep{lecesne2010discontinuation}. On the
control-theoretic side, models in which one control multiplies the growth or
recruitment rate while another kills have been analysed for antiangiogenic and
strongly targeted agents, in combination with cytotoxic chemotherapy and with
the same multiplier structure used here
\citep{hahnfeldt1999,ledzewicz2013logistic,bodzioch2021}, and the blockade and
release of cells into cycle is the recruitment manoeuvre of the compartmental
literature
\citep{swierniak2003optimal,swierniak2009,schattlerledzewicz2012,ledzewiczschattler2015}.

%% file: sections/toxicity.tex
\section{Toxicity as a state variable: myelosuppression}
\label{sec:toxicity}
Instantaneous and cumulative-dose ceilings such as those adopted in \cref{sec:ns-hjb} do not account for recovery, since the total quantity of drug can be delivered at any rate.
A better representation of toxicity requires introducing compartments that represent the organs that bear the negative effects of the drug. Here we consider myelosuppression, which is arguably the most universal and dose-limiting side-effect because rapidly dividing bone-marrow progenitors are hit by virtually any cytotoxic agent. The cytotoxic acts on two populations,
the tumour and the bone marrow, and therapy is limited by the marrow's own
dynamics.

\begin{clinicbox}[title={Toxicity effects}]
    We note here that cancer therapies induce a wide variety of side-effects besides myelosuppression (universal with cytotoxics and CDK4/6 inhibitors). These include: cardiotoxicity (chemo and targeted therapies), neurotoxicity (cytotoxics and some targeted agents), nephrotoxicity (cisplatin, targeted and checkpoint inhibitors), immune-related adverse events (checkpoint inhibitors), cytokine release syndrome (CAR-T and bispecific antibodies), hepatotoxicity (targeted and immunotherapy), gastrointestinal toxicity (near-universal), dermatological toxicity (targeted) and endocrine toxicity (checkpoint inhibitors and endocrine therapies).
\end{clinicbox}

\subsection{A two-compartment marrow model}
\label{sec:tox-model}

Granulopoiesis is commonly represented by a proliferating precursor pool, a
chain of maturation compartments, and a circulating pool that feeds back on
proliferation \citep{friberg2002}. Two characteristics matter for modelling:
the \emph{delay} between the insult and the nadir, and the \emph{feedback} that
drives recovery. Both are retained in a reduction to two compartments. Writing $P$ for
the proliferating precursors and $C$ for circulating neutrophils, both
normalised so that $(P,C)=(1,1)$ is the untreated steady state, a simple model for the marrow dynamics reads
\begin{equation}\label{eq:tox_marrow}
  \boxed{\;
  \dot P = k_m\big(C^{-\eta}-1\big)P \;-\; \kappa\,u\,P,
  \qquad
  \dot C = k_m\,(P-C).\;}
\end{equation}
This is coupled to the reduced tumour dynamics of \cref{eq:ns_dynamics} with the
cycle-independent agent alone,
\begin{equation}\label{eq:tox_tumour}
  \dot N = \big[\alpha(N)-\delta-k\,u\big]N .
\end{equation}
The same control $u\in[0,1]$ appears in both, one drug acting on two targets,
with potency $k$ on the tumour and $\kappa$ on the marrow. The state is
$(N,P,C)$.

\begin{remark}[Model parameters]\label{rem:tox_eta}
The parameters of the parent transit-compartment model
\citep{friberg2002} do not immediately carry across to \cref{eq:tox_marrow}.
Fitting the reduced model to the known phenomenology gives
$k_m=0.16$\,d$^{-1}$, $\eta=1$ and $\kappa=1.0$\,d$^{-1}$, for which a
three-day full-dose infusion gives a nadir near day $11$ and recovery to
nine-tenths of baseline within three weeks. We take the tumour parameters from
\cref{sec:ns-hjb} and $k=1$\,d$^{-1}$.
\end{remark}

\begin{figure}[!htbp]
\centering
\includegraphics[width=\linewidth]{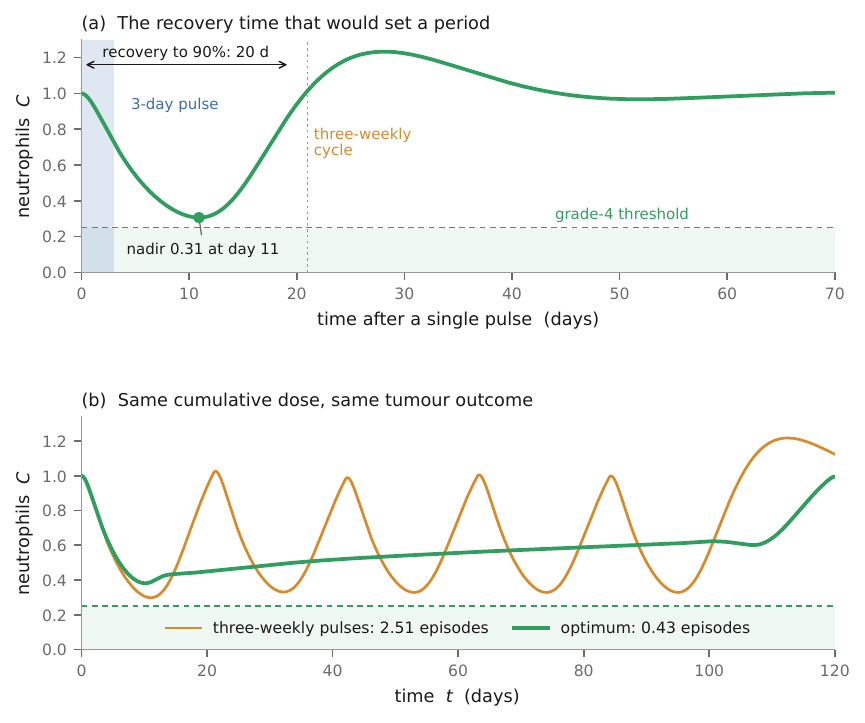}
\caption{\textbf{Neutrophil response to a single pulse and to three-weekly pulses}.
\emph{Upper panel}: neutrophil count after a single three-day full-dose pulse
from the untreated steady state. The count reaches its nadir at day $11$ and
recovers to nine-tenths of baseline by day $20$, which would set a
three-week period (vertical dotted line), the interval used in practice.
\emph{Lower panel}: the neutrophil count under the
optimal schedule of \cref{fig:marrow} against full-dose pulses at three-week intervals
carrying the \emph{same} cumulative dose, $15.4$ drug-days. The two reach almost
the same terminal burden, $5.70\times10^{-3}K$ in each case, so the two
schedules differ only in toxicity. The pulsed schedule incurs $2.51$ expected
febrile episodes against the optimum's
$0.43$.}
\label{fig:marrowcycle}
\end{figure}

\begin{remark}[The nadir and the plateau in closed form]\label{rem:tox_nadir}
Two features of \cref{eq:tox_marrow} can be read off analytically. The first is
exact and holds for every schedule: $\dot C=0$ precisely when $P=C$, so the
count turns at the instant the precursor pool has recovered to the circulating
level. The second is the plateau on which the singular arc of
\cref{sec:tox-singular} lies. At constant $u$ the marrow settles at
\begin{equation}\label{eq:tox_plateau}
  C_{\rm ss}=\Big(1+\frac{\kappa u}{k_m}\Big)^{-1/\eta},
  \qquad\text{equivalently}\qquad
  u=\frac{k_m}{\kappa}\big(C^{-\eta}-1\big),
\end{equation}
so the count depends on the drug only through $\kappa u/k_m$ and the dose that
holds a given count is exactly inversely proportional to $\kappa$. At the
parameters of \cref{rem:tox_eta}, holding $C=0.56$ costs $u=0.126$, close to
the mean dose $u^*\simeq0.12$ on the middle part of the arc of \cref{fig:marrow}
(\cref{sec:tox-singular}).

The nadir after a pulse has no closed form, but the linearisation of
\cref{eq:tox_marrow} in $(\ln P,\ln C)$ gives an approximation. With $b=\ln C$, it is the damped
oscillator $\ddot b+k_m\dot b+k_m^{2}\eta\,b=-k_m\kappa u$, of natural frequency
$k_m\sqrt\eta$ and damping ratio $\zeta=1/(2\sqrt\eta)$, neither of which
depends on the dose. A nadir followed by a rebound therefore requires
$\eta>1/4$, and for a pulse of cumulative dose $U=\int u\,\dd t$ delivered over
a time short compared with $1/k_m$,
\begin{equation}\label{eq:tox_nadir}
  t^{\ast}=\frac{\arctan\sqrt{4\eta-1}}{k_m\sqrt{\eta-1/4}},
  \qquad
  \ln C_{\min}=-\frac{\kappa U}{\sqrt{\eta}}\,
  \exp\!\left[-\frac{\arctan\sqrt{4\eta-1}}{2\sqrt{\eta-1/4}}\right],
\end{equation}
with $\arctan\sqrt{4\eta-1}\big/\sqrt{\eta-1/4}$ replaced by
$\mathrm{arctanh}\sqrt{1-4\eta}\big/\sqrt{1/4-\eta}$ on the overdamped branch.
The depth is exponential in $\kappa U$ and the timing is independent of both
$\kappa$ and $U$, equal to $2\pi/(3\sqrt3\,k_m)=7.6\,$d at $\eta=1$. The
feedback $C^{-\eta}$ makes the true nadir shallower and later than this,
increasingly so with dose: for the three-day full-dose pulse of
\cref{fig:marrowcycle}, \cref{eq:tox_nadir} gives day $9.1$ and
$C_{\min}=0.20$ against the model's day $10.9$ and $0.31$.
\end{remark}

The upper panel of \cref{fig:marrowcycle} shows the impulse response.
A single pulse drives the count to a nadir at day $11$ and the marrow takes about twenty days
to return to nine-tenths of baseline, so a controller that waited for full
recovery before dosing again would dose at roughly three-week intervals, the
interval used in clinical practice. As \cref{fig:marrow} shows, the optimal schedule is different.

\subsection{Toxicity as a hazard}
\label{sec:tox-cost}

The clinical risk depends on how long the count stays low, not only on how low it falls. The risk of a febrile neutropenic episode accumulates while the count is depressed, so
the natural object is a \emph{hazard}. Let
\begin{equation}\label{eq:tox_hazard}
  h(C) = \frac{1}{1+(C/C_{\rm crit})^{m}},
  \qquad
  J = \int_0^T\!\big[\,N + w\,h(C)\,\big]\dd t +J_{\mathrm{term}},
\end{equation}
with $C_{\rm crit}=0.25$ the grade-4 threshold (an absolute neutrophil count of
$0.5$ against a normal $2.0$) and $m$ setting its sharpness. We read $h$ as the
hazard of a febrile episode per day, normalised so that its maximum, attained
deep below the threshold, is one episode per day. Then $\int h\,\dd t$ is the
\emph{expected number of febrile episodes} over the regimen, and $w$ is the
price of one episode in units of burden-time. The running penalty therefore
counts expected episodes and penalises duration without an explicit
constraint. 
We also added terminal penalty terms $J_{\mathrm{term}}= c_T N(T)
  + c_C\,h\big(C(T)\big) + c_P\big[(1-P(T))_+^{2}+(1-C(T))_+^{2}\big]$ where the last two terms charge the
hazard and the marrow deficit still outstanding at $t=T$, which would otherwise
go unpenalised (\cref{sec:tox-discussion}). The computations use $m=8$, $w=6$,
$c_T=10$, $c_C=20$ and $c_P=40$.

\subsection{The dynamic shadow price}
\label{sec:tox-price}

With costates $(\costate_N,\costate_P,\costate_C)$ conjugate to $(N,P,C)$, the
control enters the Hamiltonian only through $-k\costate_N N u$ and
$-\kappa\costate_P P u$, so the switching function is
\begin{equation}\label{eq:tox_switching}
  \boxed{\;
  \sigma_u \;=\; -\,k\,\costate_N N \;-\; \kappa\,\costate_P\,P .\;}
\end{equation}
A tumour cell adds to the cost, so $\costate_N>0$;
a precursor reduces it, so $\costate_P\le0$, and at $t=T$ equality holds only
where the terminal marrow penalty of \cref{eq:tox_hazard} is inactive, $P(T)\ge1$. The two terms of
\cref{eq:tox_switching} are therefore of opposite sign, and therapy is given if
and only if
\begin{equation}\label{eq:tox_rule}
  k\,\costate_N N \;>\; \kappa\,(-\costate_P)\,P ,
\end{equation}
that is, when the reproductive-value-weighted tumour mass reached by the drug
exceeds the reproductive-value-weighted marrow mass it will destroy.

\begin{physicsbox}[title={From a constant to a state-dependent shadow price}]
The difference between this section and \cref{sec:ns-hjb} is visible in
\cref{eq:tox_switching}. There, the price of dosing was the constant multiplier
$\lambda_u$ of the isoperimetric constraint, uniform in time over the whole
regimen (as a chemical potential is uniform across phases). Here the price is
$\kappa(-\costate_P)P$, which depends on the state: it increases as the marrow
is depleted and decreases as it recovers.
Replacing a dose budget by a toxicity state thus replaces a constant
shadow price by a state-dependent one, and the structural differences below
follow from this.
\end{physicsbox}

\subsection{The optimum is a singular arc}
\label{sec:tox-singular}
The solution of the three-dimensional HJB equation on a grid in $(\ln N,P,C)$ supplies the
global optimum and confirms that the interior control is singular. The forward--backward sweep of \cref{sec:fbsm}, run with the
projected-gradient update and therefore continuous in both time and control,
supplies the optimal trajectory reported here.

\begin{figure}[!htbp]
\centering
\includegraphics[width=\linewidth]{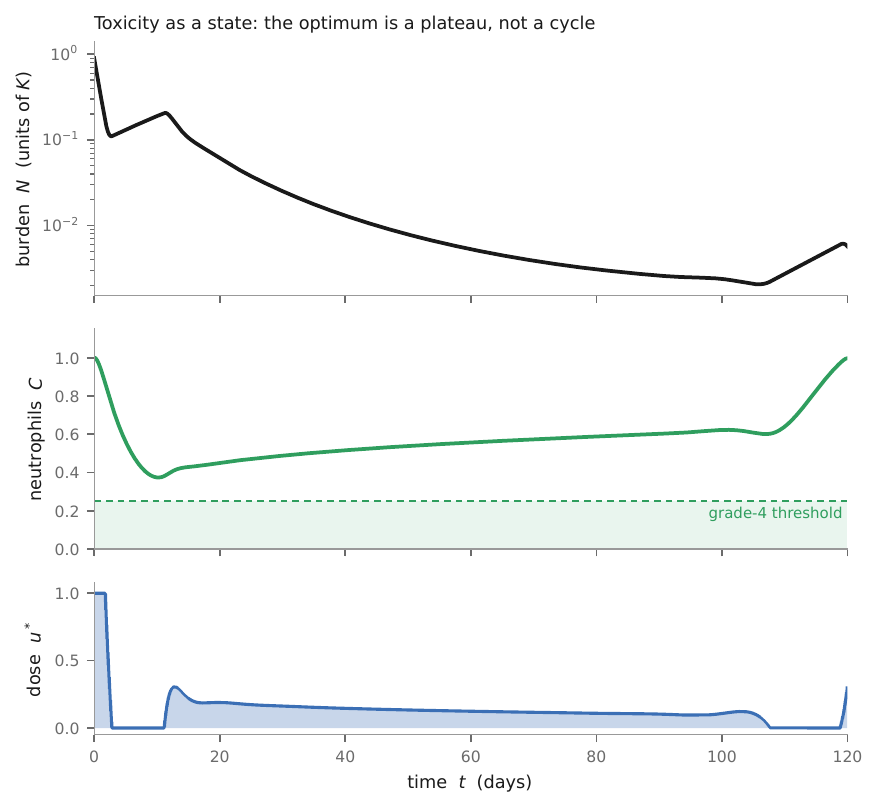}
\caption{\textbf{Optimal therapy under myelosuppression.}
After a loading burst and a short holiday, the dose settles onto a singular arc
that holds the neutrophil count above the grade-4 threshold until about day
$107$, with no periodic component. Dosing then stops and the count recovers to
baseline by the end of the horizon.}
\label{fig:marrow}
\end{figure}

\Cref{fig:marrow} shows the result at the parameters of \cref{rem:tox_eta}: a
full-dose loading burst over the first three days, a pause while the marrow
absorbs it and the count falls to its nadir, and then an interior control from
day $13$ to day $107$ that drifts slowly downwards, from about $0.19$ near day
$16$ to about $0.10$ near day $95$. Over the middle of the horizon it averages
$u^*\simeq0.12$ and holds the neutrophil count near $0.56$, about twice the
grade-4 threshold, as \cref{eq:tox_plateau} predicts. Dosing then stops, and
the marrow recovers to baseline by the end of the horizon. No day is spent below the threshold, the expected
number of febrile episodes is $0.43$, and the burden falls by two orders of
magnitude, to $N(T)=5.7\times10^{-3}K$.

This is a singular arc, on which $\sigma_u\equiv0$, so that
\begin{equation}\label{eq:tox_singular_locus}
  k\,\costate_N N \;=\; \kappa\,(-\costate_P)\,P
\end{equation}
identically along the trajectory. On this arc the dose is such that the
marginal harm to the marrow equals the marginal benefit against the tumour,
and it is held at that level.

The price $w$ of an episode does not change the shape of the optimal control,
because the singular arc is located by the dynamics through
\cref{eq:tox_singular_locus}, not by the weight $w$ in the cost.
Increasing $w$ instead raises the residual disease: in the HJB solutions, as $w$
increases from $1$ to $40$, $N(T)$ rises from $1.5\times10^{-3}K$ to
$4.0\times10^{-2}K$, a factor of about $26$, while the plateau count changes
only from $0.54$ to $0.59$ and the shape of the schedule does not change.

\begin{clinicbox}[title={Metronomic versus cyclic dosing}]
The schedule this model recommends is a continuous low dose titrated to hold
the neutrophil count just above the toxicity threshold. This corresponds to
\emph{metronomic chemotherapy} rather than to the three-weekly cycle
that dominates practice, which the model does not favour.

Because the hazard \cref{eq:tox_hazard} is convex in $C$ over the operating range,
a count oscillating about a given mean incurs more
expected febrile time than one held steady at that mean.
Delivering the optimum's cumulative dose
as three-weekly pulses reaches almost exactly the same terminal
burden but incurs nearly six times the expected febrile episodes. At
four-weekly spacing it is eighteen times, with over a day spent below the
grade-4 threshold.

\end{clinicbox}

\subsection{Limitations}
\label{sec:tox-discussion}

This section has two limitations. First, the agent is cycle-independent by
construction: a phase-specific drug would require the marrow to carry the same
$G$--$S$--$M$ structure as \cref{sec:cellcycle}, since the therapeutic window
for such agents rests on kinetic differences between tumour and marrow. Second, the finite horizon affects the solution: without a terminal penalty on the marrow state, every optimum
places a burst in the last week, because damage incurred there is not
penalised within the horizon.

\subsection{Relation to the literature}
The marrow model used here is a two-compartment reduction of the
transit-compartment description of myelosuppression that has become standard in
pharmacometrics, in which a proliferating pool feeds a chain of maturation
compartments and the circulating count feeds back on proliferation
\citep{friberg2002}. The transit chain is the general device for representing a
distributed maturation delay with a small number of ordinary differential
equations, and its calibration is treated systematically by
\citet{savic2007transit}. Optimal-control treatments in which bone marrow enters
as a second state, and in which the balance expressed by \cref{eq:tox_rule} is
made explicit, are developed at length in the geometric-control literature
\citep{schattlerledzewicz2012,ledzewiczschattler2015}. The clinical
countermeasure to the constraint studied here is granulocyte colony-stimulating
factor, whose use in the prophylaxis of febrile neutropenia is codified in
guidelines \citep{aapro2011gcsf}. The schedule obtained here, a continuous
low dose limited by a toxicity ceiling, corresponds to the metronomic regimen,
introduced on antiangiogenic grounds
\citep{browder2000antiangiogenic,klement2000continuous,hanahan2000metronomic},
examined clinically in low-dose oral schedules
\citep{colleoni2002low}, and since reviewed both clinically
\citep{andre2014metronomics} and pharmacologically
\citep{bocci2016pharmacokinetics}.

%% file: sections/immune.tex
\section{The immune compartment as a state variable: bistability and basins of attraction}
\label{sec:immune}
The patient's own immune system plays a central role in the control of tumour growth, and this fact has reshaped oncology over the past two decades. Immune surveillance (the continuous patrolling of tissues by cytotoxic T cells, natural killer cells and other effectors) constitutes a natural defence against malignant transformation. Tumours that escape clinical detection are thought to do so partly by evading or actively suppressing this surveillance. An immunosuppressive tumour microenvironment, characterised by regulatory T cells, myeloid-derived suppressor cells, and inhibitory checkpoint signalling, represents the outcome of a competition between the tumour and the immune system in which the tumour has gained the upper hand. The clinical success of immunotherapies has shown that this competition can be reversed, making the immune system a therapeutic target in its own right, alone or in combination with cytotoxic and targeted agents.

In dynamical-systems terms, every problem considered so far has had a single attractor. The burden grows to
$N^\ast$ if left alone and only therapy can stop it, so the
task is to hold the state down for the duration of the horizon at the lowest
cost. If the
immune system can control a small tumour but is itself suppressed by a large
one, the untreated dynamics has two attractors, and the aim of therapy becomes
moving the state from one basin of attraction to the other.

\subsection{Two states}
\label{sec:immune-model}

Write $I$ for immune competence, a lumped measure of effector activity against
the tumour. Coupling it to the reduced burden dynamics of \cref{sec:cellcycle} gives
\begin{equation}\label{eq:imm_dynamics}
  \boxed{\;
  \dot N = \big[\alpha(N)-\delta-\gimm I\big]N,
  \qquad
  \dot I = s_0 + \big[\sigma(N)-\delta_I\big] I ,\;}
\end{equation}
with the recruitment $\alpha(N)$ unchanged from \cref{sec:cellcycle} and
\begin{equation}\label{eq:imm_sigma}
  \sigma(N) \;=\; \mu N\Big(1-\frac{N}{N_\dagger}\Big).
\end{equation}
This is Stepanova's model \citep{stepanova1980,kuznetsov1994}: the
tumour
\emph{stimulates} the immune response in proportion to its size while it is small and
\emph{suppresses} it once it exceeds $N_\dagger$.
The structure of the model is based on the sign change at $N_\dagger$. The
homeostatic influx $s_0=\delta_I$ fixes the healthy level to $I=1$, and $\gimm$ is the
kill rate per unit competence.

\begin{remark}[Model parameters]\label{rem:imm_params}
The Stepanova and Kuznetsov parameter set is fitted to
mouse data, in which effector turnover and tumour doubling are both of order a
day. We adapt the parameters to the human setting and take
$\delta_I=0.02$\,d$^{-1}$, an effector half-life of about $35$ days, since
lymphocyte reconstitution after cytotoxic chemotherapy takes months, together
with $\gimm=0.15$\,d$^{-1}$, $N_\dagger=0.10\,K$ and $\mu=0.40$\,d$^{-1}$, and
the tumour parameters $\alpha_0=0.10$\,d$^{-1}$, $\delta=0.01$\,d$^{-1}$ of
\cref{sec:ns-hjb}. The horizon is $T=360$ days.
\end{remark}

\subsection{Fixed points and attractors}
\label{sec:immune-phase}

\begin{proposition}[Fixed points]
\label{prop:imm_cubic}
For $N>0$ the nullclines of \cref{eq:imm_dynamics} are
\begin{equation}\label{eq:imm_nullclines}
  I \;=\; \frac{\alpha(N)-\delta}{\gimm}
  \qquad\text{and}\qquad
  I \;=\; \frac{s_0}{\delta_I-\sigma(N)} ,
\end{equation}
affine and rational respectively. The fixed points obey
\begin{equation}\label{eq:imm_cubic}
  \big[\alpha(N)-\delta\big]\big[\delta_I-\sigma(N)\big] \;-\; \gimm s_0 \;=\; 0 ,
\end{equation}
a cubic in $N$: there are at most three interior equilibria, and generically
one or three. The tumour-free state $(0,\,s_0/\delta_I)$ is always an
equilibrium, and is stable when $\gimm s_0/\delta_I > \alpha_0-\delta$,
that is, when the kill rate of a healthy response exceeds the net growth rate of an unconstrained tumour.
\end{proposition}

\begin{figure}[!htbp]
\centering
\includegraphics[width=\linewidth]{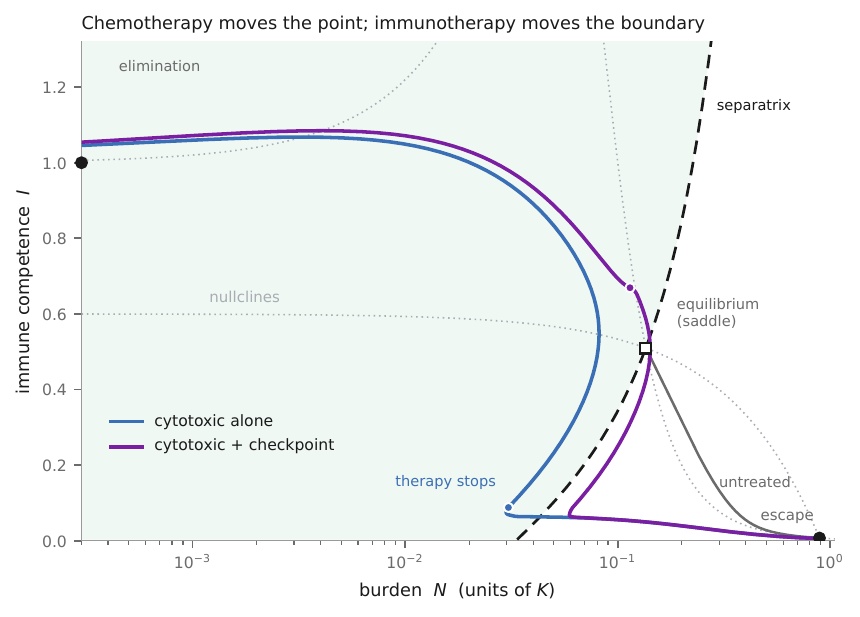}
\caption{The $(N,I)$ plane at the parameters of \cref{rem:imm_params}. Dotted:
the two nullclines. Dashed: the separatrix, the stable manifold of the saddle;
the shaded region is the basin of elimination. Grey: the untreated flow leaving
the neighbourhood of the saddle and escaping. Blue and purple: the optimal
closed-loop trajectories with the cytotoxic alone and in combination with
checkpoint blockade, with the point at which all therapy ceases marked.}\label{fig:immune_phase}
\end{figure}

At the parameters of \cref{rem:imm_params} the system is bistable. The three
states of \cref{eq:imm_cubic} are recognisable. Elimination is the tumour-free
state, a stable node carrying the healthy immune level $I=s_0/\delta_I=1$. The interior
equilibrium, at $N=0.136\,K$ and $I=0.51$, is a saddle, its two eigenvalues
having opposite signs, of about $+0.06$ and $-0.11$ per day. Escape is a stable
node at $N=0.889\,K$, with the immune compartment collapsed to under
1\% of normal. These are the three phases of immunoediting
\citep{dunn2002immunoediting,schreiber2011immunoediting}. In this model the equilibrium phase is a
saddle, so trajectories do not remain there; the clinically described
`equilibrium' acts dynamically as a threshold. Its stable manifold is the separatrix and
therapy has to get across it (\cref{fig:immune_phase}).

\subsection{One cytotoxic and three immunotherapies}
\label{sec:immune-drugs}
A cytotoxic is not selective for the tumour and affects the immune competence too.
In the presence of a drug and of immunotherapy the model reads
\begin{equation}\label{eq:imm_cytotoxic}
\boxed{\;
  \dot N = \big[\alpha(N)-\delta-\gimm I - k u\big]N,
  \qquad
  \dot I = s_0 + \big[\sigma(N)- \kappa_I u - \delta_I\big] I + g_A +g_B +g_C ,\;}
\end{equation}
where $u\in[0,1]$ is the cycle-independent agent of \cref{sec:ns-hjb},
and $g_A$, $g_B$, $g_C$ represent different types of immunotherapy.
We take $k=0.20$\,d$^{-1}$ and $\kappa_I=0.30$\,d$^{-1}$.

The immunotherapies enter as affine controls, and all three increase $I$.
They differ in their dependence on the state:
\begin{itemize}
\item \emph{Adoptive transfer and vaccination} can be described as an additive source whose vector field does not depend on state. Adoptive cell therapy directly supplies immune effectors, while cancer vaccines work by exposing the immune system to tumour antigens, thereby increasing the reactivity of immune effectors to tumour cells and their effective production rate:
\begin{equation}\label{eq:imm_gA}
  g_A \;=\; \Gamma_A .
\end{equation}
\item \emph{Cytokine-based expansion} therapies (such as interleukin-2) can be thought of as increasing the proliferation of the effector pool (or reducing its
decay), so that its vector field is proportional to the
pool it acts on,
\begin{equation}\label{eq:imm_gC}
  g_C \;=\; \theta\,I .
\end{equation}
\item \emph{Checkpoint blockade} relieves suppression imposed by the tumour, so
that its vector field carries the square of the burden,
\begin{equation}\label{eq:imm_gB}
  g_B \;=\; \frac{\phi\,\mu\,N^{2}}{N_\dagger}\,I ,
\end{equation}
where $\phi\in(0,1)$ is the fraction of the tumour-induced suppression removed
by a full dose of blockade (\cref{rem:imm_irae}).
\end{itemize}
The third follows from \cref{eq:imm_sigma} by attenuating the suppressive half
of the parabola only: $\sigma(N)\mapsto\sigma(N)+v\phi\mu N^2/N_\dagger$ with
$v\in[0,1]$. By construction, checkpoint blockade therefore acts mainly on
large tumours.
\begin{proposition}[Ordering of the immunotherapy classes]\label{prop:imm_order}
The ratios of the three vector fields are monotone functions of a single state
variable each,
\begin{equation}\label{eq:imm_ratios}
  \frac{g_C}{g_A} = \frac{\theta I}{\Gamma_A},
  \qquad
  \frac{g_B}{g_C} = \frac{\phi\,\mu\,N^2}{\theta\,N_\dagger},
\end{equation}
increasing in $I$ and in $N$ respectively. Along any trajectory on which $N$
decreases and $I$ increases monotonically, from large $N$ and small $I$ to small
$N$ and large $I$, each ratio therefore crosses unity at most once: adoptive transfer dominates while the effector pool is
depleted, cytokine expansion once it has recovered, and checkpoint blockade, if at all,
only while the burden is large.
\end{proposition}

This is the efficiency principle of \cref{sec:ns-hjb}, a comparison of marginal
effects, applied in the $I$ direction. It exposes a structural difficulty with
checkpoint blockade specifically. Its effect requires both a large tumour
and a surviving effector pool to unblock, and by
\cref{eq:imm_cubic} the escape state has the first because it lacks
the second. Normalising the three agents to equal maximal effect on a
healthy compartment, $\theta=\Gamma_A=1$, the crossover $g_B=g_C$ lies at
$N=(\theta N_\dagger/\phi\mu)^{1/2}\simeq0.91\,K$ in this model. This is above
the escape state, $N=0.889\,K$, and above the untreated plateau at $0.9\,K$,
which trajectories starting below it never exceed. Under this normalisation checkpoint blockade is
therefore never more efficient than cytokine expansion. Its relative efficiency
is highest at the upper end of the burden range, reaching $g_B/g_C\simeq0.95$
at the escape state.

\begin{remark}[Boundedness of the immune compartment]
\label{rem:imm_irae}
$I$ stays bounded only while $\delta_I-\sigma(N)>0$ throughout the domain,
which after minimising over $N$ reads
\begin{equation}\label{eq:imm_bounded}
  \delta_I \;>\; \frac{\mu N_\dagger}{4\,(1-v\phi)} ,
\end{equation}
here $v\phi<0.5$; we use $\phi=0.3$. Beyond that threshold the immune
compartment diverges. The divergence is an artefact of the model: a parabola
with its suppressive half attenuated has no bounded solution beyond a critical
attenuation, and \cref{eq:imm_bounded} records where that happens.
\end{remark}

\subsection{The control problem}
\label{sec:immune-ocp}
We now report results obtained by combining a cytotoxic agent, with control $u$, and a checkpoint inhibitor, with control $v$, over a finite horizon of a year.

We keep the cost of \cref{sec:ns-hjb} unchanged, with isoperimetric budgets on
each agent carried by constant shadow prices as established there,
\begin{equation}\label{eq:imm_cost}
  J = \int_0^T\! N\,\dd t + c_T N(T),
  \qquad
  \int_0^T\! u\,\dd t \le A_u,
  \quad
  \int_0^T\! v\,\dd t \le A_v .
\end{equation}
With costates $(\costate_N,\costate_I)$ the two switching functions are
\begin{equation}\label{eq:imm_switching}
  \boxed{\;
  \sigma_u = -k\costate_N N - \kappa_I\costate_I I + \lambda_u,
  \qquad
  \sigma_v = -\,\frac{\phi\mu N^2}{N_\dagger}\,\costate_I\, I + \lambda_v .\;}
\end{equation}
The signs are $\costate_N>0$, since tumour cells add to the cost, and
$\costate_I\le0$, since immune competence reduces it.

\begin{remark}[No stimulation singular arc]\label{rem:imm_nosingular}
Because the amount of tumour cells corresponds to the amount of antigen, which triggers immune cells, one could expect a regime in which debulking too
far removes the stimulus, so that it would be advantageous to hold $N$ near the maximum of
$\sigma$ (a singular arc). Such a regime would offer an alternative therapeutic
strategy, but it does not occur in this model, for a geometric reason. The stimulation $\sigma$ is
maximised at $N_\dagger/2$, while by \cref{eq:imm_cubic} the saddle always lies
above $N_\dagger$. The burden that would maximise the immune stimulus therefore
lies inside the benign basin, where the free flow already carries the state to
elimination and no trade-off arises. The trade-off would arise only in a model whose saddle lies below its stimulation optimum.
\end{remark}

\subsection{The effect of a cytotoxic on the immune system}
\label{sec:immune-cross}
\begin{figure}[!htbp]
\centering
\includegraphics[width=\linewidth]{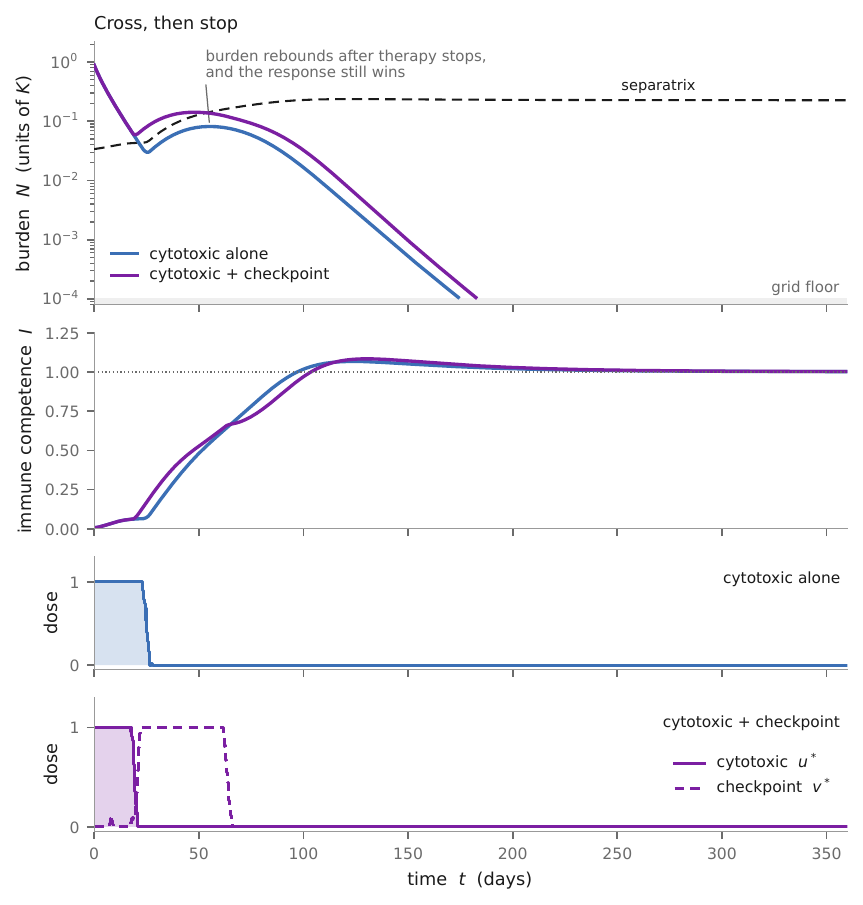}
\caption{\textbf{The joint effect of chemo and immunotherapy}.
Top: burden, with the separatrix (dashed)
evaluated along the trajectory's own immune level; the burden
rebounds from $0.031$ to $0.082\,K$ between days $26$ and $55$, after all
therapy has stopped, and the immune response still eliminates it. Middle: immune competence,
recovering from $0.007$ to $1$ over about four months. Bottom: the optimal
doses. Checkpoint blockade is mostly used after the debulking phase
and outlives the cytotoxic by six weeks.
}\label{fig:immune_sched}
\end{figure}

We begin by considering the cytotoxic agent only (see~\cref{fig:immune_sched}(top)).
Here the state is two-dimensional, so, as before, we solve the HJB equation, which is computationally affordable and returns a global
optimum together with a feedback law.

Starting from the escape state, the optimal cytotoxic schedule is essentially a single
pulse. The dose is full from day $0$ to day $23$ and then tapers to zero by
day $26$, having delivered $25$ drug-days; dosing occupies $7\%$ of the
horizon. The separatrix is crossed on day $21.6$, at
$(N,I)=(0.042,\,0.063)$. The remaining $334$ days are
untreated, and over them the burden falls a further $2.6$ orders of magnitude,
to the floor of the state grid at $10^{-4}K$, while $I$ returns to its healthy
level. In the model the burden decays without limit once the state is inside the basin.

We note two features of this solution. First,
the burden rises after treatment ends, from $0.031\,K$ on day $26$ to
$0.082\,K$ on day $55$, before the recovering response overtakes it. The trajectory is
inside the basin throughout, and the separatrix is receding faster than the
burden is growing. Second, the delivered dose depends only weakly on its price. Sweeping $\lambda_u$ over a factor of twenty-four moves the delivered exposure only from $26.5$ to $23.5$ drug-days, and then between $\lambda_u=12$ and $\lambda_u=16$
it collapses to zero. In this model there is a minimum exposure
that reaches the basin, and administering less drug than that amount is not enough for the system to be driven within the attractor basin. The floor
of the sweep lies a little above the $21.4$ drug-days that are the minimal requirement to cross the
separatrix (\cref{sec:immune-combo}).

\subsection{Adding checkpoint blockade}
\label{sec:immune-combo}

Immunotherapy alone cannot drive the trajectory out of the malignant basin from the escape state, at
any price. Checkpoint blockade instead reduces the cytotoxic dose required.
Sweeping the shadow price of the cytotoxic agent $\lambda_u$ over the range examined here, the saving grows with the price throughout. At the highest price examined the blockade gives a 19\% reduction in
cytotoxic exposure and a 15\% reduction in the augmented
cost, whereas at the lowest price, where cytotoxic dose costs little, the immune-checkpoint blockade is
barely used at all.

The timing of the blockade is also informative. In
the reference combination the cytotoxic runs from day $0$ to day $21$ and the
blockade from day $21$ to day $66$, save for a small blip around day $8$, so
the immunotherapy becomes efficient only after the preceding cytotoxic phase.

Here too the burden increases after debulking, but with the second drug the separatrix is crossed later. Apparent early progression is also observed clinically~\citep{park2020incidence,fountoukidis2026optimizing}. The model suggests a dynamic interpretation: the separatrix moves as the system evolves, so once the system is inside the basin the burden can grow temporarily without a significant overall cost.

\begin{clinicbox}[title={Chemotherapy as an immunotherapy}]
In this model cytotoxic therapy cures mainly by relieving immune suppression.
Removing burden raises $\sigma(N)$ from
$-2.8$\,d$^{-1}$ at the escape state to positive values below $N_\dagger$, and
the response recovers because the tumour no longer suppresses it. The
lymphotoxicity of the same drug works against this and is quantitatively
secondary. It raises the minimum exposure that reaches the basin from $17.0$ to
$21.4$ drug-days, by $26\%$, and it never reverses the sign. The
clinical counterpart is the observation that conventional cytotoxics can be
immunologically enabling and not only immunosuppressive
\citep{galluzzi2017icd,zitvogel2008}.
\end{clinicbox}

\subsection{Limitations}
\label{sec:immune-limits}

The benign attractor here is $N=0$. Dormancy, that is, immune-controlled
residual disease, would be represented by a different state: a stable
equilibrium at small positive burden. Modifying the kill term so that it saturates at small $N$ would replace the node at the origin by a
low-burden node and leave the rest of the analysis intact.

$I$ is a single variable representing a system with effector, memory,
regulatory and myeloid arms on quite different timescales, and $\phi$ is not fitted
to data. The results of this section therefore concern the qualitative
structure of the solution rather than the precise numbers.

\subsection{Relation to the literature}
The two-state model of \cref{eq:imm_dynamics} is the Stepanova family
\citep{stepanova1980}, whose predator--prey reading and bistable phase portrait
were established by \citet{kuznetsov1994} and whose optimal control has been
developed extensively, with cytotoxic and immunotherapeutic controls and with
several growth laws
\citep{depillis2005,depillis2005mixed,donofrio2005,ledzewicz2011immune,ledzewicz2013logistic}.
\citet{kirschner1998} is the antecedent for immunotherapy as a control in a
model of this kind. The three-state reading of the phase portrait is the
immunoediting picture of elimination, equilibrium and escape
\citep{dunn2002immunoediting,dunn2004three,schreiber2011immunoediting},
for which the experimental case that equilibrium is a maintained state rests on
occult tumours held for months in immunocompetent hosts
\citep{koebel2007adaptive}. In the present model the equilibrium
phase is instead a saddle, and therefore a threshold that trajectories cross.
Immunogenic cell death and
chemotherapy as an immunological intervention are discussed in
\citep{galluzzi2017icd,zitvogel2008}. Immune-controlled dormancy at small
positive burden, which \cref{sec:immune-limits} notes this model cannot
represent, requires a microenvironmental description of the tumour--immune
interaction \citep{wilkie2013}. The three classes of agent treated here as
vector fields are, in the clinic, adoptive cell transfer
\citep{rosenberg2015adoptive}, cytokine-based expansion
\citep{atkins1999high,rosenberg20142} and checkpoint blockade
\citep{ribas2018cancer}.
The detailed counterpart of the cartoon used here is the quantitative
systems-pharmacology literature, in which checkpoint blockade is represented by
tens of species and calibrated against trial data \citep{milberg2019}.

%% file: sections/resistance.tex
\section{Resistance and the convexity of the harm function}
\label{sec:resistance}

This section faces the problem of a tumour sub-clone resistant to the drug, whether due to genetic causes (mutations conferring resistance) or non-genetic causes (phenotypic plasticity, cell state transitions). Both cell populations (the sensitive and the resistant) compete for the same resources and are coupled through a shared carrying capacity. Killing sensitive cells then has the drawback of freeing resources for the resistant sub-clone. The therapeutic goal therefore changes from cure to long-term control. The optimisation objective moves from eradication to disease control, prioritising quality of life and avoiding unnecessary or high-dose interventions. This scenario has been theorised and tested in clinical trials by Robert Gatenby and colleagues, a framework they termed adaptive therapy~\citep{gatenby2009}.

\subsection{Sensitive and resistant clones with a shared carrying capacity}
\label{sec:sr-model}

We split the burden into a sensitive clone $S$ and a resistant clone $R$, with
$N=S+R$. The recruitment
$\alpha(N)=\alpha_0(1-N/K)$ already couples the two
clones, since the growth of each is limited by the
other's mass. The dynamics are
\begin{equation}\label{eq:sr_dynamics}
  \boxed{\;
  \dot S = \big[\alpha(N)-\delta-k u\big]S-\big(\theta_0+\theta_1 u\big)S,
  \qquad
  \dot R = \big[\eps_R\,\alpha(N)-\delta\big]R+\big(\theta_0+\theta_1 u\big)S .\;}
\end{equation}
All three routes to resistance are present: $R(0)=R_0$ pre-existing, $\theta_0$
spontaneous, and $\theta_1u$ induced by the drug. Induction here could represent the
phenotypic, chromatin-mediated tolerance of \citet{sharma2010}, a resistance or tolerance mechanism
distinct from  mutation and associated with correspondingly faster rates
\citep{marine2020nongenetic,russo2019adaptive}. This transition is taken here to be irreversible (the tolerance described by \citet{sharma2010} reverts off drug, a case treated in \cref{sec:sr-persist}), and the resistant clone fully resistant. Its fitness cost is $\eps_R<1$, determining a slower growth rate. Parameters
are as follows: $\alpha_0=0.10$\,d$^{-1}$, $\delta=0.01$\,d$^{-1}$,
$k=0.20$\,d$^{-1}$, with $\eps_R=0.7$, $\theta_0=10^{-7}$\,d$^{-1}$,
$\theta_1=10^{-4}$\,d$^{-1}$. The patient presents at $N_0=0.30\,K$ with
$R_0=10^{-3}$; the untreated plateau is $0.90\,K$.

\begin{proposition}[When containment reverses the resistant clone]\label{prop:sr_KR}
Held at a constant burden $N$, the resistant clone grows at
$\eps_R\alpha(N)-\delta$, so it shrinks if and only if
\begin{equation}\label{eq:sr_KR}
  N \;>\; K_R \;:=\; K\Big(1-\frac{\delta}{\eps_R\alpha_0}\Big),
\end{equation}
the resistant clone's own carrying capacity. Containment below $K_R$ delays
progression. Above $K_R$ it reverses it, and $R$ decays exponentially.
\end{proposition}

\Cref{eq:sr_KR} thus gives the condition under which adaptive therapy
turns the growth of the resistant clone into decay instead of only delaying
progression.

\begin{remark}[When induction matters]\label{rem:sr_origin}
The resistance generated during a course of therapy is $\theta_1\!\int\! S\,\dd
t$, and under therapy $\int_0^\infty\! S\,\dd t\le S_0/(k+\delta-\alpha_0)$ is
bounded. Induction therefore matters only when $R_0\lesssim\theta_1\!\int\!
S\,\dd t$.
\end{remark}

\subsection{How harm scales with burden}
\label{sec:sr-objectives}

We take the instantaneous hazard of death to be a function of the burden alone,
$h(N)=(N/K)^{m}$, and keep everything else as in \cref{sec:ns-hjb}: a
cumulative-dose budget $\int_0^T u\,\dd t\le A_{\max}$, carried as always by
its constant multiplier $\lambda_u$. The horizon is two years here to allow for the slow dynamics to unfold. The problem is then
\begin{equation}\label{eq:sr_cost}
  \boxed{\;
  \min_{u(\cdot)\in[0,1]}\;
  J=\int_0^T\!\Big[\Big(\frac{N}{K}\Big)^{\!m}+\lambda_u u\Big]\dd t
  \;+\; c_H\Big(\frac{N(T)}{K}\Big)^{\!m} .\;}
\end{equation}
The dose price is $\lambda_u=1$, the
reference price of \cref{sec:ns-hjb}, and the terminal coefficient is $c_H=60$
days. The terminal term charges two further months at the terminal hazard, the
analogue of $c_TN(T)$ there.

Write $\Lambda=\int_0^T h(N)\,\dd t$ for the \emph{cumulative harm}. Given a
hazard scale $h_K$ at $N=K$, the probability of surviving to $T$ is
$\e^{-h_K\Lambda}$, so policies are compared below by ratios of $\Lambda$,
which do not depend on $h_K$. As a reporting convention,
we call $N=0.80\,K$ \emph{progression} and define the \emph{Time To Progression} (TTP) as the first time the burden reaches it.

Only two properties of the harm function $h$ are used below: it increases, and for $m>1$ it is
convex. The case $m=1$
is the running cost of \cref{sec:ns-hjb,sec:cytostatic,sec:toxicity,%
sec:immune}, since $\int h\,\dd t$ is then $\int N\,\dd t/K$.

\begin{remark}[The limit of large exponent]\label{rem:sr_minimax}
Since $\Lambda^{1/m}\to\max_t N(t)/K$ as $m$ grows, the exponent interpolates
between the time-integrated burden at $m=1$ and the \emph{peak} burden in the
limit $m$ large, where the problem becomes a minimax one. For large $m$ the
objective therefore penalises the peak burden and favours flat trajectories.
\end{remark}

\subsection{Effect of the convexity on the optimal schedule}
\label{sec:sr-convexity}

The optimal control problem defined by \cref{eq:sr_cost} under \Cref{eq:sr_dynamics} is solved for exponents from $m=1$
to $m=6$, holding every other parameter fixed. Two quantities respond to $m$ in
quite different ways: the shape of the schedule, read off the depth to which
the optimum drives the burden, and its value, measured by the ratio
$\Lambda_{\rm MTD}/\Lambda^\ast$ of the cumulative harm under maximal therapy
to that under the optimum (both including the terminal term of
\cref{eq:sr_cost}).

\begin{figure}[!htbp]
\centering
\includegraphics[width=\linewidth]{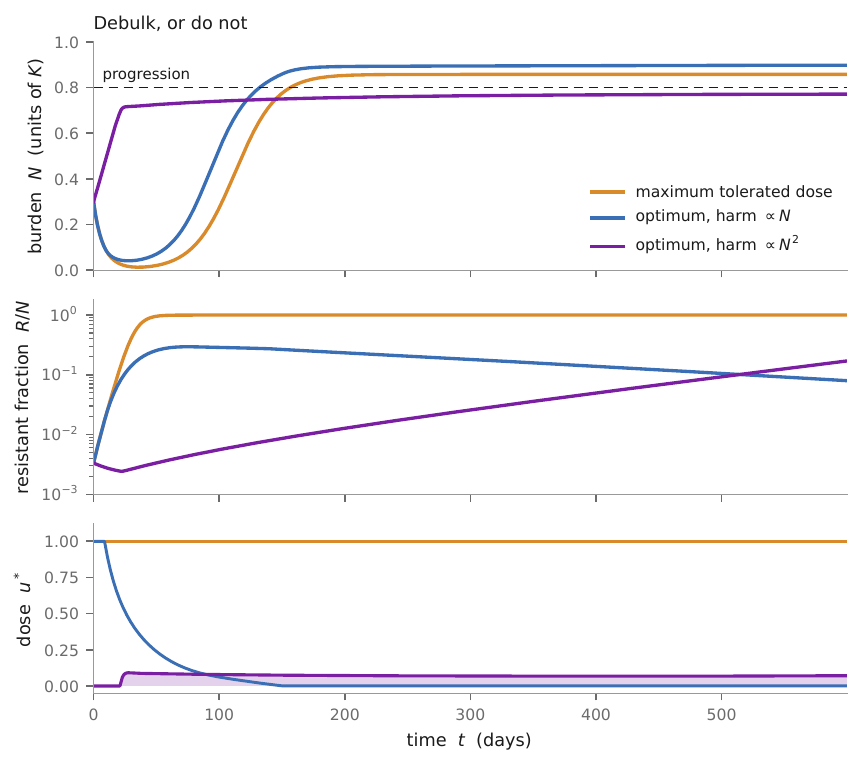}
\caption{The two regimes, at $m=1$ and $m=2$, against maximal therapy. Top: the
burden. Middle: the resistant fraction. Maximal therapy drives the sensitive
clone down without limit and the resistant clone dominates the tumour within four
months, while the convex-harm optimum keeps the resistant fraction two orders of
magnitude lower for a year. Bottom: the doses. Data obtained with the forward--backward sweep
of \cref{sec:fbsm}.}\label{fig:resistance_sched}
\end{figure}

The shape of the optimal schedule changes abruptly (\cref{fig:resistance_sched}).
At $m=1$ the optimum front-loads and then tapers out, driving
the burden to a tenth of its presenting value before losing control of it. By $m=1.05$ the deepest reduction reaches only
$0.72$ of the presenting burden and by $m=1.2$ only $0.90$, while at $m=1.3$ the
optimum stays within about $1\%$ of the presenting burden throughout. From there to $m=6$
the schedule is essentially fixed: a waiting time, followed by a long maintenance phase at small levels.

The time to progression roughly quadruples between $m=1$ and
$m=1.3$, and beyond $m=3$ progression does not occur within the horizon at all.
A 30\% convexity is thus enough to replace debulking by containment,
and further convexity changes the schedule hardly at all. The value behaves
differently. At $m=1$ the optimum improves on maximal therapy by only $2\%$,
$\Lambda_{\rm MTD}/\Lambda^\ast=1.02$, and the ratio rises steadily with the
exponent, to $1.05$ at $m=1.3$, $1.14$ at $m=2$, $1.30$ at $m=3$ and $1.91$ at
$m=6$ (HJB solutions).

\subsection{The maintenance phase is a singular arc}

\label{sec:sr-singular}

With costates $(\costate_S,\costate_R)$ the Hamiltonian is affine in $u$ and the switching function is
\begin{equation}\label{eq:sr_switching}
  \boxed{\;
  \sigma_u \;=\; \lambda_u \;-\; S\Big[\,k\,\costate_S
              \;+\; \theta_1\big(\costate_S-\costate_R\big)\Big].\;}
\end{equation}
Drug-induced resistance enters through the
\emph{difference} of two costates, that is, through the change in cost-to-go
when a sensitive cell becomes resistant. Because sensitive cells suppress the
resistant clone, $\costate_S$ itself can become negative.

Since the Hamiltonian is affine in $u$, a control strictly between $0$ and $1$
on an interval requires $\sigma_u\equiv0$ there, that is, a singular arc. The
maintenance phase of the optimum is of this kind. At $m=2$ the forward--backward
sweep returns an interior control over $96\%$ of the horizon; over the middle
half of the horizon the dose is $u\simeq0.069$, with a standard deviation of
$0.001$, and the mean of $|\sigma_u|$ there is $4\times10^{-4}$, against
$\lambda_u=1$.

\subsection{Where therapy is given}
\label{sec:sensitive-resistant}

\begin{figure}[!htbp]
\centering
\includegraphics[width=\linewidth]{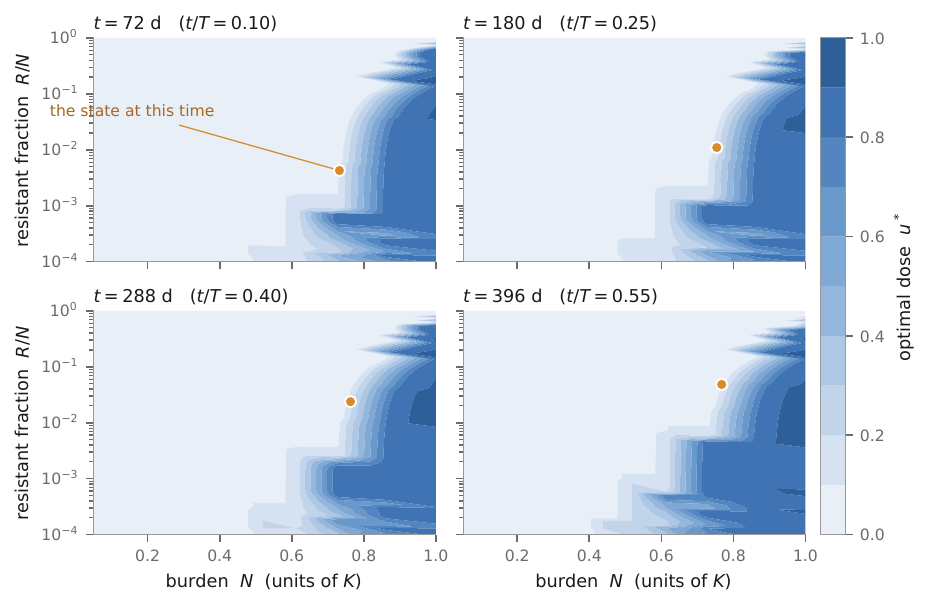}
\caption{The optimal feedback control at different times, for $m=2$. The dot marks the location of the state at that time. The trajectory moves vertically in time, keeping $N$ nearly constant as $R/N$ increases. The discretisation grid used to solve the HJB equation is visible.}\label{fig:resistance_policy}
\end{figure}

With a two-dimensional state the HJB solution is a feedback law, and the
geometry of this feedback law determines where therapy is given. In terms of total burden and resistant fraction,
the dosing region is a wedge. The optimal dose depends jointly on both variables in the relevant part of the state-space (\cref{fig:resistance_policy}).

Both coordinates are needed for the optimal feedback control; however, only one of them is routinely measured, so a rule to be
applied at the bedside must be expressed in terms of the burden alone.
This is the constraint considered by \citet{gallagher2025timing}. They derive a threshold in $N$ from the requirement that regrowth between one appointment and the next cannot carry the
tumour from below it past progression. In the decision-theoretic framework, the latter approach belongs to the partial observability setting that we discuss later in this paper.

\subsection{Drug-tolerant persisters}
\label{sec:sr-persist}

A distinct mechanism of therapy tolerance is the ability of cancer cell populations to reversibly switch between phenotypic states with different sensitivities to therapy. A subpopulation of cells, termed drug-tolerant persisters (DTPs), can survive drug exposure not through a heritable genetic alteration but through a transient, epigenetically regulated state of reduced proliferation and metabolic dormancy that renders them largely insensitive to cytotoxic and targeted agents~\citep{gupta2011}. This phenotypic plasticity (the capacity of a cell to transition between states without changes to the underlying DNA sequence) is increasingly recognised as a major driver of treatment failure across tumour types and therapeutic modalities. Persister cells have been identified in response to EGFR inhibitors in lung cancer, to BRAF inhibitors in melanoma, to chemotherapy in breast and ovarian cancer, and to androgen deprivation in prostate cancer~\citep{yuan2019cellular,perez2023cancer,russo2024cancer}. The
tolerant compartment is also the reservoir from which genetic resistance is often
acquired \citep{hata2016tumor,ramirez2016diverse}. The persister state is reversible: upon drug removal, cells can re-enter a proliferative state and regenerate a drug-sensitive population, making the phenomenon inherently dynamic and dependent on the history of drug exposure. This has direct implications for treatment scheduling as intermittent or adaptive dosing strategies that exploit the kinetics of state transitions may outperform continuous high-dose therapy by preventing the stabilisation of the persister state and maintaining a larger drug-sensitive fraction.

The simplest model considers a sensitive compartment $S$ and a tolerant one
$P$, and sets the irreversibly resistant clone of \cref{eq:sr_dynamics} aside:
\begin{equation}\label{eq:persist_dynamics}
  \boxed{\;
  \begin{aligned}
    \dot S &= \big[\alpha(N)-\delta-ku\big]S-\varphi(u)\,S+\omega(u)\,P,\\
    \dot P &= \varphi(u)\,S-\omega(u)\,P
             +\big[\eps_P\alpha(N)-\delta\big]P,
  \end{aligned}\;}
\end{equation}
with $N=S+P$ and the recruitment $\alpha(N)$ shared by both compartments as
before. Persisters are untouched by the drug and cycle slowly, $\eps_P=0.2$;
they are entered at $\varphi(u)=\varphi_0+\varphi_1u$, with $\varphi_0=10^{-3}$\,d$^{-1}$
and $\varphi_1=10^{-2}$\,d$^{-1}$, four and two orders of magnitude
above the corresponding rates $\theta_0$ and $\theta_1$ of \cref{sec:sr-model},
because this is a phenotypic switch.
The exit rate is $\omega(u)=\omega_0\,(1-\chi u)$ with $\chi\in[0,1]$ and $\omega_0=0.05\,\mathrm{d}^{-1}$,
so $\chi$ measures how far the drug blocks the exit from tolerance. At $\chi=0$
cells leave the tolerant state at the same rate whether the drug is present or
absent. At $\chi=1$ the exit rate is $\omega_0(1-u)$: it vanishes at full dose,
where the tolerant compartment is a pure sink, and full exit requires
withdrawal.

\begin{remark}[When the reservoir sustains itself]\label{rem:persist_viable}
The exit at rate $\omega(u)$ does not remove cells from the tumour but returns
them to $S$. Leaving it aside, the tolerant compartment grows at
$\eps_P\alpha(N)-\delta$, so at small burden it sustains itself exactly when
\begin{equation}\label{eq:persist_viable}
  \eps_P \;>\; \frac{\delta}{\alpha_0},
\end{equation}
which is the dimensionless group that fixes the resistant clone's own carrying
capacity in \cref{prop:sr_KR}, with $\eps_P$ in place of $\eps_R$. Below the
threshold the compartment decays on its own and a schedule that holds the
sensitive compartment down clears the tumour eventually. At or above it the
reservoir sustains itself, and the burden the drug can hold is set by how fast
the reservoir drains. The threshold is $0.1$ here. At $\eps_P=0.2$ the tolerant population
grows at $0.01\,\mathrm{d}^{-1}$ at small burden, a doubling in about ten weeks
against the much faster growth of the sensitive population. With the exit
included, the tolerant compartment itself shrinks at small burden, at the net
rate $\eps_P\alpha(N)-\delta-\omega(u)$, unless the drug blocks most of the
exit ($\chi u>0.8$ at $\omega_0=0.05$\,d$^{-1}$); the cells it loses re-enter
$S$, however, so \cref{eq:persist_viable} still decides whether the tumour as a
whole can be cleared.
\end{remark}

\begin{figure}[!htbp]
\centering
\includegraphics[width=\linewidth]{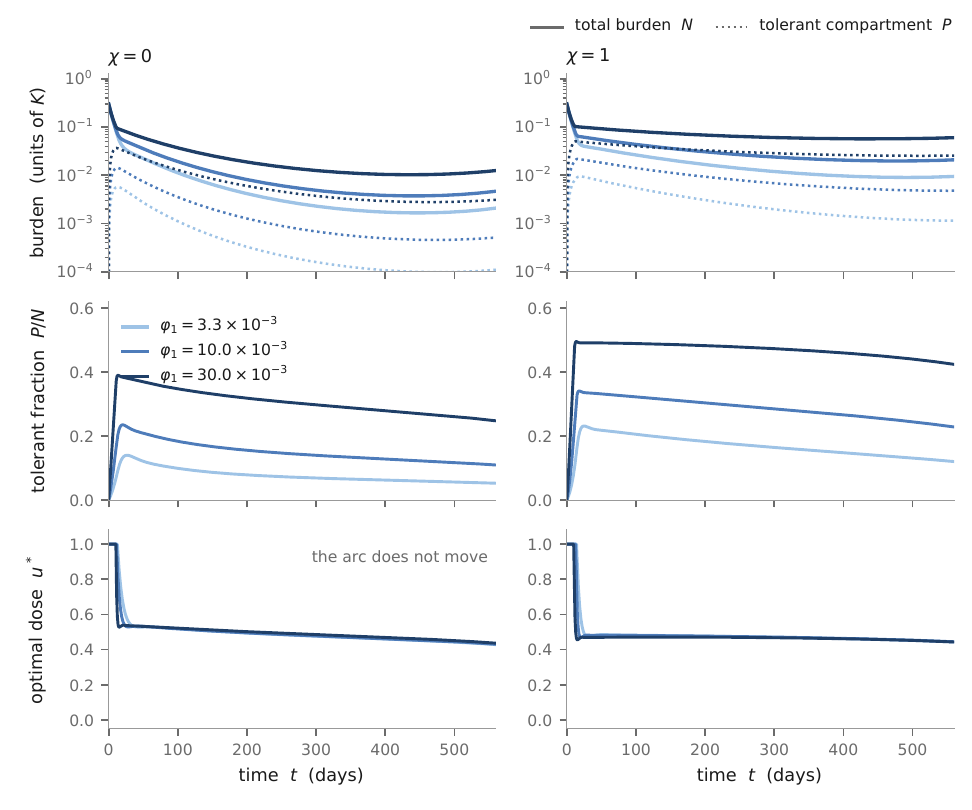}
\caption{Optimal therapy under a reversible tolerant compartment, with $m=1$. Top: the
total burden
(solid) and the tolerant compartment (dotted). Middle: the tolerant fraction.
Bottom: the optimal dose. The dose rate on the arc does not change when $\chi$ or $\varphi_1$ is varied.}
\label{fig:persister}
\end{figure}

We solve \cref{eq:sr_cost} over \cref{eq:persist_dynamics}, at $m=1$, so that convexity of the harm cannot by itself favour a smooth schedule.
The optimum is a singular arc (\cref{fig:persister}). The control is at its
bound for the first fortnight and interior over almost all of the rest of the
horizon. The control does not depend on the effect of the drug on the switching rates
and keeps the burden and the tolerant fraction at approximately constant levels throughout.
Since $m=1$, maintenance here results from reversibility rather than from convexity of the cost.

\begin{clinicbox}[title={Experimental evidence on reversible tolerance}]
The model recommends the same shape of schedule for different strengths and
types of switches, while the experimental literature reports switches of very
different kinds. \Citet{sharma2010} characterised the persister state in
non-small cell lung cancer (NSCLC) cells: a small subpopulation survives EGFR
inhibition without acquiring mutations and regains sensitivity within about nine
doublings off drug, whereas persisters that have expanded in drug need about
ninety doublings to resensitise, so tolerance stabilises with continued
exposure. In colorectal cancer the tolerant state is a diapause-like programme
that all cells can enter and leave stochastically, and it reverts during drug
holidays~\citep{rehman2021colorectal}. In the same setting the rate of entry
into persistence has been measured and found to be predominantly
drug-induced, and persisters show a transient 7- to 50-fold increase in
mutation rate~\citep{russo2022modified}. \Citet{oren2021cycling} show that a
subset of persisters resumes cycling while the drug is present, which addresses
the same question for proliferation instead of sensitivity.

\smallskip
Other systems revert slowly or not at all. In leukaemic cells treated with
vincristine the multidrug-resistance phenotype reverted within about a week,
but the transcriptome remained altered for more than 17 days after
washout~\citep{pisco2013nondarwinian}. Melanoma cells exposed to vemurafenib, in
which the drug ``burns in'' a transient transcriptional state, remained
resistant after a three-week drug holiday and carried no new mutations in the
cancer-related genes sequenced~\citep{shaffer2017rare}. NSCLC clones derived
from erlotinib persisters stayed resistant over 40 weeks off drug, most of them
through genetic alterations such as EGFR T790M, MET amplification and NRAS
mutations~\citep{ramirez2016diverse}.

\smallskip
In \cref{eq:persist_dynamics} the switching rates are constants and persisters
do not mutate. The data show reversal rates that differ between systems,
lengthen with exposure and come with a raised mutation rate, and a schedule
that relies on reversibility should be checked against these features.
\end{clinicbox}

\subsection{Limitations}
\label{sec:sr-limits}

No policy here can cure, strictly speaking. The limitation lies in the state
space rather than in the control theory: cure means the cell number reaching
zero, which a continuous variable cannot do in finite time. Both
clones obey differential equations, so
therapy can only drive a population below whatever scale one chooses to stop
counting at, and every policy eventually fails. Removing the last few resistant cells is a stochastic extinction event,
which is why the original argument of \citet{goldiecoldman1979} was probabilistic
and why this problem is treated as a branching process in
\cref{sec:sr-stoch}.

Resistance is binary, whereas a
continuum of sensitivities would weaken the competitive argument. The fitness cost $\eps_R$ is
constant, whereas it is known to depend on the environment. The optimal schedule is a
continuously modulated dose under continuous observation, whereas in the clinic
drugs are given in cycles and measurements are made every one to two months.
\Citet{gallagher2025timing} show that the optimal switching threshold depends
on that interval, so the results of this section pertain to a frequent-monitoring/dosing
limit.
\subsection{Relation to the literature}
\label{sec:sr-literature}

The schedule produced above is adaptive therapy in the sense of
\citet{gatenby2009,gatenby2009change}: the drug is used to preserve a competitive suppression of the resistant clone rather than to remove as many cells as possible. The sensitive population is depleted as slowly as the objective allows. This section adds to that programme the observation
that the recommendation depends on the objective. Under a harm linear in the
burden the containment policy is not optimal for the sensitive/resistant case, but is optimal for the sensitive/persister model.

The closest analytical comparison is \citet{viossat2021}, who study containment
in a general two-type competition model in which the resistant cells are
untouched by treatment, and show that containment at the largest tolerable
burden maximises the time to progression, and under further conditions the
survival time, relative to maximum tolerated dosing.

\Citet{gallagher2025timing} take the same two-type competition model and ask the
question of when to switch the drug on and off given
that the patient is seen only every thirty to sixty days.
Empirically the programme rests on the pilot and phase~1b trials in metastatic
prostate cancer and their successors \citep{zhang2017,zhang2022phase,%
kim2021adaptive}, on optimal-control formulations of the same disease
\citep{cunningham2018}, and on game-theoretic treatments in which the physician
moves first against an evolving population
\citep{stankova2019,gatenby2020integrating,archetti2019cooperation}.
Extensions to more than one drug \citep{west2020multidrug} and the practical
question of what decision support such policies require
\citep{strobl2023treatment,gallagher2024mathematical} are among the open
problems of the field.

\Citet{greene2019mathematical} introduce a
drug-induced transition into a resistant compartment and show that its
rate is identifiable in principle, and \citet{greene2020details} work out the
minimum-principle structure of the corresponding control problem.
\Citet{gunnarsson2020understanding} treat reversible phenotypic switching as a
branching process and find that the order in which drugs are given matters;
\citet{gunnarsson2025optimal} then solve the dosing problem with the drug
modelled as suppressing the return to sensitivity, and find the optimum running
from a low continuous dose to intermittent maximum dosing according to how
tolerance is induced: graded in the dose in the first case, switch-like in the
second. Induction in \cref{eq:persist_dynamics} is graded, which explains why the
optimum above is a continuous arc with no treatment holiday.
\Citet{gevertz2025understanding} fit such a model to time-resolved data and
again find intermediate constant doses beating the maximum tolerated dose, and
\citet{corigliano2025optimal} adapt a bacterial persistence model to colorectal
cancer and place the optimum at non-zero release periods and concentrations
below those given in the clinic. \Citet{cassidy2021role} derive a schedule for
reversibly switching tolerant cells that outperforms periodic therapy.
The inference machinery that would measure
the rates discussed in the box above is given by \citet{gunnarsson2023statistical}.

Structured-population models replace the binary sensitive--resistant
split of \cref{eq:sr_dynamics} by a continuum of phenotypes obeying an
integro-differential equation \citep{lorz2013,chisholm2016}, which blunts the
competitive argument in the way \cref{sec:sr-limits} anticipates, or couple the
phenotype to the microenvironment and the immune response
\citep{robertsontessi2015}. In each of these the harm is taken proportional to the burden.

%% file: sections/soc_fundamentals.tex
\section{Optimal control of a counting process}
\label{sec:soc}

Every population in \cref{part:oc} obeyed a differential equation, so none of them
reached zero in finite time, and the question a patient actually asks,
\emph{will this cure me}, could not be posed (\cref{sec:sr-limits}).

In this part the cell number is an integer. The example models are those
considered before, a
single population and then a sensitive and a resistant clone. We consider the regime $n\ll K$, in which the density-dependent
recruitment $\alpha(n)$ of \cref{sec:cellcycle} is flat and the process is a
linear branching process.

\subsection{The Bellman equation is a system of ODEs}
\label{sec:soc-bellman}

Let $n(t)\in\N$ be a controlled continuous-time Markov chain: from state $n$
the process jumps to $n'$ at rate $q^u(n\to n')$, with $u(t)\in[0,1]$ the dose.
For a running cost $c(n,u)$ and a terminal cost $g(n)$, the optimal cost-to-go
$\Val(n,t)=\inf_u\E\big[\int_t^T c\,\dd s+g(n(T))\big]$ satisfies
\begin{equation}\label{eq:soc_bellman}
  \boxed{\;
  -\partial_t\Val(n,t)=\min_{u\in[0,1]}\Big\{c(n,u)
    +\sum_{n'\neq n}q^u(n\to n')\big[\Val(n',t)-\Val(n,t)\big]\Big\},\;}
\end{equation}
with $\Val(n,T)=g(n)$. This is the dynamic programming principle of \citet{bellman1957} in the form of
\cref{sec:hjb}. The difference is that \cref{eq:soc_bellman} is a countable \emph{system of ordinary}
differential equations, one per state, instead of a partial differential equation
in a continuous variable. Viscosity solutions are not needed, since the right-hand
side is a minimum of finitely many smooth expressions and solutions are
classical.

Note that \cref{eq:soc_bellman} is stated for the cost-to-go $\Val$, so that the
machinery of \cref{sec:oc-fundamentals} transfers without a change of sign. The
results of \cref{sec:bd,sec:sr-stoch} are stated instead for the \emph{net
benefit}
\begin{equation}\label{eq:soc_benefit}
  \Ben(n,t)\;\equiv\;-\Val(n,t),
\end{equation}
because the quantities those sections compute (the single-clone
probabilities $q$ and $Q$, and $\Prob(\text{cure})$ itself) are benefits and
are naturally maximised. From here on, $q$ and $Q$ without a superscript denote
these probabilities, not the jump rates $q^u$ of \cref{eq:soc_bellman}. Accordingly every switching function of this Part is
$\sigma=\p\Ben/\p u$, and dose is given where $\sigma>0$.

For the birth--death chain of \cref{sec:bd}, with birth rate $\lambda n$ and
death rate $(\delta+ku)n$, \cref{eq:soc_bellman} reads
\begin{equation}\label{eq:soc_bd_bellman}
  -\partial_t\Val(n,t)=\min_u\Big\{c(n,u)+\lambda n\,\Delta^+\Val
    +(\delta+ku)\,n\,\Delta^-\Val\Big\},
\end{equation}
where $\Delta^\pm\Val=\Val(n\pm1,t)-\Val(n,t)$.

Two properties of \cref{eq:soc_bd_bellman} are used throughout this part. First, the state
$n=0$ is \emph{absorbing}: both rates vanish there, so $\Val(0,t)$ is constant
in time and equal to $g(0)$. Second, the system is lower triangular in the death
direction only when $\lambda=0$; in general every state couples to its two
neighbours, so the system must be truncated at some $n_{\max}$ before it can be
integrated. That truncation is harmless when the quantity of interest is
dominated by small $n$, as is the case for extinction problems.

\subsection{Costate and reproductive value}
\label{sec:soc-costate}

The control enters \cref{eq:soc_bd_bellman} only through
$k\,u\,n\,\Delta^-\Val$, so the switching function is
\begin{equation}\label{eq:soc_switching}
  \boxed{\;\sigma(n,t)\;=\;k\,n\,\big[\Ben(n-1,t)-\Ben(n,t)\big]\;-\;\lambda_u,\;}
\end{equation}
where $\lambda_u$ is the price charged per unit dose or, under a
cumulative-dose budget, the constant shadow price of that budget
(\cref{sec:soc-branching}). In the reading of \cref{sec:pmp}, therapy is given
where $\sigma>0$, that is, where the gain in benefit from
killing one cell exceeds the dose price. The costate is replaced
by a \emph{finite difference}. If $\Ben$ varies slowly with $n$ over the range
that matters, $\Ben(n-1)-\Ben(n)\to-\p\Ben/\p n=\costate$ and
\cref{eq:soc_switching} becomes $\sigma=k\costate n-\lambda_u$, which is
\cref{eq:ns_switching} with the sign of this Part's convention. The systems of \cref{part:oc} are
therefore the smooth limit of the ones considered here, with $\Ben(n-1)-\Ben(n)$ playing the role of the reproductive value of one cell.

\begin{remark}[The deterministic limit]\label{rem:soc_kurtz}
Rescaling $n=Kx$ and letting
$K\to\infty$, the chain's paths converge on compact time intervals to the
solution of the ODEs of \cref{part:oc} \citep{kurtz1970,kurtz1971}, and the Bellman system
converges to the HJB equation. Extinction is a large deviation,
of probability exponentially small in $K$, and is not captured by any
law-of-large-numbers limit \citep{assafmeerson2017}. Deterministic limits
describe average behaviour but not extinction, which is driven by fluctuations.
\end{remark}

This places the present part in a well-developed physics literature. The
law-of-large-numbers limit invoked in \cref{rem:soc_kurtz} is Kurtz's theorem
\citep{kurtz1970,kurtz1971}, the rigorous form of the statement that a large
well-mixed population follows a rate equation; the underlying master-equation
formalism and its system-size expansion are standard
\citep{vankampen2007,gardiner2009}. Events of exponentially small probability are not accessible to that expansion. The tools built for them are the Wentzel--Kramers--Brillouin (WKB) approximation
and optimal-path methods of large-deviation theory for stochastic populations
\citep{dykman1994,assafmeerson2017}, together with the instanton and
matched-asymptotic treatments of fluctuation-induced escape
\citep{kessler2007}. Extinction of a population is the canonical application,
reviewed for ecological models by \citet{ovaskainen2010}. The linear regime in
which the present part works is the classical theory of branching processes
\citep{durrett2015branching,athreyaney1972,kimmelaxelrod2002}. The contribution
of this part is the observation that the control problem posed against these
events has a different solution from the control problem posed against the
mean.

\begin{remark}[The maximum principle for jump processes]
\label{sec:soc-pmp}
The PMP and the HJB equation were presented together in \cref{sec:oc-fundamentals}. A maximum principle exists for
controlled jump processes: the adjoint is a process, not a function, satisfying
a backward stochastic differential equation driven by the compensated jump
martingale, and the Hamiltonian is minimised pathwise \citep{peng1990}. We do
not use it because in the problems below the cost-to-go is
available in closed form, so the adjoint can be read off it directly.
\end{remark}

\subsection{Probabilities as costs}
\label{sec:soc-costs}

The objectives of \Cref{part:oc} were integrals of the state. Here the natural
objectives are \emph{probabilities of events}, in addition to average counts. For example, possible costs take the following form:
\begin{itemize}
\item Maximising the probability of cure by $T$ corresponds to the terminal cost
$g(n)=-\mathbf{1}\{n=0\}$, since the indicator is evaluated at the horizon and
$n=0$ is absorbing, so that reaching it at all is the same as occupying it at
$T$.
\item The probability that no event of rate $\nu$ occurs multiplies the
objective by $\e^{-\int\nu\,\dd t}$, which enters \cref{eq:soc_bellman} as a
killing term $-\nu\Val$ and makes the cost-to-go a Feynman--Kac expectation.
\item The expected time spent below a threshold $n_{\rm crit}$ is the running
cost $c=-\mathbf{1}\{n<n_{\rm crit}\}$, a first-exit reward accumulated for as
long as the state stays below the threshold.
\item The expected burden at the horizon is the terminal cost $g(n)=n$.
\end{itemize}

\subsection{Control of branching processes}
\label{sec:soc-branching}

A large countable system of ODEs is only a marginal improvement on a PDE. These problems become tractable because our processes are \emph{branching}: distinct cells behave
independently, so any quantity defined multiplicatively over clones factorises.

\begin{proposition}[Product form and its two regimes]
\label{prop:soc_product}
Let the rates be linear in $n$, and let the objective be the probability of an
event $C$ that holds for the whole population exactly when it holds for every
founding clone separately, so that the objective is purely multiplicative
over clones.
\begin{enumerate}[label=(\roman*),leftmargin=*]
\item \emph{Budget.} If the drug is constrained only by a cumulative-dose budget
$\int_0^T u\,\dd t\le A$, so that the running cost vanishes identically,
$c\equiv0$, then
  \begin{equation}\label{eq:soc_product}
    \Ben(n,t)\;=\;q(t)^{\,n},
  \end{equation}
  where $q(t)$ is the single-clone probability, and the countable system
  \cref{eq:soc_bellman} collapses to one scalar equation for $q$. The optimal
control then depends on neither $n$ nor $n(0)$: it is a function of $t$ and of
the unspent budget alone, and no feedback on the tumour state is required.
\item \emph{Price.} If instead the drug carries a price $\lambda_u$ per unit
  dose, the coefficient of $u$ in \cref{eq:soc_bellman} is
  \cref{eq:soc_switching}. Its first term carries the factor $n$ and its second
does not, so the sign of the coefficient depends on $n$, no product form solves
\cref{eq:soc_bellman}, and the optimal control is a feedback law.
\end{enumerate}
\end{proposition}

\begin{proof}[Sketch]
(i) Under a fixed control the clones founded by the $n$ cells present at $t$
evolve independently and identically, so $P(C\mid n\text{ at }t)=q(t)^n$ with
$q$ the single-clone probability. Substituting $\Ben=q^n$ into
\cref{eq:soc_bd_bellman} with $c\equiv0$, every term carries the common factor
$n\,q^{n-1}$: the factor $q^{n-1}$ because the objective is multiplicative over
clones, and the factor $n$ because every rate is proportional to the number
of cells that can produce the event. Both cancel, leaving one equation
for $q$, which is \cref{eq:bd_riccati}. Since $q$ obeys an equation in which
$n$ does not appear, neither does the maximiser. A cumulative-dose budget adds
to the coefficient of $u$ the term $-\p_b\Ben$, with $b$ the unspent budget;
that is a derivative of the same product form and carries the same factor
$n\,q^{n-1}$, so the cancellation is unaffected and the budget enters only
through a shadow price that is common to every state. (ii) In this case
the cancellation fails, because a price is a running cost $\lambda_u u$, which is not
multiplicative over clones and, unlike every other term in
\cref{eq:soc_bd_bellman}, does not scale with the number of cells.
\end{proof}

\subsection{Mean burden and cure probability}
\label{sec:soc-mean}

For the linear birth--death
chain the mean obeys $\dd\E[n]/\dd t=[\lambda-\delta-ku]\,\E[n]$ exactly, so
\begin{equation}\label{eq:soc_mean}
  \E[n(T)]\;=\;n_0\exp\Big[(\lambda-\delta)T-k\!\int_0^T\! u\,\dd t\Big] .
\end{equation}
The mean depends on the schedule only through the total dose. Every schedule
with the same cumulative exposure therefore has the same expected burden at the final time, and minimising $\E[n(T)]$ does not distinguish between them.

The probability of cure, however, depends on the schedule, as the following table shows:
\begin{center}
\begin{tabular}{@{}lrrrr@{}}
\toprule
schedule & dose & $\E[n(T)]$ & $q(0)$ & $P(\text{cure})$\\
\midrule
full dose, days $0$--$24$   & $24$ & $1.61\times10^{4}$ & $0.9635$ & $2.3\times10^{-1}$\\
$u=0.2$ throughout          & $24$ & $1.61\times10^{4}$ & $0.4994$ & $8.7\times10^{-13}$\\
full dose, days $96$--$120$ & $24$ & $1.61\times10^{4}$ & $0.1035$ & $4.0\times10^{-40}$\\
\midrule
no therapy                  & $0$  & $1.96\times10^{6}$ & $0.1000$ & $1.0\times10^{-40}$\\
\bottomrule
\end{tabular}
\end{center}

The three schedules above carry the same cumulative dose, so by
\cref{eq:soc_mean} they lead to the same $\E[n(T)]$. However, their cure probabilities span many orders of magnitude.
Extinction depends on the competition between the drug and the
tumour's own growth while the population is small; a dose delivered after the
population has grown has little effect on the cure probability.

\subsection*{Relation to the literature}

The general theory behind this section is that of controlled Markov processes,
for which \citet{bertsekas2017} gives the dynamic-programming account in
discrete and continuous time and \citet{flemingsoner2006} the
viscosity-solution treatment together with the controlled-diffusion case;
\citet{oksendal2003} is the standard reference for the stochastic calculus on
which the latter rests. The maximum principle for controlled jump and diffusion
processes, whose adjoint solves a backward stochastic differential equation, is
due in its general form to
\citet{peng1990}. The uncontrolled processes are those of the classical
branching-process literature
\citep{athreyaney1972,kimmelaxelrod2002,durrett2015branching}, whose application
to resistance in cancer runs from \citet{goldiecoldman1979} and
\citet{coldmanmurray2000} through \citet{komarovawodarz2005} and
\citet{foomichor2014}; this part adds a systematic treatment of the
dose as a control variable in objectives that are probabilities of events
rather than functionals of the mean.

%% file: sections/birthdeath.tex
\section{Cure as an objective: the birth--death process}
\label{sec:bd}
This section illustrates the optimal treatment of a small population of cancer cells with a cycle-independent agent in order to achieve cure. The model is the stochastic counterpart of \cref{sec:ns-hjb}.
In the regime $n\ll K$ the recruitment $\alpha(n)$ of the single population of
\cref{sec:ns-hjb} is flat at $\alpha_0$, written $\lambda$ below. The
tumour is a linear birth--death process: each cell divides at rate $\lambda$,
dies at rate $\delta$, and is killed by the drug at the additional rate
$k\,u(t)$. The rates are
\begin{equation}\label{eq:bd_rates}
  \text{birth: }\lambda n,\qquad
  \text{death: }\mu(t)\,n,\qquad \mu(t)=\delta+k\,u(t) .
\end{equation}
We keep $\lambda=0.10$\,d$^{-1}$, $\delta=0.01$\,d$^{-1}$, $k=0.20$\,d$^{-1}$,
set the horizon to $T=120$ days, and take $n_0=40$ cells as initial condition with a cumulative-dose budget $A=24$ drug-days.
The clinical setting for this example is that of a small tumour mass that has just started growing, such as a metastatic outgrowth or a minimal residual disease left behind by an incomplete surgical resection or by a treatment with incomplete response.

The objective is
the probability of an event, extinction of the whole clone, and not the
expectation of a burden. The same model, under the two ways of charging for the
drug distinguished by \cref{prop:soc_product}, produces optimal controls of two
different kinds.

Under a cumulative-dose budget the optimal schedule follows from a monotonicity argument. \Cref{prop:bd_front} states that the probability of cure increases with the cumulative dose delivered at every time, so the budget should be spent as early as the constraint permits. \Cref{prop:sr_stoch_front}  gives a similar result for the case of a sensitive and a resistant clone, always in the linear regime.
In these cases, the optimal delivery is front-loading, an open-loop schedule that does not require measurements. However, under a price per unit dose the monotonicity argument fails and by \cref{prop:soc_product}(ii) the optimal control is a feedback law.

\subsection{A Riccati equation for the cure probability}
\label{sec:bd-riccati}

Let $q(t)$ be the probability that the clone descending from a single cell
alive at time $t$ is extinct by $T$. Condition on the first event in $[t,t+\dd
t)$: a division, at rate $\lambda$, produces two independent clones both of
which must die out; a death, at rate $\mu$, succeeds outright. Explicitly,
\begin{equation}\label{eq:bd_condition}
  q(t)=\lambda\,\dd t\,q(t+\dd t)^{2}+\mu\,\dd t
       +\big[1-(\lambda+\mu)\dd t\big]\,q(t+\dd t)+o(\dd t),
\end{equation}
and letting $\dd t\to0$,
\begin{equation}\label{eq:bd_riccati}
  \boxed{\;-\dot q=\lambda q^{2}-\big(\lambda+\mu(t)\big)q+\mu(t),
  \qquad q(T)=0 .\;}
\end{equation}
This is a Riccati equation, and by \cref{prop:soc_product}(i) the control
problem reduces to it: $P(\text{cure})=q(0)^{n_0}$. Its right-hand side
factorises,
\begin{equation}\label{eq:bd_factor}
  -\dot q=\lambda\,(q-1)\Big(q-\frac{\mu(t)}{\lambda}\Big),
\end{equation}
which makes the two fixed points visible: $q=1$, certain extinction, and
$q=\mu/\lambda$, the classical extinction probability of a constant-rate
process. For $\mu>\lambda$ the first is the only one in $[0,1]$ and $q\to1$;
for $\mu<\lambda$ the second is an attractor and $q$ saturates below one.
Therapy moves $\mu/\lambda$ across $1$, making the process subcritical; the
control problem is to choose when to do so and for how long.

\begin{proposition}[Kendall's formula]\label{prop:bd_kendall}
\Cref{eq:bd_riccati} is Bernoulli in $v=1-q$, so $w=1/v$ linearises it:
$\dot w=-(\mu-\lambda)w-\lambda$ with $w(T)=1$. Integrating with the factor
$\e^{\rho}$, $\rho(t)=\int_0^t(\mu-\lambda)\,\dd s$,
\begin{equation}\label{eq:bd_kendall}
  w(0)=\e^{\rho(T)}+\lambda\!\int_0^T\!\e^{\rho(s)}\,\dd s,
  \qquad
  P(\emph{cure})=\Big(1-\frac{1}{w(0)}\Big)^{n_0} .
\end{equation}
\end{proposition}

\noindent This is the solution of \citet{kendall1948} for the time-inhomogeneous
linear birth--death process, recovered here as the linearisation of a control
problem's cost-to-go equation.

For constant rates $\rho(t)=(\mu-\lambda)t$ and \cref{eq:bd_kendall} collapses
to
\begin{equation}\label{eq:bd_constant}
  q(0)=1-\frac{\mu-\lambda}
        {\mu\,\e^{(\mu-\lambda)T}-\lambda}\;\;
  \xrightarrow[\;T\to\infty\;]{}\;
  \begin{cases}1, & \mu\ge\lambda,\\[2pt] \mu/\lambda, & \mu<\lambda,\end{cases}
\end{equation}
 which is the textbook result.

\Cref{eq:bd_constant} also fixes the scale of the problem. A drug strong enough
to make the process subcritical, $\mu>\lambda$, cures with probability one given
unlimited time. The control problem is non-trivial because $T$ is finite and the
dose is budgeted, so subcriticality can be maintained only for part of the
horizon, and the question is when.

\subsection{The optimal schedule for a budgeted dose}
\label{sec:bd-optimal}

Let $U(s)=\int_0^s u\,\dd\tau$ denote the cumulative dose, so that
$\rho(s)=(\delta-\lambda)s+k\,U(s)$.

\begin{proposition}[Front-loading is optimal]\label{prop:bd_front}
$w(0)$ in \cref{eq:bd_kendall} is increasing in $U(s)$ \emph{pointwise in $s$}.
Among controls with $0\le u\le1$ and $U(T)\le A$, the pointwise-largest
cumulative dose is $U(s)=\min(s,A)$. Therefore full dose until the budget is
exhausted maximises $P(\emph{cure})$ among all admissible schedules.
\end{proposition}

\begin{proof}
$\rho(s)$ is increasing in $U(s)$ for each $s$, and $w(0)$ in
\cref{eq:bd_kendall} is a sum of $\e^{\rho(T)}$ and a positive integral of
$\e^{\rho(s)}$, hence increasing in each $\rho(s)$ and so in each $U(s)$. Any
admissible $U$ is non-decreasing with $U(0)=0$, slope at most $1$ and
$U(T)\le A$, so $U(s)\le\min(s,A)$ for every $s$; and $\min(s,A)$ is itself
admissible. Finally $P(\text{cure})=(1-1/w(0))^{n_0}$ is increasing in $w(0)$.
\end{proof}

By \cref{prop:soc_product}(i) the restriction to open-loop schedules entails no loss here:
under a budget no feedback law on the count does better than
the front-loading of \cref{prop:bd_front}.

\subsection{A price per unit dose}
\label{sec:bd-price}

\Cref{prop:bd_front} is a statement about \emph{schedules}: by \cref{prop:soc_product}(i) the net benefit
factorises over clones, so observing the cell count would not improve on it.
The factorisation requires a
vanishing running cost, which the budget constraint provides. If instead the drug carries a price per unit dose, the optimum becomes a feedback control and observations matter.

Take the objective to be
\begin{equation}\label{eq:bd_priced}
  \Ben=\Prob(\text{cure})-\lambda_u\!\int_0^T\!u\,\dd t ,
\end{equation}
with $\Ben(n,t)$ its optimal value from $n$ cells at time $t$. The coefficient of
$u$ in \cref{eq:soc_bellman} is \cref{eq:soc_switching},
\begin{equation}\label{eq:bd_price_coef}
  \boxed{\;\sigma(n,t)=k\,n\,\big[\Ben(n-1,t)-\Ben(n,t)\big]\;-\;\lambda_u\;}
\end{equation}
that is, the rate at which the dose removes cells times the benefit of
removing one, minus the dose price. Under a cumulative-dose budget the same coefficient
carries the factor $n$ in \emph{both} of its terms, the second through the shadow
price of the budget, so its sign is the same at every $n$ and
\cref{prop:soc_product}(i) holds. A price, in contrast, does not scale with the
state, so the
sign of \cref{eq:bd_price_coef} depends on $n$, no product form solves
the Bellman equation, and the optimal control is a feedback law.

\begin{figure}[!htbp]
\centering
\includegraphics[width=\linewidth]{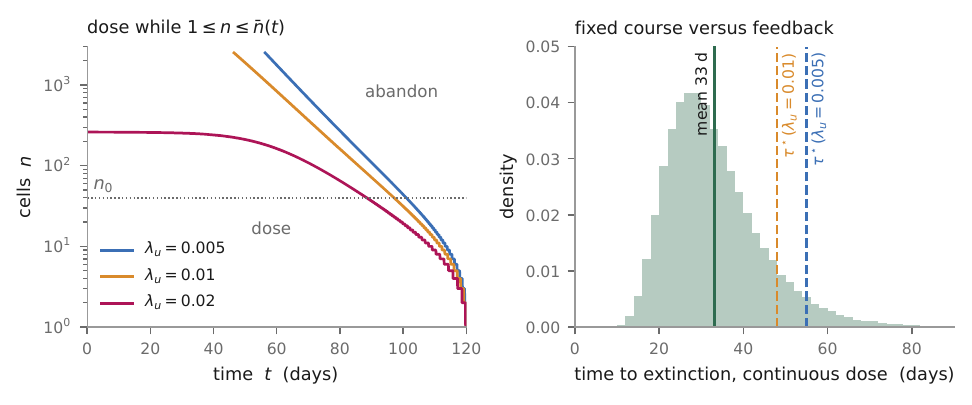}
\caption{\textbf{Optimal feedback policy with a price per unit dose.}
\emph{Left:} the region of the $(t,n)$ plane in which dose is given, at three
prices; the policy is \cref{eq:bd_price_policy}, and the futility boundary
$\bar n(t)$ descends as the horizon approaches. It is drawn only where it lies
within the lattice: at the two lower prices it stands above $2\times10^{3}$
cells for the first half of the horizon, so that early on it is optimal to
treat at any burden. \emph{Right:} the distribution
of the time to extinction from $n_0$ cells under continuous dose, against the
durations $\tau^\star$ that the best schedules fix in advance. The open-loop
schedule must cover a high percentile of that distribution, whereas the
feedback law stops, on average, at its mean.}
\label{fig:bd_price}
\end{figure}

\paragraph{The decision boundaries.} Solved on a
one-dimensional lattice in $n$, the optimal action is to give full dose while
\begin{equation}\label{eq:bd_price_policy}
  1\;\le\;n\;\le\;\bar n(t),
\end{equation}
and nothing otherwise (\cref{fig:bd_price}). The lower boundary corresponds to extinction
and the upper one to futility. The upper boundary descends as the horizon approaches (at
$\lambda_u=0.02$ from $n=261$ at the outset to $n=19$ at day $100$), because for a
population that cannot be cleared in the time left the drug is not cost-effective. At the
parameters of this section the futility boundary has no appreciable effect from
$n_0=40$: at each of the three prices of \cref{fig:bd_price}, the policy that
doses until extinction or until a fixed stopping day, whichever comes first,
recovers the optimal value to within $10^{-6}$. The gain reported below
therefore comes from the lower boundary.

\paragraph{Value of feedback.} At $\lambda_u=5\times10^{-3}$ the best open-loop schedule
commits $55$ days of drug and reaches $\Ben=0.68$ while the feedback law reaches
$0.83$. At $\lambda_u=10^{-2}$ the best open-loop schedule commits $48$ days and reaches
$\Ben=0.42$, against $0.67$ for the feedback law. At
$2\times10^{-2}$ the best open-loop
schedule gives no treatment at all, whereas the feedback law still reaches a significant benefit, $\Ben=0.34$, since it does not fix the duration of treatment in advance.

\paragraph{Origin of the gain.} The time to extinction from $40$ cells
under continuous dose has mean $33\,$d and median $31$, and a long right tail:
its ninetieth percentile is $48\,$d and its ninety-fifth is $55$
(\cref{fig:bd_price}). An open-loop schedule must fix its duration before the process runs, so it
must cover a high percentile of the extinction-time distribution for every
patient it treats, whereas a feedback law stops at extinction and so, on
average, at the mean. The difference between the mean and the percentile is
the value of observing the count, and it is large because the extinction of a
small population is a noisy event.

\subsection{Reading a survival curve}
\label{sec:bd-km}

\begin{figure}[!htbp]
\centering
\includegraphics[width=\linewidth]{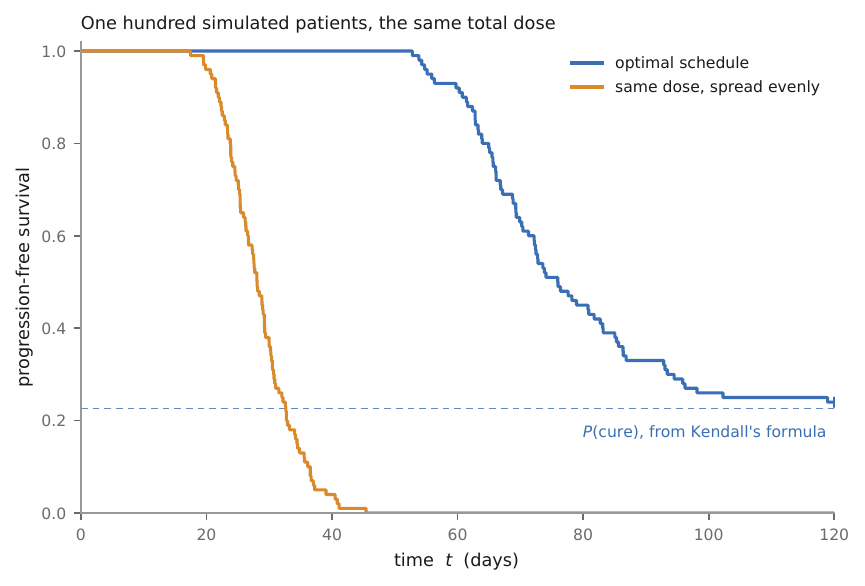}
\caption{Progression-free survival for one hundred simulated patients under two
schedules carrying the same total dose, with progression defined as the burden
reaching $4n_0$. Dashed: the cure probability from Kendall's formula
\cref{eq:bd_kendall}. The optimal schedule's curve plateaus at about $0.24$
against a predicted $0.23$, within the standard error of a plateau estimated
from one hundred patients. The uniform schedule cures nobody, and its curve
reaches zero by day $46$.}\label{fig:km}
\end{figure}

\Cref{fig:km} shows progression-free survival for one hundred patients simulated
under the optimal schedule and under the same-budget uniform one. Here, a patient is called progressed
at the first time the clone reaches four times the initial number of cells.

The \citet{kaplanmeier1958} estimator steps down only when a patient progresses, by
a factor $(r-1)/r$ with $r$ the number still at risk, so late steps are larger
than early ones and the staircase is an artefact of counting. Patients whose tumour went extinct can never progress and are
censored at $T$. The plateau is the \emph{cure
fraction}, estimating the analytic $q(0)^{n_0}$ of
\cref{eq:bd_kendall}. Being a product of conditional survivals, the estimator
accumulates variance along the curve: the plateau is estimated from whoever is
left, and with one hundred patients its standard error is several percentage
points, which sets the resolution at which any two plateaus in a trial of that
size can be compared.

One difference between the simulated plateau and the analytic cure probability
is systematic. The plateau estimates the probability of never reaching $4n_0$
before $T$, an event that strictly contains cure: a clone that stays below the
threshold for the whole horizon without dying out is counted in the plateau and
is not a cure. At the parameters used here the two
probabilities nearly coincide, which is why the simulated plateau lies close to
the analytic value in \cref{fig:km}; the residual gap is part sampling error and
part this systematic excess.

A clinician reads two features of \cref{fig:km}: the plateau height, which is
the fraction cured and does not change with further follow-up, and the initial
descent, which gives the failure rate among patients who will fail.
The uniform schedule's curve falls faster and ends lower, but a
schedule could do one without the other. Separating the two is the goal of cure models
\citep{othus2012cure}.

\begin{clinicbox}[title={Cure fraction and delayed progression}]
A treatment that lifts the plateau and a treatment that delays the descent offer
different benefits. A trial powered on median progression-free survival (PFS)
measures mostly the second. In this model the two
schedules of \cref{fig:km} deliver identical total drug, and one of them cures
nearly a quarter of patients while the other cures none, yet both would be
described as active.
The clinical trial literature has recognised, largely through the immunotherapy experience~\citep{larkin2019five}, that median PFS is a poor primary endpoint when the treatment effect is concentrated in a cure fraction rather than distributed as a uniform delay. Appropriate statistical tools to handle this, including cure models and restricted mean survival time, have been available for over a decade~\citep{othus2012cure, uno2014moving}. The problem is particularly relevant for checkpoint inhibitors, which do not shift the survival distribution uniformly but rescue a subset of patients completely, producing a bimodal outcome that standard survival analyses based on medians or proportional hazards cannot represent.
\end{clinicbox}

\subsection*{Relation to the literature}

The process treated here is among the oldest ones in mathematical population
dynamics. The pure-birth case is \citet{yule1925}; the time-inhomogeneous
solution used throughout is \citet{kendall1948}, and the general theory of
branching processes is set out by \citet{athreyaney1972}, with cell-biological
applications by \citet{kimmelaxelrod2002} and \citet{durrett2015branching}.
Extinction probabilities under therapy in this branching setting are developed
by \citet{michor2005}, \citet{komarovawodarz2005} and \citet{wodarzkomarova2005},
and extended to time-dependent rates and to mutation by \citet{foo2009} and
\citet{foomichor2014}; the cure probability as an explicit objective descends
from \citet{goldiecoldman1979} and \citet{goldie1982rationale}, whose
formulation \cref{sec:sr-stoch} takes up in the two-clone case. Simulation of a
chain whose rates vary with the control follows \citet{lewisshedler1979}, and
extinction in regimes where the linear approximation fails belongs to the
large-deviation methods of \citet{assafmeerson2017}, to which
\cref{sec:sr-stoch-limits} returns. On the statistical side the plateau is
estimated non-parametrically by \citet{kaplanmeier1958} and modelled explicitly
by the cure-model literature \citep{othus2012cure}.

%% file: sections/sr_stochastic.tex
\section{Two clones in the branching regime: an exact solution}
\label{sec:sr-stoch}

In this section we undertake the analysis of the two-clone population, sensitive and resistant, in the stochastic optimal control setting. The clinical analogy would be again that of a small mass just developing either as a metastatic seed or a small residual disease.

\subsection{The process}
\label{sec:sr-stoch-model}

The state is a pair of integers, $(s,r)\in\N^2$: the number of sensitive and of
resistant cells. Five events can occur, each at a rate proportional to the
number of cells that can produce it.

\begin{center}
\begin{tabular}{@{}llll@{}}
\toprule
event & transition & rate & effect of $u$\\
\midrule
sensitive division  & $(s,r)\to(s+1,r)$   & $\lambda\,s$   & none\\
sensitive death     & $(s,r)\to(s-1,r)$   & $\mu(u)\,s$    & raises it\\
conversion          & $(s,r)\to(s-1,r+1)$ & $\nu(u)\,s$    & raises it\\
resistant division  & $(s,r)\to(s,r+1)$   & $\lambda_R\,r$ & none\\
resistant death     & $(s,r)\to(s,r-1)$   & $\delta_R\,r$  & none\\
\bottomrule
\end{tabular}
\end{center}

\noindent with
\begin{equation}\label{eq:sr_nu}
  \mu(u)=\delta+k\,u,
  \qquad
  \nu(u)=\nu_0+\nu_1 u ,
\end{equation}
the second being the discrete counterpart of \cref{eq:sr_dynamics}'s
$\theta_0+\theta_1u$: $\nu_0$ is the spontaneous conversion rate and $\nu_1$
the part the drug induces. Equivalently, for any $f:\N^2\to\R$ the generator is
\begin{align}\label{eq:sr_generator}
  (\Lgen^u f)(s,r)
  &=\lambda s\,\big[f(s{+}1,r)-f\big]
   +\mu s\,\big[f(s{-}1,r)-f\big]
   +\nu s\,\big[f(s{-}1,r{+}1)-f\big]\notag\\
  &\quad+\lambda_R r\,\big[f(s,r{+}1)-f\big]
   +\delta_R r\,\big[f(s,r{-}1)-f\big] ,
\end{align}
and this is the operator that acts on the value function on the r.h.s. of \cref{eq:soc_bellman}.

We note three features. First, every rate is linear in the state; this
follows from the assumption that cells do not interact, makes the process a
branching process, and underlies every exact solution below.

Second, a conversion is a transfer and not a birth. The third row
removes a sensitive cell and creates a resistant one, matching the convention
of \cref{eq:sr_dynamics}, where the same term appears with opposite signs in
the two equations. The alternative (a mutation occurring at division, yielding
one sensitive and one resistant daughter, so that the transition is
$(s,r)\to(s,r+1)$) leaves \cref{eq:sr_stoch_riccati} below unchanged, because
either way a mutant forfeits the event $C$; the two differ only in
\cref{rem:sr_stoch_exact}, where the surviving sensitive line must also die out
and $\nu q_R$ is replaced by $\nu Q q_R$.

Third, the resistant clone does not act back on the sensitive one.
In \cref{sec:resistance} the two clones
were coupled through the shared $\alpha(N)$;
that competition is absent here.

Taking expectations in \cref{eq:sr_generator} with $f=s$ and $f=r$ closes,
because the rates are linear:
\begin{equation}\label{eq:sr_stoch_means}
  \frac{\dd\E[s]}{\dd t}=\big[\lambda-\mu(t)-\nu(u)\big]\E[s],
  \qquad
  \frac{\dd\E[r]}{\dd t}=\nu(u)\,\E[s]+\big[\lambda_R-\delta_R\big]\E[r],
\end{equation}
which is \cref{eq:sr_dynamics} in the linear regime where
$\alpha(N)\to\alpha_0=\lambda$: the mean of this section's process obeys
\cref{sec:resistance}'s model.

Parameters are inherited from \cref{sec:bd}: $\lambda=0.10$\,d$^{-1}$,
$\delta=0.01$\,d$^{-1}$, $k=0.20$\,d$^{-1}$, $T=120$ days, $s_0=40$ and $A=24$
drug-days, with $\nu_0=10^{-3}$\,d$^{-1}$, $\lambda_R=\lambda$,
$\delta_R=\delta$ and $r_0=0$. The induced rate $\nu_1$ is left free in
\cref{sec:sr-stoch-optimal} and set to the reference value
$\nu_1=5\times10^{-3}$\,d$^{-1}$ in \cref{sec:sr-stoch-price}. The spontaneous
rate $\nu_0$ is $10^{4}$ times the $\theta_0$ of \cref{sec:resistance}; it is
taken this large so that conversion affects the cure probability of a population
of tens of cells. With the budget given as a single bolus from $t=0$ and
$\nu_1=0$, $P(\text{cure})$ is $0.17$ at $\nu_0=10^{-3}$\,d$^{-1}$ and $0.23$
at $\nu_0=10^{-7}$\,d$^{-1}$, the latter indistinguishable from its value
without conversion. The choice $\lambda_R=\lambda$, $\delta_R=\delta$ gives the
resistant clone no fitness cost. A fitness cost plays an important role in
\cref{sec:resistance} but here, by the third feature above, is nearly
immaterial.

\subsection{A Riccati equation with a killing term}
\label{sec:sr-stoch-riccati}

Consider first the conservative event
\begin{equation}\label{eq:sr_event}
  C=\{\text{the sensitive line is extinct by }T\ \text{\emph{and} produced no
      resistant cell}\},
\end{equation}
and let $Q(t)=P(C\mid\text{one sensitive cell alive at }t)$. The cell may now
also mutate, which forfeits $C$. Conditioning on the first
event as in \cref{sec:bd-riccati} then gives
\begin{equation}\label{eq:sr_stoch_riccati}
  \boxed{\;-\dot Q=\lambda Q^{2}-\big(\lambda+\mu(t)+\nu\big)Q+\mu(t),
  \qquad Q(T)=0 .\;}
\end{equation}
The mutation rate has entered as a \emph{killing} term and $Q$ is a Feynman--Kac expectation. As before $P(\text{cure})=Q(0)^{s_0}$.

\begin{proposition}[The two-clone problem is a linear second-order equation]
\label{prop:sr_stoch_linear}
With $Q=1+\dot y/(\lambda y)$, \cref{eq:sr_stoch_riccati} becomes
\begin{equation}\label{eq:sr_stoch_secondorder}
  \boxed{\;\ddot y-\big(\mu(t)+\nu-\lambda\big)\dot y-\lambda\nu\,y=0,\;}
  \qquad y(T)=1,\quad \dot y(T)=-\lambda.
\end{equation}
Wherever $u$ is constant this is
a constant-coefficient equation with roots
\begin{equation}\label{eq:sr_stoch_roots}
  r_\pm=\tfrac12\Big[(\mu+\nu-\lambda)\pm\sqrt{(\mu+\nu-\lambda)^2+4\lambda\nu}\Big],
\end{equation}
always real and of opposite sign, since $r_+r_-=-\lambda\nu<0$. A
piecewise-constant schedule therefore has a closed-form cure probability.
\end{proposition}

\begin{proof}
Differentiating $v=-\dot y/(\lambda y)$ gives $\dot v=-\ddot y/(\lambda y)+\dot
y^{2}/(\lambda y^{2})$, while $\lambda v^{2}=\dot y^{2}/(\lambda y^{2})$; the
two square terms cancel in $\dot v-\lambda v^{2}=-\ddot y/(\lambda y)$.
Substituting into
\cref{eq:sr_stoch_riccati} and multiplying by $-\lambda y$ gives
\cref{eq:sr_stoch_secondorder}. The terminal data follow from $v(T)=1$, which
fixes $\dot y(T)/y(T)=-\lambda$; the normalisation of $y$ is free because only
the ratio enters.
\end{proof}

With a second clone the linearised problem thus becomes a second-order linear
equation, where \cref{sec:bd} had a first-order one and Kendall's formula.

\begin{remark}[Making the event exact]\label{rem:sr_stoch_exact}
$C$ is conservative, as it counts a resistant cell as fatal even when its own line
could have died out just by spontaneous death. Replacing the $0$ that a mutation contributes by
$q_R(t)$, the probability that a resistant line born at $t$ is extinct by $T$,
makes the event exactly ``both clones extinct'':
\begin{equation}\label{eq:sr_stoch_exactricc}
  -\dot Q=\lambda Q^{2}-\big(\lambda+\mu+\nu\big)Q+\mu+\nu\,q_R(t),
\end{equation}
where $q_R$ now acts as a forcing term and is subject to an independent Riccati equation of the form of \cref{prop:bd_kendall} applied to the untreated resistant
process, so that one Riccati equation drives another. \Cref{eq:sr_stoch_exactricc} linearises
the same way, with an inhomogeneous term. The correction is modest at these
parameters because $q_R(0)=\delta_R/\lambda_R=0.1$, i.e.\ a mutant's line dies out
unaided about one time in ten.
\end{remark}

\begin{remark}[A reversible tolerant state has no closed form]\label{rem:persist_closed}
\Cref{sec:sr-persist}'s tolerant compartment can be carried into this regime,
with $P$ untouched by the drug, cycling at $\eps_P\lambda$, dying at a rate
$\delta_P$ (equal to $\delta$ in \cref{eq:persist_dynamics}), entered at
$\varphi(u)$ and left at $\omega(u)$ from \cref{eq:persist_dynamics}. A sensitive
cell converts to resistance at the spontaneous rate $\nu_0$ and a tolerant cell
at the rate $\psi$, and either conversion forfeits the event $C$. Conditioning on the
first event as above gives a \emph{pair},
\begin{equation}\label{eq:persist_riccati}
  \boxed{\;
  \begin{aligned}
    -\dot Q_S &= \lambda Q_S^2
      -\big(\lambda+\mu+\varphi+\nu_0\big)Q_S+\mu+\varphi\,Q_P,\\
    -\dot Q_P &= \eps_P\lambda\,Q_P^2
      -\big(\eps_P\lambda+\delta_P+\omega+\psi\big)Q_P+\delta_P+\omega\,Q_S,
  \end{aligned}\;}
\end{equation}
with $Q_S(T)=Q_P(T)=0$ and $P(\text{cure})=Q_S(0)^{s_0}Q_P(0)^{p_0}$. The pair
does not reduce to one linear equation.
\end{remark}

\begin{remark}[Goldie--Coldman and Luria--Delbr\"uck]\label{rem:sr_stoch_gc}
The event $C$ of \cref{eq:sr_event} is the one \citet{goldiecoldman1979} built
their argument on: a tumour is curable only if no resistant clone has arisen,
and the probability of that decays with the number of cell divisions the tumour
has undergone. Their conclusion was to treat early, treat hard, and alternate
non-cross-resistant regimens. The first two follow from
\cref{prop:sr_stoch_front} below, under a criterion on the induced rate
$\nu_1$ that their argument does not state. The present formulation also gives the time-dependent version, which their argument lacked. The same event is the zero class of the
\citet{luriadelbruck1943} distribution, whose fluctuation test was designed to exclude or confirm the presence of $\nu_1$.
\end{remark}

The expected number of mutants produced is
$\nu\int_0^T\E[s(t)]\,\dd t$, a functional of the mean trajectory alone. Its
terminal value $\E[s(T)]$ is fixed by the cumulative dose through
\cref{eq:soc_mean}, and the integral responds to the schedule only through the
shape of that trajectory. The probability that no mutant is produced is
$\E[\e^{-\nu\int s\,\dd t}]$, which depends on the full distribution of the
integrated sensitive burden, not only its mean; two schedules can
agree on the first quantity and differ in the second by many orders of
magnitude. Goldie and Coldman's argument concerns the second quantity.

\subsection{The optimal schedule under induced resistance and a dose budget}
\label{sec:sr-stoch-optimal}

In this section we identify the conditions under which front-loading, an open-loop control strategy, is optimal in presence of induced resistance, mirroring the discussion in \cref{sec:bd-optimal}.

\begin{proposition}[Front-loading under induced resistance]
\label{prop:sr_stoch_front}
Let $\sigma(t)=\p Q(0)/\p u(t)$ and write $Q^\star=k/(k+\nu_1)$. Then
\begin{equation}\label{eq:sr_stoch_switch}
  \boxed{\;\sigma(t)=\Phi(t)\big[k-(k+\nu_1)Q(t)\big],\qquad
  \Phi(t)=\exp\Big[-\!\int_0^{t}\!\big(\lambda+\mu+\nu-2\lambda Q\big)\dd s\Big]>0,\;}
\end{equation}
and, with the dose cancelling from the bracket,
\begin{equation}\label{eq:sr_stoch_switchdot}
  \boxed{\;\dot\sigma(t)=\Phi(t)\Big[\nu_1\delta-k\nu_0-\lambda\nu_1Q^\star
  -\lambda(k+\nu_1)\big(Q(t)-Q^\star\big)^{2}\Big].\;}
\end{equation}
If
\begin{equation}\label{eq:sr_stoch_criterion}
  \nu_1\delta\;\le\;k\nu_0+\lambda\nu_1Q^\star ,
\end{equation}
then $\sigma$ is strictly decreasing and strictly positive on $[0,T]$, and
among all measurable controls with $0\le u\le1$ and $U(T)\le A$ the cure
probability is maximised by full dose until the budget is exhausted. No
singular arc occurs.
\end{proposition}

\begin{proof}
Write \cref{eq:sr_stoch_riccati} as $\dot Q=g(Q,t)$ with $g=-\lambda
Q^{2}+(\lambda+\mu+\nu)Q-\mu$, integrated backward from $Q(T)=0$. A needle at
$t$ displaces $Q(t)$ by $-g_u\,\dd t$, and the linearisation of the backward
flow carries that displacement to the origin with the scalar transition factor
of \cref{eq:variational}, $\Phi(t)=\exp[-\int_0^{t}g_Q]$, so
$\sigma=-\Phi\,g_u$; since $g_u=(k+\nu_1)Q-k$ this is
\cref{eq:sr_stoch_switch}. Differentiating,
$\dot\sigma=\Phi\big[-g_Q\big(k-(k+\nu_1)Q\big)-(k+\nu_1)g\big]$ with
$g_Q=\lambda+\mu+\nu-2\lambda Q$; the quadratic and linear terms collect to
$-\lambda(k+\nu_1)Q^{2}+2\lambda kQ$ and the constant to
$\nu_1\mu-k(\lambda+\nu)$, in which $\mu=\delta+ku$ and $\nu=\nu_0+\nu_1u$
cancel the two terms in $ku$ and leave $\nu_1\delta-k\nu_0-\lambda k$.
Completing the square about $Q^\star$, and using $k(1-Q^\star)=\nu_1Q^\star$,
gives
\cref{eq:sr_stoch_switchdot}.

The bracket attains its maximum, $\nu_1\delta-k\nu_0-\lambda\nu_1Q^\star$, at
$Q=Q^\star$, so when \cref{eq:sr_stoch_criterion} holds strictly the bracket is
negative for every $Q$. When it holds with equality the bracket vanishes at
$Q=Q^\star$ only, and $Q$ never takes that value on $[0,T]$: the coefficient of
$u$ in $g(Q^\star,t)$ is $(k+\nu_1)Q^\star-k=0$ and the remaining terms equal
$[\lambda\nu_1Q^\star+k\nu_0-\nu_1\delta]/(k+\nu_1)=0$, so $Q^\star$ is an
equilibrium of the flow, which the solution started from $Q(T)=0<Q^\star$
cannot reach in finite time. In either case the bracket, being independent of
$u$, is negative along every admissible trajectory, and $\sigma$ is strictly
decreasing. At the
horizon $Q(T)=0$ gives $\sigma(T)=k\Phi(T)>0$, so $\sigma>0$ throughout. Here
$\sigma$ is the switching function of \cref{eq:soc_switching} evaluated on the
single-clone problem, so the sign convention of \cref{sec:soc-costate}
applies and dose is given where $\sigma$ exceeds the price of the budget.
A strictly monotone $\sigma$ meets that level once and cannot vanish on an interval, so every extremal is bang--bang with a single
switch, from full dose to none, at the time the budget is spent. That extremal
is unique and therefore optimal, and $P(\text{cure})=Q(0)^{s_0}$ is increasing
in $Q(0)$.
\end{proof}

$Q^\star$ is the
probability that a drug-caused event is a death rather than a conversion (the
drug's kill fraction), and \cref{eq:sr_stoch_switch} states that dose is
beneficial as long as the line's chance of dying out lies below it.

\begin{remark}[Late dosing when the criterion fails]

\label{rem:sr_stoch_reverse}
\Cref{eq:sr_stoch_criterion} is sufficient and not necessary.
Because $Q$ falls with $t$, the region in which
\cref{eq:sr_stoch_switch} is negative is an initial interval: where the criterion
fails, early dose converts more cells than it kills and the budget is better used
late. At $\lambda=0.02\,$d$^{-1}$ and $\nu_1=0.5\,$d$^{-1}$, the other
parameters unchanged, the optimum is nothing for $114\,$d and then full dose
for six of the twenty-four days available, with a cure probability some six
orders of magnitude above the front-loaded schedule and twenty times that of no
therapy at all, so that front-loading is then worse than
withholding treatment. The size of that gain also reflects the fixed horizon of
$C$, extinction being required by $T$.
\end{remark}

\subsection{Dose cost and feedback on composition}
\label{sec:sr-stoch-price}

When the drug is priced, the objective becomes
\cref{eq:bd_priced},
\begin{equation}\label{eq:sr_priced}
  \Ben=\Prob(\text{cure})-\lambda_u\!\int_0^T\!u\,\dd t ,
\end{equation}
The coefficient of $u$ in \cref{eq:soc_bellman} now carries two terms from the
drug,
\begin{equation}\label{eq:sr_price_coef}
  \boxed{\;\sigma(s,t)=s\Big\{k\big[\Ben(s-1,t)-\Ben(s,t)\big]
        \;-\;\nu_1\,\Ben(s,t)\Big\}\;-\;\lambda_u,\;}
\end{equation}
the rate at which dose removes a sensitive cell times the value of removing one,
less the rate at which dose converts one times the value of the whole prospect,
minus the cost of the dose. The brace carries the factor $s$ and the
price does not, so the sign of \cref{eq:sr_price_coef} depends on the state and
no product form solves the Bellman equation.

The problem is nonetheless one-dimensional. Under the event $C$ of
\cref{eq:sr_event} a conversion forfeits the objective outright, so the
continuation value from any state with $r\ge1$ is zero, so with a per-unit dose
cost the optimal control there is $u=0$. The action therefore depends on $s$
alone, with $\nu(u)$ entering as the
killing term of \cref{eq:sr_stoch_riccati}.

\begin{figure}[!htbp]
\centering
\includegraphics[width=\linewidth]{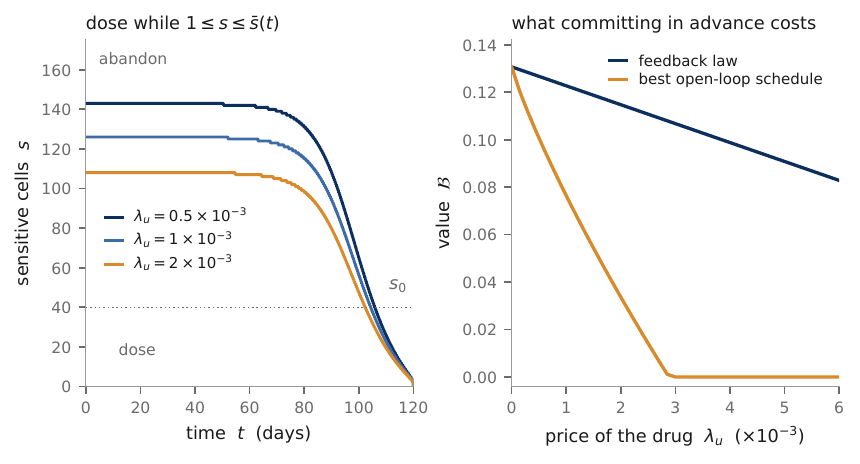}
\caption{\textbf{Optimal feedback law and best open-loop schedule with a dose cost.} \emph{Left:} the futility boundary $\bar s(t)$ which separates the region where dose is given from the one where it is not, at three drug prices $\lambda_u$.
\emph{Right:} value against the price. The best open-loop strategy gives no drug above $\lambda_u \approx 2.9\times10^{-3}$, while the optimal feedback law always doses, because it doses only in the states where dosing is beneficial.}
\label{fig:sr_price}
\end{figure}

\paragraph{The policy and its value.}
\Cref{fig:sr_price} shows the optimal control obtained from the solution of the Bellman equation \eqref{eq:soc_bellman}. The optimal action is to give full
dose while
\begin{equation}\label{eq:sr_price_policy}
  1\;\le\;s\;\le\;\bar s(t)
  \qquad\text{and no resistant cell has appeared,}
\end{equation}
and nothing otherwise. At $s=0$ the sensitive line is already extinct. Above
$\bar s(t)$ the line is too large to be extinguished by $T$ with appreciable
probability, so the gain in cure probability that a dose brings is smaller than
its cost $\lambda_u$, and dosing is futile.

At the reference induction rate
$\nu_1=5\times10^{-3}$\,d$^{-1}$ and $\lambda_u=10^{-3}$ the futility boundary
$\bar s(t)$ descends from $126$ cells at the outset to $56$ at day $100$, remaining
above the initial count $s_0=40$ over that interval.

The right panel compares the optimal feedback controller with the best open-loop one.
For all prices the feedback law has a larger benefit. As $\lambda_u$ rises
through $2.9\times10^{-3}$ the course of the best open-loop control falls
discontinuously from $37$ days to none, whereas the value of the feedback law decreases smoothly.

\begin{remark}[Observations required by the feedback law]\label{rem:sr_price_observe}
The feedback law of \cref{sec:bd-price} requires the burden; \cref{eq:sr_price_policy}
also requires knowing whether any resistant cell exists, which is a question
about \emph{composition}. The gain is largest in states holding tens of cells,
where the second clause requires a single cell of one type to be distinguished
from cells of another, which is far from what is achievable in practice.
Part~\ref{part:po} examines the value of a measurement of the hidden composition
and the optimal policy when none is available.
\end{remark}


\begin{physicsbox}[title={Containment and cure}]
Containment relies on competition between cells and is relevant when $N\sim K$,
whereas cure relies on extinction and is attainable only when $n$ is of order
the number of cells that chance can remove. No single schedule serves both
aims, and choosing between them amounts to deciding which regime the patient is in.
\end{physicsbox}

\begin{clinicbox}[title={Minimal residual disease}]
The regime discussed in this Part applies wherever treatment is given because
the burden is presumed small: minimal residual disease (MRD) after induction,
adjuvant therapy after resection, and the founding population of a metastasis.
In the adjuvant case the population may not exist at all, and whether to treat
is itself the decision. In stage II colon cancer, guiding that decision by
post-surgical circulating tumour DNA (ctDNA) rather than by clinicopathological
features reduced the use of adjuvant chemotherapy from 28\% to 15\% of patients
without compromising recurrence-free survival~\citep{tie2022circulating}.

\smallskip
Residual disease after induction and residual disease after surgery start the
model from different initial conditions. Residual
disease after induction or neoadjuvant chemotherapy has been selected by the
drug, so its composition depends on the treatment it survived, whereas residual
disease after surgery in a systemically untreated patient is drug-naive. A
controller therefore starts from different priors over the sensitive and
resistant fractions in the two cases.

\smallskip
In neither case is the count observed. In multiple myeloma, minimal residual
disease is called negative at a sensitivity of at least one clonal cell in
$10^5$ nucleated cells, and sequencing can reach
$10^{-6}$~\citep{kumar2016imwg}. With of order $10^{12}$ nucleated cells in the
marrow, a negative call is still consistent with $10^6$--$10^7$ surviving
tumour cells. In solid tumours the sensitivity of ctDNA assays is limited by
the number of tumour genomes present in the plasma sample rather than by
sequencing depth~\citep{moding2021}. Neither assay resolves what the feedback
law of \cref{sec:sr-stoch-price} requires, namely the number of surviving cells
and their split between sensitive and resistant.

\smallskip
The decision that remains is how long to treat. A duration fixed by protocol is
an open-loop control, whose cost is computed in \cref{sec:bd-price}: a duration
long enough to cover most of the extinction-time distribution treats most
patients beyond the time at which they are cured, and a shorter one stops some
of them too early, whereas a controller that observed the process would stop
each patient close to their own extinction time. MRD-adapted duration closes
part of this gap using a coarse, thresholded and intermittent reading of the
hidden state. In FLAIR~\citep{munir2024flair}, ibrutinib--venetoclax
(inhibitors of BTK and BCL-2, respectively) was continued for twice the time
taken to reach undetectable MRD, so treatment continues well beyond the first
negative assay. The gap computed above is the value of an exact observation and
therefore an upper bound on what such designs can achieve;
Part~\ref{part:po} examines how much of it remains when observation is
imperfect.
\end{clinicbox}

\subsection{Limitations}
\label{sec:sr-stoch-limits}

The exact solutions rest on linearity, and linearity is the assumption that
$n\ll K$ throughout. A trajectory that starts small and is not cured leaves
that regime, and \cref{fig:km}'s later time points are formally outside it; the
cure probability itself is unaffected, being determined early, but the progression
times are not to be read quantitatively.

Between the two regimes lies a range that neither approximation of this review
covers: a burden neither close to the carrying capacity, where
\cref{sec:resistance}'s deterministic competition is accurate, nor small enough
for the branching limit used here, where the nonlinearity in $\alpha(N)$ may be
dropped. Methods for this range exist, although we do not use them here. Typical trajectories are described by a diffusion approximation obtained
from the system-size expansion of the master equation
\citep{vankampen2007,gardiner2009}, whose leading order is the deterministic law
of \citet{kurtz1970,kurtz1971} and whose next order is a Gaussian fluctuation
about it. The expansion describes typical fluctuations accurately but not
extinction, because extinction from a stable state is a large-deviation event
whose probability is not given by a Gaussian correction. For the extinction event itself the appropriate
machinery is the WKB treatment of the master equation and the optimal-path
formulation that accompanies it
\citep{dykman1994,kessler2007,assafmeerson2017}, together with the
persistence-time and quasi-stationary results collected by
\citet{ovaskainen2010}. \\

Another limitation, already mentioned, is that calculations are carried out in the simplest and most conservative case, in which a resistant clone never arises, whereas the stochastic description also allows the birth and subsequent extinction of a resistant clone to be considered. This can be included by solving one more Riccati equation, with an additional inhomogeneous term.

\subsection{Relation to the literature}

The object of this section is a two-type branching process with mutation, the
standard stochastic model of drug resistance in a growing cell population.
\citet{luriadelbruck1943} supplies its zero class and
\citet{goldiecoldman1979,goldie1982rationale} the oncological argument, extended
to explicit scheduling and to alternating regimens by
\citet{coldmanmurray2000}; the general theory of multitype branching is in
\citet{athreyaney1972} and
\citet{kimmelaxelrod2002}, with cancer applications collected by
\citet{durrett2015branching}. Resistance and extinction probabilities under
time-dependent therapy in this class are computed by
\citet{komarovawodarz2005},
\citet{wodarzkomarova2005} and \citet{michor2005}, and for explicitly
time-varying rates by \citet{foo2009} and \citet{foomichor2014}, whose results
the closed form of \cref{prop:sr_stoch_linear} specialises;
\citet{sharma2010}'s reversible tolerant state, which a single irreversible
conversion omits, is restored in \cref{rem:persist_closed}, and the
optimal-control literature on that state, surveyed in \cref{sec:sr-literature},
minimises a functional of the population in every case
\citep{greene2020details,gunnarsson2025optimal,gevertz2025understanding,%
corigliano2025optimal,cassidy2021role}, whereas the pair
\cref{eq:persist_riccati} gives the probability of extinction, which is not a
functional of the population. Optimal control of
resistance in related models is treated by \citet{ledzewicz2006resistance} and
\citet{swierniak2003optimal}, in each case for objectives that are functionals
of the mean, whereas the objective here is a probability and belongs to the
stochastic-control framework of \citet{bellman1957}, \citet{oksendal2003} and
\citet{flemingsoner2006}.

%% file: sections/twodrug.tex
\section{Two drugs and two resistance mutations}
\label{sec:twodrug}

In this section we consider two agents and the possibility that a double mutant arises which is resistant to both.
We ask what the optimal pair of controls is when they jointly determine the patient's tolerance. This section completes our review of the Goldie--Coldman argument~\citep{goldiecoldman1979,goldie1982rationale} and of its extension to drugs with unequal potency~\citep{day1986}.

\subsection{The model}
\label{sec:td-setup}

We consider two agents, $A$ and $B$, with no cross-resistance: a cell resistant to one is
fully sensitive to the other. Splitting the population by resistance genotype
gives four types,
\begin{equation}\label{eq:td_types}
  S,\qquad R_A,\qquad R_B,\qquad R_{AB},
\end{equation}
sensitive to both, resistant to $A$ alone, to $B$ alone, and to both. Each
divides at $\lambda$ and dies at $\delta$; agent $A$ adds $k_Au_A$ to the death
rate of every type it reaches, which is $S$ and $R_B$, and agent $B$ adds
$k_Bu_B$ to that of $S$ and $R_A$. Nothing affects $R_{AB}$. Resistance is
acquired along the two paths
\begin{equation}\label{eq:td_lattice}
  S\xrightarrow{\ \theta_A\ }R_A\xrightarrow{\ \theta_B\ }R_{AB},
  \qquad
  S\xrightarrow{\ \theta_B\ }R_B\xrightarrow{\ \theta_A\ }R_{AB},
\end{equation}
with no reversion, and each rate is raised by the agent whose action it escapes,
\begin{equation}\label{eq:td_induction}
  \boxed{\;\theta_A(u_A)=\theta_{A0}+\theta_{A1}u_A,
  \qquad
  \theta_B(u_B)=\theta_{B0}+\theta_{B1}u_B.\;}
\end{equation}
This is \cref{sec:sr-stoch}'s induced resistance carried over. Although the
transitions are called mutations below, the induced component is meant to
represent the phenotypic, chromatin-mediated tolerance of \citet{sharma2010},
which is faster than mutation.

The rates are linear in the counts throughout, so the process is a multitype branching process.

\paragraph{When is this model relevant?} It is close to a description of a targeted doublet. A kinase
inhibitor is escaped by mutations at its own binding site, so ``resistant to
$A$'' and ``resistant to $B$'' are distinct genotypes with distinct rates.
An example could be the emergence of double mutations on the gene \textit{BCR-ABL} in chronic myeloid leukaemia, targeted with specific drugs (for example imatinib and dasatinib)~\citep{michor2005,bozic2013evolutionary}. Since a doublet may be given together or in sequence, it is meaningful to ask what optimal control prescribes.

\paragraph{Shared dose budget.} If the toxicities do not overlap, each agent has its own budget and both are given at once. The scheduling question arises when the
agents share one cumulative-dose
budget,
\begin{equation}\label{eq:td_budget}
  u_A,u_B\ge0,\qquad u_A+u_B\le1,\qquad
  \int_0^T\!\big(u_A+u_B\big)\,\dd t\;\le\;\mathcal A .
\end{equation}
Parameters are inherited from \cref{sec:sr-stoch}: $\lambda=0.10$\,d$^{-1}$,
$\delta=0.01$\,d$^{-1}$, potencies with geometric mean $0.20$\,d$^{-1}$,
$T=120$ days, $n_S(0)=40$ with the other three types absent, spontaneous rates
with geometric mean $10^{-3}$\,d$^{-1}$, and $\mathcal A=60$ drug-days.

\subsection{The exact cure probability and the Goldie--Coldman estimate}
\label{sec:td-exact}

Let $z_h(t)$ be the probability that the clone initiated by one type-$h$ cell at
time $t$ is extinct by $T$. Distinct cells found independent clones and the
event holds for the population exactly when it holds for every founding clone,
so \cref{prop:soc_product} applies with four types in place of one:
\begin{equation}\label{eq:td_product}
  \Prob(\text{cure})\;=\;\prod_{h}z_h(0)^{\,n_h(0)} ,
\end{equation}
and under the budget of \cref{eq:td_budget} (a cumulative constraint with no
running cost) the optimum is an open-loop schedule, requiring no feedback
on the state.
The four probabilities obey one backward cascade of equations
\begin{equation}\label{eq:td_cascade}
  \boxed{\;
  \dot z_h=-\Big[\lambda z_h^{2}-\big(\lambda+\mu_h+\Theta_h\big)z_h+\mu_h
  +\sum_{h'}\theta_{hh'}(u)\,z_{h'}\Big],\qquad z_h(T)=0,\;}
\end{equation}
with $\mu_S=\delta+k_Au_A+k_Bu_B$, $\mu_{R_A}=\delta+k_Bu_B$,
$\mu_{R_B}=\delta+k_Au_A$, $\mu_{R_{AB}}=\delta$; with $\Theta_h$ the total
mutation rate out of $h$; and with the sources
$\theta_A(u_A)z_{R_A}+\theta_B(u_B)z_{R_B}$ for $S$, $\theta_B(u_B)z_{R_{AB}}$
for $R_A$, $\theta_A(u_A)z_{R_{AB}}$ for $R_B$, and none for $R_{AB}$. The
system is solved from the bottom up:
$z_{R_{AB}}$ is Kendall's formula with no control in it, each singly resistant
type follows a Riccati equation in one control driven by $z_{R_{AB}}$, and $z_S$ obeys a
Riccati equation in both controls driven by the two. Setting
$k_B=\theta_{B0}=\theta_{B1}=0$ reduces the problem to \cref{sec:sr-stoch}'s
two clones.

\paragraph{The Goldie--Coldman event.} \Cref{eq:td_cascade} also
contains the quantity \citet{goldiecoldman1979} estimated. The event they
considered is \emph{avoidance}, the absence of any doubly resistant cell in the
growing, untreated tumour. It obeys the same equations with the control switched
off, the doubly resistant type absorbing, and the terminal
condition $z_h=1$ at the end of growth in place of $z_h=0$ at the horizon.

\begin{figure}[!htbp]
\centering
\includegraphics[width=\linewidth]{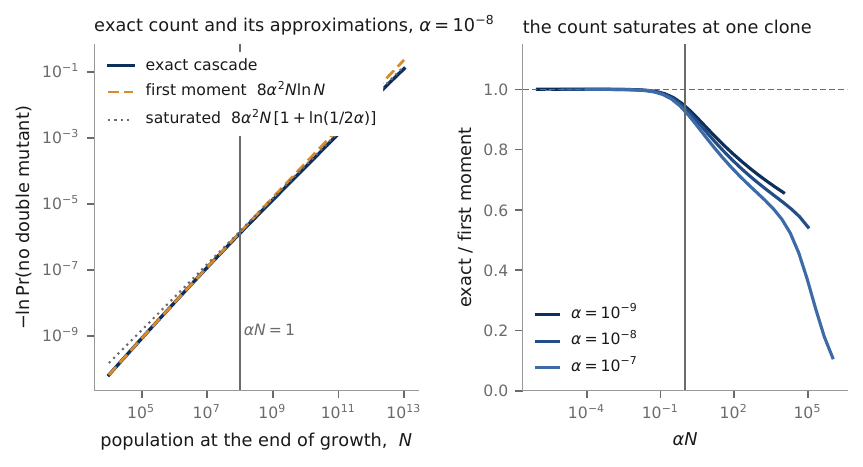}
\caption{\textbf{Exact and first-moment estimates of the probability of a double
mutant.} \emph{Left:} the exact avoidance equations against
\cref{eq:td_expansion} and against the saturated form \cref{eq:td_saturated}, at
$\alpha=10^{-8}$. \emph{Right:} the ratio of the exact exponent to the first
moment, against $\alpha N$, at three mutation rates. The curves collapse on
$\alpha N$ and leave unity where the first singly resistant clone becomes large
enough to be certain to produce a double mutant. The classical estimate overstates
the probability of a double mutant.}
\label{fig:td-gc}
\end{figure}

\begin{remark}[The double-mutant scaling]
\label{rem:td_firstmoment}
Expanding the avoidance cascade about $z=1$ for a pure-birth growth from one
cell to mean size $N$ gives the following result:
\begin{equation}\label{eq:td_expansion}
 -\ln\Prob[\text{no double mutant}]
  \approx n_S(0)\,\varepsilon_S(0)
  = \frac{2\theta_A\theta_B}{\lambda^2}\,n_S(0)
    \Big[N\ln N-N+1\Big].
\end{equation}
\emph{Sketch of the proof.} Put $u\equiv0$ and $\mu_h=0$ in \cref{eq:td_cascade}, let
$\varepsilon_h=1-z_h$ be the probability that the clone founded by one
type-$h$ cell \emph{does} carry a doubly resistant descendant by the end of
growth, and let $\tau$ be the time still to run, so $\varepsilon_h(0)=0$. The
quadratic term contributes $\lambda(1-2\varepsilon_h)$ and the linear one
$-(\lambda+\Theta_h)(1-\varepsilon_h)$, while $\sum_{h'}\theta_{hh'}=\Theta_h$
makes the zeroth order cancel identically, leaving
$\dd\varepsilon_h/\dd\tau=\lambda\varepsilon_h+\sum_{h'}\theta_{hh'}
\varepsilon_{h'}$ up to a term $-\Theta_h\varepsilon_h$ smaller by
$O(\theta/\lambda)$. Neglecting that term and the quadratic term
$\lambda\varepsilon_h^{2}$, the two approximations made, reduces the probability
to a first moment.

The cascade is triangular, so it solves from the bottom. The doubly resistant
type is absorbing, $\varepsilon_{R_{AB}}\equiv1$, so
$\dd\varepsilon_{R_A}/\dd\tau=\lambda\varepsilon_{R_A}+\theta_B$ and
$\varepsilon_{R_A}(\tau)=(\theta_B/\lambda)(\e^{\lambda\tau}-1)
=\theta_B\!\int_0^{\tau}\!\e^{\lambda s}\dd s$, which is the mean number of
second hits a clone of that age delivers; $\varepsilon_{R_B}$ is the same with
$\theta_A$. The two routes drive $S$ symmetrically,
$\dd\varepsilon_S/\dd\tau=\lambda\varepsilon_S
+(2\theta_A\theta_B/\lambda)(\e^{\lambda\tau}-1)$, and the integrating factor
$\e^{-\lambda\tau}$ with $\varepsilon_S(0)=0$ gives
$\varepsilon_S=(2\theta_A\theta_B/\lambda^{2})\,
[\lambda\tau\e^{\lambda\tau}-\e^{\lambda\tau}+1]$. Writing $N=\e^{\lambda\tau}$
for the mean size the clone reaches, $\lambda\tau=\ln N$ and the bracket is
$N\ln N-N+1$. The factor $N$ reflects the final size of a singly resistant
clone, and $\ln N$ the integration over its founding time.

The $n_S(0)$ founding cells are independent, so $\Prob=z_S(0)^{n_S(0)}$ by
\cref{eq:td_product} and $-\ln\Prob=-n_S(0)\ln[1-\varepsilon_S(0)]
\simeq n_S(0)\,\varepsilon_S(0)$ while $\varepsilon_S\ll1$. Combining the above gives
\cref{eq:td_expansion}.

With one founding
cell and $\theta_A=\theta_B=2\lambda\alpha$ (division at rate $\lambda$, two
daughters, probability $\alpha$ each) the prefactor is $8\alpha^{2}$.

The leading term can be understood as follows. Take $\theta_A=\theta_B=\theta$. A cell divides at
$\lambda$ and mutates at $\theta$ along each edge, so carrying the population
from $j$ to $j+\dd j$ requires $\dd j$ divisions and founds $(\theta/\lambda)\dd j$
clones of each singly resistant type. A clone founded at $j$ grows as the
tumour does and so reaches $N/j$ cells by the time the tumour reaches $N$, in
$N/j-1$ divisions, each producing a double mutant with probability
$\theta/\lambda$ along the edge the clone has not yet taken. Summing over
foundings and doubling for the two routes one gets
$2\int_1^N(\theta/\lambda)\,\dd j\cdot(\theta/\lambda)(N/j-1)
=2(\theta/\lambda)^{2}\big[N\ln N-N+1\big] = 8\alpha^{2}\big[N\ln N-N+1\big]$.

\Cref{eq:td_expansion} is a first-moment estimate (an expected count
exponentiated as though it were Poisson), accurate for $\alpha N\ll1$. Beyond that a singly
resistant clone of $m$ cells generates $(\theta/\lambda)m$ doubles on average and
is therefore already certain to create one once
$m\gtrsim\lambda/\theta=1/2\alpha$, so counting its founding events over-counts.
Cutting the inner factor off at that clone size rather than at $N$, the
saturated foundings contributing one apiece, gives
\begin{equation}\label{eq:td_saturated}
  -\ln\Prob\;\simeq\;8\,\alpha^{2}N\big[1+\ln(1/2\alpha)\big]
  \qquad\text{in place of}\qquad 8\,\alpha^{2}N\ln N ,
\end{equation}
which closely tracks the exact value over four
decades of $\alpha N$ (\cref{fig:td-gc}).
\end{remark}

\begin{remark}[Conditioning on size or on time]
\label{rem:td_conditioning}
The original result of Goldie and Coldman is conditioned on the tumour \emph{having reached} $N$
cells, where the number of divisions is exactly $N-1$ and the mutation count is
Poisson. At fixed time,
the size of a branching population is geometric, so its Laplace
transform is a power law rather than an exponential:
\begin{equation}\label{eq:td_conditioning}
  \Prob(\text{no mutant}\mid N)=\e^{-2\alpha N},
  \qquad
  \Prob(\text{no mutant at time }t)=\frac{1}{1+2\alpha\bar N} .
\end{equation}
At $\alpha=10^{-8}$ and $\bar N=10^{9}$ these are $2\times10^{-9}$ and
$5\times10^{-2}$.
\end{remark}

\subsection{The optimal allocation}
\label{sec:td-control}

A budget that binds is spent at full intensity, so $u_A+u_B=1$ while the drug is
given and the only decision is the allocation
\begin{equation}\label{eq:td_allocation}
  \phi(t)=u_A(t)\in[0,1],\qquad u_B=1-\phi .
\end{equation}
Simultaneity at equal shares is $\phi\equiv\tfrac12$, alternation is a square
wave, a sequential regimen is a single step.

\paragraph{Switching functions.}
Differentiating $\prod_hz_h(0)^{n_h(0)}$ with respect to a needle in each
control gives
\begin{equation}\label{eq:td_switch}
  \boxed{\;
  \begin{aligned}
    \sigma_A&=\costate_S\big[k_A(1-z_S)+\theta_{A1}(z_{R_A}-z_S)\big]
            +\costate_{R_B}\big[k_A(1-z_{R_B})+\theta_{A1}(z_{R_{AB}}-z_{R_B})\big],\\[2pt]
    \sigma_B&=\costate_S\big[k_B(1-z_S)+\theta_{B1}(z_{R_B}-z_S)\big]
            +\costate_{R_A}\big[k_B(1-z_{R_A})+\theta_{B1}(z_{R_{AB}}-z_{R_A})\big],
  \end{aligned}\;}
\end{equation}
with $\costate$ the adjoint of \cref{eq:td_cascade}. Each bracket is a kill term
and an induction term. The kill term is the potency times the extinction deficit
of a type the agent kills. The
induction term carries the \emph{difference} of extinction probabilities between
the type a conversion produces and the type it consumes. That difference is
negative, since a clone the agent no longer reaches is harder to extinguish,
so induction reduces the switching function of the agent that causes it.
The coefficient of $\phi$ is the difference $\sigma_A-\sigma_B$, and the maximum
principle sets $\phi=1$ where it is positive, $\phi=0$ where it is negative, and
leaves it undetermined where it vanishes.

\begin{proposition}[Initial allocation, potency and induction]
\label{prop:td_potency}
If the tumour is composed at $t=0$ of sensitive cells alone, then
\begin{equation}\label{eq:td_potency}
  \big(\sigma_A-\sigma_B\big)\big|_{t=0}
  =(k_A-k_B)\big(1-z_S(0)\big)
  -\theta_{A1}\big(z_S(0)-z_{R_A}(0)\big)
  +\theta_{B1}\big(z_S(0)-z_{R_B}(0)\big),
\end{equation}
and all three brackets are positive. The optimal allocation opens with the more
potent agent if and only if its potency advantage exceeds the excess of its
induction term over that of its partner. With no induction it
opens with the more potent agent whatever the mutation rates.
\end{proposition}

\begin{proof}
The objective is $z_S(0)^{n_S(0)}$, a function of the $S$ coordinate alone at
$t=0$, so the adjoint's terminal condition is $\costate_S(0)=1$ and zero for the other components. Substituting into
\cref{eq:td_switch} leaves the $S$ row of each, which is
\cref{eq:td_potency}. The brackets are positive because $z_S<1$ and because a
clone both agents reach is easier to extinguish than one reached by a single agent
we have $z_S(0)>z_{R_A}(0)$ and $z_S(0)>z_{R_B}(0)$.
\end{proof}

\begin{figure}[!htbp]
\centering
\includegraphics[width=\linewidth]{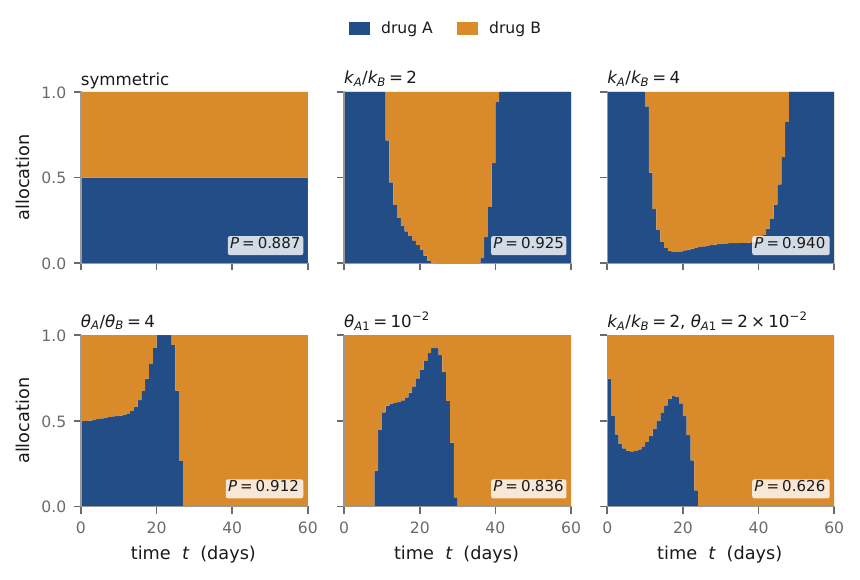}
\caption{\textbf{Optimal allocations.} The share of a binding budget given to
each agent, against time, at $\mathcal A=60$ drug-days from a tumour of
sensitive cells alone; $P$ is the cure probability.}
\label{fig:td-opt}
\end{figure}

\paragraph{Six parameter regimes.} \Cref{fig:td-opt} shows the optimal allocation in
six situations, each from a tumour of
sensitive cells alone and at the same exposure.

\emph{Exchangeable agents.} The optimal allocation is the equal split
$\phi\equiv\tfrac12$, that is, simultaneity at equal shares, and moving towards a
sequential split of the same exposure lowers the cure probability
(\cref{fig:td-opt} top-left).

\emph{Unequal potency.} The optimum has three phases: the
stronger agent alone while the sensitive clone is large; the weaker agent while
the clone resistant to the stronger one is cleared; the stronger agent again to
finish. At $k_A/k_B=4$ the middle phase is not a block of $B$ but an interior
arc carrying about a tenth of the dose as $A$, on which the two switching
functions are equal.
Dividing the course this way gives a gain of 4--5\% over simultaneity (\cref{fig:td-opt} top-centre and top-right).

\emph{Unequal mutability.} Equal potencies, resistance to $A$ arising four times
as fast. The optimum opens near an equal split, spends the middle of the course
on $A$ alone and the second half on $B$ alone. The agent to which resistance
arises faster is used while its resistant clone is still small, and its partner is held back to
clear what it leaves; $A$ takes under a third of the budget (\cref{fig:td-opt} bottom-left).

\emph{Induced resistance.} Equal potencies, and only $A$ inducing. The optimum
opens with $B$, admits $A$ for a hump in the middle of the course, and returns
to $B$. This is \cref{eq:td_potency} with its first term set to zero, so the
induction term determines the initial allocation. Simultaneity gives
$P=0.700$, against $0.836$ for the optimum (\cref{fig:td-opt} bottom-centre).

\emph{Potency against induction.} The stronger agent is the one that induces. At
twice the potency and $\theta_{A1}=2\times10^{-2}$\,d$^{-1}$ the two terms of
\cref{eq:td_potency} nearly cancel, the optimum opens at an almost even split,
and thereafter the induction term dominates, and $A$ takes under a fifth of the budget.
The gain over simultaneity is 65\%, the largest in the set,
because under simultaneous administration the inducing agent is given for half of a long course (\cref{fig:td-opt} bottom-right).

\begin{remark}[No alternating optimum]\label{rem:td_alternation}
None of the six optima alternates, in the sense that no periodic and alternated optimal solution emerges. Where the agents are exchangeable the
allocation is constant; where they are not it is graded, with two transitions
and sometimes an interior arc between them. Periodic alternation is not optimal
in either case. The trial
that compared alternating (ABABABAB) with sequential (AAAABBBB) doxorubicin and CMF found evidence supporting the
sequential arm~\citep{bonadonna1995sequential}.
\end{remark}

\begin{remark}[Conditions for a worst-drug rule]\label{rem:td_worstdrug}
\citet{day1986} elaborates on the notion of the worst-drug rule: when the two drugs are asymmetric it is optimal to give more or earlier doses of the weaker drug. Although this is counterintuitive and contrary to clinical practice, the reasoning is that the weaker drug is the only one active against cells resistant to the stronger. Giving the stronger drug first and heavily eliminates sensitive cells efficiently but lets cells resistant to it expand unchecked. The weaker drug, given early and in greater quantity, keeps those resistant cells suppressed while the stronger drug is saved to exploit the sensitive population later.\\
Here as well this comes in two variants: give more of the weaker agent,
and give the weaker agent first. \cref{eq:td_switch} contains two separate
routes for this to happen. One is induction, as in the bottom-centre and bottom-right panels of
\cref{fig:td-opt}: an agent that induces its own resistance is
penalised for it at the outset and gives way to its partner. The other is
the term $-k_B\costate_{R_A}(1-z_{R_A})$, the value of holding down the clone
resistant to $A$ with the only agent that reaches it. Populating
the compartment resistant to the stronger agent turns $\sigma_A-\sigma_B$
negative at the outset. This is a premise of \citet{day1986},
whereas \cref{sec:td-setup} assumes a residual-disease setting
instead. The reversal by this second route needs the pre-existing resistance
weighted towards the stronger agent.
\end{remark}
\subsection{Limitations}
\label{sec:td-limits}

Cross-resistance is set to zero here. \citet{bozic2013evolutionary} show that a single mutation
conferring resistance to both agents changes the expected number of resistant
cells from $O(\theta^{2})$ to $O(\theta)$ and destroys the advantage of the
combination in any tumour large enough to contain one.

The tolerability constraint of \cref{eq:td_budget} is a linear one.
Agents whose combined toxicity exceeds the sum of their
separate toxicities would make that set non-convex. In that case the
optimum could be approached by chattering between two
admissible points.

Three further simplifications carry over from
\cref{sec:sr-stoch}. Mutation is a single irreversible step along each
edge, where the phenotypic mechanism is reversible. The drug acts instantaneously
through the death rate. The objective is the probability of clearing every
clone by a fixed horizon, so the section is about cure and not about
containment.

\subsection{Relation to the literature}

The model is the one considered by \citet{goldiecoldman1979} and \citet{goldie1982rationale}
and \cref{sec:hist-goldiecoldman} gives the clinical history. The exact branching computation of the cure
probability under two agents is \citet{bozic2013evolutionary}, who parametrise
it on melanoma patients under vemurafenib and reach the conclusion that
simultaneous administration is far better than sequential. The
principles governing whether one or two agents can prevent resistance at all are
set out by \citet{komarovawodarz2005} and \citet{wodarzkomarova2005}.

The control problem itself is not new. \citet{coldmanmurray2000} pose it on the
same four sensitivity states with a toxicity constraint and solve it by dynamic
programming, concluding that equivalent agents should be given ``in a symmetric
manner''. The asymmetric case has its own literature, opened by
\citet{day1986}, whose worst-drug rule holds that an optimal protocol gives the less effective agent earlier or in greater quantity.
\citet{katouli2011}, revisiting the rule over all cyclic strategies rather than
Day's sixteen preset ones, conclude that the best strategy is to begin with the
stronger agent but to give the weaker one the longer cycles. Their constraint is on the length of treatment, in which a cycle of either agent takes the same time unit, whereas here it is on the total dose delivered. Because the two formulations constrain different resources, they can favour different agents.

%% file: sections/pomdp.tex
\section{Partially observable decision processes}
\label{sec:pomdp}

In Part~\ref{part:oc} and Part~\ref{part:soc} the state and the dynamics are known to the controller.
Here we address the question of finding optimal controls when the state of the system (e.g. cell counts or population sizes) and/or some parameters of the dynamics (e.g. death rates, induction rates) are hidden from the controller. The only information available for decisions consists of partial, noisy observations, and what is not measured must be inferred.

This section is general. The two that follow provide examples of decision making under partial observability.
\Cref{sec:rescan} hides a \emph{state}: a resistant clone that may or may not
exist and, if it does, is of unknown size. \Cref{sec:marrow-pomdp} hides a
\emph{parameter}: how much marrow a particular patient can spare.

The two sections also differ in the type of action. \Cref{sec:rescan} treats an action that is \emph{purely informational}, an assay that changes what is known and nothing
else, so the controller chooses when to learn. \Cref{sec:marrow-pomdp} has interventional actions only: the drug is the only instrument, so information
about the patient is obtained only by giving it, at the cost of toxicity.

\subsection{The information state}
\label{sec:pomdp-info}

A Partially Observable Markov Decision Process (POMDP) is specified by five objects:
\begin{equation}\label{eq:pomdp-tuple}
  \big(\mathcal X,\ \mathcal A,\ \mathcal Z,\ \mathsf P,\ \mathsf O\big),
\end{equation}
a state space $\mathcal X$, an action set $\mathcal A$, an observation set
$\mathcal Z$, a transition kernel $\mathsf P(x'\mid x,a)$ and an observation
kernel $\mathsf O(z\mid x,a)$, together with a running cost $\ell(x,a)$ and, if
the horizon is finite, a terminal cost $h(x)$. The state $x_t\in\mathcal X$ is
never seen. It may include dynamical variables as well as static parameters of the dynamics.
The information available to the controller at time $t$ is the \emph{information set}
\begin{equation}\label{eq:pomdp-Info}
  \mathcal I_t=\big(z_0,z_1,\dots,z_t;\ a_0,a_1,\dots,a_{t-1}\big),
\end{equation}
and an admissible policy is a map $\mathcal I_t\mapsto a_t$.

The information set is difficult to handle because $\mathcal I_t$ grows without bound, so the
policy is a map from a space whose dimension increases with time.
POMDP theory rests on the observation that the belief, a bounded summary of $\mathcal I_t$, suffices.

\subsection{Sufficiency of the belief}
\label{sec:pomdp-belief}

Define the \emph{belief} as the conditional law of the state given everything
known,
\begin{equation}\label{eq:pomdp-belief}
  b_t(x)=\Prob\big[x_t=x\mid\mathcal I_t\big],
  \qquad b_t\in\Delta(\mathcal X),
\end{equation}
a point in the simplex of probability distributions over $\mathcal X$. The
belief $b_t$ is a \emph{sufficient statistic} for control: any
policy measurable with respect to $\mathcal I_t$ can be replaced, without loss,
by one measurable with respect to $b_t$ alone \citep{astrom1970}.

Given the pair $(b_t,a_t)$, and nothing else
about the history, one can compute the expected running cost, the law of the
next observation, and the law of the next belief. Nothing else in $\mathcal
I_t$ carries information relevant to the future. Formally, $(b_t)$ is a
controlled Markov process on $\Delta(\mathcal X)$, and the expected running
cost is the linear functional
\begin{equation}\label{eq:pomdp-cost}
  \ip{\ell(\cdot,a)}{b}=\sum_{x\in\mathcal X}\ell(x,a)\,b(x).
\end{equation}

\subsection{The Bayes operator}
\label{sec:pomdp-bayes}

The belief evolves in two steps. \emph{Prediction} pushes it through the
dynamics; \emph{correction} conditions on the new observation. In discrete time
the two compose into a single map $\Phi$,
\begin{equation}\label{eq:pomdp-bayes}
  \boxed{\;
  b'(x')=\Phi(b,a,z)(x')
  =\frac{\mathsf O(z\mid x',a)\displaystyle\sum_{x}\mathsf P(x'\mid x,a)\,b(x)}
        {\mathsf Z(z\mid b,a)},\;}
\end{equation}
where the normalising constant
\begin{equation}\label{eq:pomdp-eviden}
  \mathsf Z(z\mid b,a)=\sum_{x'}\mathsf O(z\mid x',a)\sum_x\mathsf P(x'\mid x,a)b(x)
\end{equation}
is the predictive likelihood of the observation.

Two special cases may occur. If the observation is uninformative, $\mathsf
O(z\mid x,a)$ independent of $x$, then \cref{eq:pomdp-bayes} reduces to pure
prediction and the belief evolves according to the dynamics.
If instead the observation is perfectly informative
on some event, the belief collapses onto that event.
Most decision problems of interest lie between these extremes.

\subsection{The belief MDP}
\label{sec:pomdp-mdp}

With $b$ as state, the problem is a fully observed Markov decision process on the probability space
$\Delta(\mathcal X)$, and the Bellman equation is
\begin{equation}\label{eq:pomdp-bellman}
  \boxed{\;
  \Val_t(b)=\min_{a\in\mathcal A}\Big\{\ip{\ell(\cdot,a)}{b}
  +\sum_{z\in\mathcal Z}\mathsf Z(z\mid b,a)\,
  \Val_{t+1}\big(\Phi(b,a,z)\big)\Big\},\;}
\end{equation}
with $\Val_T(b)=\ip{h}{b}$. \Cref{eq:pomdp-bellman} is exact but in general computationally intractable.
The belief $b$ lives in a simplex of dimension $|\mathcal X|-1$, and the sum over $z$
inside the minimisation couples every point of that simplex to every other. The
literature on POMDPs is largely the study of when the hard computational problem set by \cref{eq:pomdp-bellman} can
be solved approximately \citep{astrom1970,kumarvaraiya1986,bertsekas2005,spaan2012pomdp,krishnamurthy2016pomdp}.

\paragraph{Structure of the cost-to-go.} For
finite $\mathcal X$ and a finite horizon, $\Val_t$ is \emph{piecewise linear
and concave} in $b$: it is a minimum of finitely many linear functionals,
$\Val_t(b)=\min_i\ip{\alpha_i}{b}$, the vectors $\alpha_i$ being generated
recursively \citep{smallwoodsondik1973}. Concavity has a direct interpretation. Because $\E_z[\Phi(b,a,z)]= \mathsf{P}_a b$, the predicted belief, concavity gives
\begin{equation}\label{eq:pomdp-voi}
  \E_z\big[\Val\big(\Phi(b,a,z)\big)\big]\;\le\;\Val(\mathsf{P}_a b),
\end{equation}
that is, observing cannot increase the expected cost. The value of information
is the concavity gap of the cost-to-go in \cref{eq:pomdp-voi}.

\paragraph{Computation.} The piecewise-linear-concave representation is exact. However, dynamic programming over $\alpha$-vectors generates a set whose cardinality grows explosively with the horizon. Pruning the dominated vectors is itself costly, so exact solution is confined
to problems with a handful of states, actions and observations. Practical applications generally require approximations. Point-based solvers sample a finite set of beliefs reachable from
the initial belief and perform backups only at those points, carrying one
$\alpha$-vector per sampled belief and thereby bounding the representation by
construction \citep{pineau2003pbvi}. Guiding the sampling by reachability, with upper and
lower bounds on the optimal cost-to-go to direct the search, makes problems of
realistic size tractable \citep{kurniawati2008sarsop}.
For continuous state spaces the filter itself must be approximated, most often by a particle
ensemble. The cost-to-go is then carried on particle sets.
One can avoid
all of this machinery by working in cases where the belief is
parametrised by a finite-dimensional space of parameters which is closed under prediction and observation (see \cref{sec:pomdp-finite}).

\subsection{Continuous time: flows and jumps}
\label{sec:pomdp-cont}

When observations arrive at isolated instants, as scans and blood draws do, the
continuous-time picture is cleaner. Let $\mathcal G_a$
denote the generator of the state process under a constant action $a$, in the
sense of \cref{eq:soc_bellman}. Between observations no correction occurs, so
the belief obeys the forward (Kolmogorov) equation
\begin{equation}\label{eq:pomdp-flow}
  \dot b=\mathcal G_a^{\dagger}\,b ,
\end{equation}
a \emph{deterministic} flow on the simplex; at an observation it jumps
according to \cref{eq:pomdp-bayes}. The belief is therefore a
piecewise-deterministic Markov process, with smooth arcs punctuated by jumps.

When the controller also chooses when to observe, and each observation carries
a fixed cost, \cref{eq:pomdp-bellman} becomes an impulse-control problem: on the continuation
set the cost-to-go satisfies a linear equation in $b$, on the intervention set
it equals the cost of observing plus the post-observation cost-to-go, and the
two are joined by smooth fit \citep{bensoussanlions1984}.

\subsection{Parametrised beliefs}
\label{sec:pomdp-finite}

The tractable examples of this Part all rely on the belief remaining in a
finite-dimensional family. The criterion is \emph{closure}: a family
$\{b_\eta:\eta\in\mathbb R^k\}$ is useful when both the prediction
\cref{eq:pomdp-flow} and the correction \cref{eq:pomdp-bayes} map it to itself,
so that the full belief is carried by the finite parameter
$\eta$. Relevant examples include:

\emph{Linear--Gaussian.} If the dynamics are linear with Gaussian noise and the
observation linear with Gaussian error, the Gaussian family is closed and
$\eta=(\hat x,P)$ is the mean and covariance. The covariance obeys a Riccati
recursion that does not depend on the data at all, so it can be computed
offline; this is the Kalman filter, and the reason linear--quadratic--Gaussian
problems are the worked examples of every textbook \citep{astrom1970,
kumarvaraiya1986}.

\emph{Branching processes and their conjugate families.}
For a pure birth (Yule) process the geometric
family is closed under the dynamics \citep{yule1925, athreyaney1972}, so a
belief that starts geometric stays geometric and is carried by a single
parameter. The analogue of the Riccati recursion is then a scalar ordinary
differential equation for that parameter.

\emph{Deterministic dynamics.} If the dynamics are
deterministic, the flow \cref{eq:pomdp-flow} is transport along a family of
trajectories, and the belief is pushed forward and never
spreads. Closure under the dynamics is then automatic for any family, and in
particular a belief supported on a finite set of hypotheses stays supported on
the images of those hypotheses. The filter degenerates to a bank of models
carrying a vector of likelihood weights and correction is a reweighting.
The problem then reduces to the correction step, and to whether the
observations discriminate between the hypotheses.

Closure makes the computation cheap and the resulting policy more interpretable, but the general POMDP approach is not restricted to the class of models that have this property. Finding approximate solutions for the Bellman \cref{eq:pomdp-bellman} in general is possible, but requires more powerful computational approaches.

\subsection{Optimal stopping, free boundaries and threshold rules}
\label{sec:pomdp-stopping}

Many clinical decisions are not ``how much drug'' but ``now or later'': stop
treatment, switch regimen, order a scan. The horizon is then chosen rather than
given, and the terminal cost $h$ of \cref{eq:pomdp-bellman} is replaced by a
\emph{stopping} cost $g(x)$, the cost of acting in state $x$, whenever one
acts. In belief space these are optimal stopping problems
\citep{wald1945, shiryaev1963},
\begin{equation}\label{eq:pomdp-stop}
  \Val(b)=\min\Big\{\underbrace{\ip{g}{b}}_{\text{stop now}},\ \
  \underbrace{\ip{\ell}{b}\,\dd t+\E\big[\Val(b+\dd b)\big]}_{\text{continue}}\Big\},
\end{equation}
which partitions $\Delta(\mathcal X)$ into a continuation region and a stopping
region separated by a free boundary, with value matching and smooth pasting
across it \citep{oksendal2003, flemingsoner2006}. When $\mathcal X$ has two
states the simplex is an interval, the belief is the scalar
$b=\Prob[x=1\mid\mathcal I]$, and the free boundary is a single number: the
optimal policy is a \emph{threshold rule}, act when $b$ crosses $b^\star$. This
threshold structure is used repeatedly below, for example in \cref{sec:rescan-schedule}.

\subsection{Certainty equivalence, and the dual effect}
\label{sec:pomdp-separation}

We define here two notions that recur in the literature.

\emph{Certainty equivalence} is the practice of substituting
$\hat x=\E[x\mid\mathcal I]$ into the full-information law. Outside the
linear--quadratic--Gaussian case it is an approximation, and often a poor one.

\emph{The dual effect} arises when the action has two roles at once: it acts
on the state through $\mathsf P$, and it also changes how much future
observations reveal about the hidden state, either through the dependence of
$\mathsf O(z\mid x,a)$ on $a$ or through the states it produces
\citep{feldbaum1960}. The controller then has a motive to act in order to learn,
distinct from any motive to act on the state to minimise cost. An action that
changes what is observed but not the state, such as the assay of
\cref{sec:rescan}, is purely informational; it has the second role without the
first, so there is no dual effect to trade off. \Cref{sec:marrow-pomdp} shows the dual effect in an unusually
sharp form, since there the drug is the only source of information about the
tolerance it depletes, and a dose held back to spare the marrow also
forgoes information about the marrow of that particular patient.

\subsection{Notation and relation to the literature}
\label{sec:pomdp-notation}

The symbols used throughout this Part are collected in the local glossary
below.

\begin{center}
\begin{tabular}{ll}
\toprule
symbol & meaning \\
\midrule
$\mathcal X,\ \mathcal A,\ \mathcal Z$ & state, action and observation sets \\
$\mathsf P(x'\mid x,a)$ & transition kernel; $\mathcal G_a$ its generator \\
$\mathsf O(z\mid x,a)$ & observation kernel \\
$\ell(x,a),\ h(x)$ & running cost, and terminal cost at a fixed horizon \\
$g(x)$ & cost of stopping in state $x$, \cref{eq:pomdp-stop} \\
$\mathcal I_t$ & information set, \cref{eq:pomdp-Info} \\
$b\in\Delta(\mathcal X)$ & belief, \cref{eq:pomdp-belief} \\
$\Phi(b,a,z)$ & Bayes operator, \cref{eq:pomdp-bayes} \\
$\mathsf Z(z\mid b,a)$ & predictive likelihood, \cref{eq:pomdp-eviden} \\
$\Val(b)$ & cost-to-go on the belief simplex \\
$b^\star$ & threshold separating continuation from stopping \\
\bottomrule
\end{tabular}
\end{center}

The formulation used here is standard and is taken from the control literature
without rederivation. The information state and its sufficiency are due to
\citet{astrom1970}; the piecewise-linear-concave representation of the
finite-horizon cost-to-go, together with the first exact algorithm, to
\citet{smallwoodsondik1973}. Textbook developments of the belief MDP are given by \citet{kumarvaraiya1986,bertsekas2005, bertsekas2017, krishnamurthy2016pomdp}; the continuous-time material (filtering, free boundaries,
smooth pasting and impulse control) by \citet{oksendal2003}, \citet{
flemingsoner2006} and \citet{bensoussanlions1984}, with the optimal-stopping
tradition going back to \citet{wald1945} and \citet{shiryaev1963}. The dual
effect and the resulting probing behaviour are due to \citet{feldbaum1960}.
Approximate solution of \cref{eq:pomdp-bellman} at realistic scale is dominated
by point-based value iteration and its reachability-guided refinements
\citep{pineau2003pbvi, kurniawati2008sarsop,spaan2012pomdp}. In medicine, POMDP formulations of
screening and surveillance decisions (when to test, and when the accumulated
posterior justifies acting) are developed by \citet{ayer2012}, building on an
older tradition of optimal examination scheduling
\citep{lee1998}; \citet{parmigiani2002} is the general reference for Bayesian
decision models of medical testing, and covers the surveillance-timing problem
of \cref{sec:rescan}. The most developed line of work in oncology is that of
\citet{zhang2012biopsy} and \citet{zhang2022surveillance} on prostate cancer,
where the hidden state is the disease stage, the observation is a prostate
specific antigen measurement, and the optimal biopsy policy is proved to be of
control-limit type in the belief.

%% file: sections/rescan.tex
\section{Molecular surveillance after therapy}
\label{sec:rescan}

Consider a patient who has completed therapy and has no detectable tumour. A
resistant clone may or may not have been founded during treatment, and if one
was, it is growing silently. When should the next assay be, and the following ones,
and when should the surveillance programme be closed? \\
The clinical setting is that of post-treatment surveillance: after a patient achieves a complete response to first-line treatment, with no detectable tumour, they enter a follow-up or monitoring phase. The clinical goal is to detect relapse or recurrence as early as possible so that second-line treatment can be initiated before the disease becomes too advanced.

This is a POMDP in the sense of \cref{sec:pomdp}.
The actions are \emph{purely informational} (an assay changes what is
known and nothing else), so there is no dual effect to entangle learning with
control. The problem is exactly solvable because of a property of the
\emph{observation likelihood} rather than of the dynamics: a sequencing assay
returns a Poisson read count, whose likelihood is a geometric tilt, and a tilt
preserves the belief family.
The belief therefore stays two-dimensional under any number of
negative assays. The timing of the first assay, the spacing of later ones and
the decision to stop are determined by two free boundaries in the belief plane,
which can be computed.
The problem belongs to the literature on screening and surveillance intervals
\citep{lee1998, parmigiani2002, ayer2012}, from which it differs in being solved as an impulse-control problem in belief coordinates, where that literature optimises over a parametrised family of schedules.

\subsection{The model}
\label{sec:rescan-setup}

\paragraph{State space $\mathcal X$.} The hidden state is the size of the
resistant clone,
\begin{equation}\label{eq:rescan-X}
  \mathcal X=\{\varnothing\}\cup\{1,2,3,\dots\},
\end{equation}
with $\varnothing$ meaning no clone was ever founded; in formulas $\varnothing$ is
identified with $x=0$, at which the birth rate $\mu x$ below vanishes. Both parts are needed,
because the clinical uncertainty concerns whether there is a clone at all as well
as how large it is, and \cref{sec:rescan-schedule} shows that the question of
existence eventually determines when the programme is closed.

\paragraph{Dynamics $\mathcal G_a$.} A founded clone is resistant, so therapy
does not touch it and it grows as a pure birth (Yule) process at rate $\mu$
\citep{yule1925, athreyaney1972}; $\varnothing$ is absorbing. During the
preceding treated phase clones are founded at the hazard $\nu_0 N$, with
$\nu_0=10^{-7}$ per cell per day. This is the spontaneous hazard $\theta_0$ of
\cref{eq:sr_dynamics}, written here as $\nu_0$ (the symbol used for the
spontaneous conversion rate in \cref{sec:sr-stoch}, where its value is larger)
because $\theta$ denotes the geometric parameter of the belief below. The value follows the
mutation-per-cell-division picture of \citet{goldiecoldman1979}. Meanwhile the
sensitive burden falls at
\begin{equation}\label{eq:rescan-r}
  r=k-(\alpha_0-\delta)=0.11\ \mathrm{d}^{-1},
\end{equation}
the small-population limit of \cref{eq:sr_dynamics} at $u=1$; starting from
$N_0=10^{6}$ cells the treated phase lasts $\simeq84\,$d. The generator is
\begin{equation}\label{eq:rescan-gen}
  \big(\Lgen\varphi\big)(x)=\mu\,x\,\big[\varphi(x+1)-\varphi(x)\big],
\end{equation}
and the belief is carried by its adjoint, \cref{eq:pomdp-flow} for this
problem, which is the master equation of the Yule process,
\begin{equation}\label{eq:rescan-fwd}
  \boxed{\;\dot b(x)=\big(\Lgen^{\dagger}b\big)(x)
  =\mu\,(x-1)\,b(x-1)-\mu\,x\,b(x).\;}
\end{equation}
Its $\varnothing$ component vanishes identically (the first term because there is no
state $x=-1$, the second because the birth rate $\mu x$ is zero), so the mass
at ``no clone'' is conserved by the flow. A clone that does not exist cannot
start growing, and we assume, as an approximation, that no new clone is founded
after the tumour becomes undetectable, the founding hazard $\nu_0N$ having
decayed with $N$.

\paragraph{Action set $\mathcal A$.} At each instant,
$\mathcal A=\{\text{wait},\text{assay},\text{discharge}\}$. None of the three
affects the state, so $\mathsf P(x'\mid x,a)$ is independent of $a$ and the
problem has \emph{no dual effect} in the sense of \cref{sec:pomdp-separation}.
Discharge closes the programme: no further assays, and no further chance of
detection.

\paragraph{Observation kernel $\mathsf O$.} An assay is a read count. A
tumour-informed gene panel for DNA sequencing counts variant molecules in plasma, and near the limit of
detection it counts a handful of them, so the physically correct kernel is
Poisson in the number of shedding cells,
\begin{equation}\label{eq:rescan-O}
  \boxed{\;Y\mid x,\text{assay}\ \sim\ \mathrm{Poisson}(c\,x),
  \qquad \text{``detected''}=\{Y\ge1\},\;}
\end{equation}
with $c$ the expected variant reads per cell per draw, so that
$\Pr(\text{detected}\mid x)=1-\e^{-cx}$. Detection probability thus rises
smoothly with clone size, with half-detection at $\ln2/c$; we take $c=\ln2/10^{2}$, so
that a clone of $10^{2}$ cells is found half the time, a molecular scale
below what imaging can reach. Circulating tumour DNA (ctDNA, \cref{sec:sr-stoch}) is the assay that best fits this model.
It is detectable across most solid tumours and tracks tumour burden
\citep{bettegowda2014, diehl2008}, and in the post-operative setting a positive
result identifies molecular residual disease months before radiological
relapse, with tumour-informed panels now reaching variant fractions of order
$10^{-5}$
\citep{tie2022circulating, tie2025circulating, chan2023ctdna}. Reviews of the
modality and of its pre-analytical limits are given by
\citet{pantel2019liquid},
\citet{siravegna2017integrating} and \citet{garzarelli2022biofluids}. The constant $c$ here absorbs everything about the measurement chain: shedding rate per cell, dilution into the circulating DNA pool, gene-panel capture efficiency and sequencing depth. Imaging, by
contrast, resolves some $10^{9}$ cells, which is already above $N_0$ and would
make the question vacuous.

\paragraph{Costs $\ell,g$.} Delay is charged at a rate $\kappa$ once the clone is large enough to
matter, at a size $N_{\rm harm}$ or larger. Each assay costs $c_a$ whatever it finds.
Closing the programme with a clone still present costs $M$:
\begin{equation}\label{eq:rescan-costs}
  \ell(x,\text{wait})=\kappa\,\mathbf 1\{x\ge N_{\rm harm}\},\qquad
  \ell(x,\text{assay})=c_a,\qquad
  g(x)=M\,\mathbf 1\{x\ge1\}.
\end{equation}
The cost is always averaged over the belief, \cref{eq:pomdp-cost}, since the state is never directly observed. Detection terminates the problem at no further cost.

First, $N_{\rm harm}$ is a \emph{biological} scale and $c$ is an
\emph{instrumental} one. We take $N_{\rm
harm}=10^{3}$ cells against a half-detection size of $10^{2}$: the premise of
molecular surveillance is that the assay can detect the clone before it causes
harm, and $c\,N_{\rm harm}\gg1$ ensures this. Keeping the two scales separate
allows us to ask how assay sensitivity affects the schedule.
Second, the choice of $N_{\rm harm}$ is the most consequential free input in
the section, more so than the cost ratios.

\paragraph{Dimensionless groups.} The problem is governed by $c/\mu$, by
$c\,N_{\rm harm}$, and by the two cost ratios $\kappa/(M\mu)$ and $c_a/M$. The
base case is $\mu=\ln2/60\,\mathrm{d}^{-1}$, $c=\ln2/10^{2}$, $N_{\rm
harm}=10^{3}$, $\kappa=0.02\,\mathrm{d}^{-1}$, $M=40$, $c_a=0.05$. When the tumour becomes undetectable,
\cref{eq:rescan-p} below gives $p=0.60$ and a mean clone age of $75\,$d, so
$\E[x\mid\text{clone exists}]=2.38$ cells.

\subsection{The conjugate filter}
\label{sec:rescan-closure}
\label{sec:rescan-filter}

The belief recursion has two halves, \cref{eq:pomdp-flow} and
\cref{eq:pomdp-bayes}. The flow poses no difficulty, because the
Yule probability generating function is a M\"obius map, so the rational family
\begin{equation}\label{eq:rescan-family}
  \mathcal F=\Big\{\,G(s)=P(s)\big/(1-\rho s)^{d}\ :\ \deg P\le d\,\Big\}
\end{equation}
is carried into itself with $d$ unchanged. It contains, as the case $d=1$, the
geometric family of \cref{sec:pomdp-finite}. For the
correction step the criterion is sharp: $\mathcal F$ is preserved by any
likelihood of the form
\begin{equation}\label{eq:rescan-tilt}
  \boxed{\;L(y\mid x)=a(y)\,\pi_y(x)\,t(y)^{x},\qquad \pi_y\ \text{polynomial},\;}
\end{equation}
because a geometric tilt $t^{x}$ maps $\rho\mapsto\rho t$ and each polynomial
degree raises $d$ by one. The Poisson read \cref{eq:rescan-O} is a tilt exactly.
Its negative branch (i.e. referring to no-detection of a resistant clone) is
\begin{equation}\label{eq:rescan-neg}
  L(Y=0\mid x)=\e^{-cx}=q^{x},\qquad q=\e^{-c},
\end{equation}
with $\pi_y\equiv1$, so it leaves $d$ unchanged. Its positive branch,
$\pi_y(x)=x^{y}$, would raise $d$ to $d+y$, but a positive assay terminates
the problem, so the controller never conditions on that event.
The belief stays in $\mathcal F$ however many
negative assays precede it.

Because the clone may not exist, the belief is a mixture,
\begin{equation}\label{eq:rescan-mixture}
  b=(1-p)\,\delta_0+p\,\mathrm{Geom}(\theta),\qquad
  \mathrm{Geom}(\theta)[x]=\theta(1-\theta)^{x-1},\ x\ge1 .
\end{equation}
The geometric distribution is exact. A Yule clone of age $\tau$ founded by one
cell has exactly that law \citep{yule1925, athreyaney1972}, with
$\theta=\e^{-\mu\tau}$. The atom's mass is inherited from the treated phase,
where a clone is founded at hazard $\nu_0N$, so
\begin{equation}\label{eq:rescan-p}
  1-p=\exp\Big[-\nu_0\!\int_0^{t}\!N(s)\,\dd s\Big]
  =\exp\Big[-\tfrac{\nu_0N_0}{r}\big(1-\e^{-rt}\big)\Big],
\end{equation}
the cell-days law of \cref{sec:sr-model} in the form given by
\citet{goldiecoldman1979}. It \emph{saturates}: the exponent tends to
$\nu_0N_0/r\simeq0.91$, giving $p\simeq0.60$, and nine tenths of that is
accumulated in the first twenty-five days. Almost all the mutational risk is
incurred while the tumour is still large, so once the tumour becomes
undetectable the cumulative founding hazard has saturated and $p$ is an initial
condition inherited from the treated phase.

\paragraph{The two maps.} \Cref{eq:rescan-mixture} is closed under both halves of
the recursion:
\begin{equation}\label{eq:rescan-update}
  \boxed{\;\text{wait }\Delta:\ \ \theta\mapsto\theta\e^{-\mu\Delta},\ \ p\ \text{fixed};
  \qquad
  \text{negative assay:}\ \ 1-\theta^{+}=q(1-\theta),\ \
  \frac{p^{+}}{1-p^{+}}=\frac{p}{1-p}\cdot\frac{q\,\theta}{\theta^{+}} .\;}
\end{equation}
The belief is described by the two parameters $p$ and $\theta$ even after numerous wait and negative-assay steps; there is no growing index and no truncation. A wait step does not change the probability that a clone exists, but it changes the geometric distribution, by causing $\theta$ to decrease indicating a growing clone and hence a spreading distribution tail. \\
The negative assay step does not change the first term of the belief, while it determines an update of the parameter $\theta \rightarrow \theta^+$ obtained by multiplying it by the tilt factor $q^x$, which satisfies the relation in \cref{eq:rescan-update}. As expected, the new parameter is larger than the previous one, reflecting the negative assay. The clone component of the belief also contains the probability that the clone exists which is $p\E[q^{x}\mid\text{clone exists}]=pq\theta/\theta^{+}$, where the factor
$q\theta/\theta^{+}=\E[q^{x}\mid\text{clone exists}]$ is the likelihood of
silence that drives the odds update. After normalisation of the updated belief one obtains the expression for $p^+<p$ which shifts the probability towards the side of no clone after a negative assay. \\

\begin{remark}[Clones founded at different times]
\label{rem:rescan-mixture}
\Cref{eq:rescan-mixture} carries a single $\theta$, that is, a clone of definite
age, whereas clones are founded at random times and the exact belief is a
mixture over ages of geometrics. A tilt acts componentwise on such a mixture
and merely reweights it, so the \emph{exact} age-mixed belief is conjugate too,
with the age law as a fixed component index.
The single-$\theta$ form is retained below only because it
makes the state two-dimensional.
\end{remark}

\begin{remark}[Variability of the time to harm]
\label{rem:rescan-variance}
The time $T_{\rm harm}$ from the end of therapy, when the tumour becomes undetectable, to the time when a clone first reaches $N_{\rm harm}$ varies for two reasons: the variability in the founding time and demographic noise. In this model, $T_{\rm harm}$ is a
Yule first passage, $\sum_{k<N_{\rm harm}}\mathrm{Exp}(k\mu)$ offset by the
founding age, and is asymptotically Gumbel \citep{athreyaney1972,
durrett2015branching}:
\begin{equation}\label{eq:rescan-gumbel}
  T_{\rm harm}\sim\mathrm{Gumbel}(\alpha,\beta),\qquad
  \beta=\frac1\mu,\qquad
  \alpha=\frac{\ln N_{\rm harm}}{\mu}-\langle\text{clone age}\rangle.
\end{equation}
The standard deviation of $T_{\rm harm}$ is $111\,$d, of
which only $9\,$d comes from the spread in founding times. The timing of relapse
is set by demographic noise in a clone that starts from one cell.
\end{remark}

\paragraph{Coordinates.} Write
\begin{equation}\label{eq:rescan-coords}
  v=1/\theta=\E[x\mid\text{clone exists}],\qquad
  w=\ln\frac{p}{1-p},
\end{equation}
in which \cref{eq:rescan-update} becomes
\begin{equation}\label{eq:rescan-maps}
  \dot v=\mu v,\quad \dot w=0
  \qquad\text{between assays};\qquad
  v^{+}=\frac{v}{v(1-q)+q},\quad
  \Delta w=-c-\ln\big[v(1-q)+q\big]
\end{equation}
at a negative assay. The problem is thus a two-dimensional impulse-control
problem with exponential drift and an explicit M\"obius jump; both jumps
depend on $v$ alone, so the coupling between the coordinates is triangular,
which the solver exploits.

\subsection{The schedule}
\label{sec:rescan-schedule}

With discrete assays the cost-to-go $\Val(v,w)$ satisfies \cref{eq:pomdp-stop} with three branches,
\begin{equation}\label{eq:rescan-qvi}
  \boxed{\;\min\Big\{
  \underbrace{\kappa p(1-\theta)^{N_{\rm harm}-1}+\mu v\,\p_v\Val}_{\text{wait}},\ \
  \underbrace{c_a+\big[(1-p)+p\,\tfrac{q\theta}{\theta^{+}}\big]\Val(v^{+},w^{+})-\Val}_{\text{assay}},\ \
  \underbrace{Mp-\Val}_{\text{discharge}}\Big\}=0,\;}
\end{equation}
an impulse-control problem \citep{bensoussanlions1984} of the
quickest-detection type \citep{shiryaev1963} on a two-dimensional belief space.
It is solved by value iteration on a grid in $(\ln v,w)$, following
\cref{sec:pomdp-mdp}. The inter-assay dynamics are deterministic and, in these
coordinates, a uniform drift in $\ln v$, so the time step is chosen to move the
belief by exactly one grid cell and only the post-assay belief has to be
interpolated.

\begin{figure}[!htbp]
\centering
\includegraphics[width=\textwidth]{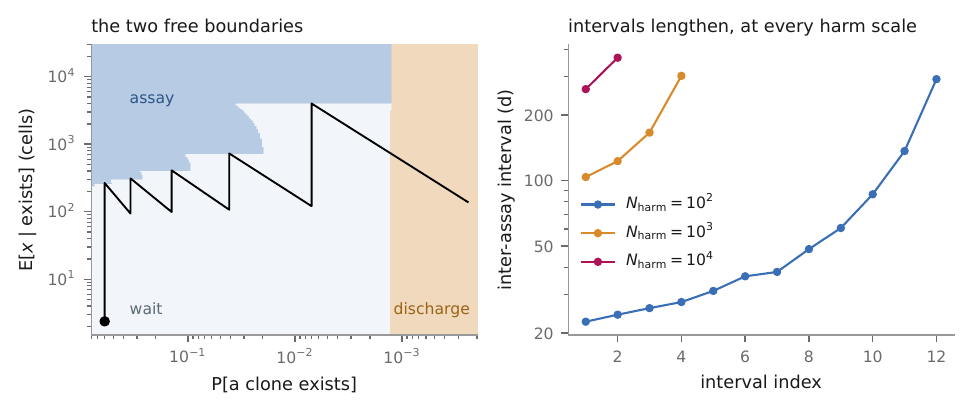}
\caption{\textbf{The sequential policy.} \emph{Left:} the three regions of
\cref{eq:rescan-qvi} in the belief plane, with the trajectory from the time the tumour becomes undetectable
(circle) under repeated negative results; vertical segments are growth, diagonal
segments are assays. The ragged edge near $p\sim10^{-3}$ is a grid artefact. \emph{Right:} inter-assay intervals against index for three harm scales;
intervals lengthen in every case.}
\label{fig:rescan-schedule}
\end{figure}

\paragraph{Two free boundaries.} The policy is a partition of the $(p,v)$ plane
into wait, assay and discharge, shown in \cref{fig:rescan-schedule}. The assay
boundary is a curve $v^\star(p)$, and it moves \emph{up} as the odds of
existence fall: once the evidence indicates that there is probably no clone,
an assay is justified only at a larger conditional clone size. Over the range the trajectory visits,
the conditional size at which an assay is taken rises by more than an order of
magnitude, from a few hundred cells at the outset to several thousand at the
last test. Below $p\simeq10^{-3}$ the programme is closed, close to the myopic
estimate $c_a/[M(1-q\theta/\theta^{+})]$. At the base
parameters the schedule is
\begin{equation}\label{eq:rescan-schedule}
  t=409,\ 512,\ 635,\ 802,\ 1105\ \text{d},\quad\text{then discharge},
\end{equation}
with intervals of $103$, $123$, $167$, $303\,$d.

\paragraph{Two mechanisms lengthen the intervals.} The tapering in
\cref{eq:rescan-schedule} persists across harm scales: at $N_{\rm harm}=10^{2}$ the programme runs
to thirteen assays with intervals from $23$ to $293\,$d, and at $10^{4}$ to
three assays with intervals of $263$ and $367\,$d, tapering in both cases
(\cref{fig:rescan-schedule}).
A growing clone makes each assay more informative, which justifies longer
waits, and each negative result lowers $p$, which lowers the expected cost of a
missed clone.

\paragraph{Timing of the first assay.} The harm cost plays the most important role.
With $\kappa=0$ the optimal policy never assays at all, since waiting has no cost, later
assays are strictly more informative, and the problem has no timescale.
$N_{\rm harm}$ moves the first assay more than any other input: $241\,$d at
$10^{2}$, $409$ at $10^{3}$, $577$ at $10^{4}$. The remaining inputs mainly change
the \emph{length} of the programme. Over a $128$-fold range in the cost of
testing, the first assay runs only from $460$ to $367\,$d while the number of
assays goes from three to eight. Over a $100$-fold range in assay
resolution (half-detection from $10^{3}$ down to $10$ cells) it runs only
from $440$ to $377\,$d while the number of assays falls from thirteen to three,
so higher sensitivity reduces the number of assays but barely advances the first one.

\begin{clinicbox}[title={Clinical implications}]
Post-treatment protocols test most intensively in the first year and taper. For
the specific purpose of catching a clone founded \emph{during} therapy, the
optimal schedule agrees with these protocols in lengthening the intervals, but
not in testing most intensively early. At the growth rate assumed
here such a clone cannot reach a detectable size for well over a year, so early
tests are close to uninformative; the optimal programme begins at about
$400\,$d and then spaces out, and the spacing is driven partly by the clone's
growth and partly by the accumulating evidence that there is no clone at all.
With the dimensionless groups held fixed, all these times scale with the
growth time $1/\mu$ of the clone, and $\mu$ is the least well measured of the
inputs.
The harm scale, and not the assay sensitivity, sets the date of the first test,
so a more sensitive panel is better used to shorten the programme than to start
it earlier. Relapse risk enters the same way, determining
how many tests are given and when the programme closes.
The argument does not extend to clones seeded before
treatment or to disease never fully cleared, both of which become visible
sooner and are presumably part of why the protocols look as they do.
\end{clinicbox}

\subsection{The continuous monitoring limit}
\label{sec:rescan-continuous}

\paragraph{Dense-assay limit.}
The staircase above has a continuum limit that is exactly solvable. Let reads
arrive as a Cox process of intensity $c_r x$ at a monitoring cost $c_m$ per
unit time, the regime towards which continuous ctDNA surveillance is moving. Letting
$\Delta\to0$ in \cref{eq:rescan-update},
\begin{equation}\label{eq:rescan-ode}
  \boxed{\;\dot\theta=c_r-(\mu+c_r)\,\theta,
  \qquad
  \frac{\dd}{\dd t}\ln\frac{p}{1-p}=-\frac{c_r}{\theta}
  =-c_r\,\E[x\mid\text{silence}] .\;}
\end{equation}
The second equation is the log-likelihood ratio of continued silence, and the
first has a \emph{stable fixed point},
\begin{equation}\label{eq:rescan-fixed}
  \boxed{\;\theta_\infty=\frac{c_r}{\mu+c_r}
  \qquad\Longrightarrow\qquad
  \E[x\mid\text{silence}]\ \longrightarrow\ 1+\frac{\mu}{c_r},
  \qquad
  \frac{\dd}{\dd t}\ln\frac{p}{1-p}\to-(\mu+c_r).\;}
\end{equation}
Under sustained monitoring the posterior on the clone size remains bounded
and the belief converges to a fixed occult size.
The interpretation is a large-deviation one: conditional on no read ever having
occurred, the most probable history is one in which the clone has not grown,
and the two rates add because the silent path
must avoid both a birth and a read.

\begin{figure}[!htbp]
\centering
\includegraphics[width=0.52\textwidth]{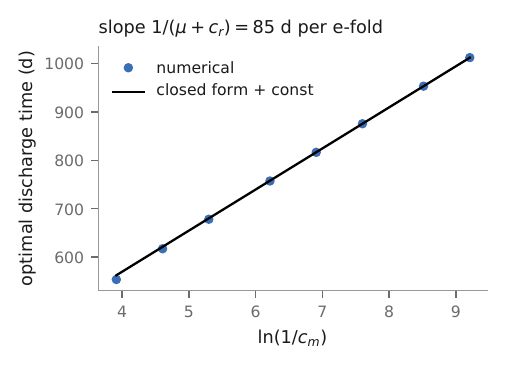}
\caption{\textbf{The continuous-monitoring limit.} The optimal discharge time
against $\ln(1/c_m)$, numerical (points) against \cref{eq:rescan-tdisch} plus a
constant (line), slope $1/(\mu+c_r)$ with nothing fitted but the offset.}
\label{fig:rescan-silence}
\end{figure}

Discharge is then in closed form. With $\theta$ relaxed, $p$ small and
$A=(1-\theta_\infty)^{N_{\rm harm}-1}$, the marginal value of continuing is
$p[M(\mu+c_r)-\kappa A]-c_m$, so the programme is closed when $p$ falls to
$p^\star=c_m/[M(\mu+c_r)-\kappa A]$, and since $\ln p$ falls linearly at
$\mu+c_r$,
\begin{equation}\label{eq:rescan-tdisch}
  \boxed{\;t^\star_{\rm disch}
  =\text{const}+\frac{1}{\mu+c_r}\,
  \ln\frac{M(\mu+c_r)-\kappa A}{c_m}\;}
\end{equation}
that is, one \emph{growth-and-sensing} time per e-fold of the cost ratio (\cref{fig:rescan-silence}). This is the
law the discrete staircase of \cref{sec:rescan-schedule} obeys in the opposite
limit $c_r\to0$, with the growth-and-sensing rate degenerating to $\mu$.
Note that $A$ is negligible at $N_{\rm harm}=10^{3}$, so the harm
term has no visible effect in this limit, unlike in
\cref{sec:rescan-schedule}.

\subsection{Limitations and scope}
\label{sec:rescan-limitation-scope}
Overdispersed shedding can be included without leaving the family. If reads are negative-binomial rather than
Poisson, $Y\mid x\sim\mathrm{NB}(r_{\rm NB}\,x,\varsigma)$, the negative branch is
$(1-\varsigma)^{r_{\rm NB}x}$, still a pure tilt, and \cref{eq:rescan-update} holds with
$q$ rewritten. A constant false-positive rate can be included for the same reason. By
\cref{rem:rescan-mixture} the exact age-mixed belief is also conjugate, so the
assumption of a single clone age is not needed.

If the expected read count
depends on $x$ like $x/(1+x/x_{\rm sat})$ rather than linearly, the likelihood is
no longer log-linear in $x$, \cref{eq:rescan-tilt} fails, and the belief leaves
$\mathcal F$. The construction therefore relies on shedding being linear in
cell number.

Models that lack conjugacy remain within the scope of the general POMDP approach, but they lack the compactness of the case discussed here and require the heavy computational machinery needed to solve the Bellman \cref{eq:pomdp-bellman} when closure does not hold.

Two idealisations remain: clones founded \emph{after} the tumour becomes
undetectable are neglected, and the discharge action is terminal, whereas
a real programme can be reopened on symptoms; adding that would put a second
absorbing branch into \cref{eq:rescan-qvi}.

\subsection{Relation to the literature}
The question treated here, when to schedule a test whose purpose is to detect
a process that cannot be seen and when to conclude that there is nothing to
detect, is the subject of a long literature on screening and surveillance intervals.
\Citet{lee1998} optimise periodic examination schedules for breast cancer within a
three-state disease model, and \citet{parmigiani2002} develops the Bayesian
decision-theoretic setting in which such schedules are compared.
\citet{ayer2012} formulate personalised mammography screening as a POMDP with the
structure of \cref{sec:pomdp}.
For prostate cancer screening and active surveillance
\citet{zhang2012biopsy} and \citet{zhang2022surveillance} prove that the
optimal biopsy policy is of control-limit type in the belief.
The present treatment differs in that the belief
recursion is conjugate rather than discretised.

The regime is the one opened
by circulating tumour DNA and molecular residual disease
\citep{bettegowda2014, diehl2008, tie2022circulating, tie2025circulating,
pantel2019liquid, batool2023liquidbiopsy, pantel2026towards}, in which
ctDNA-guided decisions are already being tested prospectively
\citep{bidard2022switch, sartore2022circulating}.

%% file: sections/marrow_pomdp.tex
\section{Dose adaptation with unknown marrow sensitivity}
\label{sec:marrow-pomdp}

At every cycle of cytotoxic chemotherapy blood is drawn
around the expected nadir and again before the next cycle falls due, the
neutrophil count is read, and a dose is set for the cycle that follows. It is
among the most frequently made dose decisions in oncology, and it is based on a
single observation indicating how much marrow the patient can spare.
Two patients given
the same drug at the same dose reach nadirs differing by a factor of two or
more, mainly because of individual responses of the marrow rather than other sources of variability.
For the model of \cref{sec:tox-model} the timing of the nadir is set mostly by the marrow parameters $k_m$ and $\eta$ and depends only weakly on the potency $\kappa$ of the drug on the precursors, whereas the depth of the nadir increases markedly with $\kappa$.

\Cref{sec:toxicity} solved the control problem for this model with the
potency $\kappa$ of \cref{eq:tox_marrow} known. Its optimum is a singular arc
holding the count just above the threshold for as long as therapy continues.

When the potency $\kappa$ is not known beforehand, observing the nadir depth can provide this information. In this section we formulate the problem as a POMDP and show the dual character of the action of administering a dose: acquiring knowledge about the patient and reducing the tumour, at the cost of toxicity.

\subsection{The model and its Bellman equation}

\label{sec:marrow-model}

The dynamics are \cref{eq:tox_marrow} unchanged: a proliferating pool $P$ and a
circulating pool $C$, normalised so that $(P,C)=(1,1)$ is the untreated steady
state, with the cytotoxic removing precursors at $\kappa u$. The drug is given
as a three-day infusion at the head of a twenty-one-day cycle, and the dose
$u\in[0,1]$ of each cycle is the control. The hidden parameter is $\kappa$,
drawn from a finite set of hypotheses.

Conditional on $\kappa$ the dynamics are
deterministic, which is the third case of \cref{sec:pomdp-finite}: the belief
is a vector of likelihood weights on a bank of models, prediction integrates
each branch, and correction reweights.

The observation is a noisy measurement of the log-nadir $y$, which contains information about the potency $\kappa$.

We assume for simplicity that each cycle begins from the untreated steady state, so
the physical variables carry no information between cycles and the Bellman equation reads
\begin{equation}\label{eq:marrow-bellman}
  \Val_k(b)=\min_{u}\Big\{\textstyle\sum_h b_h\,\ell(h,u)
  +\E_y\big[\Val_{k+1}\big(\Phi(b,u,y)\big)\big]\Big\},
  \qquad \Val_K\equiv0,
\end{equation}
with $\ell(h,u)$ the cycle cost under hypothesis $h$ (a value of $\kappa$)  and $y$ the noisy measurement of the log-nadir.

\begin{remark}[Bayes update in log-odds coordinates]\label{rem:marrow-shift}
Writing the belief in log-odds against a reference
hypothesis $r$ one has $\xi_h=\ln(b_h/b_r)$ (written $\xi$ to avoid a clash with the price $w$ of the febrile episodes). Let $m_h(u)$ be the log-nadir that
hypothesis $h$ predicts at dose $u$. We take the log-likelihood of an observed
log-nadir $y$ to be $-(y-m_h)^2/2\sigma^2$, so the update is
\begin{equation}\label{eq:marrow-shift}
  \boxed{\;\Delta \xi_h=\frac{y\,\big(m_h-m_r\big)
    -\tfrac12\big(m_h^{2}-m_r^{2}\big)}{\sigma^{2}},\;}
\end{equation}
which is affine in the reading and \emph{independent of the belief}. The Bayes
operator is thus a translation of the $(\xi_h)$ plane whose displacement is set
by the dose and the reading alone.
\end{remark}

\emph{The dose is the only source of information about $\kappa$.} At $u=0$ every hypothesis predicts the
same count, so a cycle in which no drug is given reveals nothing about
$\kappa$. The dose is therefore simultaneously therapeutic and informational,
which is Feldbaum's dual effect \citep{feldbaum1960}.
A sub-pharmacological probe given to identify the patient before treating does
not predict individual exposure at therapeutic doses \citep{heermavanvoss2024},
so information about $\kappa$ can be obtained only from therapeutic doses.

\begin{remark}[Persistence of the parameter]
\label{rem:marrow-iov}
We are assuming that $\kappa$
is a property of the patient that does not change in time. Across
six cytotoxics, the variability between occasions of the myelosuppression
parameters is less than the variability between
individuals \citep{hansson2010}, which is the condition under which evidence accumulates
between cycles. The population
spread in $\kappa$ used here is taken from the literature.
\end{remark}

We take as hypotheses the three classes $\kappa\in\{0.6,1.0,1.6\}\,$d$^{-1}$ (resistant, typical, sensitive marrow). The prior is flat, i.e.\ the patient is initially assigned equal probability of belonging to each of the three classes; a clinician with additional indirect information might prefer a different prior. The other
marrow parameters are from \cref{sec:tox-model}, and the cost is the same as in \cref{sec:toxicity}:
the expected number of febrile episodes, priced at $w$, against the
log-kill delivered.

\subsection{Information from the first nadir}
\label{sec:marrow-nadir}

\begin{figure}[!htbp]
\centering
\includegraphics[width=\linewidth]{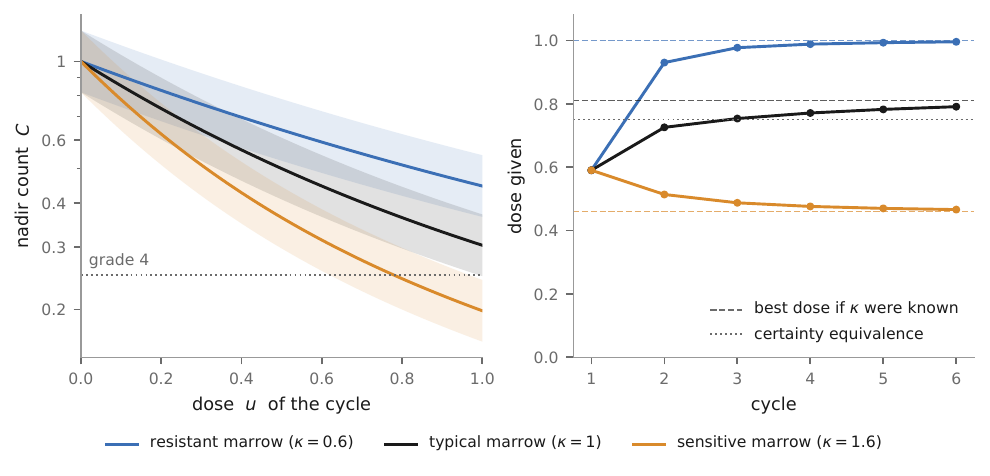}
\caption{\textbf{Adapting the dose to the patient.}
\emph{Left:}
 the nadir count against the dose of the cycle for three marrow
sensitivities, with bands at one standard deviation of the assay and the grade-4
threshold dotted. The hypotheses coincide at $u=0$ and separate monotonically,
so the informativeness of the observation depends on the dose. \emph{Right:} the mean dose given at
each cycle by the optimal controller, by true sensitivity, against the dose a
controller knowing $\kappa$ would give (dashed) and the certainty-equivalent dose
(dotted). All patients start at the same dose, which within a few cycles
separates towards each patient's own optimum.}
\label{fig:marrow-pomdp}
\end{figure}

A full first dose drives the count to a nadir of $0.45$, $0.30$ and $0.20$ of
baseline under the three hypotheses, or in the units a clinician reads, to an
absolute neutrophil count of $0.89$, $0.61$ and $0.40$ against a baseline of
$2.0$. Those are between two and four standard deviations of the assay apart
(\cref{fig:marrow-pomdp}), so one observation at full dose nearly identifies the patient.
The posterior placed on the truth after a single nadir is between $0.79$ and
$0.91$.

The separation is produced by the dose and vanishes with it, which quantifies
the dual effect. The curves of \cref{fig:marrow-pomdp} meet at
$u=0$ and spread apart monotonically, so a cycle held back to spare the marrow
also has a reduced discriminatory power to identify the class to which the patient belongs. The objective is to give the dose that balances the gain in information about the patient with the burden reduction and the toxicity. The optimal policy derived from the solution of the Bellman equation achieves this.

\subsection{Value of observing the nadir}
\label{sec:marrow-value}
\begin{figure}[!htbp]
\centering
\includegraphics[width=0.5\linewidth]{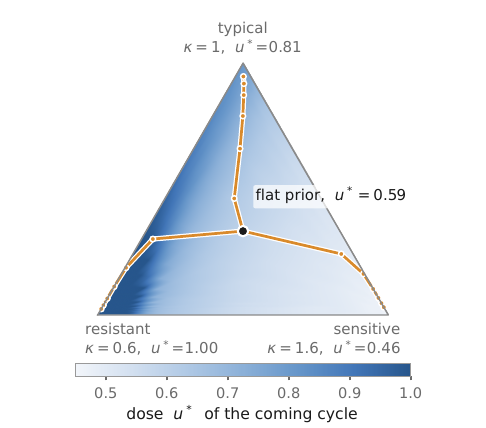}
\caption{\textbf{The optimal POMDP policy.} Shading is the dose prescribed for the coming cycle.  Orange: the mean belief under the optimal policy when observations are sampled from a patient with a given $\kappa$ in the class. Each dot is a cycle. All trajectories start from the flat prior at the centre.
}
\label{fig:marrow-policy}
\end{figure}

The Bellman equation can be solved numerically and it gives the policy shown in \cref{fig:marrow-policy} as a dose for every probability that the patient's marrow has a given response profile. Three hypotheses make the belief a point of a triangle, so $u^*(b)$ is the scalar field shown in the figure. At the vertices the belief is degenerate and, since $\kappa$ is a fixed property of the patient, no reading can move it; there $u^*$ equals the full-information dose.

Over a course of six cycles, four controllers can be compared.
In \cref{sec:toxicity}'s cost
units they are $-11.90$ for a clairvoyant controller that is told the true $\kappa$ beforehand, $-10.81$ for the
optimum POMDP controller, $-8.25$ for one that commits to a dose in advance from the prior and ignores observations, and
$-5.68$ for prior-mean certainty equivalence, that is, a controller that applies at every cycle the full-information law for the prior mean of $\kappa$ and does not update it. This differs from the certainty equivalence of \cref{sec:pomdp-separation}, which substitutes the posterior mean.

Measured from the controller that commits to a dose from the prior, reading the
nadir therefore recovers 70\% of the value of knowing $\kappa$ exactly.

\paragraph{Comparison with certainty equivalence.} Prior-mean certainty equivalence
performs worst of the four, by a wide margin. Substituting the mean parameter into a law
derived for a known one doses as though the patient were average.
A controller that commits
in advance but averages over the prior does much better without observing
anything at all.

\paragraph{Initial dose reduction.} The right panel of
\cref{fig:marrow-pomdp} shows that every patient receives the same $0.59$ at the
first cycle, determined only by the prior. By the third
cycle the three groups have separated onto $0.98$, $0.75$ and $0.49$ against
clairvoyant doses of $1.00$, $0.81$ and $0.46$, and they move little
thereafter. The loss due to uncertainty is concentrated in the first cycle, before anything is known, and is largely recovered as the posterior concentrates.

\subsection{Scope and limitations}
\label{sec:sr-scope}

The filter is exact for any finite hypothesis set and requires one branch per
hypothesis, so several parameters may be carried at once at a computational cost linear in
the number of combinations.
The patient's sensitivity is taken to be constant in time, whereas it is more likely a dynamical variable in its own right.
The dose is chosen once per cycle and the cycle length is fixed, whereas the singular arc of \cref{sec:toxicity} is a continuous control, and in practice the interval between cycles is
itself a decision.
The hidden parameter is the marrow potency alone, with the
tumour's response to the drug known, which makes this a problem about toxicity
and not about efficacy. A patient whose tumour sensitivity is also unknown
faces a harder problem in which the two unknowns are learned from different
measurements at different rates.

\subsection{Relation to the literature}
\label{sec:sr-value-lit}

The model is \citet{friberg2002}'s, in the two-compartment reduction of
\cref{sec:tox-model}. The practice of steering it from observed counts has a
developed literature under the names of therapeutic drug monitoring and
model-informed precision dosing. \Citet{wallin2010} ask in simulation how much
neutrophil-guided dose adaptation improves outcomes and with how much information.
\Citet{maier2021} carry a Bayesian posterior over patient-specific parameters
and choose doses against it, which is the belief-state formulation of this
section. \citet{lombard2021} turn to clinical data, finding in
a phase~III docetaxel dataset that the model-predicted drug effect on
first-cycle counts is associated with survival and that an algorithm using it
would have reduced dose in a majority of patients after one cycle. The
empirical claim that the parameters are properties
of patients rather than of occasions is from \citet{hansson2010}. The contribution of
this section is to recast this practice as a partially observed control problem.

%% file: sections/rl_fundamentals.tex
\section{Fundamentals of model-free optimal control}
\label{sec:rl}

The previous Parts assumed a known model. This Part considers the case in which the model is not available, because it is not known, or too large to be of practical use, or cannot be trusted. This also applies to costs which define the objective and are part of the modelling. In such cases, the knowledge that is not available \emph{a priori} must be provided \emph{a posteriori}, i.e. by data. Can one find, at least approximately, an optimal policy without knowing the model? Direct solution of the Bellman equation is precluded because it explicitly requires the model.
\emph{Reinforcement
Learning} addresses this case. Broadly speaking, it is a family of \emph{stochastic approximation} schemes to solve the Bellman equation using data\footnote{Here we mention the Bellman equation to keep the continuity with previous sections. Other approaches which take the form of search in policy-space are possible too \citep{suttonbarto2018}.}. In the following we give a short, self-contained introduction to this field. We then turn to examples relevant to clinical decision-making in cancer therapy.

\subsection{Solving the Bellman equation by sampling trajectories}
\label{sec:rl-access}

With a decision epoch of length $\Delta$ (in this Part, a treatment
cycle), the problem is written in discrete time. Given a transition kernel
$P(\cdot\mid x,u)$, a per-stage cost $c(x,u)$, a horizon of $M$ stages and a
terminal cost $h$, the cost-to-go is defined by backward induction,
\begin{equation}\label{eq:rl-bellman}
  \boxed{\;\Val_j(x)=\min_{u\in\U}\Big\{c(x,u)
  +\E_{x'\sim P(\cdot\mid x,u)}\big[\Val_{j+1}(x')\big]\Big\},
  \qquad \Val_M=h,\;}
\end{equation}
which is \cref{eq:hjb_finite_horizon} with the derivatives replaced by
differences; both express the principle of optimality. Control theory
takes $P$ and $c$ as given and iterates \cref{eq:rl-bellman}.

\begin{remark}[Discounting]
\label{rem:rl-discount}
Much of the reinforcement-learning literature works at infinite
horizon with a per-stage discount $\gamma$. A
discount is a geometric random horizon, so $\gamma$ encodes a competing
hazard, the rate at which the patient leaves the problem for reasons unrelated
to the tumour, and $1/(1-\gamma)$ is the effective horizon in cycles. Since
Parts~\ref{part:soc} and~\ref{part:po} both work at a stated finite horizon,
and both applications below inherit it, we keep \cref{eq:rl-bellman}
undiscounted and let $M$ carry the horizon explicitly, so that a learned
schedule is compared against the same fixed clinical follow-up as an optimal
one.
\end{remark}

In Reinforcement Learning one has access to neither $P$ nor $c$, and observes only a stream of transitions
\begin{equation}\label{eq:rl-sample}
  \big(x_k,\ u_k,\ c_k,\ x_{k+1}\big),\qquad
  x_{k+1}\sim P(\cdot\mid x_k,u_k),\quad \E[c_k]=c(x_k,u_k).
\end{equation}
The algorithms below solve \cref{eq:rl-bellman} when its defining
expectations can only be estimated from samples.

It is convenient to carry the action cost (the \emph{$Q$-factor} of
\citet{bertsekas2017}) alongside the state cost-to-go,
\begin{equation}\label{eq:rl-qdef}
  Q_j(x,u)=c(x,u)+\E_{x'\sim P(\cdot\mid x,u)}\big[\Val_{j+1}(x')\big],
  \qquad \Val_j(x)=\min_{u\in\U}Q_j(x,u),
\end{equation}
because $Q$ makes the optimal policy $\mu_j(x)=\argmin_u Q_j(x,u)$ immediately available, whereas extracting a policy from $\Val$ requires
evaluating $\E[c(x,u)+\Val_{j+1}(x')]$ and hence the model. For this reason
the value-based family of algorithms works with the action cost $Q$ rather than
the cost-to-go $\Val$.

\subsection{From evaluation to control}
\label{sec:rl-td}
\label{sec:rl-control}

For a fixed policy $\mu$ and the problem of \emph{evaluation} alone, $\Val^\mu$
is the unique function for which
\begin{equation}\label{eq:rl-tdzero}
  \E\big[\underbrace{c_k+\Val_{k+1}^\mu(x_{k+1})-\Val_k^\mu(x_k)}
  _{\displaystyle \delta_k,\ \text{\tiny the temporal-difference error}}\ \big]=0
  \qquad\text{for every }x_k .
\end{equation}
The quantity $\delta_k$ is computable from a single observed transition,
comparing the cost-to-go at $x_k$ against a one-step-better estimate built from
the realised cost and the successor. \Cref{eq:rl-tdzero} says $\Val^\mu$ is
characterised by $\delta$ having zero conditional mean. This is the setting of
Robbins--Monro stochastic approximation \citep{robbins1951}, the problem of
finding the root of a function observable only through unbiased noisy
evaluations. The resulting update is
\begin{equation}\label{eq:rl-tdupdate}
  \boxed{\;\Val_k(x_k)\ \leftarrow\ \Val_k(x_k)+\alpha\,\delta_k,\;}
\end{equation}
which is TD(0) \citep{suttonbarto2018}.
In the tabular case it converges with
probability one to $\Val^\mu$, the cost-to-go of the policy being followed and not the optimum of \cref{eq:rl-bellman}, provided every state is visited infinitely often and the step
size is decreased over successive updates, $\alpha=\alpha_k$, so as to satisfy the Robbins--Monro conditions (the step sizes sum to infinity and their squares to a finite value).

First, \cref{eq:rl-tdupdate}
\emph{bootstraps}, since the target for the update contains the current estimate $\Val(x_{k+1})$
instead of an observed return. This makes the algorithm efficient but also prone to bias. The
alternative, waiting for the realised return and regressing on it (the Monte
Carlo method), is unbiased but has large variance. Second, one backup moves
information about the cost-to-go one stage backwards, so it needs $O(M)$ sweeps
to cross the horizon.

Control requires improving the policy. Applying the same construction to
\cref{eq:rl-qdef} gives two algorithms.

\paragraph{SARSA (on-policy).} The next action $u_{k+1}$ is sampled from the
policy actually being followed, and the target bootstraps from it:
\begin{equation}\label{eq:rl-sarsa}
  Q_k(x_k,u_k)\ \leftarrow\ Q_k(x_k,u_k)+\alpha\Big[
  c_k+Q_{k+1}(x_{k+1},u_{k+1})-Q_k(x_k,u_k)\Big].
\end{equation}
To obtain the
optimum one must let $\mu$ improve, typically by allowing some degree of exploration, for instance adding randomness to the greedy action choice with intensity $\varepsilon$
and letting $\varepsilon\to0$. The conditions under which this converges are
collectively called GLIE, greedy in the limit with infinite exploration. They
are necessary, because the policy must keep exploring long enough to
evaluate the alternatives, and efficient learning requires a balance between exploration and exploitation.

\paragraph{$Q$-learning (off-policy).} The sampled next action is replaced by the
minimising one:
\begin{equation}\label{eq:rl-qlearn}
  \boxed{\;Q(x_k,u_k)\ \leftarrow\ Q(x_k,u_k)+\alpha\Big[
  c_k+\min_{u'\in\U}Q(x_{k+1},u')-Q(x_k,u_k)\Big].\;}
\end{equation}
The target now involves no action actually taken, so the fixed point is $Q^*$
regardless of which policy generated the data, provided every pair $(x,u)$ is
visited infinitely often \citep{watkins1992}.

\paragraph{Multi-step returns.} Between the one-step bootstrap of
\cref{eq:rl-qlearn} and the full return of Monte Carlo lies a continuum of
methods, the $n$-step target, or its geometrically weighted average TD($\lambda$),
implemented with eligibility traces. Increasing $n$ trades bias for variance
and propagates information $n$ stages per update instead of one \citep{suttonbarto2018}.

\paragraph{The bandit problem.} When the action does not move the state, the
problem simplifies considerably. Each choice of $u$ returns a cost
drawn from a fixed distribution and the next decision faces the same situation as the last one. $Q(x,u)$ loses its first
argument and becomes $Q(u)$, estimated by averaging the costs that arm has
returned. This is the multi-armed bandit, in which the exploration--exploitation trade-off remains. Each decision has a cost and also provides information about an arm, and a finite
number of decisions has to be divided between the two purposes. The excess cost incurred
by learning is the \emph{regret}. See \citet{lattimore2020} for a modern review on the subject.

\subsection{Representing the state space}
\label{sec:rl-triad}
\label{sec:rl-pg}

The guarantees above assume a lookup table, which applies to discrete states and actions. When this is not possible or desirable, the cost-to-go or the policy must be represented through function approximation.

With $Q$ represented by a parametrised family $Q_\theta$, e.g. a linear basis expansion or a neural network,
the natural update is the \emph{semi-gradient} step
\begin{equation}\label{eq:rl-semigrad}
  \theta\ \leftarrow\ \theta+\alpha \,\delta_k\,\nabla_\theta Q_\theta(x_k,u_k).
\end{equation}

\Cref{eq:rl-semigrad} does not always converge. The failure may happen when three ingredients are combined: \emph{bootstrapping}, \emph{off-policy} sampling, and
\emph{function approximation}, known collectively as the deadly triad.
\citet{baird1995} exhibits a small Markov chain on which the parameters of a linear
approximator diverge under an off-policy semi-gradient update.
On-policy weighting removes the divergence, and so does abandoning the bootstrap or using a tabular representation.

The alternative to basing the policy on a value function (i.e. adopting a \emph{critic only} architecture) is to
parametrise the policy $\mu_\theta$ and follow directly the gradient of its expected cost $J(\theta)$, the cost-to-go of $\mu_\theta$ averaged over the initial states. The policy-gradient theorem gives
\begin{equation}\label{eq:rl-pg}
  \nabla_\theta J
  =\E_{(x,u)\sim d^{\mu_\theta}}\!\big[\,\nabla_\theta\log\mu_\theta(u\mid x)\,
  Q^{\mu_\theta}(x,u)\,\big],
\end{equation}
where $d^{\mu_\theta}$ is the occupancy of the current policy. The estimator is
unbiased if one uses sample-based returns as estimators for $Q$ and needs no model, but its variance is large. Subtracting the value leaves \cref{eq:rl-pg} unchanged in expectation and reduces the variance. Finally, estimating $\Val$ by a TD scheme running alongside the policy improvement gives the \emph{actor--critic} architecture.

Some optimal schedules of Part~\ref{part:oc} are \emph{singular}, interior
controls held at a value balancing two terms exactly, as on the containment arc
of \cref{sec:sr-singular}. A method with a discretised action set
can represent a singular arc only if the singular value happens to lie in the
set. Continuous action sets require custom approaches.

\subsection{Reward design and the choice of objective}
\label{sec:rl-reward}
``Reward shaping'' is presented in the reinforcement-learning literature as an engineering modelling choice based on convenience. It is the same activity as choosing between Mayer and
Bolza objectives in \cref{sec:oc-formulation} and deciding what functional dependence they should have on the dynamical variables. We did so in
\Cref{sec:sr-convexity} by analysing the impact of convexity on the cost functional.
A learning algorithm optimises exactly the measurable cost it is given, so an error in the objective cannot be corrected by a better algorithm.
\subsection{Offline Reinforcement Learning}
\label{sec:rl-offline}

In oncology the learning problem is usually offline: one has
to learn from a fixed dataset
\begin{equation}\label{eq:rl-batch}
  \mathcal D=\big\{(x_i,u_i,c_i,x_i')\big\}_{i=1}^{n},
  \qquad u_i\sim\beta(\cdot\mid x_i),
\end{equation}
collected under a \emph{behaviour policy} $\beta$ \citep{levine2020offline}.
For our case, this is in practice the standard of care.

\paragraph{Fitted $Q$-iteration, the base algorithm.} With a fixed batch the
incremental update \cref{eq:rl-qlearn} is unnecessary; the Bellman operator can
be applied to the whole dataset at once and the result regressed. Given the
current estimate $Q^{(m)}$, targets are formed and fitted:
\begin{equation}\label{eq:rl-fqi}
  \boxed{\;
  y_i^{(m)}=c_i+\min_{u'\in\U}Q^{(m)}(x_i',u'),
  \qquad
  Q^{(m+1)}=\argmin_{Q\in\mathcal Q}\sum_{i=1}^n\big(Q(x_i,u_i)-y_i^{(m)}\big)^2 ,\;}
\end{equation}
which is the scheme of \citet{ernst2005} and, with a neural family, of
\citet{riedmiller2005}. In the tabular case with $\mathcal Q$ unrestricted the
regression simply averages the targets within each $(x,u)$ cell, so
\cref{eq:rl-fqi} is exact value iteration on the \emph{empirical} MDP
\begin{equation}\label{eq:rl-mle}
  \widehat P(x'\mid x,u)=\frac{\#\{i:\,x_i=x,u_i=u,x_i'=x'\}}{\#\{i:\,x_i=x,u_i=u\}},
  \qquad
  \widehat c(x,u)=\frac{1}{n(x,u)}\!\!\sum_{i:\,x_i=x,u_i=u}\!\! c_i,
\end{equation}
and tabular offline reinforcement learning and certainty-equivalent model-based
control coincide.

\paragraph{Failure of fitted $Q$-iteration off the data support.} The minimisation in \cref{eq:rl-fqi} ranges
over all $u'$, including actions never taken by the behaviour policy $\beta$ at $x_i'$. At such pairs
$\widehat Q$ is unconstrained by data and reflects the bias in initialisation. The error does not
stay local: it enters the target, is fitted, and re-enters at the next
iteration, so the bias compounds along the trajectories the learned policy
will follow. This is the \emph{distribution shift}, in which the learned policy's occupancy
$d^\pi$ differs from the data's $d^\beta$. Following the offline literature, from here on we write $\pi$ for the learned policy, keeping $\mu$ for a generic policy and $\beta$ for the behaviour policy. The standard bound makes the
dependence explicit through the concentrability coefficient
\begin{equation}\label{eq:rl-concentrability}
  C_\infty=\sup_{x,u}\frac{d^{\pi}(x,u)}{d^{\beta}(x,u)},
  \qquad
  \norm{\Val^{\pi}-\Val^*}_\infty\ \lesssim\ \sqrt{C_\infty}\;M^2\,
  \varepsilon_{\rm fit},
\end{equation}
with $\varepsilon_{\rm fit}$ the one-step Bellman residual measured in
$L^2(d^\beta)$.
This is the standard form of the fitted-value-iteration bound
\citep{munos2008, chen2019}.
Note that the bound is vacuous whenever $\pi$ visits
any state--action pair that is not visited by  $\beta$. In this case there is no guarantee that the value of the learned policy is ``close'' to the optimal one.

\paragraph{Remedy 1: constrain the policy.} The first family excludes
actions the data do not support from the minimisation,
\begin{equation}\label{eq:rl-bcq}
  y_i=c_i+\!\!\min_{u'\in\mathcal A_\tau(x_i')}\!\!Q(x_i',u'),
  \qquad
  \mathcal A_\tau(x)=\big\{u:\widehat\beta(u\mid x)\ge\tau\textstyle\max_{u'}
  \widehat\beta(u'\mid x)\big\},
\end{equation}
where $\hat{\beta}$ is the estimator of the behaviour policy and $\mathcal A_\tau(x)$ is the restricted set of valid actions.
This is the discrete form of Batch-Constrained-Q-Learning (BCQ) \citep{fujimoto2019bcq}. Raising $\tau$
bounds $C_\infty$ by construction and shrinks the policy class towards $\beta$.
At $\tau\to1$ one recovers the most likely action under the behaviour policy.

Implicit $Q$-learning (IQL) \citep{kostrikov2022iql} avoids the minimum over
actions altogether. It carries a
second function $W(x)$, fits it to a low \emph{expectile} of $Q(x,\cdot)$ under
the actions the data contain, and backs that up in place of the
minimum,
\begin{equation}\label{eq:rl-iql}
  W\leftarrow\argmin_{w}\ \E_{(x,u)\sim\mathcal D}
  \Big[\big|m-\mathbf{1}\{Q(x,u)<w(x)\}\big|
       \big(Q(x,u)-w(x)\big)^{2}\Big],
  \qquad
  y_i=c_i+W(x_i') ,
\end{equation}
with $m<1/2$ in the cost convention of this review, so that the asymmetric
square weights the low-cost side of the distribution. The expectile level $m$
interpolates between two limits. At $m=1/2$ the expectile is the mean and \cref{eq:rl-iql} is
policy evaluation of $\beta$ itself, which cannot improve on it. As $m\to0$ it
approaches the minimum over the actions $\beta$ actually takes, which is
\cref{eq:rl-bcq} in the limit $\tau\to0^+$. The level therefore plays the same role as $\tau$ in
BCQ. A policy is then extracted by advantage-weighted regression, or in a
tabular problem by taking the greedy action among the pairs the data support.

\paragraph{Remedy 2: penalise the cost.} Where the first remedy restricts the argmin, the second adds to the fitted-$Q$ objective a term that pushes $Q$ up where the data are thin. In the cost convention of this review, conservative
$Q$-learning (CQL) \citep{kumar2020cql} augments \cref{eq:rl-fqi} with
\begin{equation}\label{eq:rl-cql}
  \lambda\Big(\E_{(x,u)\sim\mathcal D}\big[Q(x,u)\big]
  -\E_{x\sim\mathcal D}\big[\min_{u}Q(x,u)\big]\Big),
\end{equation}
whose minimisation over $Q$ holds the cost down on the pairs the data contain
and pushes the minimum up everywhere else, yielding a $Q$ that
upper-bounds the true cost of any policy deviating from $\beta$. The
robust counterpart penalises the cost directly by an uncertainty estimate,
$\widehat c(x,u)+\kappa\,n(x,u)^{-1/2}$, which is the form used below.

\begin{physicsbox}[title={Pessimistic and optimistic uncertainty penalties}]
The penalty $\kappa\,n(x,u)^{-1/2}$ is formally the exploration bonus of
optimistic online algorithms, with the opposite sign. Online one
\emph{subtracts} it, so that poorly-known actions look attractive and get tried.
Offline one \emph{adds} it, so that they look unattractive and are avoided.
\end{physicsbox}

\paragraph{Off-policy evaluation.} After learning a candidate $\pi$,
estimating its cost $\Val^\pi$ from the pre-existing dataset $\mathcal D$ is not correct. Its actual expected cost should be evaluated along trajectories generated by $\pi$. If it is not possible to run the policy on fresh data, one has to introduce a correction. Importance
sampling reweights trajectories by $\prod_k \pi(u_k\mid x_k)/\beta(u_k\mid x_k)$. This gives an unbiased estimate
but with variance growing exponentially in the horizon. Self-normalised and
doubly-robust variants reduce it at the cost of introducing bias \citep{thomas2016}. The alternative is to evaluate $\pi$ inside the fitted model \cref{eq:rl-mle},
which removes the variance but introduces any misspecification of the model.

\paragraph{An example from critical care.} The closest study of the question addressed here comes from outside
oncology. \citet{komorowski2018} learned a policy for the management of
sepsis (the joint choice of intravenous fluids and vasopressors) offline from
intensive-care records. They reported that mortality was lowest among patients
whose clinicians happened to act as the learned policy recommends. The approach
was subsequently criticised on the basis of the arguments that we just discussed. The learned policy recommends actions in regions where the behaviour policy supplied few
samples or none, and the
evidence offered for the policy improvement is itself an off-policy estimate computed from the same records that trained it \citep{gottesman2019}.

\paragraph{Clinical constraints.} Requirements that actually govern a clinical protocol, like asking that certain events (a
toxicity above a stated grade, a cumulative dose above a stated cap, a schedule
outside the licensed label) occur with probability below a stated bound,
go beyond the formulation in terms of costs. These are
constrained Markov decision processes \citep{altman1999}, in which a second
functional of the trajectory is bounded instead of being added to the cost. The
learning problem here is harder, because the constraint must hold during
learning as well as at the optimum. This is the subject of
the safe reinforcement-learning literature \citep{garcia2015safe} for which
exploration itself must be certified in advance.

\subsection{Dynamic treatment regimes and Reinforcement Learning in oncology}
\label{sec:rl-dtr}
\label{sec:rl-oncology}

The problem we are addressing here was posed independently, and earlier, in biostatistics as the
estimation of optimal \emph{dynamic treatment regimes} \citep{murphy2003,
chakraborty2014, laber2014}, sequences of decision rules mapping accrued
history to the next treatment. $Q$-learning appears there as backward-induction
regression, stage by stage, which is \cref{eq:rl-fqi} run once per decision
point on a finite horizon. $A$-learning models the advantage directly and is
more robust to misspecification of the baseline. The trial designs that support
this approach are sequential multiple-assignment randomised trials, in which
randomisation is repeated at each decision point, in order to guarantee, by
construction, the coverage that \cref{eq:rl-concentrability} requires.

This literature treats confounding, causal identification and inference more
carefully than reinforcement learning, but uses simpler function approximation;
reinforcement learning has the opposite emphasis.

Currently, there is a large literature applying reinforcement learning to
chemotherapy dosing and scheduling \citep{zhao2009, yauney2018, mashayekhi2023,
niazmand2024}, running alongside the dynamic-treatment-regime work. It draws its algorithms from an offline literature
developed largely outside medicine \citep{levine2020offline, fujimoto2019bcq,
kumar2020cql, kostrikov2022iql}. Oncology applications often
share a methodological limitation: policies are trained and evaluated on data generated by a
simulator. The exceptions are the studies that make
an evaluation distinct from the training distribution or that learn from
records instead of from a generator.

\subsection{Relation to the literature}

The material of this section is standard. The
stochastic-approximation reading of temporal-difference learning
\citep{robbins1951}, SARSA, $Q$-learning \citep{watkins1992} and the
policy-gradient theorem follows \citet{suttonbarto2018}, and the
dynamic-programming foundations follow \citet{bertsekas2005,
bertsekas2017}. The instability of off-policy semi-gradient updates under
function approximation is due to \citet{baird1995} and its analysis to
\citet{tsitsiklis1997}. Fitted $Q$-iteration is due to \citet{ernst2005} and
\citet{riedmiller2005}, and its error propagation, the source of
\cref{eq:rl-concentrability}, to \citet{munos2008} and \citet{chen2019}. The
offline problem and its remedies are surveyed by \citet{levine2020offline},
with the two families represented here by \citet{fujimoto2019bcq},
\citet{kumar2020cql} and \citet{kostrikov2022iql}, and off-policy evaluation by
\citet{thomas2016}. The biostatistical tradition that solved the same problem
first is that of \citet{murphy2003}, \citet{chakraborty2014} and
\citet{laber2014}, with \citet{zhao2009} as the entry into oncology alongside
\citet{yauney2018, mashayekhi2023, niazmand2024}. Constrained formulations follow
\citet{altman1999}, and the safe-learning problem is surveyed by
\citet{garcia2015safe}. The clinical cautionary case is \citet{komorowski2018}
with the critique of \citet{gottesman2019}.

%% file: sections/trial_rl.tex
\section{Clinical trials of schedules as a bandit problem}
\label{sec:trial-rl}

Online Reinforcement Learning cannot be performed within a single patient,
because the horizon is years and each trajectory happens once, but it can be
done across patients. A clinical trial is such a scheme, with patients as
rounds, schedules as arms and outcome as reward. A trial that
reallocates its randomisation as results accrue is then a \emph{bandit algorithm}.
The correspondence is well established. Response-adaptive
randomisation has been analysed as a multi-armed bandit and shown to trade
in-trial regret against power \citep{villar2015}. Bayesian adaptive designs have been adopted in oncology, particularly in early-phase and platform trials \citep{berry2006}, and platform trials such as I-SPY~2 implement the reallocation in practice \citep{barker2009ispy2}.

This section applies that machinery to the model
that we have discussed in \cref{sec:resistance}.

\subsection{Populations, arms, endpoints}
\label{sec:trial-rl-setup}

Patients are drawn from a population by giving \cref{eq:sr_dynamics} random
parameters: $\alpha_0$ and $k$ log-normal with a $25\%$ spread about the values
of \cref{sec:resistance}, $\eps_R$ normal about $0.70$ with standard deviation
$0.08$ and confined to $[0.40,0.98]$, so that resistance stays partial, the
presenting burden $N_0$ log-normal about $0.30K$ with a $30\%$ spread and
confined to $[0.05K,0.75K]$, and the initial resistant fraction $f_0$
log-normal with median $10^{-3}$ and spread one decade.

Each patient is then a
deterministic trajectory and the randomness in the trial is between patients.

Five arms (schedules) are compared: maximum dose throughout, two metronomic schedules at $u=0.15$ and $u=0.30$, and the containment feedback of \cref{sec:sensitive-resistant} at set points $N_0$ and
$2.5N_0$. Outcomes are recorded at three different time points: the log-kill at six weeks; a
volumetric response rate at eighteen weeks  (defined as the share of patients
whose burden has fallen to $65\%$ of its presenting value by day $126$), and the
time to progression. These mimic clinical practice.

\begin{table}[!htbp]
\centering
\caption{The five arms over $4000$ simulated patients. Response at six weeks is
$-\ln[N(42)/N(0)]$; the volumetric response rate counts a fall to $65\%$ of the
presenting volume by day $126$, TTP is time to progression.
Between-patient standard deviations are in parentheses. The
last column is the delivered dose in drug-days.}
\label{tab:trial-arms}
\begin{tabular}{lrrrr}
\toprule
schedule & response 6\,wk & vol.\ response & TTP (d) & dose \\
\midrule
maximum dose        & $\phantom{-}3.07\ (1.46)$ & $29.2\%$ & $229.9\ (184.4)$ & $720$ \\
metronomic $u=0.15$ & $-0.56\ (0.37)$ & $\phantom{0}1.4\%$ & $445.8\ (170.6)$ & $108$ \\
metronomic $u=0.30$ & $\phantom{-}0.08\ (0.61)$ & $19.8\%$ & $293.1\ (168.2)$ & $216$ \\
contain at $N_0$    & $-0.01\ (0.09)$ & $\phantom{0}0.0\%$ & $273.8\ (179.5)$ & $226$ \\
contain at $2.5N_0$ & $-0.85\ (0.13)$ & $\phantom{0}0.0\%$ & $292.6\ (269.4)$ & $105$ \\
\bottomrule
\end{tabular}
\end{table}

In \cref{tab:trial-arms}, the
best arm on time to progression delivers one seventh of maximum dose's drug,
$108$ drug-days against $720$, and at the same time performs very poorly
at six weeks. Moreover, the between-patient spread in time to progression is
comparable across the arms, with standard deviations of order $170$ to $270$
days, so the differences of means are read against a common scale of variation.

\subsection{Sample sizes for separating the arms}
\label{sec:trial-rl-power}
At $80\%$ power with a two-sided $5\%$ test, separating the best arm on time to
progression from each of the others takes between eleven and thirty-four
patients per arm. The standardised differences run from $1.22$ against maximum
dose down to $0.68$ against containment at $2.5N_0$, which are large effect sizes,
so this range of sample sizes should be considered a lower bound.

The same calculation on response at six weeks returns between $1.1$ and $2.2$
patients per arm, at standardised differences of $2.7$ to $3.8$. The early log-kill
separates the arms by several times its own between-patient spread, whereas time
to progression separates them by a fraction. The fast endpoint therefore requires
about fifteen times fewer patients, and the saving in calendar time is even larger,
six weeks against the year or two a progression endpoint takes to mature.

On these two criteria, which a trial specialist would focus on, there would be a
strong case for replacing the progression endpoint with the fast response one as a
surrogate. The arm it selects, however, is maximum dose, which has the shortest time to progression of the five.
This reflects the sensitive--resistant dynamics of \cref{sec:sr-model}, discussed below in \cref{sec:trial-rl-endpoint}.

\subsection{The readout delay and the benefit of adaptivity}
\label{sec:trial-rl-delay}

Reallocation in a trial requires observed outcomes. Let $D$ be the readout delay measured
in patients, the accrual rate times the time to outcome, so that the outcome of
patient $i$ becomes visible when patient $i+D$ enrols. A phase~III accruing
fifteen patients a month against a two-year progression endpoint has
$D\approx360$.  Delayed feedback of this kind has a bandit theory of its own, in
which the regret of an online rule degrades additively in the delay
\citep{joulani2013}.

To measure the benefit of adaptivity, we ran a Gaussian bandit calibrated on \cref{tab:trial-arms} at $N=600$ over $200$ replicate trials per delay, with the reward being the patient's
progression-free time. We compare fixed randomisation with posterior sampling, one of the earliest suggestions for adaptive clinical trials
\citep{thompson1933}. Thompson sampling relies on Bayesian estimates and takes optimal actions according to the posterior distribution, which automatically balances exploration and exploitation \citep{lattimore2020}.

First, adaptivity does not help the trial decision. Both rules
identify the best arm in every one of the $200$ replicates at every delay
examined. At $N=600$ the trial carries $120$ patients per arm against the
thirty-four \cref{sec:trial-rl-power} requires for its hardest comparison, so the
selection is determined by the sample size irrespective of the allocation rule.
The benefit of adaptive allocation here is that fewer patients receive an
inferior schedule during the trial.

\begin{figure}[!htbp]
\centering
\includegraphics[width=\textwidth]{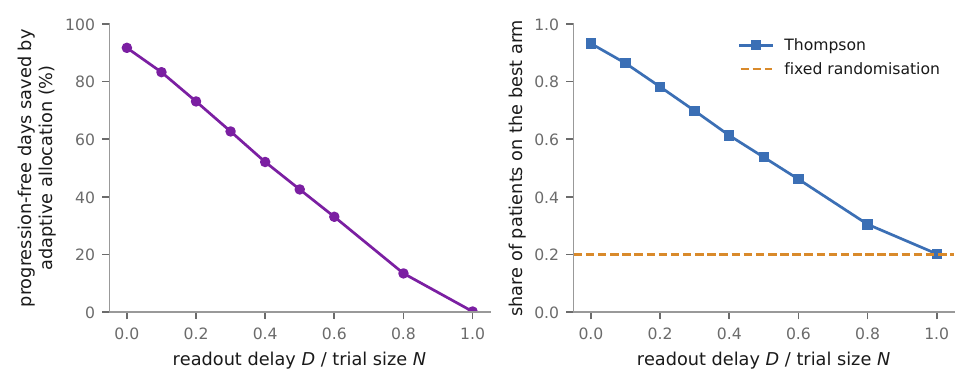}
\caption{\textbf{Effect of the readout delay on adaptive allocation.} \emph{Left:} the
share of the progression-free patient-days lost under fixed randomisation
(relative to allocating every patient to the best arm) that posterior sampling
saves, against the delay expressed as a fraction of the trial size.
\emph{Right:} the share of patients allocated to the best arm; fixed
randomisation gives $1/5$ by construction, and adaptive allocation converges to
it as the delay grows.}
\label{fig:trial-delay}
\end{figure}

Second, the readout delay removes that benefit smoothly and
completely. Fixed randomisation forgoes, over the trial, a number of progression-free
patient-days relative to allocating every enrolled patient to the best arm.
The share of these days that posterior sampling saves falls from $92\%$ when feedback is immediate to $33\%$ at $D=360$, the delay a
two-year endpoint imposes, and to nothing at $D=N$; the share of patients
reaching the best arm falls from $0.93$ to the one in five that fixed
randomisation gives by construction (\cref{fig:trial-delay}). The controlling
ratio is $D/N$. At a delay comparable to the trial size an adaptive trial
behaves like a fixed-randomisation trial, because every allocation decision is made
before outcomes are available. The trade between in-trial regret and
the power of the final comparison is the one identified for response-adaptive
designs by \citet{villar2015}.

\subsection{Opposite rankings by early and late endpoints}
\label{sec:trial-rl-endpoint}

\begin{figure}[!htbp]
\centering
\includegraphics[width=0.72\textwidth]{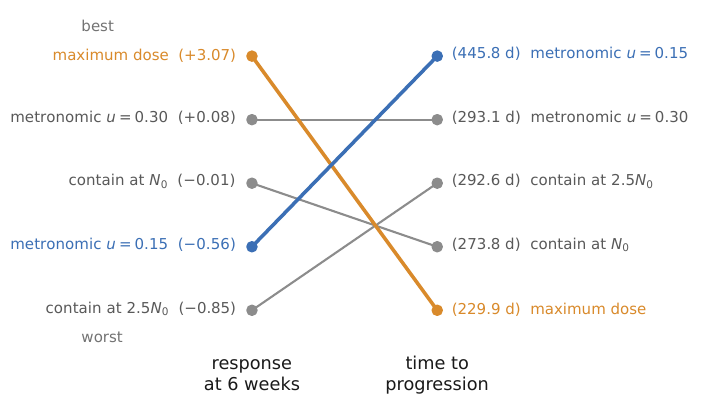}
\caption{\textbf{Ranking of the arms by early and late endpoints.} The five arms ranked by the endpoint that
is available at six weeks, on the left, and by time to progression, the endpoint the schedules are meant to
improve, on the right. Maximum dose (orange) runs from first to last and
metronomic $u=0.15$ (blue) from very bad to best. A trial that reallocates on early
response converges to the worst time to progression.}
\label{fig:trial-reversal}
\end{figure}

A way around the delay problem is to adapt on a faster endpoint.
Response at six weeks is available almost immediately, which would make $D/N$
negligible and restore the whole of the benefit just measured, with a fifteenth
of the patients by \cref{sec:trial-rl-power}.
\Cref{fig:trial-reversal} shows the consequence of this substitution.

Maximum dose has the deepest early response, $3.07$ log-kill at six weeks, and
the highest volumetric response rate, $29\%$. It also has the shortest time to
progression of the five, $230$ days. Metronomic $u=0.15$ produces a volumetric
response in about one patient in seventy and nearly doubles the time to
progression, to $446$ days. Across the five arms the rank correlation between
response at six weeks and time to progression is $-0.50$, so in this model the
early endpoint is negatively associated with the late one and favours the opposite schedule.

The reversal is due to competitive release in the dynamics of
\cref{sec:resistance}, observed at two different times. The sensitive and the resistant populations compete for
one carrying capacity. Maximum dose clears the sensitive population fastest,
which an imaging study at six weeks records. Clearing it lifts the suppression
of the resistant population, which then rebounds with cells insensitive to the
drug, and a progression endpoint records this rebound. The early and late
endpoints measure opposite effects of the same treatment, so the schedules
that do best on one tend to do poorly on the other, and maximum dose goes
from first place to last. This is the
argument adaptive therapy makes for containment
\citep{gatenby2009, zhang2017, gatenby2020integrating}.

In the vocabulary of surrogate-endpoint validation, the early endpoint fails
the criteria a surrogate must satisfy before it can substitute for the clinical
outcome. The treatment effect on time to progression is not captured by the
treatment effect on early response, so the condition of \citet{prentice1989} is
violated. The association between
the two treatment effects across arms, the quantity trial-level surrogacy
requires \citep{buyse2000}, is of the wrong sign, so no surrogacy relation
fitted on these arms could be used to predict the outcome of a new one.

\subsection{Limitations}
\label{sec:trial-rl-limits}

The arm set is finite and fixed and adaptation to the patient's trajectory
is present only in the containment feedback built into two of them, so
the schedule space is explored very little. Designs that do adapt within the patient are dynamic
treatment regimes, and their estimation and trial designs are a separate
literature \citep{murphy2003, chakraborty2014, laber2014}. The response endpoint is a volumetric threshold, not a regulatory response criterion. Accrual is treated as uniform and the delay as
deterministic. The population model has heterogeneity in
parameters but not in the model form. A trial run on patients whose tumours
obey different equations could separate these arms differently.

\subsection{Relation to the literature}
\label{sec:trial-rl-lit}

The bandit reading of a clinical trial is the oldest applied setting for the
exploration--exploitation problem \citep{thompson1933, suttonbarto2018}, and
the specific tension this section measures (response-adaptive
randomisation reduces the harm borne inside the trial while doing little for,
and sometimes damaging, the power of the final comparison) is the central
finding of the design literature on such rules \citep{villar2015}. The
degradation of an adaptive rule under delayed outcomes is quantified in the
bandit literature by
\citet{joulani2013}. Bayesian adaptive designs \citep{berry2006} and oncology
platform trials \citep{barker2009ispy2} supply the operational machinery, and
I-SPY~2 in particular adapts on an early endpoint, which is the substitution
that might be unsafe for schedule comparisons of this kind.
The framework for judging that substitution is surrogate-endpoint validation,
individual-level in the sense of \citet{prentice1989} and trial-level in the
sense of \citet{buyse2000}, with response itself defined by the RECIST criteria
\citep{eisenhauer2009recist}. Trials that adapt within rather than across
patients belong to the dynamic treatment regime tradition \citep{murphy2003,
chakraborty2014, laber2014}. Finally, the
schedules compared here are dose optimisation questions in the regulatory
sense. The argument that registration doses are chosen by tolerance instead of
outcome, and that the optimum frequently lies below the maximum tolerated dose,
has been made repeatedly from the pharmacological \citep{le2009dose,
postel2009clinical, sachs2016optimal} and the regulatory side
\citep{fouriezirkelbach2022improving, shah2021drug}.

%% file: sections/offline_rl.tex
\section{Offline Reinforcement Learning from standard-of-care records}
\label{sec:offline-rl}

The improvement a trial would give (\cref{sec:trial-rl}) may already be implicit
in the data that ordinary practice generates, and the offline methods
of
\cref{sec:rl-offline} \citep{levine2020offline} might be able to extract it.
However, when prescribing is nearly
deterministic given the patient, the records may contain little or no information about the
schedules that could actually bring a benefit. In this case, an algorithm may end up either recommending actions without evidence supporting their value
or returning current practice. Is it possible to learn better clinical decisions from existing records?

\subsection{The offline problem and the behaviour policy}
\label{sec:offline-rl-setup}
We take as observation the pair of binned logarithms
\begin{equation}\label{eq:off-state}
  x=\big(\log_{10}(N/K),\ \log_{10}f\big),\qquad f=\Rz/N,
\end{equation}
which we aggregate on a $20\times12$ grid. This is done for the sake of simplicity so we can apply tabular methods. Note that these are not Markov states for the population.
\begin{remark}[Non-Markovian observations]
 \label{rem:off-markov}
The observation  defined in \cref{eq:off-state} is not a Markov state for the
population, because it has no information about the patient. It aggregates different patients only by their burden and the fraction of resistant cells but leaves out the parameters that determine the individual response to therapy. Coarse-graining in bins also produces an aggregation, but mixing across patients is the larger effect here.
\end{remark}

The action is one of six dose levels held for a $21$-day
cycle: a hold $u=0$, the metronomic $u=0.15$ of \cref{sec:trial-rl-setup}, an intermediate dose $u=0.4$,  and the three levels prescribed by standard of care $\{0.70,0.85,1.00\}$ (see below). The cost of a cycle is \cref{eq:sr_cost}'s harm integral at $m=2$ with a
terminal weight and no cost on dose. The horizon is $24$ cycles. Patients are drawn
from \cref{sec:trial-rl-setup}'s population.

\paragraph{The behaviour policy.} Standard of care is modelled as a
clinician-specific fixed dose level drawn from $\{0.70,0.85,1.00\}$, a holiday once
the patient's cumulative tolerance is reached, and withdrawal at progression. A
fraction $\eps$ of prescriptions is drawn uniformly from the dose grid.
The randomised fraction plays an important role in what follows. Ordinary practice is $\eps=0$, while  $\eps=1$ would correspond to full randomisation of the doses among those possible.

\paragraph{The target.} The target is the arm that
\cref{sec:trial-rl} selected, metronomic $u=0.15$. In fresh patients it
costs $272.0$, against $306.3$ for standard of care and $306.8$ for maximum dose throughout, an improvement of about $11\%$.
For reference, an oracle giving every patient
their own best fixed rate would cost $264.3$.

This section asks what fraction of this improvement an offline learner can recover.

\subsection{Coverage}
\label{sec:offline-rl-cover}

\begin{figure}[!htbp]
\centering
\includegraphics[width=\textwidth]{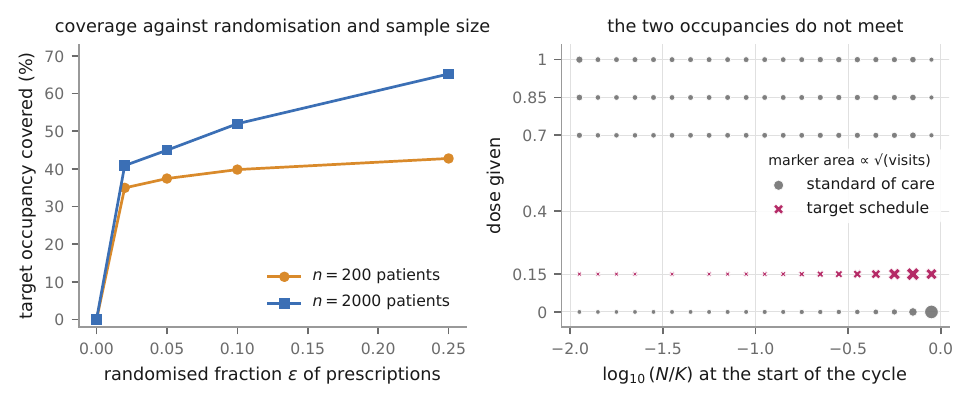}
\caption{\textbf{Overlap between the log and the target schedule.} \emph{Left:} the share of the
target schedule's occupancy supported by the log, against the randomised
fraction $\eps$, for two cohort sizes. \emph{Right:} the state--action pairs
actually visited, in burden and dose; standard of care occupies four dose levels
none of which is the target schedule. }
\label{fig:off-cover}
\end{figure}

In a log of standard of care with no randomisation, the overlap of given doses with
the target is empty (see the right panel of \cref{fig:off-cover}). In the
language of \cref{eq:rl-concentrability} the concentrability coefficient is $C_\infty=\infty$
and the standard bound is vacuous. This reflects a real lack of data, not a technicality of the bound.
Standard of care prescribes doses in
$\{0,0.70,0.85,1.00\}$ while the target schedule prescribes $0.15$ at every cycle.
No patient treated by the rule ever receives that dose under any burden, so there is no evidence about its efficacy.

Randomisation can supply the missing coverage. Going from $\eps=0$ to $\eps=0.02$ at
fixed cohort size already adds about forty percentage points of the target's
occupancy (\cref{fig:off-cover}, left). This is one motivation for sequential randomised designs.

\subsection{The offline methods on a standard-of-care log}
\label{sec:offline-rl-alg}

We start by running offline reinforcement-learning algorithms on the $\eps=0$
log of $2000$ patients and evaluate them by rolling
each learned policy out on $3000$ fresh patients.
The methods of \cref{sec:rl-offline} are considered: unconstrained fitted $Q$-iteration; a
pessimistic scheme that penalises the empirical cost by $\kappa\,n(x,u)^{-1/2}$
and excludes state--action pairs the log does not contain;
batch-constrained $Q$-learning (BCQ); implicit $Q$-learning (IQL).

In principle an offline learner could i) reproduce the behaviour policy, i.e. recommend what clinicians already do; ii) improve within the support, i.e. find a better combination of actions that were observed in the data (for example systematically choose one of the three possible doses); or iii) extrapolate outside the support, i.e. recommend actions never seen in the data. We now describe which of these the different algorithms do.

\begin{table}[!htbp]
\centering
\caption{Offline methods on records of standard of care, at $\eps=0$.
``claims'' is each method's own estimate of its cost from the empirical MDP;
``incurs'' is what it costs on $3000$ fresh patients; ``agrees'' is the
fraction of states at which the learned policy prescribes what standard of care
prescribed. Only the first row ever recommends an action the log does not
contain. The three pessimistic
penalties $\kappa=0,1,5$ return nearly the same policy (the policies differ at no more than $6\%$ of the states and incur the same cost to within $0.2$) and are collapsed into one row.
At $\kappa=0$ the penalty vanishes but unvisited pairs are still excluded,
so that row is a support restriction without a penalty, not an unconstrained
control.}

\label{tab:off-alg}
\begin{tabular}{lrrr}
\toprule
method & claims & incurs & agrees \\
\midrule
fitted $Q$-iteration, unconstrained & $\phantom{00}0.7$ & $437.0$ & $40\%$ \\
pessimistic, $\kappa=0$ to $5$ & $250$--$266$ & $307.6$ & $64$--$67\%$ \\
IQL, expectile $0.02$ to $0.1$ & $271$--$286$ & $307.7$ & $64$--$65\%$ \\
BCQ, $\tau=0$              & $249.8$ & $307.6$ & $64\%$ \\
BCQ, $\tau=0.05$           & $266.3$ & $320.5$ & $65\%$ \\
BCQ, $\tau=0.1$            & $270.1$ & $316.1$ & $65\%$ \\
BCQ, $\tau=0.2$            & $272.6$ & $313.7$ & $66\%$ \\
BCQ, $\tau=0.5$            & $283.0$ & $308.6$ & $70\%$ \\
BCQ, $\tau=0.9$            & $294.9$ & $307.1$ & $90\%$ \\
\midrule
\emph{standard of care}            & --- & $306.3$ & $100\%$ \\
\emph{maximum dose throughout}     & --- & $306.8$ & --- \\
\emph{target}: metronomic $u=0.15$ & --- & $272.0$ & --- \\
\bottomrule
\end{tabular}
\end{table}

The first row of \cref{tab:off-alg} exemplifies the failure of a naive offline approach.
At every one of the presenting states, the policy the
unconstrained learner recommends is an action that appears nowhere in the log.
The policy costs $437$ on fresh patients, worse than every
schedule in \cref{tab:trial-arms} and $43\%$ worse than current practice,
while its estimate of its own cost is essentially zero. This happens because
for all unvisited state--action pairs the estimated
cost is set by the initialisation, and if this initial value is optimistic, the minimisation selects it, and
the error propagates backwards through backups into the states that are
visited. This is the failure mode \citet{gottesman2019}
identify in clinical applications of the same methods.

The constrained methods avoid this failure, but they select only actions that are present in the log. They all land within $5\%$ of standard of care, largely agreeing with it. This is the intended behaviour of a pessimistic estimator, which does not recommend actions it cannot evaluate and therefore recommends current practice.

Comparing the ``claims'' and ``incurs'' columns shows a second effect:
every method consistently underestimates its own cost based on the log data.
This is the remark made in \cref{sec:rl-offline}
that evaluation is a separate problem from optimisation.
A study reporting only the claims column would report a
success in every row, whereas all of them either fail or do not improve on standard of care when confronted with fresh patients.
\subsection{Learning with logs from randomised practice}
\label{sec:offline-rl-eps}

\begin{figure}[!htbp]
\centering
\includegraphics[width=\textwidth]{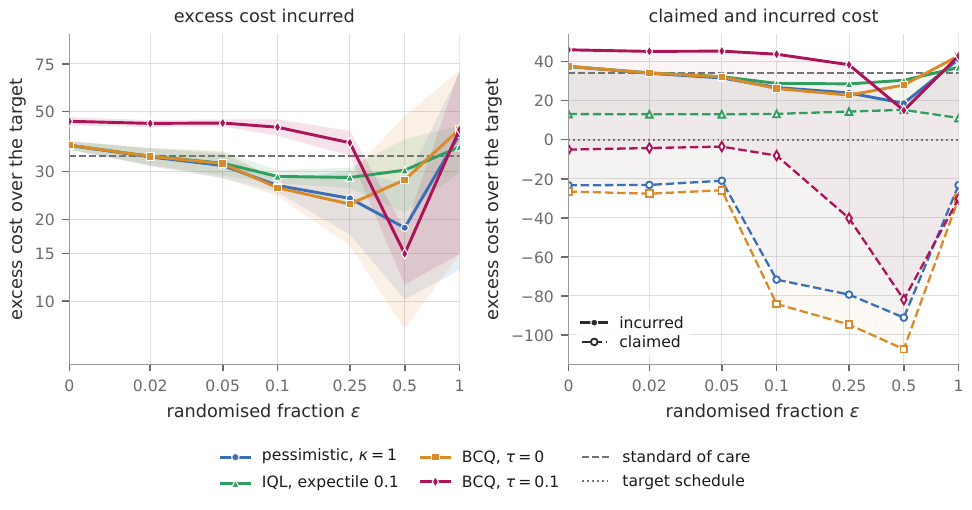}
\caption{\textbf{Offline methods on logs with a randomised fraction of prescriptions.}
\emph{Left:} the excess cost over the target schedule that each method incurs on $3000$ fresh patients, against the
randomised fraction $\eps$. Bands are one replicate standard
deviation over six logs.
\emph{Right:} the excess cost each method estimates for itself (dashed) against the one it
incurs (solid). An estimate below the dotted line corresponds to a claim to beat the target schedule.
The gap between the two curves of the same colour measures how much a method underestimates its own cost. IQL is the only method that does not grossly underestimate its cost from log data.}
\label{fig:off-eps}
\end{figure}

We now repeat the experiment of \cref{sec:offline-rl-alg} at $\eps=0.02$, $0.05$, $0.10$, $0.25$, $0.50$ and $1$, with the
cohort size, the state grid, the dynamic programme and the evaluation held
fixed, so that the log is the only thing that varies. Six replicate logs are
generated at each $\eps$ and every learned policy is rolled out on the same $3000$
fresh patients. The left panel of \Cref{fig:off-eps} displays the excess cost a method incurs over the target schedule, so that the target is at zero and standard of care is a line at
$34.3$ (see the last three rows of~\cref{tab:off-alg}).
If the log has been generated with a sufficient level of randomisation, offline methods can improve on standard practice. Although coverage is already about $40\%$ at $\eps=0.02$, the improvement is modest at that level of randomisation. Significant gains appear at larger randomised fractions, even though all methods fall short of recovering the target policy. As the right panel of \Cref{fig:off-eps} shows, they all suffer from the evaluation issue and underestimate their cost from log data, grossly so for every method except IQL.

\begin{clinicbox}[title={Learning schedules from clinical records}]
The first obstacle to learning better
schedules from standard-of-care records is neither the size of the records nor the
algorithm. When prescribing is nearly deterministic given the
patient, the data contain no evidence about alternatives. Randomising a fraction
of decisions changes the data from uninformative to partially
informative about schedules nobody currently gives.

Randomisation in clinical trials is ethically justified by clinical equipoise, that is, uncertainty within the expert medical community about which of the randomised treatments is superior. Under equipoise, randomisation is ethically permissible and arguably required, since withholding a potentially better treatment from the control arm is no more justified than withholding a potentially worse one from the experimental arm~\citep{chien2022multi}. Randomising mainly to improve data coverage for a learning algorithm, instead of to answer a clinical question from which the patients would benefit, is ethically less clear, and each randomised arm then needs careful justification.
\end{clinicbox}

The learner trained on randomised logs falls short of the target mainly because the observation does not identify the patient: each cell mixes individuals whose optimal doses differ because they have different parameters, and finer binning would not remove this.

\begin{figure}[!htbp]
\centering
\includegraphics[width=\textwidth]{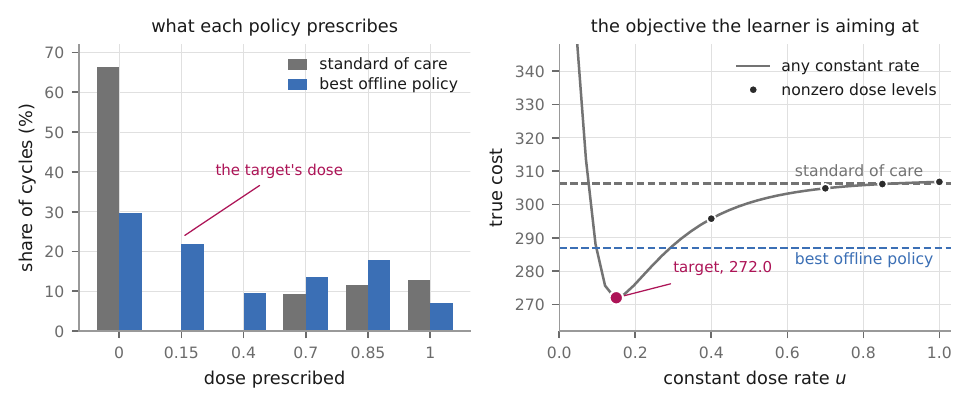}
\caption{\textbf{Dose distribution of the best offline policy.} \emph{Left:} the share of cycles at each of the six dose levels, for
standard of care and for the best policy any method returns (BCQ at $\tau=0.1$
on a log with half the prescriptions randomised, $\eps=0.5$,
averaged over six logs). The
learner does use the target's dose, which standard of care never gives, but also spreads out to other doses.
\emph{Right:} the cost of a constant dose rate, with the five nonzero dose levels of the action set marked. Dashed rules: standard of care, and the best offline policy.}
\label{fig:off-shape}
\end{figure}

Every method here selects its policy by
minimising the cost of the fitted model, and, as pointed out in \cref{rem:off-markov}, the observations defined here mix patients of different types, so the policy that
looks best under the fitted kernel is not the best one. The bias does
not vanish with more data or with grid refinement. This is also reflected in the policy identified by the best offline method, shown in \Cref{fig:off-shape}.

\begin{clinicbox}[title={Personalised therapy}]
Tailoring the treatment to a patient requires observing those properties of the state and of the parameters that contain the information about the optimal dose. A controller that personalises on the basis of irrelevant observations can even do worse than one that treats all patients equally.
Individualised dosing requires a measurement informative about both patient and
tumour. \Cref{sec:marrow-pomdp} gives an example of this approach, in which
the nadir count measures the unknown marrow sensitivity.
\end{clinicbox}

\subsection{Limitations}
\label{sec:offline-rl-limits}
We already discussed the lack of information about individual patients' profiles.
The behaviour policy is highly simplified. Real prescribing varies with performance
status, comorbidity and preference, all of which would widen the support
somewhat. Probably none of those would put a dose $0.15$ into the record
at a burden of $0.3K$, however.
The resistant fraction $f$ is treated
as measurable, which, as we know from Part~\ref{part:po}, it is not.
Confounding is absent by construction, since the
simulated prescriber does not act on anything the log omits, whereas a real log
would contain confounding.
The randomisation is uniform over the whole dose grid, which is small.
This is the most informative design but not a
clinically admissible one. A randomisation confined to a band around the
prescribed dose would extend the support more slowly.
The optimal $\eps$ near a half is a
property of this cohort size and this state. The shape of the curve should
generalise, but the location of its minimum need not.

\subsection{Comparison of the online and offline experiments}
\label{sec:offline-rl-pair}

The last two sections describe one experiment run under the two conditions in which data about schedules can arise.
The online setting of \cref{sec:trial-rl} supplies the support by construction. Its arms are
randomised, the singular containment value is placed in the set by hand, and
the algorithm can gather the evidence an offline learner might lack. In the trial
the limiting factor is the objective, since the only endpoint that arrives in time to provide feedback
is the one that ranks the arms incorrectly.
For the offline learner the objective is not in question. Its limits are the coverage of the log and, once randomisation supplies coverage, an observation that does not identify the patient (\cref{rem:off-markov}), which biases both the policy it selects and its estimate of that policy's cost.

In neither experiment is the limitation a shortage of data, the problem from which most reinforcement-learning applications suffer.
Two thousand patients' records and six hundred trial patients already exceed the sample
complexity of either problem.

\subsection{Directions}
\label{sec:offline-rl-directions}

\paragraph{Model-based candidates.} \Cref{sec:rl-pg} showed that a
value-based learner can express a singular arc only if the singular value lies
in its action set, and \cref{sec:trial-rl} put that value there by hand, which
is not possible in the clinic. A weaker version is available. The
control theory of Parts~\ref{part:oc} to~\ref{part:po} predicts where a
singular arc is located as a function of parameters that can be estimated, so a model
can suggest where to look. This use of a model tolerates model error, because the model only proposes candidate schedules to be tested.

\paragraph{Randomisation in practice.} By
\cref{sec:offline-rl-cover}, drawing $2\%$ of prescriptions at random gives
about forty percentage points of the target schedule's occupancy but achieves little or no improvement. A significant gain over standard of care requires a large fraction of randomised prescriptions. Whether this variation is already in the data and how much added randomisation is acceptable are questions for clinicians and regulators.

\paragraph{Evaluation on held-out patients.} Every method in
\cref{tab:off-alg} understated its own cost. For all of them the
claim fell below what standard of care costs while the actual deployment of the learned policy cost more. A literature reporting only the claims column would record all of them as successes. \Cref{fig:off-eps} shows the discrepancy. Offline clinical reinforcement learning needs accurate
off-policy evaluation more than new methods for policy optimisation
\citep{thomas2016, gottesman2019}.

\subsection{Relation to the literature}
\label{sec:offline-rl-lit}

The methods examined here are the standard ones, and their failure modes are
well known. Extrapolation error at state--action pairs
the behaviour policy never visits is described as the main difficulty of the offline setting by
\citet{levine2020offline}. Batch constrained methods address it by restricting the admissible actions to those the data support \citep{fujimoto2019bcq}.
Conservative and implicit value-learning schemes address it by penalising, or never
forming, a cost estimate at unsupported actions \citep{kumar2020cql,
kostrikov2022iql}. The clinical instance most often cited, the sepsis
treatment policy learned from intensive-care records by
\citet{komorowski2018}, was criticised on these grounds. The reporting
standards proposed in response \citep{gottesman2019} are designed to make the
absence of support visible before a policy is recommended. The constructive
response belongs to the dynamic treatment regime literature, whose sequential
multiple-assignment randomised designs are intended to provide the support that
observational data cannot supply
\citep{murphy2003, chakraborty2014, laber2014}.

%% file: sections/conclusions.tex
\section{Conclusions and perspectives}
\label{sec:conclusions}
\subsection{What is the objective of treatment?}
\label{sec:conc-objectives}
A control problem has three parts (dynamics, admissible controls and objective),
and the literature has spent most of its effort on the first two, debating the
dynamics in detail and stating the admissible controls with care.
The examples in this review show that defining the objective requires at least
the same effort, since for fixed dynamics and control space the objective can
change the optimal schedules radically.

The clinical-trial community has already formalised this requirement.
The \textsc{ich} \textsc{e9(r1)} addendum requires that a trial
state its \emph{estimand} (the treatment conditions, the
population, the variable, the population-level summary, and the strategy for
each intercurrent event) before its analysis, on the grounds that a treatment effect is
uninterpretable until the question it answers is written
down~\citep{ich2019e9r1}. A cost functional plays the same role for a scheduling
problem. The adaptive-therapy literature
has reached the same point from the biological side, listing among its open
questions what success should mean~\citep{west2023openquestions}.

Deriving the objective from clinical practice would be desirable, but it is harder than importing it from a trial protocol. The quantity that a patient trades against tumour burden typically is not in the record, the endpoints that are
recorded are surrogates chosen for measurability, and the conditions under which
a surrogate can stand in for the endpoint are restrictive and rarely
checked~\citep{prentice1989, buyse2000}.

\subsection{Using simplified models}
\label{sec:conc-models}

All models in this review are simplifications, and their most useful outputs are structural: that an optimum is bang--bang with a singular
arc, that the switching function is a comparison of two prices, that two agents
with separate budgets should each be used where it gives the most log-kill per
unit dose, that containment and cure are different regimes rather than competing
policies. A clinical demonstration that this kind of output can be useful is the adaptive
abiraterone experience, where a deliberately coarse two-population model, used
to time withdrawal rather than to predict a trajectory, substantially prolonged
response against a continuous schedule~\citep{zhang2017, zhang2022abiraterone}.
Such models are more reliable for proposing candidate schedules than for
prescribing doses, which can be very sensitive to model error.

Regulators have arrived at a similar conclusion from a different direction. The
\textsc{fda}'s draft framework for artificial intelligence in regulatory
decision-making asks for
\emph{credibility evidence} proportional to risk, assessed against a declared
context of use, so that the same model may be adequate for one claim and
inadequate for another~\citep{fda2025ai}. The dose-optimisation guidance that
came out of Project Optimus likewise invites model-informed approaches to
dosage selection while declining to accept a model in place of a
comparison~\citep{fda2024optimus}.

A harder case arises when several models fit the data equally well but
recommend different schedules. This is the calibration problem the
adaptive-therapy community identifies as unsolved~\citep{west2023openquestions}.
Good practice here is to report a recommendation when it is stable
across the family of models consistent with the data and, when it is not, to
report the disagreement together with the measurement
that would resolve it.

\subsection{Information relevant to scheduling}
\label{sec:conc-information}

The information useful for therapeutic optimisation is information about both the patient and the tumour. Circulating tumour DNA is attractive here
less for its sensitivity than for being repeatable at a cadence that imaging
cannot match~\citep{bettegowda2014, tie2022circulating}.
The informativeness of a clinical record is also
a design variable. Standard-of-care prescribing is
nearly deterministic given the patient, so its record contains no evidence about
the schedules that could improve on it. This deficit can be remedied by deliberate
variation, as the dynamic treatment regime literature has
argued for two decades~\citep{murphy2003, chakraborty2014, laber2014}.

\subsection{Regulatory and ethical constraints}
\label{sec:conc-limits}

Randomising a patient between options requires uncertainty within the
expert community about which is preferable. This is clinical equipoise, and it
is a collective standard~\citep{freedman1987}.
Randomising among the dose levels already in use is
compatible with it, since the variation already exists. The
improvement, however, may lie at doses or schedules nobody currently
prescribes, because the community is
confident about the standard of care, and a model of this kind questions
precisely that confidence. Extending the support where equipoise is contested is
more difficult.

The regulatory position on dose has moved in this direction. Project
Optimus and the guidance that followed it push dose selection in oncology away
from the maximum tolerated dose and towards comparison of more than one dosage,
supported where appropriate by model-informed
analysis~\citep{fda2024optimus}.

The position on deployed policies is more complex. A rule that sets doses is a
high-risk system under the European framework, with obligations for risk
management, human oversight and post-market monitoring that attach to the
deployer and not only to the developer~\citep{euaiact2024}. This review gives
a concrete argument for the last of those. Several of the policies learned in
\cref{sec:offline-rl} from standard-of-care records report a
cost below that of the best schedule the review has produced, while all of them incur a cost
above current practice, and no internal diagnostic available to the learner
detects the discrepancy. A monitoring regime that audits a
model's own confidence would certify such a policy; only evaluation on
patients the learner never saw reveals the problem. This is the minimal
standard we consider defensible, and the one used throughout Part~\ref{part:rl}.

A further obstacle to exploration is that the cost of
deploying a schedule that is worse than current practice is borne by identifiable
patients, whereas the cost of not deploying one that is better is not accounted for.

\subsection{A closing remark}
\label{sec:conc-close}
In this review we have discussed the problem of cancer treatment scheduling from the point of view of decision-making theory. We hope to have given an overview of this field that can raise the interest of physicists and modellers at large. We believe that the potential of quantitative approaches to cancer treatment scheduling is still largely untapped.

%% file: sections/acknowledgements.tex
\section*{Acknowledgements}

This work was supported by AIRC (Associazione Italiana per la Ricerca sul Cancro)
via grant MFAG-25040 to A. Puliafito; FPRC ETS 5 per mille, Ministero della Salute 2022 --
CARESS to A. Puliafito; MUR (Dipartimenti di Eccellenza DM 11/05/2017 n262)
to the Department of Oncology, University of Turin (2023--2027 14586 DIORAMA); Italian Ministry of Health, Ricerca Corrente 2025–2026. We acknowledge fruitful discussions
with Livio Trusolino and Andrea Bertotti.

\section*{Declaration of competing interest}
The authors declare that they have no known competing financial interests or
personal relationships that could have appeared to influence the work reported
in this paper.

\section*{Declaration of generative AI and AI-assisted technologies in the manuscript preparation process}
During the preparation of this work the authors used Anthropic's Claude Opus 5 in order to assist with language editing of the manuscript, code generation, parameter sweeping and plot generation. The authors also used Google's Gemini (v. 3.6 Thinking), OpenAI's ChatGPT (v. 5.6 Sol Extra High) and Google Scholar Labs as an aid for literature search. After using these tools/services, the authors reviewed and edited the content as needed and take full responsibility for the content of the published article.

%% file: sections/appendix.tex
\makeatletter
\@ifpackageloaded{longtable}{}{\PackageError{appendix}{The notation tables need
  \string\usepackage{longtable} in preamble.tex}{Add it after \string\usepackage{booktabs}.}}
\makeatother
\providecommand{\Needspace}[1]{}
\section{Notation}
\label{app:notation}

Each table lists the
symbols that section introduces, in order of first appearance. An equation number
in brackets, or a section number, gives the place where each symbol is defined. A
symbol that keeps its meaning is listed only once, where it first appears. A symbol
that takes a new meaning in a later section is listed again in that section, marked
\emph{new meaning}. \Cref{tab:not-reuse} at the end collects the letters that carry
more than one meaning.

\newcommand{\notblock}[2]{%
  \par\Needspace{7\baselineskip}\medskip\noindent\textbf{\Cref{#1}. #2}\par\nopagebreak\smallskip\nopagebreak}
\newcommand{\newm}{\emph{new meaning}: }
\setlength{\LTpre}{2pt}\setlength{\LTpost}{4pt}\setlength{\LTleft}{0pt}\setlength{\LTright}{0pt}

\notblock{sec:oc-fundamentals}{Fundamentals of optimal control theory}
{\small
\begin{longtable}{@{}p{0.20\linewidth}p{0.12\linewidth}p{0.62\linewidth}@{}}
\toprule
Symbol & Where & Meaning \\
\midrule
\endhead
$x$, $x_0$ & \eqref{eq:sys_dynamics} & state; its value at the initial time $t_0$ \\
$u$, $\U$ & \eqref{eq:sys_dynamics} & control; the set of admissible control values \\
$f$ & \eqref{eq:sys_dynamics} & vector field of the controlled dynamics \\
$J[u]$, $T$ & \eqref{eq:cost_functional} & cost functional; horizon \\
$g$, $h$ & \eqref{eq:cost_functional} & running cost; terminal cost \\
$\Ham$, $\costate$ & \eqref{eq:hamiltonian} & control Hamiltonian; costate, the marginal cost of the state and, throughout this review, a reproductive value. Its dynamics are \eqref{eq:adjoint_dynamics}, its terminal condition \eqref{eq:transversality_cond} \\
$\tau$, $\epsilon$, $v$ & \S\labelcref{sec:pmp} & time, duration and alternative value of a needle variation. These meanings hold only within that derivation, and $\epsilon$ is lunate, unlike $\eps$ \\
$\Delta$ & \eqref{eq:needle_kick} & jump in the velocity produced by the needle \\
$A(t)$, $\Phi(t,\tau)$ & \eqref{eq:variational}, \eqref{eq:delta_x_terminal} & Jacobian $\nabla_x f$ along the optimum; state-transition matrix of the variational equation \\
$W$ & \eqref{eq:costate_is_gradient}, Thm.~\labelcref{thm:verification} & smooth candidate for the cost-to-go, as used in the verification theorem \\
$\Hmin$ & \eqref{eq:minimised_hamiltonian} & minimised Hamiltonian, $\min_{v\in\U}\Ham$ \\
$f_0$, $f_i$, $b_i$ & \eqref{eq:affine} & drift, control vector fields and linear control costs of a control-affine system \\
$\switch^{(i)}$ & \eqref{eq:switchfun} & switching function, $\p\Ham/\p u_i$ \\
$u^i_{\max}$ & \eqref{eq:bangbang} & upper bound on the $i$-th control \\
$c(x)$, $\eta$ & \eqref{eq:adjoint_stateconstraint} & state constraint $c(x)\le0$; its measure-valued multiplier \\
$\Val$ & \eqref{eq:value_function_def} & cost-to-go, the optimal cost of continuing from $(t,x)$ \\
$\rho$ & Rem.~\labelcref{rem:discounting} & discount rate \\
\bottomrule
\end{longtable}\addtocounter{table}{-1}}

\notblock{sec:cellcycle}{The cell cycle as a control target}
{\small
\begin{longtable}{@{}p{0.20\linewidth}p{0.12\linewidth}p{0.62\linewidth}@{}}
\toprule
Symbol & Where & Meaning \\
\midrule
\endhead
$G$, $S$, $M$ & \S\labelcref{sec:gsm-model} & cell-cycle compartments: $G_1$ with the exchanging $G_0$ pool; DNA synthesis; $G_2$ with mitosis \\
$N$ & \S\labelcref{sec:gsm-model} & tumour burden, $G+S+M$ \\
$\alpha(N)$, $\beta$, $\gamma$ & \eqref{eq:gsm} & recruitment rate $G\to S$; transit rates $S\to M$ and $M\to 2G$ \\
$\delta$ & \eqref{eq:gsm} & loss (death) rate \\
$\cycfrac$ & \eqref{eq:gsm_eps} & cycling fraction $(S+M)/N$ at flux equilibrium \\
$\alpha_0$, $K$ & Rem.~\labelcref{rem:alpha_form} & recruitment rate at small burden; carrying capacity \\
$u_1,\dots,u_4$ & \eqref{eq:gsm_controlled} & doses of the four drug classes of \cref{tbl:drugclasses} \\
$a$, $\phi$, $\theta$ & \eqref{eq:gsm_dictionary} & drugged recruitment rate; fraction of $S$ cells that pass on to $M$; fraction of $M$ cells that complete division \\
$\mu_G$, $\mu_S$, $\mu_M$ & \eqref{eq:gsm_dictionary} & phase-specific death rates \\
$k_G$, $k_S$, $k_M$; $\kappa_2$, $\kappa_3$ & \eqref{eq:gsm_dictionary} & kill per unit dose of the cycle-independent agent in each phase; kill per unit dose of the $S$- and $M$-phase agents \\
$C$, $w$, $w_{\max}$ & \eqref{eq:gsm_pkpd} & drug concentration; infusion rate; its maximum \\
$\lambda_e$ & \eqref{eq:gsm_pkpd} & elimination (clearance) rate of the drug \\
$h$, $\EC$ & \eqref{eq:gsm_pkpd} & \newm ($h$) Hill exponent; half-maximal concentration \\
$g_1,\dots,g_4$ & \eqref{eq:gsm_vectorfields} & control vector fields of $u_1,\dots,u_4$ \\
$\pi_S$, $\pi_M$ & \eqref{eq:gsm_pi} & probabilities of completing $S$ and $M$ \\
$\Rcyc$ & \eqref{eq:gsm_R} & per-cycle reproductive number, $2\pi_S\pi_M$ \\
$\Neff$ & \eqref{eq:gsm_Neff} & reproductive-value-weighted burden \\
$S^\star$, $M^\star$ & \eqref{eq:gsm_qss} & quasi-steady values of $S$ and $M$ \\
$\cycfracu$ & \eqref{eq:gsm_epsu} & cycling fraction weighted by reproductive value under drug \\
$\lambda$, $\lambda_{\rm dom}$ & \eqref{eq:gsm_undrugged_rate}, \eqref{eq:gsm_signmatch} & \newm Malthusian growth rate, the dominant eigenvalue \\
\bottomrule
\end{longtable}\addtocounter{table}{-1}}

\notblock{sec:ns-hjb}{Scheduling a cycle-independent and a cycle-specific agent}
{\small
\begin{longtable}{@{}p{0.20\linewidth}p{0.12\linewidth}p{0.62\linewidth}@{}}
\toprule
Symbol & Where & Meaning \\
\midrule
\endhead
$u$, $v$ & \eqref{eq:ns_dynamics} & \newm ($v$) doses of the cycle-independent and the cycle-specific agent \\
$k$, $N_0$ & \eqref{eq:ns_dynamics} & kill per unit dose of $u$; presenting burden \\
$c_T$ & \eqref{eq:ns_cost} & weight on the terminal burden \\
$\Amax^{(u)}$, $\Amax^{(v)}$ & \eqref{eq:ns_budgets} & cumulative-dose ceilings \\
$y_u$, $y_v$ & \eqref{eq:ns_augmented} & cumulative doses as auxiliary states \\
$\costate_u$, $\costate_v$ & \eqref{eq:ns_hamiltonian} & their costates \\
$\lambda_u$, $\lambda_v$ & \eqref{eq:ns_slackness} & constant multipliers of the dose ceilings (shadow prices); from \cref{sec:resistance} on, $\lambda_u$ is an imposed price instead \\
$x$ & \eqref{eq:ns_logdynamics} & \newm log-burden, $\ln N$ \\
$q$ & \S\labelcref{sec:ns-pmp} & log-costate, $\costate N$ \\
$\sigma_u$, $\sigma_v$ & \eqref{eq:ns_switching} & switching functions of $u$ and $v$ \\
$D_u$, $D_v$, $J_{\rm aug}$ & \eqref{eq:ns_jaug} & delivered doses; cost augmented by their price \\
\bottomrule
\end{longtable}\addtocounter{table}{-1}}

\notblock{sec:cytostatic}{Adding a third, cytostatic, agent}
{\small
\begin{longtable}{@{}p{0.20\linewidth}p{0.12\linewidth}p{0.62\linewidth}@{}}
\toprule
Symbol & Where & Meaning \\
\midrule
\endhead
$w$ & \eqref{eq:cyt_dynamics} & \newm dose of the cytostatic agent \\
$\lambda_w$, $\sigma_w$ & \eqref{eq:cyt_switching} & its multiplier and switching function \\
\bottomrule
\end{longtable}\addtocounter{table}{-1}}

\notblock{sec:toxicity}{Toxicity as a state variable: myelosuppression}
{\small
\begin{longtable}{@{}p{0.20\linewidth}p{0.12\linewidth}p{0.62\linewidth}@{}}
\toprule
Symbol & Where & Meaning \\
\midrule
\endhead
$P$, $C$ & \eqref{eq:tox_marrow} & \newm marrow precursors; circulating neutrophils. Both are normalised to $1$ at the untreated steady state \\
$k_m$, $\eta$ & \eqref{eq:tox_marrow} & maturation rate; \newm exponent of the feedback on precursors \\
$\kappa$ & \eqref{eq:tox_marrow} & marrow potency, the precursor kill per unit dose \\
$C_{\rm ss}$ & \eqref{eq:tox_plateau} & neutrophil plateau under a constant dose \\
$U$, $t^\ast$, $C_{\min}$ & \eqref{eq:tox_nadir} & cumulative dose of a pulse; time of the nadir; nadir \\
$h(C)$, $C_{\rm crit}$, $m$ & \eqref{eq:tox_hazard} & \newm toxicity hazard per day; its threshold (grade 4); its steepness \\
$c_C$, $c_P$ & \eqref{eq:tox_hazard} & weights of the terminal marrow penalty \\
$w$ & \eqref{eq:tox_hazard} & \newm price of one unit of toxicity hazard \\
$\costate_N$, $\costate_P$ & \eqref{eq:tox_switching} & costates of $N$ and $P$ \\
\bottomrule
\end{longtable}\addtocounter{table}{-1}}

\notblock{sec:immune}{The immune compartment as a state variable: bistability and basins of attraction}
{\small
\begin{longtable}{@{}p{0.20\linewidth}p{0.12\linewidth}p{0.62\linewidth}@{}}
\toprule
Symbol & Where & Meaning \\
\midrule
\endhead
$I$, $\gimm$ & \eqref{eq:imm_dynamics} & immune competence; kill rate per unit competence \\
$s_0$, $\delta_I$ & \eqref{eq:imm_dynamics} & influx of effectors; their decay rate \\
$\sigma(N)$, $\mu$, $N_\dagger$ & \eqref{eq:imm_sigma} & \newm stimulation of the immune system by the tumour; its strength; the burden at which suppression takes over \\
$\kappa_I$ & \S\labelcref{sec:immune-drugs} & loss of immune competence per unit cytotoxic dose \\
$g_A$, $\Gamma_A$ & \eqref{eq:imm_gA} & adoptive transfer or vaccination, as an additive source \\
$g_C$, $\theta$ & \eqref{eq:imm_gC} & cytokine expansion; \newm its rate per unit competence \\
$g_B$, $\phi$ & \eqref{eq:imm_gB} & checkpoint blockade; \newm its efficacy \\
$v$ & \S\labelcref{sec:immune-drugs} & \newm dose of the immunotherapy \\
$A_u$, $A_v$ & \eqref{eq:imm_cost} & cumulative-dose ceilings, the $\Amax^{(u)}$, $\Amax^{(v)}$ of \cref{sec:ns-hjb} \\
$\costate_I$ & \eqref{eq:imm_switching} & costate of $I$ \\
\bottomrule
\end{longtable}\addtocounter{table}{-1}}

\notblock{sec:resistance}{Resistance and the convexity of the harm function}
{\small
\begin{longtable}{@{}p{0.20\linewidth}p{0.12\linewidth}p{0.62\linewidth}@{}}
\toprule
Symbol & Where & Meaning \\
\midrule
\endhead
$S$, $\Rz$ & \eqref{eq:sr_dynamics} & \newm sensitive and resistant clones; $N=S+\Rz$ \\
$\muth_0$, $\muth_1$ & \eqref{eq:sr_dynamics} & spontaneous and drug-induced hazards of the transition $S\to\Rz$ \\
$\eps_R$ & \eqref{eq:sr_dynamics} & relative proliferative fitness of resistant cells; $1-\eps_R$ is the cost of resistance \\
$K_R$ & \eqref{eq:sr_KR} & burden above which the resistant clone declines \\
$m$ & \eqref{eq:sr_cost} & \newm exponent of the harm $(N/K)^m$ \\
$\lambda_u$, $c_H$ & \eqref{eq:sr_cost} & \newm price of a unit of dose; weight on the terminal harm \\
TTP & \S\labelcref{sec:sr-convexity} & time to progression, the first time $N$ reaches $0.80K$ \\
$\costate_S$, $\costate_R$ & \eqref{eq:sr_switching} & costates of $S$ and $\Rz$ \\
$P$ & \eqref{eq:persist_dynamics} & \newm drug-tolerant (persister) compartment \\
$\varphi(u)$; $\varphi_0$, $\varphi_1$ & \eqref{eq:persist_dynamics} & rate of entry into tolerance, $\varphi_0+\varphi_1u$ \\
$\omega(u)$; $\omega_0$, $\chi$ & \eqref{eq:persist_dynamics} & rate of reversion, $\omega_0(1-\chi u)$; $\chi$ is how far the drug blocks the exit from tolerance \\
$\eps_P$ & \eqref{eq:persist_dynamics} & relative proliferative fitness of tolerant cells \\
\bottomrule
\end{longtable}\addtocounter{table}{-1}}

\notblock{sec:soc}{Optimal control of a counting process}
{\small
\begin{longtable}{@{}p{0.20\linewidth}p{0.12\linewidth}p{0.62\linewidth}@{}}
\toprule
Symbol & Where & Meaning \\
\midrule
\endhead
$n$ & \eqref{eq:soc_bellman} & integer cell count \\
$c(n,u)$ & \eqref{eq:soc_bellman} & \newm running cost \\
$q^u(n\to n')$ & \eqref{eq:soc_bellman} & \newm jump rate from $n$ to $n'$ under control $u$ \\
$\Ben$ & \eqref{eq:soc_benefit} & benefit, $-\Val$ \\
$\lambda$ & \eqref{eq:soc_bd_bellman} & \newm per-cell birth rate \\
$\Delta^{\pm}$ & \eqref{eq:soc_bd_bellman} & forward and backward differences in $n$ \\
$\sigma(n,t)$ & \eqref{eq:soc_switching} & \newm switching function of the counting process \\
$q(t)$ & \eqref{eq:soc_product} & \newm extinction probability by $T$ of a clone founded by one cell, so that $\Ben=q^n$ \\
$n_0$ & \eqref{eq:soc_mean} & initial count \\
\bottomrule
\end{longtable}\addtocounter{table}{-1}}

\notblock{sec:bd}{Cure as an objective: the birth--death process}
{\small
\begin{longtable}{@{}p{0.20\linewidth}p{0.12\linewidth}p{0.62\linewidth}@{}}
\toprule
Symbol & Where & Meaning \\
\midrule
\endhead
$\mu(t)$ & \eqref{eq:bd_rates} & \newm per-cell death rate, $\delta+ku$ \\
$\rho(t)$, $w(0)$ & \eqref{eq:bd_kendall} & \newm $\int_0^t(\mu-\lambda)\,\dd s$; Kendall's auxiliary quantity \\
$\lambda_u$ & \eqref{eq:bd_priced} & price of a unit of dose, as in \cref{sec:resistance} \\
$\bar n(t)$ & \eqref{eq:bd_price_policy} & futility boundary: treat only while $1\le n\le\bar n(t)$ \\
\bottomrule
\end{longtable}\addtocounter{table}{-1}}

\notblock{sec:sr-stoch}{Two clones in the branching regime: an exact solution}
{\small
\begin{longtable}{@{}p{0.20\linewidth}p{0.12\linewidth}p{0.62\linewidth}@{}}
\toprule
Symbol & Where & Meaning \\
\midrule
\endhead
$\nu(u)$; $\nu_0$, $\nu_1$ & \eqref{eq:sr_nu} & conversion (mutation) hazard $\nu_0+\nu_1u$, the discrete counterpart of $\muth_0+\muth_1u$ in \cref{sec:resistance} \\
$s$, $r$ & \eqref{eq:sr_generator} & sensitive and resistant cell counts \\
$\lambda_R$, $\delta_R$ & \eqref{eq:sr_generator} & birth and death rates of resistant cells \\
$\Lgen^u$ & \eqref{eq:sr_generator} & generator of the Markov jump process under control $u$ \\
$s_0$ & \S\labelcref{sec:sr-stoch-model} & \newm initial sensitive count \\
$C$ & \eqref{eq:sr_event} & \newm cure event: the sensitive line is extinct by $T$ and produced no resistant cell \\
$Q(t)$ & \eqref{eq:sr_stoch_riccati} & probability of $C$ for a line founded by one sensitive cell \\
$y$, $r_\pm$ & \eqref{eq:sr_stoch_secondorder}, \eqref{eq:sr_stoch_roots} & linearising variable, $Q=1+\dot y/(\lambda y)$; roots of the constant-rate problem \\
$q_R(t)$ & \eqref{eq:sr_stoch_exactricc} & extinction probability by $T$ of a resistant line born at $t$ \\
$Q_S$, $Q_P$, $p_0$ & \eqref{eq:persist_riccati} & the pair of extinction probabilities with a tolerant compartment; initial tolerant count \\
$\delta_P$, $\psi$ & \eqref{eq:persist_riccati} & death rate of a tolerant cell; rate at which a tolerant cell converts to resistance \\
$\Phi(t)$, $Q^\star$ & \eqref{eq:sr_stoch_switch}, \eqref{eq:sr_stoch_switchdot} & \newm positive integrating factor; $k/(k+\nu_1)$ \\
$\bar s(t)$ & \eqref{eq:sr_price_policy} & treatment boundary for the priced problem \\
\bottomrule
\end{longtable}\addtocounter{table}{-1}}

\notblock{sec:twodrug}{Two drugs and two resistance mutations}
{\small
\begin{longtable}{@{}p{0.20\linewidth}p{0.12\linewidth}p{0.62\linewidth}@{}}
\toprule
Symbol & Where & Meaning \\
\midrule
\endhead
$u_A$, $u_B$; $k_A$, $k_B$ & \S\labelcref{sec:td-setup} & doses of the two agents; kill per unit dose of each \\
$S$, $R_A$, $R_B$, $R_{AB}$ & \eqref{eq:td_types} & sensitive cells, cells resistant to $A$, to $B$, and to both \\
$\muth_A$, $\muth_B$ & \eqref{eq:td_lattice} & mutation hazards to resistance against $A$ and against $B$ \\
$\muth_{A0}$, $\muth_{A1}$, $\muth_{B0}$, $\muth_{B1}$ & \eqref{eq:td_induction} & their spontaneous and drug-induced parts \\
$\mathcal A$ & \eqref{eq:td_budget} & total dose budget \\
$h$, $z_h$, $n_h$ & \eqref{eq:td_product} & \newm cell type; extinction probability of a clone founded by one type-$h$ cell; number of type-$h$ cells \\
$\mu_h$, $\Theta_h$, $\muth_{hh'}$ & \eqref{eq:td_cascade} & death rate of type $h$; its total mutation hazard; the hazard $h\to h'$ \\
$\varepsilon_h$ & Rem.~\labelcref{rem:td_firstmoment} & \newm $1-z_h$, the probability that a type-$h$ clone survives \\
$\alpha$ & \eqref{eq:td_saturated} & \newm mutation probability per daughter cell \\
$\bar N$ & \eqref{eq:td_conditioning} & burden at which the mutant count is evaluated \\
$\phi(t)$ & \eqref{eq:td_allocation} & \newm fraction of the dose allocated to $A$ \\
$\sigma_A$, $\sigma_B$; $\costate_h$ & \eqref{eq:td_switch} & switching functions of $u_A$, $u_B$; costate of $z_h$ \\
\bottomrule
\end{longtable}\addtocounter{table}{-1}}

\notblock{sec:pomdp}{Partially Observable Decision Processes}
{\small
\begin{longtable}{@{}p{0.20\linewidth}p{0.12\linewidth}p{0.62\linewidth}@{}}
\toprule
Symbol & Where & Meaning \\
\midrule
\endhead
$\mathcal X$, $\mathcal A$, $\mathcal Z$ & \eqref{eq:pomdp-tuple} & \newm ($\mathcal A$) sets of states, actions and observations \\
$\mathsf P$, $\mathsf O$ & \eqref{eq:pomdp-tuple} & transition and observation kernels \\
$\mathcal I_t$; $z_t$, $a_t$ & \eqref{eq:pomdp-Info} & information available at $t$; observation and \newm action \\
$b_t$, $\Delta(\mathcal X)$ & \eqref{eq:pomdp-belief} & \newm ($b$) belief; the simplex of beliefs \\
$\ell(x,a)$ & \eqref{eq:pomdp-cost} & running cost \\
$\Phi(b,a,z)$ & \eqref{eq:pomdp-bayes} & \newm Bayes operator \\
$\mathsf Z(z\mid b,a)$ & \eqref{eq:pomdp-eviden} & predictive likelihood of the next observation \\
$\Val_t(b)$ & \eqref{eq:pomdp-bellman} & cost-to-go on the belief simplex \\
$\mathcal G_a$ & \eqref{eq:pomdp-flow} & generator of $\mathsf P$ in continuous time \\
$g(x)$, $b^\star$ & \eqref{eq:pomdp-stop} & \newm cost of stopping in $x$; threshold belief for stopping \\
\bottomrule
\end{longtable}\addtocounter{table}{-1}}

\notblock{sec:rescan}{Molecular surveillance after therapy}
{\small
\begin{longtable}{@{}p{0.20\linewidth}p{0.12\linewidth}p{0.62\linewidth}@{}}
\toprule
Symbol & Where & Meaning \\
\midrule
\endhead
$x$, $\varnothing$ & \eqref{eq:rescan-X} & \newm size of the residual clone; the state with no clone \\
$r$ & \eqref{eq:rescan-r} & \newm net regression rate under therapy \\
$\mu$, $\varphi$ & \eqref{eq:rescan-gen} & \newm growth rate of the clone (a Yule process); test function \\
$Y$, $c$ & \eqref{eq:rescan-O} & reads returned by an assay; \newm reads per cell \\
$\kappa$, $N_{\rm harm}$ & \eqref{eq:rescan-costs} & \newm cost per day of an undetected clone of size at least $N_{\rm harm}$ \\
$c_a$, $M$ & \eqref{eq:rescan-costs} & cost of an assay; \newm cost of discharging a patient who still carries a clone \\
$\mathcal F$, $\rho$, $d$ & \eqref{eq:rescan-family} & family of generating functions closed under the filter; \newm its geometric ratio; its degree \\
$q$ & \eqref{eq:rescan-neg} & \newm probability that one cell gives no read, $\e^{-c}$ \\
$p$, $\theta$ & \eqref{eq:rescan-mixture} & \newm probability that a clone exists; geometric parameter of its size \\
$\nu_0$ & \eqref{eq:rescan-p} & \newm hazard of founding a clone, per cell per day (the $\muth_0$ of \cref{sec:resistance}) \\
$T_{\rm harm}$; $\alpha$, $\beta$ & \eqref{eq:rescan-gumbel} & time to reach $N_{\rm harm}$; \newm its Gumbel location and scale \\
$v$, $w$ & \eqref{eq:rescan-coords} & \newm expected clone size given that a clone exists; log-odds that a clone exists \\
$c_r$, $c_m$ & \eqref{eq:rescan-ode} & read rate per cell and cost per unit time of continuous monitoring \\
$r_{\rm NB}$, $\varsigma$ & \S\labelcref{sec:rescan-limitation-scope} & parameters of the negative-binomial read model (overdispersed shedding) \\
$\theta_\infty$, $A$ & \eqref{eq:rescan-fixed}, \S\labelcref{sec:rescan-continuous} & stable fixed point of $\theta$; \newm $(1-\theta_\infty)^{N_{\rm harm}-1}$ \\
$t^\star_{\rm disch}$ & \eqref{eq:rescan-tdisch} & optimal discharge time \\
\bottomrule
\end{longtable}\addtocounter{table}{-1}}

\notblock{sec:marrow-pomdp}{Dose adaptation with unknown marrow sensitivity}
{\small
\begin{longtable}{@{}p{0.20\linewidth}p{0.12\linewidth}p{0.62\linewidth}@{}}
\toprule
Symbol & Where & Meaning \\
\midrule
\endhead
$\kappa$ & \S\labelcref{sec:marrow-model} & marrow potency of \eqref{eq:tox_marrow}, here the hidden parameter \\
$h$, $b_h$ & \eqref{eq:marrow-bellman} & \newm hypothesis (a value of $\kappa$); the weight the belief places on it \\
$\ell(h,u)$, $y$ & \eqref{eq:marrow-bellman} & \newm cost of a cycle under hypothesis $h$; \newm measured log-nadir \\
$k$, $K$ & \eqref{eq:marrow-bellman} & \newm cycle index; number of cycles \\
$r$, $\xi_h$ & Rem.~\labelcref{rem:marrow-shift} & \newm reference hypothesis; log-odds $\ln(b_h/b_r)$ \\
$m_h(u)$, $\sigma$ & \eqref{eq:marrow-shift} & \newm log-nadir predicted by $h$ at dose $u$; \newm standard deviation of the assay noise \\
\bottomrule
\end{longtable}\addtocounter{table}{-1}}

\notblock{sec:rl}{Fundamentals of model-free optimal control}
{\small
\begin{longtable}{@{}p{0.20\linewidth}p{0.12\linewidth}p{0.62\linewidth}@{}}
\toprule
Symbol & Where & Meaning \\
\midrule
\endhead
$P(\cdot\mid x,u)$, $c(x,u)$ & \eqref{eq:rl-bellman} & \newm transition kernel; \newm cost per stage \\
$j$, $M$, $\Val_j$ & \eqref{eq:rl-bellman} & stage; \newm number of stages; cost-to-go at stage $j$ \\
$\gamma$ & Rem.~\labelcref{rem:rl-discount} & \newm discount per stage \\
$(x_k,u_k,c_k,x_{k+1})$ & \eqref{eq:rl-sample} & one sampled transition \\
$Q_j(x,u)$ & \eqref{eq:rl-qdef} & \newm action cost, the $Q$-factor \\
$\mu$, $\Val^\mu$, $\delta_k$ & \eqref{eq:rl-tdzero} & \newm policy; its cost-to-go; temporal-difference error \\
$\alpha$ & \eqref{eq:rl-tdupdate} & \newm step size \\
$\theta$, $Q_\theta$ & \eqref{eq:rl-semigrad} & \newm parameters of the approximation; parametrised $Q$-factor \\
$\mu_\theta$, $d^{\mu}$ & \eqref{eq:rl-pg} & parametrised policy; its state--action occupancy \\
$\mathcal D$, $n$ & \eqref{eq:rl-batch} & \newm ($n$) batch of logged transitions; its size \\
$\beta$ & \eqref{eq:rl-batch} & \newm behaviour policy that generated the batch \\
$Q^{(m)}$, $y_i^{(m)}$, $\mathcal Q$ & \eqref{eq:rl-fqi} & \newm ($m$) $m$-th fitted-$Q$ iterate; its regression targets; the function class \\
$\widehat P$, $\widehat c$, $n(x,u)$ & \eqref{eq:rl-mle} & empirical model; visit count of $(x,u)$ \\
$C_\infty$; $\pi$, $d^\pi$, $d^\beta$ & \eqref{eq:rl-concentrability} & \newm ($C$) concentrability coefficient; learned policy and the occupancies of the learned and behaviour policies \\
$\varepsilon_{\rm fit}$ & \eqref{eq:rl-concentrability} & \newm regression error per iteration \\
$\tau$, $\mathcal A_\tau$, $\widehat\beta$ & \eqref{eq:rl-bcq} & \newm support threshold; actions allowed by it; estimated behaviour policy \\
$W$, $m$ & \eqref{eq:rl-iql} & \newm expectile value; expectile level, $m<\tfrac12$ \\
$\lambda$ & \eqref{eq:rl-cql} & \newm weight of the conservative penalty \\
$\kappa$ & \S\labelcref{sec:rl-offline} & \newm pessimism coefficient of the penalty $\kappa\,n(x,u)^{-1/2}$ \\
\bottomrule
\end{longtable}\addtocounter{table}{-1}}

\notblock{sec:trial-rl}{Clinical trials of schedules as a bandit problem}
{\small
\begin{longtable}{@{}p{0.20\linewidth}p{0.12\linewidth}p{0.62\linewidth}@{}}
\toprule
Symbol & Where & Meaning \\
\midrule
\endhead
$f_0$ & \S\labelcref{sec:trial-rl-setup} & \newm initial resistant fraction \\
$D$ & \S\labelcref{sec:trial-rl-delay} & readout delay, measured in patients enrolled \\
$N$ & \S\labelcref{sec:trial-rl-delay} & \newm trial size, in patients \\
\bottomrule
\end{longtable}\addtocounter{table}{-1}}

\notblock{sec:offline-rl}{Offline Reinforcement Learning from standard-of-care records}
{\small
\begin{longtable}{@{}p{0.20\linewidth}p{0.12\linewidth}p{0.62\linewidth}@{}}
\toprule
Symbol & Where & Meaning \\
\midrule
\endhead
$x$, $f$ & \eqref{eq:off-state} & \newm observation, the binned $(\log_{10}(N/K),\log_{10}f)$; \newm resistant fraction $\Rz/N$ \\
$\eps$ & \S\labelcref{sec:offline-rl-setup} & \newm fraction of prescriptions drawn at random from the dose grid \\
\bottomrule
\end{longtable}\addtocounter{table}{-1}}

\Needspace{10\baselineskip}
{\small
\begin{longtable}{@{}p{0.10\linewidth}p{0.84\linewidth}@{}}
\caption{Letters that carry more than one meaning. The meaning is fixed by the
section in which the letter is used.}
\label{tab:not-reuse}\\
\toprule
Letter & Meanings (section) \\
\midrule
\endfirsthead
\toprule
Letter & Meanings (section) \\
\midrule
\endhead
$\alpha$ & recruitment rate (\labelcref{sec:cellcycle}--\labelcref{sec:resistance}); mutation probability per daughter (\labelcref{sec:twodrug}); Gumbel location (\labelcref{sec:rescan}); step size (\labelcref{sec:rl}) \\
$\beta$ & $S\to M$ transit rate (\labelcref{sec:cellcycle}); Gumbel scale (\labelcref{sec:rescan}); behaviour policy (\labelcref{sec:rl}, \labelcref{sec:offline-rl}) \\
$\gamma$ & $M\to 2G$ transit rate (\labelcref{sec:cellcycle}); discount per stage (\labelcref{sec:rl}) \\
$\eps,\epsilon$ & needle duration (\labelcref{sec:oc-fundamentals}); cycling fraction (\labelcref{sec:cellcycle}); relative fitness $\eps_R$, $\eps_P$ (\labelcref{sec:resistance}); survival probability $\varepsilon_h$ (\labelcref{sec:twodrug}); fitting error (\labelcref{sec:rl}); randomised fraction (\labelcref{sec:offline-rl}) \\
$\theta$ & surviving fraction in $M$ (\labelcref{sec:cellcycle}); cytokine rate (\labelcref{sec:immune}); transition hazards (\labelcref{sec:resistance}, \labelcref{sec:twodrug}; written $\nu_0$ in \labelcref{sec:rescan}); geometric parameter of the belief (\labelcref{sec:rescan}); parameters of the approximation (\labelcref{sec:rl}) \\
$\kappa$ & phase kill $\kappa_2,\kappa_3$ (\labelcref{sec:cellcycle}); marrow potency (\labelcref{sec:toxicity}, \labelcref{sec:marrow-pomdp}); immune loss $\kappa_I$ (\labelcref{sec:immune}); cost of delayed detection (\labelcref{sec:rescan}); pessimism (\labelcref{sec:rl}) \\
$\lambda$ & growth rate (\labelcref{sec:cellcycle}; the clearance rate there is $\lambda_e$); multipliers and prices $\lambda_u$, $\lambda_v$, $\lambda_w$ (\labelcref{sec:ns-hjb}--\labelcref{sec:sr-stoch}); birth rate (\labelcref{sec:soc}--\labelcref{sec:twodrug}); penalty weight (\labelcref{sec:rl}) \\
$\mu$ & phase death rates (\labelcref{sec:cellcycle}); immune stimulation strength (\labelcref{sec:immune}); death rate (\labelcref{sec:bd}--\labelcref{sec:twodrug}); clone growth rate (\labelcref{sec:rescan}); policy (\labelcref{sec:rl}) \\
$\rho$ & discount rate (\labelcref{sec:oc-fundamentals}); integrated net death rate (\labelcref{sec:bd}); geometric ratio (\labelcref{sec:rescan}) \\
$\sigma$ & switching functions (\labelcref{sec:oc-fundamentals}--\labelcref{sec:twodrug}); immune stimulation $\sigma(N)$ (\labelcref{sec:immune}); assay noise (\labelcref{sec:marrow-pomdp}) \\
$\phi,\varphi$ & surviving fraction in $S$ (\labelcref{sec:cellcycle}); checkpoint efficacy (\labelcref{sec:immune}); entry into tolerance (\labelcref{sec:resistance}); test function (\labelcref{sec:rescan}); dose allocation (\labelcref{sec:twodrug}) \\
$\Phi$ & state-transition matrix (\labelcref{sec:oc-fundamentals}); integrating factor (\labelcref{sec:sr-stoch}); Bayes operator (\labelcref{sec:pomdp}--\labelcref{sec:marrow-pomdp}) \\
$C$ & drug concentration (\labelcref{sec:cellcycle}); neutrophils (\labelcref{sec:toxicity}); cure event (\labelcref{sec:sr-stoch}); concentrability $C_\infty$ (\labelcref{sec:rl}) \\
$h$ & terminal cost (\labelcref{sec:oc-fundamentals}, \labelcref{sec:rl}); Hill exponent (\labelcref{sec:cellcycle}); toxicity hazard (\labelcref{sec:toxicity}); cell type (\labelcref{sec:twodrug}); hypothesis (\labelcref{sec:marrow-pomdp}) \\
$K$ & carrying capacity; number of cycles (\labelcref{sec:marrow-pomdp}) \\
$M$ & $G_2$/mitosis compartment (\labelcref{sec:cellcycle}); cost of a missed clone (\labelcref{sec:rescan}); number of stages (\labelcref{sec:rl}) \\
$m$ & steepness of the toxicity hazard (\labelcref{sec:toxicity}); harm exponent (\labelcref{sec:resistance}, \labelcref{sec:offline-rl}); predicted log-nadir $m_h$ (\labelcref{sec:marrow-pomdp}); iterate index and expectile level (\labelcref{sec:rl}) \\
$N$ & tumour burden; trial size (\labelcref{sec:trial-rl}) \\
$P$ & marrow precursors (\labelcref{sec:toxicity}); tolerant compartment (\labelcref{sec:resistance}); transition kernel (\labelcref{sec:rl}) \\
$p$ & costate (\labelcref{sec:oc-fundamentals}--\labelcref{sec:twodrug}); probability that a clone exists (\labelcref{sec:rescan}) \\
$q$ & log-costate (\labelcref{sec:ns-hjb}, \labelcref{sec:cytostatic}); jump rate and extinction probability (\labelcref{sec:soc}--\labelcref{sec:bd}); no-read probability (\labelcref{sec:rescan}) \\
$r$ & resistant count (\labelcref{sec:sr-stoch}); regression rate (\labelcref{sec:rescan}); reference hypothesis (\labelcref{sec:marrow-pomdp}) \\
$S$ & $S$-phase compartment (\labelcref{sec:cellcycle}); sensitive clone (\labelcref{sec:resistance}, \labelcref{sec:twodrug}) \\
$s_0$ & effector influx (\labelcref{sec:immune}); initial sensitive count (\labelcref{sec:sr-stoch}) \\
$v$, $w$ & needle value (\labelcref{sec:oc-fundamentals}); second and third doses (\labelcref{sec:ns-hjb}--\labelcref{sec:immune}); infusion rate (\labelcref{sec:cellcycle}); toxicity price (\labelcref{sec:toxicity}); Kendall's $w(0)$ (\labelcref{sec:bd}); clone size and log-odds (\labelcref{sec:rescan}) \\
$x$ & state (\labelcref{sec:oc-fundamentals}, \labelcref{sec:pomdp}, \labelcref{sec:rl}); log-burden (\labelcref{sec:ns-hjb}); clone size (\labelcref{sec:rescan}); binned observation (\labelcref{sec:offline-rl}) \\
$y$ & dose states $y_u,y_v$ (\labelcref{sec:ns-hjb}); linearising variable (\labelcref{sec:sr-stoch}); log-nadir (\labelcref{sec:marrow-pomdp}); regression targets (\labelcref{sec:rl}) \\
\bottomrule
\end{longtable}}